\documentclass[11pt,letterpaper]{article}
\usepackage[T1]{fontenc}
\usepackage[utf8]{inputenc}
\usepackage{lmodern}
\usepackage{amsmath,amssymb,amsthm,mathtools}
\usepackage[margin=1in]{geometry}
\usepackage{graphicx,booktabs,array,enumitem,microtype,xcolor}
\usepackage{needspace}
\usepackage[ruled,vlined,linesnumbered,noend]{algorithm2e}
\DontPrintSemicolon
\SetAlgoCaptionSeparator{.}
\renewcommand{\thealgocf}{\Alph{algocf}}
\usepackage{tikz}
\usepackage[numbers,sort&compress]{natbib}
\usepackage[colorlinks=true,linkcolor=blue!45!black,citecolor=blue!45!black,urlcolor=blue!45!black]{hyperref}
\newtheorem{theorem}{Theorem}[section]
\newtheorem{lemma}[theorem]{Lemma}

\newtheorem{corollary}[theorem]{Corollary}
\newtheorem{claim}[theorem]{Claim}

\newtheorem*{claim*}{Claim}
\newtheorem*{fact*}{Fact}
\newtheorem*{observation*}{Observation}
\theoremstyle{definition}
\newtheorem{definition}[theorem]{Definition}
\newtheorem{remark}[theorem]{Remark}
\newtheorem*{remark*}{Remark}
\newcommand{\cre}{\mathsf{cr}}
\newcommand{\cost}{\mathsf{cost}}

\newcommand{\opt}{\mathsf{opt}}
\newcommand{\OPT}{\mathsf{OPT}}
\newcommand{\bl}{\operatorname{bl}}
\newcommand{\br}{\operatorname{br}}
\newcommand{\comp}{\operatorname{comp}}

\newcommand{\authornote}[2]{\par\smallskip\noindent\begingroup\color{red!65!black}\textbf{Author checkpoint #1.} #2\par\endgroup\smallskip}

\newcommand{\gluingnote}[1]{\authornote{gluing}{#1}}
\title{Improved Approximations for Two-Edge-Connected and Two-Vertex-Connected Spanning Subgraphs%
\thanks{An earlier version of this manuscript was submitted to
STOC 2027 (submission no.~1163) in November 2026.}}
\author{Afrouz Jabal Ameli\\
Utrecht University\\
\texttt{a.jabalameli@uu.nl}}
\date{}
\begin{document}
\pagenumbering{roman}
\begin{titlepage}
\maketitle
\begin{abstract}
The minimum 2-edge-connected and 2-vertex-connected spanning
subgraph problems ask for a spanning network that survives any
single edge or vertex failure, respectively, using as few edges
as possible. We develop approximation algorithms with
ratios $1040/833+\varepsilon<1.2485+\varepsilon$ for edge
connectivity and $13/10+\varepsilon$ for vertex connectivity,
for every fixed $\varepsilon>0$.

One of our main technical contributions is a highly cost-efficient bridge covering
through combinatorial exchanges with simple credit accounting,
without borrowing credits from later operations. For 2VCSS, we develop a cut-vertex-covering procedure with
similarly small credit requirements. We connect techniques developed for the
two problems: maintaining a large component supports the
vertex-connectivity exchanges, while eliminating small cycles
with multiple neighboring components strengthens edge-connectivity
augmentation. For 2ECSS, two algorithms exploit
complementary distributions of 4-cycles. One completes the solution
by solving a contracted instance exactly; its optimum also supplies
a lower bound for the approximation analysis.

Given a polynomial-time $\mu$-approximation for minimum
$\{3,4\}$-cycle-free 2-edge-cover, the corresponding bounds are
$11\mu/9+1/144+\varepsilon$ and $9\mu/7+\varepsilon$, respectively.
After the submission of this manuscript, Noguchi and Terao developed
a PTAS for $\{3,4\}$-cycle-free 2-matching. Combining their result
with ours yields unconditional approximation ratios of
$59/48+\varepsilon$ for edge connectivity and $9/7+\varepsilon$
for vertex connectivity. For sufficiently small $\varepsilon>0$,
the edge-connectivity ratio is strictly below $1.23$.
\end{abstract}
\end{titlepage}
\pagenumbering{arabic}

% \authornote{R0}{This version consolidates the technical arguments and
% their notation. The intended numerical results are recorded below,
% but are not asserted as completed theorems where an author checkpoint
% remains. The numerical comparison is now explicit. The remaining
% structural dependencies are identified where they are used.}

\part{Short version}\label{part:short}
\section{Introduction}
\label{short:sec:introduction}
Connectivity alone is insufficient for a network that must tolerate
failures. A connected network may fail after the loss of a single link
or a single node. The minimum 2-edge-connected spanning subgraph problem
(2ECSS) asks for a spanning subgraph that remains connected after any
one edge is deleted. The minimum 2-vertex-connected spanning subgraph
problem (2VCSS) imposes the analogous requirement for vertex deletion.
In both problems, the objective is to minimize the number of selected
edges in an undirected input graph.

Both problems are NP-hard: a feasible spanning subgraph on $n$ vertices
has at least $n$ edges, with equality precisely when it is a Hamiltonian
cycle. They are also APX-hard~\cite{CL,CristG}.
A common starting point is a sparse spanning subgraph in which
every vertex has degree at least two. The main difficulty is to
turn this local degree condition into global connectivity while
adding few edges. Both problems admit this approach, but their
augmentation procedures must preserve different structures:
eliminating bridges suffices within a connected component for
2ECSS, whereas 2VCSS must also eliminate cut vertices.

For 2ECSS, Khuller and Vishkin~\cite{KV} gave a $3/2$-approximation.
After further improvements~\cite{CSS}, the factor reached $4/3$
through two different approaches: the combinatorial algorithm
of Hunkenschr\"oder, Vempala, and Vetta~\cite{HVV}, and the
ear-decomposition approach of Seb\H{o} and Vygen~\cite{SV}.
Garg, Grandoni, and Jabal Ameli~\cite{GGA} improved this to
$118/89+\varepsilon$ by reducing to structured graphs that are
nearly 3-vertex-connected. Kobayashi and Noguchi~\cite{KN2023}
then obtained $1.3+\varepsilon$ by starting from a triangle-free
2-edge-cover and applying the augmentation framework of~\cite{GGA}.
Bosch-Calvo et al.~\cite{BGGHAL} achieved $5/4$, using a large
component to support the gluing of smaller components.
Hommelsheim, Lindermayr, and Liu~\cite{HLL}
subsequently improved the factor to $5/4-\eta$ for a constant $\eta\ge10^{-6}$.
Their two algorithms exploit complementary distributions of
4-cycles in the initial cover. This distinction is necessary for
their analysis because a $5/4$ budget allows each 4-cycle to pay
for one additional edge, whereas a smaller budget does not.

For 2VCSS, Khuller and Vishkin~\cite{KV} gave a $5/3$-approximation.
Garg, Vempala, and Singla~\cite{GVS}, and Cheriyan
and Thurimella~\cite{CT}, obtained $3/2$. Heeger and Vygen~\cite{HV}
improved the factor to $10/7$, and Bosch-Calvo, Grandoni, and
Jabal Ameli~\cite{BGJ} to $4/3$. Kobayashi and Noguchi~\cite{KN2026}
obtained $95/72+\varepsilon$; their joint work with
Jabal Ameli~\cite{JKN2026} improves this to $21/16+\varepsilon$. 

We develop the two-algorithm approach for 2ECSS further, combining
more efficient bridge covering with exact completion on a contracted
instance. We also connect the augmentation techniques for edge
and vertex connectivity, improving their credit budgets while
retaining simple accounting rules.

\subsection{Our contributions}
\label{short:subsec:intro-contributions}

\paragraph{Edge connectivity.}

We give two polynomial-time algorithms for 2ECSS. Comparing their
approximation ratios gives the following result.

\begin{theorem}
\label{short:thm:ecss-combined}
For every fixed
$\varepsilon>0$, the two algorithms give a polynomial-time
$(1040/833+\varepsilon)$-approximation for 2ECSS.
In particular, this gives a $1.2485$-approximation when
$\varepsilon$ is sufficiently small.
\end{theorem}
The algorithms exploit complementary distributions of 4-cycle
components in the initial cover. Their comparison distinguishes
cycles merged during augmentation from those surviving to the
final stage.

One of our main technical contributions is efficient combinatorial
bridge covering under considerably smaller credit budgets. The bridge-covering analysis of~\cite{HLL} uses a loan mechanism:
some credits required by the credit assignment are supplied
temporarily and must be repaid from savings obtained during
subsequent exchanges. The authors keep track of these debts
and ensure that all loans are repaid before bridge covering ends.
Our approach avoids this additional bookkeeping. Through a refined
combinatorial analysis, we find successful exchanges that can be
paid for directly from the available credits, retaining the simpler
accounting of earlier approaches while working with a substantially
smaller credit budget. Thus, our bridge-covering procedure improves
both credit efficiency and the simplicity of the accounting. A second contribution brings fixed-parameter
techniques into the gluing phase. After contracting the large
components, we solve the resulting bounded-treewidth instance
exactly and expand its solution to a spanning subgraph of the original graph. The treewidth
is bounded in terms of the fixed accuracy parameters, so this
step runs in polynomial time. The optimum of the contracted
instance also supplies a computable lower bound on the original
optimum. Combining this lower bound with the credit analysis
improves the approximation ratio; see
Section~\ref{sec:ecss-exact-completion}.

\Needspace{6\baselineskip}
\paragraph{Vertex connectivity.}
For 2VCSS, we obtain the following approximation.

\begin{theorem}\label{short:thm:vc-general}
For every fixed $\varepsilon>0$ there is a polynomial-time
$(13/10+\varepsilon)$-approximation algorithm for 2VCSS.
\end{theorem}
Here the central step is cut-vertex covering with only $1/5$
credit per bridge, compared with $1/4$ in earlier
approaches~\cite{BGJ,KN2026,JKN2026}, together with component
and block credits.
The exchanges eliminate cut vertices and join components while
preserving the structure required by subsequent exchanges.

These improvements connect techniques from the two problems.
We bring the strategy of creating and maintaining a sufficiently
large component from 2ECSS to 2VCSS. In the other direction, we
extend the treatment of small cycles with multiple neighbors
from 2VCSS to 2ECSS. The technical difficulty is to make these
operations compatible: each exchange must meet its smaller credit
budget and preserve the hypotheses needed by later operations.
Our structural invariants and exchange analysis provide this
connection.

Unlike the augmentation after initialization in~\cite{HLL}, our
algorithms also include steps that simply delete an eligible bridge,
even though this increases the number of connected components. These deletions simplify the case analyses
for bridge covering and cut-vertex covering by eliminating configurations
that would otherwise require additional augmentation arguments; see
Sections~\ref{sec:ecss-bridge-covering}
and~\ref{subsec:cut-vertex-covering-proof}.
We establish polynomial-time termination using potential functions
that track structural progress, together with cost
where appropriate.

\paragraph{Conditional results from restricted covers.}
A \emph{2-edge-cover} is a spanning subgraph in which every vertex
has degree at least two. It is \emph{$\{3,4\}$-cycle-free} if none
of its connected components is a triangle or a 4-cycle; these
cycles may still occur within larger components. Similarly,
a \emph{triangle-free 2-edge-cover} excludes triangles as entire components.
A minimum triangle-free 2-edge-cover can be computed in polynomial
time~\cite{KN2023,R-HartD}. Starting from such a cover led to the
$(1.3+\varepsilon)$-approximation for 2ECSS~\cite{KN2023} and
underlies subsequent improvements~\cite{BGGHAL,HLL}.
Triangle-free covers with additional cycle restrictions also support
the recent improvements for 2VCSS~\cite{KN2026,JKN2026}.
Excluding 4-cycle components as well motivates the following
conditional approximations.

\begin{theorem}
\label{short:thm:ecss-conditional}
Suppose there is a polynomial-time $\mu$-approximation algorithm
for minimum $\{3,4\}$-cycle-free 2-edge-cover in 2-edge-connected
graphs, where $\mu\ge1$.
For every fixed $\varepsilon>0$, there is a polynomial-time
\[
 \left(\frac{11}{9}\cdot \mu+\frac1{144}+\varepsilon\right)
 \text{-approximation for 2ECSS.}
\]
In particular, a PTAS for minimum $\{3,4\}$-cycle-free
2-edge-cover yields a
$(59/48+\varepsilon<1.23)$-approximation, for $\varepsilon$ small enough.
\end{theorem}

\begin{theorem}
\label{short:thm:vc-conditional}
Suppose there is a polynomial-time $\mu$-approximation algorithm
for minimum $\{3,4\}$-cycle-free 2-edge-cover in 2-edge-connected
graphs, where $\mu\ge1$. Then, for every fixed $\varepsilon>0$,
there is a polynomial-time $(\frac97\mu+\varepsilon)$-approximation
algorithm for 2VCSS.
\end{theorem}

The derivations appear in Sections~\ref{sec:short-ecss-ratios}
and~\ref{sec:short-vcss}; their full proofs are in
Sections~\ref{sec:ecss-final} and~\ref{sec:vc-final}.
%\authornote{V-conditional-dependency}{The vertex-connectivity
%conditional approximation retains the dependency on
%Lemma~\ref{lem:trans} and the canonicalization results of
%Section~\ref{subsec:strongly-canonical}.}
Under the same cover assumption, the approximation
in~\cite[Theorem 2]{HLL} is $1.24\mu+\varepsilon$ for 2ECSS.

The factors $11/9$ and $9/7$ are natural thresholds for our credit
assignments. Assigning two credits to a nine-edge 2EC component
gives cost $11$, and assigning two credits to a seven-edge 2VC
component gives cost $9$. These are thresholds of the accounting
scheme, not approximation-hardness bounds. Within this scheme,
improving on them requires a different treatment of these components. See Section~\ref{sec:ecss-credit-A} and
Lemma~\ref{lem:initial-cost} for the corresponding credit bounds.
For $\mu=1$, our edge-connectivity factor exceeds $11/9$ by only
$1/144$, while the vertex-connectivity factor reaches $9/7$,
in both cases up to the additive $\varepsilon$.

Restricted 2-matching connects these approximations to a natural
open optimization problem. A \emph{2-matching} is an edge set
in which every vertex has degree at most two. By
Lemma~\ref{lem:restricted-matching-cover}, a polynomial-time
$(1+\delta)$-approximation for maximum-cardinality 2-matching
with no triangle or 4-cycle yields a $(1+\delta)$-approximation
for the corresponding minimum-cover problem.
The triangle-free case is polynomial-time
solvable~\cite{KN2023,R-HartD}, and simpler approximation schemes
are also available~\cite{BGA,KN2025}.
In contrast, maximum-cardinality 2-matching with no cycle of
length three, four, or five is NP-hard~\cite{CP}.
The complexity of solving the $\{3,4\}$-cycle-free matching
and cover problems exactly remains open~\cite{BGA,HLL}.

\paragraph{Subsequent developments.}
After the submission of this manuscript to STOC 2027,
Noguchi and Terao~\cite[Theorem~1]{NT2026} gave a PTAS for
maximum-cardinality $\{3,4\}$-cycle-free 2-matching based on local search.
By Lemma~\ref{lem:restricted-matching-cover}, their PTAS also yields
a PTAS for the corresponding minimum 2-edge-cover problem.
Taking $\mu$ sufficiently close to one in
Theorems~\ref{short:thm:ecss-conditional} and~\ref{short:thm:vc-conditional}
therefore gives the following unconditional bounds
(see also~\cite[Corollary~2]{NT2026}).

\begin{corollary}\label{short:cor:nt-connectivity}
For every fixed $\varepsilon>0$, there exist polynomial-time
$(59/48+\varepsilon)$- and $(9/7+\varepsilon)$-approximation algorithms
for 2ECSS and 2VCSS, respectively.
\end{corollary}

Since $59/48<1.23$, the former is strictly below $1.23$
for sufficiently small $\varepsilon>0$.

\paragraph{Reusable bridge covering and further improvements.}
For 2ECSS, Algorithm A's bridge-covering procedure provides a
reusable first stage. In the absence of 4-cycle components, its
$2/9$ initial credit budget reaches the $11/9$ accounting threshold.
This lets future work focus on gluing under our structural and
credit bounds. Exact completion and its lower bound also allow
independent improvements: the conditional approximation can improve
through either a smaller bridge-covering budget for Algorithm A or
a stronger completion bound; the unconditional approximation can
also improve through Algorithm B. Improving a bound governing the
worst-case comparison can thus improve the overall ratio while
retaining the other stages and their structural requirements.

\paragraph{Organization.}\label{short:subsec:intro-organization}
In this short version, Section~\ref{sec:short-framework} describes the
framework, Section~\ref{sec:short-ecss} the two 2ECSS algorithms,
and Section~\ref{sec:short-vcss} the 2VCSS algorithm. We include
the accounting and approximation calculations and refer to full
proofs of the exchange lemmas. Part~\ref{part:full} contains the
complete manuscript, readable independently with the same notation.

\section{Preliminaries and augmentation framework}
\label{sec:short-framework}\label{short:subsec:intro-techniques}
The input $G=(V,E)$ is a finite simple undirected graph; write
$n=|V|$ and $m=|E|$. Our partial solutions are spanning subgraphs
of $G$, which we identify with their edge sets $S\subseteq E(G)$.
A bridge is an edge whose deletion increases the number of connected
components; a cut vertex is defined analogously by vertex deletion.
A graph is 2-edge-connected (2EC) if it is connected and has no
bridge, and 2-vertex-connected (2VC) if it has at least three
vertices and deleting any vertex leaves
it connected. Write $\opt_E(G)$ and $\opt_V(G)$ for the optimum
values of 2ECSS and 2VCSS, respectively, and $\opt(G)$ for the
optimum of the problem under consideration. 

A \emph{credit} is a nonnegative accounting allowance assigned to
part of $S$, rather than an input edge weight. If $\cre(S)$ is
the total allowance, set $\cost(S)=|S|+\cre(S)$.
An operation adding $a$ edges and deleting $d$ has nonincreasing
cost precisely when $a-d\le\cre(S)-\cre(S')$.
The right-hand side is the \emph{released credit}: it is measured
after reserving every credit required by the new partial solution. Bounding
the initial cost and maintaining cost monotonicity bounds the
size of the final solution. Each algorithm fixes its own assignment;
subscripts $A$, $B$, and $V$ identify the assignments for the two
2ECSS algorithms and the 2VCSS algorithm, respectively.

We use the common three-phase approach for these
and related network-design problems~\cite{GGA,BGGHAL,HLL,BGJ,CDGKN20,GAT}:
\begin{enumerate}
\item \emph{Preprocessing:} reduce to structured instances with
      useful separator and local-density exclusions.
\item \emph{Initialization:} compute a sparse 2-edge-cover and
      impose canonical properties without increasing its size.
\item \emph{Augmentation:} add and delete edges until the required
      connectivity is obtained, paying for the additions with credits.
      We call the process of joining distinct connected components
      \emph{gluing}.
\end{enumerate}
For every fixed $\varepsilon>0$, preprocessing allows us to work
with graphs satisfying additional structural restrictions, called
\emph{structured graphs}, with an additive loss of at most
$\varepsilon$ in the final approximation factor. For 2ECSS, we use
the reduction of~\cite{HLL}, extending~\cite{GGA,BGGHAL}; for
2VCSS, we extend these reductions to obtain the corresponding
transfer of our approximation bounds. The precise restrictions
and reduction statements appear in
Sections~\ref{sec:ecss-preprocessing} and~\ref{sec:preprocessing}.

As in recent work on 2ECSS and 2VCSS~\cite{HLL,KN2026,JKN2026},
one of our main tools in the augmentation proofs is the
\emph{3-matching property}: every cut with at least four vertices
on each side contains three edges with pairwise distinct endpoints.
Preprocessing ensures this property; see Lemma~\ref{lem:3match}.

A \emph{block} means a maximal nontrivial 2EC subgraph for 2ECSS
and a maximal 2VC subgraph for 2VCSS; bridges are counted separately.
A nontrivial component not itself 2EC, or respectively 2VC,
is \emph{complex}. For 2VCSS, a \emph{leaf block} of a complex
component is a block containing exactly one of its cut vertices.
A \emph{lonely vertex} lies outside all 2EC blocks.
Write $\comp(S),\bl(S),\br(S)$ for the numbers of components,
blocks, and bridges of $S$. An \emph{exchange} replaces $S$ by
$S'=(S\setminus F^-)\cup F^+$, with $F^-\subseteq S$ and
$F^+\subseteq E(G)\setminus S$. It is \emph{successful} if
its final output preserves the algorithm's invariant, has no
greater cost, and strictly decreases its potential function.
The potentials below are tuples ordered lexicographically: the first
coordinate that changes must decrease.

The \emph{component graph} $G_S$ is obtained from $G$ by contracting
each connected component of $S$, retaining parallel edges and
discarding loops. Two parallel edges count as a cycle. Neighbors
of components refer to adjacency in this graph. A \emph{component
cycle} is a cycle of the component graph; its edges represent
edges of $G$ joining different components. A \emph{shortcut pair} of a cycle
component $D$ consists of two vertices joined by a spanning path
in $G[V(D)]$, called a \emph{shortcut path}. Replacing $E(D)$
by this path saves one edge. A component cycle \emph{shortcuts}
$D$ when its two connecting edges use the endpoints of such a path.
These definitions and the shared tools appear in full in
Sections~\ref{sec:preliminaries} and~\ref{sec:shared-framework}.

\section{Two-edge-connected spanning subgraphs}
\label{sec:short-ecss}

We first compute a canonical triangle-free 2-edge-cover and perform
\emph{initial 4-cycle merging}: whenever two 4-cycle components
admit an 8-cycle spanning their union, replace them by that cycle.
Repeat until no such replacement is possible,
and denote the resulting cover by $S_0$. These replacements preserve
the number of edges and the condition that every block of a complex
component has at least five vertices. Let $m_4$ count the edges of
$S_0$ in 4-cycle components, and put $m_{\ne4}=|S_0|-m_4$.
Every subsequent 4-cycle component is an unchanged surviving
4-cycle of $S_0$; no new 4-cycle component is created. The
initial-cover construction, including its restricted-cover version,
is proved in Appendix~\ref{app:ecss-initial-normalization}.

\subsection{Algorithm A: bridge covering and exact completion}
\label{sec:short-A}
\paragraph{Partial solutions, credits, and progress.}
A \emph{weak 2-edge-cover} is a spanning subgraph $S$ in which
every vertex has degree zero or at least two. We call its isolated
vertices \emph{singletons}. Algorithm A maintains such a cover
together with a collection $\mathcal M$ of disjoint pairs of
singletons. We may pair $u,v$ when $uv\in E(G)$; their
\emph{available edge} $uv$ belongs to $G$ but not to $S$.
A singleton not belonging to a pair is \emph{unpaired}.

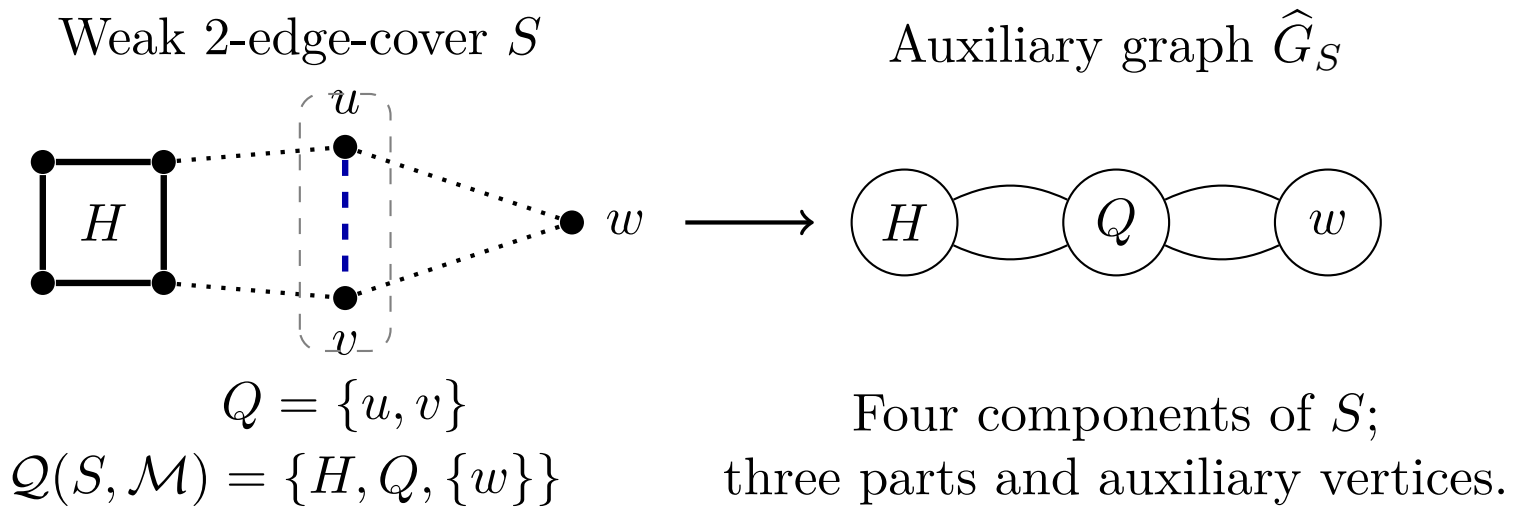
\begin{figure}[htbp]
\centering
\begin{tikzpicture}[x=1cm,y=1cm,
  vertex/.style={circle,fill=black,inner sep=1.6pt},
  part/.style={circle,draw,fill=white,minimum size=7mm,inner sep=1pt},
  every node/.style={font=\small}]
  \node at (1.7,1.4) {Weak 2-edge-cover $S$};
  \node[vertex] (a) at (0,0.6) {};
  \node[vertex] (b) at (0.8,0.6) {};
  \node[vertex] (c) at (0.8,-0.2) {};
  \node[vertex] (d) at (0,-0.2) {};
  \draw[very thick] (a)--(b)--(c)--(d)--(a);
  \node at (0.4,0.2) {$H$};
  \node[vertex,label=above:$u$] (u) at (2,0.7) {};
  \node[vertex,label=below:$v$] (v) at (2,-0.3) {};
  \node[vertex,label=right:$w$] (w) at (3.5,0.2) {};
  \draw[dashed,very thick,blue!65!black] (u)--(v);
  \draw[dotted,thick] (b)--(u) (c)--(v) (u)--(w) (v)--(w);
  \draw[dashed,rounded corners,gray] (1.7,-0.65) rectangle (2.3,1.05);
  \node[below] at (2,-0.7) {$Q=\{u,v\}$};
  \node at (1.6,-1.5) {$\mathcal Q(S,\mathcal M)=\{H,Q,\{w\}\}$};
  \draw[->,thick] (4.25,0.2)--(5.1,0.2);
  \node[above] at (4.68,0.3) {};
  \node at (7.1,1.4) {Auxiliary graph $\widehat G_S$};
  \node[part] (H) at (5.7,0.2) {$H$};
  \node[part] (Q) at (7.1,0.2) {$Q$};
  \node[part] (W) at (8.5,0.2) {$w$};
  \draw (H) to[bend left=25] (Q);
  \draw (H) to[bend right=25] (Q);
  \draw (Q) to[bend left=25] (W);
  \draw (Q) to[bend right=25] (W);
  \node[align=center] at (7.1,-1.3) {Four components of $S$;\\three parts and auxiliary vertices.};
\end{tikzpicture}
\caption{A weak cover with a cycle component $H$, paired singletons
$u,v$, and an unpaired singleton $w$. On the left, thick solid edges
belong to $S$, the blue dashed edge $uv$ belongs to $G$ but not to $S$,
and dotted edges join different parts in $G$. Identifying parts
retains parallel edges. The pair $Q$ is one auxiliary vertex but
represents two connected components of $S$.}
\label{fig:short-weak-cover}
\end{figure}

We call the nontrivial connected components of $S$, the unpaired
singletons, and the pairs in $\mathcal M$ the \emph{parts} of the
partial solution. Their vertex sets partition $V(G)$; write
$\mathcal Q(S,\mathcal M)$ for this partition. A pair represents
two connected components of $S$, not one. Contracting each part,
retaining parallel edges, and discarding loops gives the auxiliary
component graph $\widehat G_S$.
Figure~\ref{fig:short-weak-cover} illustrates the distinction.
A pair used at both vertices requires adding its available edge;
when used at only one vertex, its other vertex remains a singleton.
We suppress the pairing in the notation when it is clear.

\begin{figure}[htbp]
\centering
\begin{tikzpicture}[
    x=1.25cm,y=1.1cm,
    block/.style={circle,draw,fill=white,minimum size=8mm,inner sep=0pt},
    lonely/.style={circle,fill=black,inner sep=1.8pt},
    every node/.style={font=\small}]
  \node[block] (b1) at (0,0) {$B_1$};
  \node[lonely,label=below:$x$] (x) at (1,0) {};
  \node[lonely,label=below:$y$] (y) at (2,0) {};
  \node[block] (b2) at (3,0) {$B_2$};
  \node[block] (b3) at (1,1.25) {$B_3$};
  \node[lonely,label=below:$z$] (z) at (4,0) {};
  \node[block] (b4) at (5,0) {$B_4$};
  \draw[thick,blue!65!black] (b1)--(x)--(y)--(b2);
  \draw[thick,blue!65!black] (x)--(b3);
  \draw[thick,orange!75!black] (b2)--(z)--(b4);
  \node[blue!65!black] at (2,0.55) {$T_1$};
  \node[orange!75!black] at (4,0.55) {$T_2$};
\end{tikzpicture}
\caption{Bridge segments, shown after contracting each 2EC block.
Hollow vertices represent blocks and filled vertices represent lonely
vertices. All solid edges are bridges. The four-edge segment $T_1$
branches at $x$; the two-edge segment $T_2$ meets $T_1$ only at
the block $B_2$.}
\label{fig:short-bridge-segments}
\end{figure}
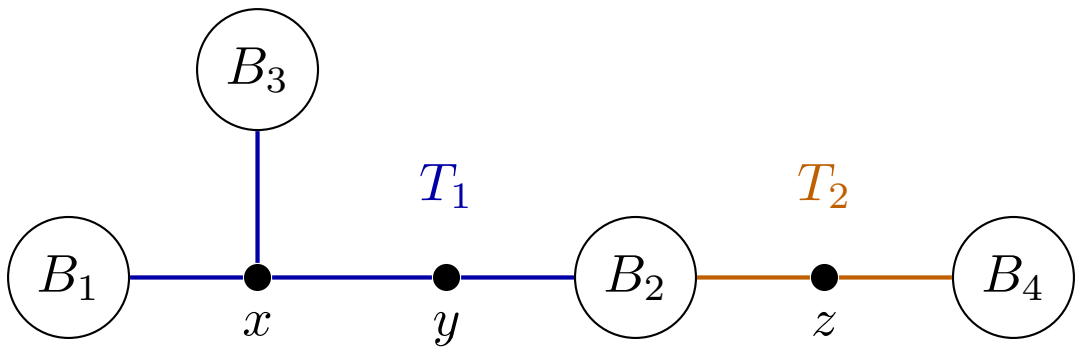

A weak cover, together with its pairing, is \emph{canonical for Algorithm A} if every nontrivial
component is a 4--8-cycle, a large 2EC component, or a complex
component whose blocks have at least five vertices. Here a 2EC
component is \emph{large} if it is not a cycle or has at least
nine edges. The invariant also preserves each old block's vertex
set inside a block and allows only surviving initial 4-cycles.
Put
\[
 W_A(S)=\sum_{B\text{ a 2EC block of }S}|V(B)|^2,
 \qquad \phi_A(S)=(-W_A(S),\br(S)).
\]
Assign one credit to a 4-cycle, $2i/9$ to an $i$-cycle for
$5\le i\le8$, two to a large 2EC component, $22/9$ to an
unpaired singleton, and $11/3$ to a pair. Except for one special
configuration, a complex component receives one component credit, one per block, and a
budget on its bridge segments. A \emph{bridge segment} is a
maximal tree of bridges whose non-leaf vertices are lonely;
these segments partition the bridges. Figure~\ref{fig:short-bridge-segments}
shows two segments meeting at a block. A segment with $q$ edges receives
\[
 f(q)=\begin{cases}
 0,&q\le6,\\
 1,&7\le q\le12,\\
 (q-1)/6,&q\ge13.
 \end{cases}
\]
Thus $f(q)<q/6$. One special configuration requires an adjusted
credit assignment; its definition and accounting are given in
Section~\ref{sec:ecss-credit-A}. The initial credit bound, proved
in Lemma~\ref{lem:ecss-initial-A}, is
\begin{equation}\label{eq:short-KA}
 \cost_A(S_0)\le K_A:=\frac54m_4+\frac{11}{9}\cdot m_{\ne4}.
\end{equation}

\paragraph{Covering bridges.}
We first eliminate bridges using connections through other parts
or by deleting an eligible bridge. In Algorithm A, a bridge whose
two endpoints have degree at least three in $S$ can be deleted outright:
the resulting cover preserves the invariant and has no greater cost,
although its number of components increases. The precise statement
and accounting are in Claim~\ref{clm:ecss-delete-bridge}.

A \emph{pseudo-edge} $\rho$ between two vertices of a component
$C$ consists of edges in $E(G)\setminus S$ through pairwise distinct
other parts, called its \emph{internal parts}. Write $E(\rho)$ for
these edges. Paths inside the nontrivial components complete the connection. For a pair of singletons,
the available edge and any unused singleton are handled as above.
Figure~\ref{fig:pseudo-edge} illustrates a pseudo-edge, its internal
components, and its external edges.

A \emph{chain sequence} coordinates such connections with bridge
deletions. Choose a block $B$ of $C$, $v_0\in V(B)$, and a path
$Q$ in $C$ from $v_0$ to $z\notin V(B)$. A chain is
\[
 \mathcal R=\langle B,\rho_1,v_1,\ldots,\rho_k,v_k=z\rangle,
 \qquad k\ge1.
\]
The vertices $v_1,\ldots,v_k$ occur after $v_0$ in this order
on $Q$. Write $Q[a,b]$ for the subpath between vertices $a,b$
of $Q$. Every edge of $Q[v_0,v_{k-1}]$ is a bridge when
$k\ge2$. Choose $u_0\in V(B)$; for $1\le i<k$, let $u_i$
immediately precede $v_i$ on $Q$. The pseudo-edge $\rho_i$
joins $u_{i-1}$ to $v_i$. The associated exchange has the form
\begin{equation}\label{eq:short-chain-exchange}
 S_{\mathcal R}=
 \left(S\setminus\{u_iv_i:1\le i<k\}\right)
 \cup\bigcup_{i=1}^k E(\rho_i),
\end{equation}
with the specified pair modifications. In particular, $u_0=v_0$
is allowed for 2ECSS. A chain is \emph{normalized} when no
internal part occurs twice across its pseudo-edges. By
Claim~\ref{clm:ecss-normalize}, we may assume that the chain is
normalized. The formal chain definition is
Definition~\ref{def:chain-sequence}; Figure~\ref{fig:chain-sequence}
shows its supporting path, pseudo-edges, and deleted bridges.

The key accounting separates the cost of the connections from
that of their internal parts. For a normalized chain with $k$
pseudo-edges and $t$ internal parts, there are $t+k$ external
edges and $k-1$ deleted bridges. Each internal part pays at least
one unit after reserving residual credits and paying for pair
modifications, leaving a charge of at most
\[
 (t+k)-(k-1)-t=1.
\]
For a target component other than the special configuration,
merging $\mu$ old blocks releases
$\mu-1$ credits. Writing $\Phi,\Phi'$ for its old and new
bridge-segment credits gives
\begin{equation}\label{eq:short-chain-budget}
 \cost_A(S_{\mathcal R})-\cost_A(S)
 \le1-(\mu-1)+\Phi'-\Phi.
\end{equation}
This is why short bridge segments can receive no credit: block
mergers pay for their covering. Claim~\ref{clm:ecss-internal-accounting}
proves the internal-part bound, including the special configuration;
the adjustment when that configuration is the target is handled in
Section~\ref{sec:ecss-A-bridge}.
The structural analysis finds chains or bridge deletions
for which these budgets suffice, yielding the following lemma.

\Needspace{6\baselineskip}
\begin{lemma}\label{lem:short-A-bridges}
Let $S$ be a canonical weak 2-edge-cover satisfying Algorithm A's invariant
on a structured instance. If $S$ contains a bridge, one can find
a successful exchange in polynomial time. Its output $S'$ is
canonical, preserves every old block vertex set, and satisfies
$\cost_A(S')\le\cost_A(S)$. Either $W_A(S')>W_A(S)$, or
$W_A(S')=W_A(S)$ and $\br(S')<\br(S)$.
\end{lemma}
The proof is given in Section~\ref{sec:ecss-A-bridge}, using the
common tools of Section~\ref{sec:ecss-bridge-covering}; see
Theorem~\ref{thm:ecss-bridge-covering}.

\paragraph{Merging along component cycles.}
Once $S$ is bridgeless, two 4-cycles in a common 2VC block allow
two simultaneous shortcuts. These pay the two credits required
by the merged component, even when the component cycle is short.

\Needspace{6\baselineskip}
\begin{lemma}\label{lem:short-A-two-four}
Let $S$ be a bridgeless canonical weak 2-edge-cover for Algorithm A. If two
4-cycle components belong to the same 2VC block of $\widehat G_S$,
one can find in polynomial time a successful exchange that
shortcuts both along a component cycle. Its output is bridgeless,
preserves the invariant, and has fewer connected components.
\end{lemma}
Lemma~\ref{lem:simultaneous-four-cycle-shortcuts} supplies the
cycle. A cycle with $k$ parts adds $k$ connecting edges and saves
two edges of $S$. Each part supplies at least one available
credit, after pair modifications, so its cost change is at most
$k-2+2-k=0$. The expansion and progress argument is in the
proof of Claim~\ref{clm:gluing-orFindingHuge}.

We next merge long component cycles. Fix $0<\eta<1/26$ and
$q=\lceil1/\eta\rceil$; a cycle is \emph{long} if it has at
least $q$ vertices. After the preceding operation is exhausted,
a component cycle contains at most one 4-cycle. Every other
part supplies at least $10/9$ available credit.

\Needspace{6\baselineskip}
\begin{lemma}\label{lem:short-A-long}
Let $S$ be a bridgeless canonical weak 2-edge-cover for Algorithm A in which
no 2VC block of $\widehat G_S$ contains two 4-cycles. If
$\widehat G_S$ contains a long cycle, one can find in polynomial
time a successful exchange whose output is bridgeless and has
fewer components, including a component with at least $q$ vertices.
\end{lemma}
For a cycle of length $k\ge q$ containing $r$ 4-cycles, where
$r\le1$, the bound is
\[
 \cost_A(S')-\cost_A(S)
 \le k+2-r-\frac{10}{9}\cdot(k-r)
 =2-\frac{k-r}{9}<0.
\]
The construction and the polynomial-time cycle search are given
in Claim~\ref{clm:gluing-orFindingHuge} and the paragraph following
its proof. Both merging operations preserve bridgelessness and
create no new 4-cycle component.

\paragraph{Exact completion and its certificate.}
Suppose that $S$ is bridgeless, no two 4-cycle components belong
to a common 2VC block of $\widehat G_S$, and $\widehat G_S$ contains
no long cycle. Contract every ordinary large 2EC component
$C_i$, retain parallel edges, and discard loops. Let $G'$ be the
result and $L=\sum_i|E(C_i)|$. The remaining parts have at most
eight vertices. Since $\widehat G_S$ has no long cycle, its
treewidth is bounded in terms of $q$~\cite{Birmele2003}; expanding
the remaining parts preserves a bound depending only on $q$.
Recall that the treewidth of a graph is the minimum width of a tree decomposition of that graph; the precise definition appears in the proof of
Claim~\ref{clm:gluing-orFindingHuge}.
Compute an optimal 2ECSS of $G'$ using the deterministic algorithm
of Berger and Grigni~\cite[Theorem~2]{BG2007}
(see also~\cite[Corollary~1.2]{JKNW2026} for a randomized alternative).
Then replace its selected edges by their corresponding edges in $G$
and retain all $L$ internal edges of the contracted components. If there are no large components, this solves $G$ itself.

The bridge-covering credits alone do not establish the completion
bound. For its analysis, increase each residual $i$-cycle's credit
from $2i/9$ to $3i/13$, for $5\le i\le8$. If $R$ is their
total number of edges, the increase is $R/117$. The structural
analysis constructs a completion retaining every contracted edge
under this larger budget. Exact optimization is no worse than that
completion; its optimum also gives a lower bound on $\opt(G)$.

\Needspace{6\baselineskip}
\begin{lemma}\label{lem:short-A-certificate}
The exact-completion algorithm returns a 2ECSS $F_A$ in polynomial
time for fixed $q$. At its contraction stage,
\begin{align}
 |F_A|&=\opt_E(G')+L\le \opt(G)+L,\label{eq:short-exact}\\
 |F_A|&\le K_A+R/117-2,\label{eq:short-cert}\\
 L+\frac{11}{9}\cdot R&\le K_A,\qquad R\le m_{\ne4}.
 \label{eq:short-residual}
\end{align}
\end{lemma}
The proof appears in Appendix~\ref{app:ecss-exact-completion-analysis}.
Its gluing
exchanges are used to certify the bound, rather than executed by
the exact solver.

\vspace{0.3cm}
Algorithm~\ref{alg:short-A} summarizes the procedure.

\begin{algorithm}[H]
\caption{Computing a 2ECSS in the few-4-cycles case}
\label{alg:short-A}
\KwIn{A canonical 2-edge-cover $S$.}
Transform $S$ into a canonical weak 2-edge-cover using
Lemma~\ref{lem:ecss-initial-A}\;
\While{$S$ contains a bridge}{
 Find a successful exchange by applying Lemma~\ref{lem:short-A-bridges}\;
}
\While{two 4-cycles lie in one 2VC block of $\widehat G_S$}{
 Find a successful exchange by applying Lemma~\ref{lem:short-A-two-four}\;
}
\While{$\widehat G_S$ contains a long cycle}{
 Find a successful exchange by applying Lemma~\ref{lem:short-A-long}\;
}
\KwRet{the exact completion of Lemma~\ref{lem:short-A-certificate}}\;
\end{algorithm}
\vspace{0.3cm}
The first loop of Algorithm~\ref{alg:short-A} terminates because $\phi_A$ decreases and has
polynomially many values: $W_A\le n^2$ and $\br\le m$.
Each subsequent exchange decreases the number of actual components;
its merged component creates no new 4-cycle, and a component cycle
lies within one block of $\widehat G_S$. Thus later merges preserve
the exclusion established by the second loop. All searches and
completion take polynomial time for fixed $q$.

The certificate yields two complementary estimates. The first
already improves the non-4-cycle coefficient $1.24$ of~\cite{HLL}
to $16/13$; the second also exploits the exact lower bound.

\Needspace{6\baselineskip}
\begin{lemma}\label{lem:short-A-completion}
Algorithm~\ref{alg:short-A} returns a solution satisfying
\begin{align}
 |F_A|&\le\frac54m_4+\frac{16}{13}\cdot m_{\ne4}-2,
 \label{eq:short-A-dist}\\
 |F_A|&\le K_A+\frac{\opt(G)}{144}.\label{eq:short-A-opt}
\end{align}
\end{lemma}
\begin{proof}
Substitute $R\le m_{\ne4}$ in~\eqref{eq:short-cert}, using
$11/9+1/117=16/13$, to obtain~\eqref{eq:short-A-dist}.
Alternatively, $R\le9(K_A-L)/11$ gives
\[
 |F_A|\le\frac{144}{143}\cdot K_A-\frac{L}{143}-2.
\]
Multiply this inequality by $143/144$ and
$|F_A|\le \opt(G)+L$ by $1/144$, and add. The $L$ terms cancel,
proving~\eqref{eq:short-A-opt}.
\end{proof}
If $L$ is large, little residual credit must be added; if $L$ is
small, exact completion is close to $\opt(G)$. The combination exploits
both situations. In particular, improving the bridge-covering
budget or the completion certificate can improve the final bound
without requiring both to improve simultaneously.

\subsection{Algorithm B: local 4-cycles and two final constructions}
\label{sec:short-B}
\paragraph{Partial solutions, credits, and progress.}
A canonical 2-edge-cover for Algorithm B has minimum degree two. Its
components are 4- or 5-cycles, large 2EC components (non-cycles,
or cycles with at least six edges), and complex components with
blocks on at least five vertices. Some component has at least ten
vertices. The invariant preserves each block that is neither a
4- nor a 5-cycle inside a block of the same class, and permits
only surviving initial 4-cycle components.
Assign $4/5$ to a 4-cycle, $17/10$ to a 5-cycle, two to a large
2EC component, and one component credit, one per block, and
$1/5$ per lonely vertex to a complex component. Initialization
satisfies
\[
 \cost_B(S_0)\le\frac65m_4+\frac{67}{50}\cdot m_{\ne4};
\]
see Lemma~\ref{lem:ecss-initial-B}.
Let $\mathcal L(S)$ be the blocks of $S$ that are neither 4- nor
5-cycles and let $s_B(S)$ count all 4- and 5-cycle blocks,
including those inside complex components. Put
\[
 W_B(S)=\sum_{B\in\mathcal L(S)}|V(B)|^2,
 \qquad\phi_B(S)=(-W_B(S),s_B(S),\br(S)).
\]

\paragraph{Eliminating small-cycle obstructions.}
We call a 5-cycle component or a 4-cycle component with at least
two neighbors a \emph{small-cycle obstruction}. We first eliminate
these obstructions. The exchanges extend paths through 4-cycles using a
shortcut inside each intermediate cycle. Either an extension
reaches a new component, or a return connection closes an exchange.
For a 5-cycle, two such paths may start in opposite shortcut
directions. These are chains through components, distinct from
the bridge-supported chains of~\eqref{eq:short-chain-exchange}.
This extends the 2VCSS construction of~\cite{BGJ} to 2ECSS with
only $4/5$ credit per 4-cycle; the extra edge savings are essential.

\Needspace{6\baselineskip}
\begin{lemma}\label{lem:short-B-small}
Let $S$ satisfy Algorithm B's invariant on a structured instance.
If a 5-cycle component exists, or a 4-cycle component has at least
two neighbors, one can find a successful exchange in polynomial
time. Its output satisfies $W_B(S')\ge W_B(S)$ and
$s_B(S')<s_B(S)$, preserves the invariant, and has no greater cost.
\end{lemma}
The proof is given by Lemmas~\ref{lem:five-cycle-one-component}
and~\ref{lem:five-cycle-two-components} and
Theorem~\ref{thm:eliminate-branching-four-cycles}, assembled in
Theorem~\ref{thm:remove-small-cycle-components}.

\paragraph{Covering the remaining bridges.}
With these obstructions removed, every remaining 4-cycle has
exactly one neighboring component. We call such a 4-cycle \emph{local}. Their connections support bridge-covering
exchanges under assignment B. If deleting a bridge would destroy
the ten-vertex condition, we cover that bridge instead, merging
two blocks with at least five vertices each.

\Needspace{6\baselineskip}
\begin{lemma}\label{lem:short-B-bridges}
Let $S$ satisfy Algorithm B's invariant on a structured instance,
with no 5-cycle component and exactly one neighbor for each
4-cycle component. If $S$ contains a bridge, one can find a
successful exchange in polynomial time. Its output preserves
the invariant and has no greater cost. Moreover, one of the following holds:
\begin{enumerate}
\item $W_B(S')>W_B(S)$;
\item $W_B(S')=W_B(S)$ and $s_B(S')<s_B(S)$;
\item $W_B(S')=W_B(S)$, $s_B(S')=s_B(S)$, and $\br(S')<\br(S)$.
\end{enumerate}
\end{lemma}
This is Theorem~\ref{lem:ecss-cover-A}; its proof is in
Appendix~\ref{app:ecss-B-bridge-covering}.

\vspace{0.3cm}
Algorithm~\ref{alg:short-B} combines these exchanges with the two final constructions.

\begin{algorithm}[H]
\caption{Computing a 2ECSS in the many-4-cycles case}
\label{alg:short-B}
\KwIn{A canonical 2-edge-cover $S$ for Algorithm B.}
\While{a small-cycle obstruction or a bridge remains}{
 \eIf{a 5-cycle exists or a 4-cycle has at least two neighbors}{
  Find a successful exchange by applying Lemma~\ref{lem:short-B-small}\;
 }{
  Find a successful exchange by applying Lemma~\ref{lem:short-B-bridges}\;
 }
}
\BlankLine
Merge the large components along component cycles\;
\KwRet{the smaller of the two final constructions of Lemma~\ref{lem:short-B-final}}\;
\end{algorithm}
\vspace{0.3cm}

Every loop iteration of Algorithm~\ref{alg:short-B} strictly decreases $\phi_B$. Its integer
coordinates have polynomial ranges, so the loop terminates in
polynomial time. Counting small blocks rather than only components
is necessary: bridge deletion may expose a 5-cycle block as a
component without increasing $s_B$. The first branch handles any
small-cycle obstruction before bridge covering is resumed.

\paragraph{Two final constructions.}
At this point every component is large or a 4-cycle with exactly
one neighboring component. If several large components remain,
we can find in polynomial time a cycle in $G_S$ whose $k\ge2$
vertices all represent large components. Adding its corresponding
edges of $G$ gives cost change at most $k+2-2k\le0$. Repeating
this leaves one large component $H$ and $s$ 4-cycles adjacent
only to $H$. Put $h=|V(H)|$. Let $m_4^{\rm merged}$ count the
initial 4-cycle edges already absorbed, and let
$m_4^{\rm surv}=4s$ count those still in 4-cycles. Then
$m_4^{\rm merged}+m_4^{\rm surv}=m_4$.
This resembles the earlier configuration with one large component
and triangles; the comparison is discussed in
Section~\ref{sec:finishing-many-four-cycles}.
Figure~\ref{fig:four-cycle-final-configuration} illustrates our
configuration and the colored artificial edges used in the second
construction.

Denote the solutions of the two final constructions by $F_{B,1}$
and $F_{B,2}$. The first shortcuts the remaining 4-cycles into $H$
one by one. The second chooses their connections jointly by matroid
intersection. Each permitted five-edge path through a 4-cycle
is represented by an artificial edge on $V(H)$, colored by that
cycle. Choose one edge of each color minimizing the number
$\kappa$ of connected components, including isolated vertices.
The construction and its lower bound give
\begin{equation}\label{eq:short-matroid}
 |F_{B,2}|\le5s+h+\kappa-2,
 \qquad \opt(G)\ge5s+\kappa-1.
\end{equation}
These statements are proved in
Section~\ref{sec:finishing-many-four-cycles}.

\Needspace{6\baselineskip}
\begin{lemma}\label{lem:short-B-final}
From the final cover, the two constructions return in polynomial
time 2ECSS solutions satisfying
\begin{align}
 |F_{B,1}|&\le\frac65m_4^{\rm merged}
 +\frac54m_4^{\rm surv}+\frac{67}{50}\cdot m_{\ne4}-2,
 \label{eq:short-B1}\\
 |F_{B,2}|&\le \opt(G)+m_4^{\rm merged}+m_{\ne4}-1.
 \label{eq:short-B2}
\end{align}
\end{lemma}
\begin{proof}
The first construction uses five edges per surviving 4-cycle,
so $|F_{B,1}|=|E(H)|+5s$. The current credit is $2+4s/5$;
therefore $|F_{B,1}|\le\cost_B(S_0)-2+s/5$, giving
\eqref{eq:short-B1}. Subtracting the two bounds
in~\eqref{eq:short-matroid} gives $|F_{B,2}|\le \opt(G)+h-1$.
Since the initial cover has minimum degree two,
$h\le m_4^{\rm merged}+m_{\ne4}$, proving~\eqref{eq:short-B2}.
\end{proof}

\subsection{Approximation ratios}
\label{sec:short-ecss-ratios}
We use $|S_0|\le \opt(G)$ and we put $x=m_{\ne4}/|S_0|$ and
$y=m_4^{\rm merged}/|S_0|$. Lemmas~\ref{lem:short-A-completion}
and~\ref{lem:short-B-final} imply
\[
 \frac{\min\{|F_A|,|F_{B,1}|,|F_{B,2}|\}}{\opt(G)}
 \le\min\left\{\frac54-\frac{x}{52},
 \frac54+\frac{9x}{100}-\frac{y}{20},1+x+y\right\}.
\]
The first bound improves when many initial edges are outside
4-cycles; the second when many initial 4-cycles are absorbed;
the third when most initial edges lie in surviving 4-cycles.
Weighting these expressions by $728/833$, $100/833$, and
$5/833$ cancels $x,y$ and gives $1040/833$.
More generally as  $|S_0|$ is a lowerbound on $\opt(G)$, the same combination yields
\[
 \min\{|F_A|,|F_{B,1}|,|F_{B,2}|\}
 \le\frac{1035}{833}\cdot |S_0|+\frac5{833}\opt(G)
 \le\left(\frac{1040}{833}\right)\opt(G).
\]
This proves
Theorem~\ref{short:thm:ecss-combined} after the $\varepsilon$-loss due to preprocessing.

For the conditional approximation, $m_4=0$ and $|S_0|\le\mu \opt(G)$.
Equation~\eqref{eq:short-A-opt} gives
$|F_A|\le(11\mu/9+1/144)\opt(G)$. Absorbing preprocessing in
$\varepsilon$ proves Theorem~\ref{short:thm:ecss-conditional}.
The complete accuracy choices are in Section~\ref{sec:ecss-final}.

\section{Two-vertex-connected spanning subgraphs}
\label{sec:short-vcss}
Here blocks are 2VC and a component is complex if it is not 2VC.
Our preprocessing extends the edge-connectivity reductions with
separator and reducible-set conditions. In particular, it handles
the obstruction to shortcutting 6-cycles in preprocessing, rather
than imposing the isolated-pair and isolated-triple restrictions
on the initial cover used in~\cite{KN2026,JKN2026}; see
Section~\ref{sec:preprocessing}.

\subsection{Initialization and credit assignments}
A cover is \emph{strongly canonical} if it is triangle-free,
every component with at most six edges or at most five vertices
is a cycle, and every block of a complex component has at least
six vertices. We also maintain the existence of a component
that is neither a 4- nor a 5-cycle, called the \emph{persistence
condition}. This does not prescribe a fixed vertex set.
Inspired by the Pac-Man gluing strategy for 2ECSS~\cite{BGGHAL},
we use this component as a starting point for the chain arguments.
Once 6-cycle components have been handled, it lies outside the
remaining small cycles, substantially reducing the configurations
that the analysis must consider.

The following lemma shows that we can enforce the persistence
condition initially while controlling the size of the cover.

\Needspace{6\baselineskip}
\begin{lemma}\label{lem:short-vc-initial}
Let $\gamma>1$, and suppose a polynomial-time algorithm
constructs, for every 2VC graph $H$, a triangle-free 2-edge-cover
with at most $\gamma\opt_V(H)$ edges.
On a structured instance outside the small-instance base case,
one can construct in polynomial time a strongly canonical cover $S_0$ with a
component on at least six vertices and
\[
 |S_0|\le\gamma \opt(G)+5(\gamma-1).
\]
If the cover algorithm excludes 4-cycle components, so does $S_0$.
\end{lemma}
The proof is Lemma~\ref{lem:vc-initial-cover}, with the
canonicalization details in Appendix~\ref{app:vc-initial-cover}.

Fix $\lambda=3/10$ for the general algorithm, or $\lambda=2/7$
when the initial cover has no 4-cycle component. Assign $i\lambda$
credits to an $i$-cycle for $i\in\{4,5,6\}$. Every other
component receives one credit, each of its blocks receives one,
and each bridge receives $1/5$. Thus a 7-cycle or any other
remaining 2VC component has two credits. In this section, we call
4-, 5-, and 6-cycle components \emph{small}, and every other 2VC
component \emph{large}. The assignment stays fixed.

\Needspace{6\baselineskip}
\begin{lemma}\label{lem:short-vc-cost}
For either assignment, $\cost_V(S_0)\le(1+\lambda)|S_0|$.
\end{lemma}
\begin{proof}
A cycle of length at most six receives exactly $\lambda$ per edge.
Any other 2VC component has at least seven edges and needs two
credits, paid by $7\lambda\ge2$. A complex component has two
leaf blocks with at least six edges each; their $12\lambda>3$
budget pays both block credits and the component credit.
Every other block pays its one credit, and $\lambda\ge1/5$
pays each bridge. Blocks and bridges partition the edges of $S_0$.
\end{proof}

\subsection{Four augmentation cases}
The invariant consists of strong canonicity, persistence, a fixed
assignment, and a nonincreasing number of 4-cycle components.
We use the lexicographic potential
\[
 \phi_V(S)=\bigl(\cost_V(S),\comp(S),\bl(S)+\br(S)\bigr).
\]
Thus a successful exchange preserves the invariant and decreases
this triple. Cost may decrease while the number of components
increases. Every lemma below assumes a structured instance and
a current cover satisfying this invariant.

While $S$ is not 2VC, we consider the following cases in order.

\paragraph{Case 1: a 6-cycle component exists.}
The preprocessing condition supplies the shortcut needed for a
6-cycle. If its connections do not already yield an exchange,
we extend a chain of 6-cycles using the cycle-edge-chain idea
of~\cite{JKN2026}. The argument works under both credit assignments.

\Needspace{6\baselineskip}
\begin{lemma}\label{lem:short-vc-four}
If $S$ contains a 6-cycle component, one can find a successful
exchange in polynomial time.
\end{lemma}
The proof is Lemma~\ref{lem:exist6} in Section~\ref{sec:exist6},
with the cycle-edge-chain argument in
Appendix~\ref{app:vc-six-cycle-chains}.

\paragraph{Case 2: otherwise, a small cycle has multiple neighbors.}
With no 6-cycle present, persistence supplies a component that is
not a small cycle. We keep such a component at one end of a path
through small cycles. This leaves at most one endpoint component
to shortcut, reducing the required credit and the endpoint cases
in the joining-path construction of~\cite{BGJ,KN2026,JKN2026}.

\Needspace{6\baselineskip}
\begin{lemma}\label{lem:short-vc-three}
If $S$ has no 6-cycle component and some 4- or 5-cycle component
has at least two neighbors, one can find a successful exchange
in polynomial time.
\end{lemma}
The proof is Lemma~\ref{lem:no6_twoad} in
Section~\ref{sec:no6_twoad}.

\paragraph{Case 3: otherwise, a complex component remains.}
The preceding cases do not apply, so there is no 6-cycle component
and every 4- or 5-cycle has exactly one neighbor. We now cover
cut vertices in a complex component.
The bridge-supported chains of Section~\ref{sec:short-A} start
at a leaf block $B$. If $v_0$ is its unique cut vertex, the first
pseudo-edge must start in $V(B)\setminus\{v_0\}$. This is the
extra restriction for 2VCSS: the connection must bypass $v_0$.
Merging blocks releases block credits, and each eliminated bridge
releases $1/5$. Normalization also controls the entry and exit
vertices in small internal components.

\Needspace{6\baselineskip}
\begin{lemma}\label{lem:short-vc-two}
If $S$ has a complex component, no 6-cycle component, and exactly
one neighbor for each 4- or 5-cycle component, one can find a
successful exchange in polynomial time.
\end{lemma}
The proof is Lemma~\ref{lem:vc-case-two} in
Section~\ref{sec:BridgeCovering}; chain normalization is proved
in Appendix~\ref{app:vc-chain-normalization}.

A basic exchange explains why cost is the first coordinate of
$\phi_V$. If a bridge $xy$ has endpoints of degree at least three,
its deletion leaves minimum degree two on both sides. Blocks are
unchanged, and every new component contains an old block on at
least six vertices, preserving strong canonicity and persistence.
One extra component credit is paid by deleting the edge, giving
\[
 \cost_V(S\setminus\{xy\})-\cost_V(S)
 =-1+1-\frac15=-\frac15.
\]
This is successful even though $\comp(S)$ increases. The harder
exchanges cover the configurations where such a deletion is unavailable.

\paragraph{Case 4: none of the preceding cases applies.}
Now all components are 2VC, there is no 6-cycle component, and
every 4- or 5-cycle has exactly one neighbor. If $S$ is not yet
2VC, we join its remaining components. A small cycle
can be shortcut into its 2VC neighbor by adding a path between
two distinct vertices of that neighbor. The net edge increase is
one, paid by the small cycle's credit. Once only large components
remain, the gluing procedure of~\cite{BGJ} applies.

\Needspace{6\baselineskip}
\begin{lemma}\label{lem:short-vc-one}
If $S$ is not 2VC, all its components are 2VC, it has no 6-cycle
component, and every 4- or 5-cycle has exactly one neighbor,
one can find a successful exchange in polynomial time.
\end{lemma}
The proof is Lemma~\ref{lem:no6_onead} in
Section~\ref{sec:vc-case-one}.

Algorithm~\ref{alg:short-vcss} applies the exchange corresponding to the current case.

\begin{algorithm}[H]
\caption{Computing a 2VCSS}
\label{alg:short-vcss}
\KwIn{A strongly canonical cover $S$ satisfying the augmentation invariant.}
\While{$S$ is not 2VC}{
 Find a successful exchange by applying the applicable lemma
 among Lemmas~\ref{lem:short-vc-four}--\ref{lem:short-vc-one}\;
}
\KwRet{$S$}\;
\end{algorithm}
\vspace{0.3cm}

The four cases are exhaustive. Each exchange preserves their common
invariant, so the next iteration again falls under one of them.
The same potential proves termination across all cases.

\Needspace{6\baselineskip}
\begin{lemma}\label{lem:short-vc-finish}
Algorithm~\ref{alg:short-vcss} returns a 2VC spanning subgraph $F$ in polynomial
time, with $|F|\le\cost_V(S_0)-2$.
\end{lemma}
\begin{proof}
Every credit is a nonnegative multiple of $1/70$ and the initial
cost is $O(m)$. Cost never increases, so it takes only polynomially
many values. The other two coordinates are polynomially bounded
integers. Strict lexicographic decrease therefore permits only
polynomially many iterations. The final graph has one component
and one block credit, giving
$|F|=\cost_V(F)-2\le\cost_V(S_0)-2$.
\end{proof}

\subsection{Approximation ratios}
Combining Lemmas~\ref{lem:short-vc-initial},
\ref{lem:short-vc-cost}, and~\ref{lem:short-vc-finish}, with
$\beta=1+\lambda$, gives
\begin{equation}\label{eq:short-vc-ratio}
 |F|\le\beta\gamma \opt(G)+5\beta(\gamma-1)-2.
\end{equation}
For the general algorithm, take $\beta=13/10$ and $\gamma=1$
using the exact algorithm of Lemma~\ref{lem:trifree-2cover}.
Then $|S_0|\le\opt(G)$ and $|F|\le(13/10)\opt(G)-2$.
Choosing a sufficiently small fixed preprocessing error proves
Theorem~\ref{short:thm:vc-general}.

For the conditional algorithm, take $\beta=9/7$ and
$\gamma=\mu=1+\delta$. If $\delta\ge1/90$, the general algorithm
already gives the desired ratio. Otherwise set
$\eta=\min\{\varepsilon/2,1/100\}$ and
$\alpha=\beta(1+\delta)+\eta$. The structured instances outside
the base case have $n\ge4/\eta+20$, and $\opt(G)\ge n$, so
$\eta \opt(G)\ge4>5\beta\delta$. Equation~\eqref{eq:short-vc-ratio}
therefore gives $|F|\le\alpha \opt(G)-2$. Preprocessing yields
$\alpha+\eta\le9\mu/7+\varepsilon$, proving
Theorem~\ref{short:thm:vc-conditional}. The full reduction and
parameter choices are in Section~\ref{sec:vc-final} and
Appendix~\ref{app:vc-preprocessing}.

\label{sec:short-end}
%\clearpage
% \paragraph{AI methodology.}
% The author prepared an initial draft and used OpenAI's ChatGPT
% to improve its organization, exposition, formatting, and figures
% throughout the short and full versions. The tool also assisted with checking the calculations and formally
% presenting the author's proof arguments.
% The author is responsible for the correctness and originality of the final manuscript.

%AI methodology. All results, algorithms, proof ideas, and technical arguments in this paper are the author’s own; the AI tool did not contribute research ideas. The author used OpenAI’s ChatGPT to assist with improving the organization, exposition, and figures of the author’s draft, with checking calculations, and with writing the author’s proof arguments in formal form. The tool materially affected the presentation of the proofs in [Sections 6–9 and Appendices A–F] and the calculations in [Sections 3.3, 4.3, 8.4, and 9.9]. The author verified the correctness and originality of all content, including references.
\bibliographystyle{plainnat}
\bibliography{ref}
\clearpage
\part{Full version}\label{part:full}
\section{Introduction}
\label{sec:introduction}
Connectivity alone is insufficient for a network that must tolerate
failures. A connected network may fail after the loss of a single link
or a single node. The minimum 2-edge-connected spanning subgraph problem
(2ECSS) asks for a spanning subgraph that remains connected after any
one edge is deleted. The minimum 2-vertex-connected spanning subgraph
problem (2VCSS) imposes the analogous requirement for vertex deletion.
In both problems, the objective is to minimize the number of selected
edges in an undirected input graph.

Both problems are NP-hard: a feasible spanning subgraph on $n$ vertices
has at least $n$ edges, with equality precisely when it is a Hamiltonian
cycle. They are also APX-hard~\cite{CL,CristG}.
A common starting point is a sparse spanning subgraph in which
every vertex has degree at least two. The main difficulty is to
turn this local degree condition into global connectivity while
adding few edges. Both problems admit this approach, but their
augmentation procedures must preserve different structures:
eliminating bridges suffices within a connected component for
2ECSS, whereas 2VCSS must also eliminate cut vertices.

For 2ECSS, Khuller and Vishkin~\cite{KV} gave a $3/2$-approximation.
After further improvements~\cite{CSS}, the factor reached $4/3$
through two different approaches: the combinatorial algorithm
of Hunkenschr\"oder, Vempala, and Vetta~\cite{HVV}, and the
ear-decomposition approach of Seb\H{o} and Vygen~\cite{SV}.
Garg, Grandoni, and Jabal Ameli~\cite{GGA} improved this to
$118/89+\varepsilon$ by reducing to structured graphs that are
nearly 3-vertex-connected. Kobayashi and Noguchi~\cite{KN2023}
then obtained $1.3+\varepsilon$ by starting from a triangle-free
2-edge-cover and applying the augmentation framework of~\cite{GGA}.
Bosch-Calvo et al.~\cite{BGGHAL} achieved $5/4$, using a large
component to support the gluing of smaller components.
Hommelsheim, Lindermayr, and Liu~\cite{HLL}
subsequently improved the factor to $5/4-\eta$ for a constant $\eta\ge10^{-6}$.
Their two algorithms exploit complementary distributions of
4-cycles in the initial cover. This distinction is necessary for
their analysis because a $5/4$ budget allows each 4-cycle to pay
for one additional edge, whereas a smaller budget does not.

For 2VCSS, Khuller and Vishkin~\cite{KV} gave a $5/3$-approximation.
Garg, Vempala, and Singla~\cite{GVS}, and Cheriyan
and Thurimella~\cite{CT}, obtained $3/2$. Heeger and Vygen~\cite{HV}
improved the factor to $10/7$, and Bosch-Calvo, Grandoni, and
Jabal Ameli~\cite{BGJ} to $4/3$. Kobayashi and Noguchi~\cite{KN2026}
obtained $95/72+\varepsilon$; their joint work with
Jabal Ameli~\cite{JKN2026} improves this to $21/16+\varepsilon$. 

We develop the two-algorithm approach for 2ECSS further, combining
more efficient bridge covering with exact completion on a contracted
instance. We also connect the augmentation techniques for edge
and vertex connectivity, improving their credit budgets while
retaining simple accounting rules.

\subsection{Our contributions}
\label{subsec:intro-contributions}

\paragraph{Edge connectivity.}

We give two polynomial-time algorithms for 2ECSS. Comparing their
approximation ratios gives the following result.

\begin{theorem}
\label{thm:ecss-combined}
For every fixed
$\varepsilon>0$, the two algorithms give a polynomial-time
$(1040/833+\varepsilon)$-approximation for 2ECSS.
In particular, this gives a $1.2485$-approximation when
$\varepsilon$ is sufficiently small.
\end{theorem}
We prove Theorem~\ref{thm:ecss-combined} in
Section~\ref{sec:ecss-final}.
The algorithms exploit complementary distributions of 4-cycle
components in the initial cover. Their comparison distinguishes
cycles merged during augmentation from those surviving to the
final stage.

One of our main technical contributions is efficient combinatorial
bridge covering under considerably smaller credit budgets. The bridge-covering analysis of~\cite{HLL} uses a loan mechanism:
some credits required by the credit assignment are supplied
temporarily and must be repaid from savings obtained during
subsequent exchanges. The authors keep track of these debts
and ensure that all loans are repaid before bridge covering ends.
Our approach avoids this additional bookkeeping. Through a refined
combinatorial analysis, we find successful exchanges that can be
paid for directly from the available credits, retaining the simpler
accounting of earlier approaches while working with a substantially
smaller credit budget. Thus, our bridge-covering procedure improves
both credit efficiency and the simplicity of the accounting. A second contribution brings fixed-parameter
techniques into the gluing phase. After contracting the large
components, we solve the resulting bounded-treewidth instance
exactly and expand its solution to a spanning subgraph of the original graph. The treewidth
is bounded in terms of the fixed accuracy parameters, so this
step runs in polynomial time. The optimum of the contracted
instance also supplies a computable lower bound on the original
optimum. Combining this lower bound with the credit analysis
improves the approximation ratio; see
Section~\ref{sec:ecss-exact-completion}.

\paragraph{Vertex connectivity.}
For 2VCSS, we obtain the following approximation.

\begin{theorem}\label{thm:vc-general}
For every fixed $\varepsilon>0$ there is a polynomial-time
$(13/10+\varepsilon)$-approximation algorithm for 2VCSS.
\end{theorem}
Its proof appears in Section~\ref{sec:vc-final}.
Here the central step is cut-vertex covering with only $1/5$
credit per bridge, compared with $1/4$ in earlier
approaches~\cite{BGJ,KN2026,JKN2026}, together with component
and block credits.
The exchanges eliminate cut vertices and join components while
preserving the structure required by subsequent exchanges.

These improvements connect techniques from the two problems.
We bring the strategy of creating and maintaining a sufficiently
large component from 2ECSS to 2VCSS. In the other direction, we
extend the treatment of small cycles with multiple neighbors
from 2VCSS to 2ECSS. The technical difficulty is to make these
operations compatible: each exchange must meet its smaller credit
budget and preserve the hypotheses needed by later operations.
Our structural invariants and exchange analysis provide this
connection.

Unlike the augmentation after initialization in~\cite{HLL}, our
algorithms also include steps that simply delete an eligible bridge,
even though this increases the number of connected components. These deletions simplify the case analyses
for bridge covering and cut-vertex covering by eliminating configurations
that would otherwise require additional augmentation arguments; see
Sections~\ref{sec:ecss-bridge-covering}
and~\ref{subsec:cut-vertex-covering-proof}.
We establish polynomial-time termination using potential functions
that track structural progress, together with cost
where appropriate.

\paragraph{Conditional results from restricted covers.}
A \emph{2-edge-cover} is a spanning subgraph in which every vertex
has degree at least two. It is \emph{$\{3,4\}$-cycle-free} if none
of its connected components is a triangle or a 4-cycle; these
cycles may still occur within larger components. Similarly,
a \emph{triangle-free 2-edge-cover} excludes triangles as entire components.
A minimum triangle-free 2-edge-cover can be computed in polynomial
time~\cite{KN2023,R-HartD}. Starting from such a cover led to the
$(1.3+\varepsilon)$-approximation for 2ECSS~\cite{KN2023} and
underlies subsequent improvements~\cite{BGGHAL,HLL}.
Triangle-free covers with additional cycle restrictions also support
the recent improvements for 2VCSS~\cite{KN2026,JKN2026}.
Excluding 4-cycle components as well motivates the following
conditional approximations.

\begin{theorem}
\label{thm:ecss-conditional}
Suppose there is a polynomial-time $\mu$-approximation algorithm
for minimum $\{3,4\}$-cycle-free 2-edge-cover in 2-edge-connected
graphs, where $\mu\ge1$.
For every fixed $\varepsilon>0$, there is a polynomial-time
\[
 \left(\frac{11}{9}\cdot \mu+\frac1{144}+\varepsilon\right)
 \text{-approximation for 2ECSS.}
\]
In particular, a PTAS for minimum $\{3,4\}$-cycle-free
2-edge-cover yields a
$(59/48+\varepsilon<1.23)$-approximation, for $\varepsilon$ small enough.
\end{theorem}

\begin{theorem}
\label{thm:vc-conditional}
Suppose there is a polynomial-time $\mu$-approximation algorithm
for minimum $\{3,4\}$-cycle-free 2-edge-cover in 2-edge-connected
graphs, where $\mu\ge1$. Then, for every fixed $\varepsilon>0$,
there is a polynomial-time $(\frac97\mu+\varepsilon)$-approximation
algorithm for 2VCSS.
\end{theorem}

The proofs appear in Sections~\ref{sec:ecss-final}
and~\ref{sec:vc-final}, respectively.
%\authornote{V-conditional-dependency}{The vertex-connectivity
%conditional approximation retains the dependency on
%Lemma~\ref{lem:trans} and the canonicalization results of
%Section~\ref{subsec:strongly-canonical}.}
Under the same cover assumption, the approximation
in~\cite[Theorem 2]{HLL} is $1.24\mu+\varepsilon$ for 2ECSS.

The factors $11/9$ and $9/7$ are natural thresholds for our credit
assignments. Assigning two credits to a nine-edge 2EC component
gives cost $11$, and assigning two credits to a seven-edge 2VC
component gives cost $9$. These are thresholds of the accounting
scheme, not approximation-hardness bounds. Within this scheme,
improving on them requires a different treatment of these components. See Section~\ref{sec:ecss-credit-A} and
Lemma~\ref{lem:initial-cost} for the corresponding credit bounds.
For $\mu=1$, our edge-connectivity factor exceeds $11/9$ by only
$1/144$, while the vertex-connectivity factor reaches $9/7$,
in both cases up to the additive $\varepsilon$.

Restricted 2-matching connects these approximations to a natural
open optimization problem. A \emph{2-matching} is an edge set
in which every vertex has degree at most two. By
Lemma~\ref{lem:restricted-matching-cover}, a polynomial-time
$(1+\delta)$-approximation for maximum-cardinality 2-matching
with no triangle or 4-cycle yields a $(1+\delta)$-approximation
for the corresponding minimum-cover problem.
The triangle-free case is polynomial-time
solvable~\cite{KN2023,R-HartD}, and simpler approximation schemes
are also available~\cite{BGA,KN2025}.
In contrast, maximum-cardinality 2-matching with no cycle of
length three, four, or five is NP-hard~\cite{CP}.
The complexity of solving the $\{3,4\}$-cycle-free matching
and cover problems exactly remains open~\cite{BGA,HLL}.

\paragraph{Subsequent developments.}
After the submission of this manuscript to STOC 2027,
Noguchi and Terao~\cite[Theorem~1]{NT2026} gave a PTAS for
maximum-cardinality $\{3,4\}$-cycle-free 2-matching based on local search.
By Lemma~\ref{lem:restricted-matching-cover}, their PTAS also yields
a PTAS for the corresponding minimum 2-edge-cover problem.
Taking $\mu$ sufficiently close to one in
Theorems~\ref{thm:ecss-conditional} and~\ref{thm:vc-conditional}
therefore gives the following unconditional bounds
(see also~\cite[Corollary~2]{NT2026}).

\begin{corollary}\label{cor:nt-connectivity}
For every fixed $\varepsilon>0$, there exist polynomial-time
$(59/48+\varepsilon)$- and $(9/7+\varepsilon)$-approximation algorithms
for 2ECSS and 2VCSS, respectively.
\end{corollary}

Since $59/48<1.23$, the former is strictly below $1.23$
for sufficiently small $\varepsilon>0$.

\subsection{Related work}
\label{subsec:related-work}
The problems studied here belong to survivable network design,
where connectivity must persist after prescribed failures.
Jain's iterative-rounding algorithm gives a factor-$2$
approximation for the general edge-connectivity requirements
of the generalized Steiner network problem~\cite{Jain}.
Several augmentation problems ask instead to improve a given
network by choosing additional edges, called links. Only the
added links contribute to the objective.

\paragraph{Connectivity augmentation.}
Given a $k$-edge-connected graph and candidate links, connectivity
augmentation asks for a minimum set of links that raises edge
connectivity to $k+1$. Tree augmentation is its basic $k=1$
case after contracting the existing 2EC components. Byrka,
Grandoni, and Jabal Ameli~\cite{BGJA23} obtained an approximation
below $1.91$ for unweighted connectivity augmentation through a
reduction to Steiner tree. For weighted links, Traub and
Zenklusen~\cite{TZ23} gave a $(1.5+\varepsilon)$-approximation,
following their earlier progress on weighted tree
augmentation~\cite{TZ21}.

\paragraph{Forest augmentation.}
Here the given edges form a forest, and the goal is to add as few
links as possible to obtain a 2EC spanning graph. The forest may
be disconnected: an empty forest gives 2ECSS, while a spanning
tree gives tree augmentation. Grandoni, Jabal Ameli, and
Traub~\cite{GAT} broke the factor-$2$ barrier for forest
augmentation. Their approach reduces to path augmentation and
uses implicit credits to analyze the augmentation steps.
More recent work develops a cover-inspired relaxation for
bounded-length path augmentation~\cite{Hommelsheim26PAP}.
These problems share with our algorithms the need to pay both
for connecting components and for covering bridges.

\paragraph{Matching augmentation.}
Matching augmentation is the special case of forest augmentation
in which the given edges form a matching; equivalently, zero-cost
edges form a matching and all other edges have unit cost.
Cheriyan et al.~\cite{CDGKN20} gave a $7/4$-approximation,
subsequently improved to $5/3$~\cite{CCDZ21} and
$13/8$~\cite{GHM23}. The latter uses structured-instance reductions
and simultaneous contractions. These results provide further
examples of the role of preprocessing, local exchanges, and
credit accounting in connectivity augmentation. In our setting,
the initial cover is selected by the algorithm, and its edges
also contribute to the final objective.

\subsection{Overview of the techniques}
\label{subsec:intro-techniques}

Our algorithms follow the common three-phase approach used for
2ECSS, 2VCSS, and related network-design problems
\cite{GGA,BGGHAL,HLL,BGJ,CDGKN20,GAT}:
\begin{enumerate}
    \item \emph{Preprocessing.}
    Reduce the input to smaller instances with additional
    structural properties, losing only a controlled amount
    in the approximation ratio.

    \item \emph{Computing an initial solution.}
    Construct a sparse spanning subgraph, traditionally a
    minimum 2-edge-cover or a minimum triangle-free 2-edge-cover,
    and impose useful local structural conditions without
    increasing its size.
    Triangle-free here means that no connected component is
    a triangle. Every feasible connectivity solution on at
    least four vertices is such a cover, so the minimum cover
    size is a lower bound on the optimum.

    \item \emph{Augmentation.}
    Add and delete edges until the subgraph has the required
    global connectivity. A credit-based argument controls
    the increase in its number of edges.
\end{enumerate}
Credits are accounting quantities assigned to parts of the
current subgraph. Its cost is its number of selected edges plus
its total credit. An exchange uses released credit to pay for
additional edges while keeping the cost nonincreasing. A separate
progress argument ensures polynomially many exchanges.
Joining the remaining connected components is usually called
\emph{gluing}. Our improvements concern both the budget needed
before gluing and the way in which the remaining components are
joined.

\paragraph{Algorithm A: efficient bridge covering followed by exact completion.}
Algorithm A is effective when few initial edges belong to
4-cycle components. It starts with one credit per 4-cycle and
a budget of $2/9$ per edge outside these cycles.
The bridge-covering procedure groups bridges into trees and
assigns strictly less than $q/6$ credits to a group with $q$
edges. These credits supplement the component and block credits.
Our combinatorial analysis obtains the savings needed to work
with this small budget, while avoiding borrowing and subsequent
repayment. The treatment of isolated vertices created by the
exchanges is specified in the technical section.

After bridge covering, we either solve the instance exactly or
obtain a component with sufficiently many vertices. No large
component needs to be preserved during the earlier steps.
We then merge components along long cycles of the component
graph. The credit surplus pays for these merges; cycles containing
multiple 4-cycle components admit further savings by replacing
those components with spanning paths. When no long cycle remains,
contracting the large components leaves an instance of bounded
treewidth. We solve it exactly in polynomial time for fixed
accuracy parameters, replace the selected edges by their corresponding
edges in $G$, and retain all internal edges of the contracted components.

The analysis uses two complementary bounds. First, allowing
slightly more credit on cycles of lengths five through eight
lets us bound a feasible completion, and therefore also the
completion returned by the exact solver. Second, the optimum
of the contracted instance is a lower bound on the original
optimum. Combining the two bounds controls the additional credit
and gives a stronger approximation ratio. The detailed
gluing analysis is deferred to
Appendix~\ref{app:ecss-exact-completion-analysis}.

\paragraph{Algorithm B: exploiting many 4-cycles.}
Algorithm B gives 4-cycles less credit and compensates with a
larger budget elsewhere. It first eliminates 5-cycle components
and ensures that each remaining 4-cycle has edges to exactly
one other component. This extends the treatment of small cycles
with multiple neighbors introduced for 2VCSS by
Bosch-Calvo et al.~\cite[Lemma 3.2]{BGJ}.

A component is \emph{complex} if it contains a bridge.
Algorithm B uses a different bridge-covering assignment from
Algorithm A: it assigns $1/5$ credit to each vertex outside the
maximal 2-edge-connected subgraphs of a complex component.
It also maintains a component with sufficiently many vertices.
Ultimately, one large component remains together with 4-cycles
adjacent only to it. We compare a solution joining these cycles
individually with a matroid-intersection construction that
coordinates the choices of paths through them, building
on~\cite{GGA,HJS}.
The comparison retains the distinction between initial 4-cycles
absorbed earlier and those still present. This distinction is
essential when combining Algorithm B with Algorithm A.

\paragraph{2VCSS: cut-vertex covering and compatible transformations.}
For vertex connectivity, eliminating bridges is not enough;
cut vertices must also be removed. Our cut-vertex-covering
argument uses $1/5$ credit per bridge. We use two versions of
augmentation, with different credits on small cycles: one for
the general approximation, and one for the conditional result
starting without 4-cycle components. In this setting, a component
is complex if it is not 2VC.
The exchanges distinguish four configurations:
\begin{enumerate}
    \item All components are 2VC, no component is a 6-cycle,
    and every 4- or 5-cycle has only one neighboring component.
    \item There is a complex component, no component is a
    6-cycle, and every 4- or 5-cycle has only one neighboring
    component.
    \item There is no 6-cycle component, but a 4- or 5-cycle 
    has at least two neighboring components.
    \item There is a 6-cycle component.
\end{enumerate}
Within each version, every exchange preserves the same invariant
and improves the lexicographic triple consisting of cost, number
of components, and number of blocks plus bridges.

We extend preprocessing techniques from 2ECSS to vertex
connectivity. Earlier approaches impose isolated-pair and
isolated-triple restrictions when constructing the initial cover
\cite{KN2026,JKN2026}. Instead, we handle the obstruction to
shortcutting 6-cycles during preprocessing. The reducible-set
condition applies beyond this configuration and may be useful
in future work.

We also bring the large-component strategy from
2ECSS~\cite{BGGHAL} to vertex connectivity. Guessing and
subdividing the edges of a fixed-size tree enforces a suitable
component in the initial cover, and augmentation preserves
the existence of such a component. This is complementary to
the transfer of small-cycle exchanges in Algorithm B.
For both transfers, the important point is compatibility with
later steps: exchanges must preserve the required block sizes,
the relevant component types, and the progress measure, as well
as meet their immediate credit budgets.

\paragraph{Reusable bridge covering and further improvements.}
For 2ECSS, Algorithm A's $2/9$ initial credit budget reaches the
$11/9$ accounting threshold for bridge covering in the absence
of 4-cycle components.
Since bridge covering precedes gluing, it provides a reusable
first stage: subsequent work toward $11/9$ can focus on joining
the resulting components under the structural and credit
bounds established here.

Moreover, our exact-completion method and the lower bound supplied
by the contracted instance provide a framework for future
improvements. Rather than requiring simultaneous advances in
bridge covering and gluing, the framework allows improvements
to their bounds to be exploited separately. For the conditional
approximation, future work can focus on either reducing Algorithm A's
bridge-covering budget or strengthening its completion bound,
while retaining the other parts of the algorithm. For the
unconditional approximation, improving Algorithm B offers an
additional direction. An improvement to any one of the bounds
governing the worst-case comparison can therefore yield a
smaller overall approximation ratio without redesigning the remaining
stages, provided their structural requirements are preserved.

\subsection{Organization of the paper}
\label{subsec:intro-organization}

Section~\ref{subsec:related-work} discusses related augmentation problems.
Section~\ref{sec:preliminaries} introduces the notation and basic
definitions, and Section~\ref{sec:shared-framework} develops the
shared structural and accounting tools.
Section~\ref{sec:ecss} presents the two 2ECSS algorithms and
combines their bounds.
Section~\ref{sec:vcss} gives the 2VCSS preprocessing, augmentation
cases, and approximation ratios.
Appendix~\ref{app:ecss-initial-normalization} gives the initial-cover
construction proofs, including the restricted-cover case.
Appendix~\ref{app:ecss-exact-completion-analysis} proves the
exact-completion bound through the gluing analysis.
Appendices~\ref{app:vc-preprocessing} and~\ref{app:vc-initial-cover}
provide the 2VCSS preprocessing and initial-cover proofs.
Appendix~\ref{app:ecss-B-bridge-covering} contains the remaining
bridge-covering details for Algorithm B, and
Appendix~\ref{app:vc-augmentation-tools} gives the auxiliary
2VCSS augmentation proofs.

\section{Preliminaries}
\label{sec:preliminaries}
Our algorithms start from sparse spanning subgraphs and modify
them until the required connectivity is reached. In this section we first fix
the graph notation and block conventions, then define the covers,
shortcut paths, and component graphs used to describe these
modifications. We also explain the initial-cover algorithms on
which the approximation ratios rely.

All input graphs are finite and undirected. They are simple unless a
contraction or an auxiliary construction explicitly creates parallel
edges. We write $n=|V(G)|$ and $m=|E(G)|$. A graph is 2-edge-connected
(2EC) if it is connected and has no bridge. A graph with at least three
vertices is 2-vertex-connected (2VC) if deleting any vertex leaves it
connected. We write $\opt_E(G)$ and $\opt_V(G)$ for the optimum values
of 2ECSS and 2VCSS. Within a section devoted to one problem, $\opt(G)$
denotes that problem's optimum. An optimal edge set is denoted by
$\OPT$; its cardinality is $\opt(G)$.

We identify an edge set $S\subseteq E(G)$ with the spanning subgraph
$(V(G),S)$, not with an induced subgraph. For a subgraph $H$, its vertex
and edge sets are $V(H)$ and $E(H)$. For $X\subseteq V(G)$, the induced
subgraph is $G[X]$ and the edge boundary is $\delta_G(X)$.
For disjoint $X,Y$, write $E_G(X,Y)$ for the edges joining them.
The degree of $v$ in $H$ is $d_H(v)$; $N_H(X)$ denotes all vertices
with a neighbor in $X$. Set differences between subgraphs always
specify vertices or edges when the meaning is not explicit.

Paths have distinct vertices and their lengths count edges. For
vertices $x,y$ on a path $P$, $P[x,y]$ is its $x$--$y$ subpath.
The notation $P^{-1}$ reverses its order, and $+$ denotes
concatenation at a common endpoint. A cycle is simple, except that
two parallel edges form a cycle of length two in a multigraph.
\begin{definition}[Open ear]\label{def:open-ear}
Let $H_1$ be a subgraph of a graph $H_2$. An \emph{open ear}
of $H_1$ in $H_2$ is a path in $H_2$ with distinct endpoints
in $V(H_1)$, all internal vertices outside $V(H_1)$, and all
edges outside $E(H_1)$.
An ear consisting of one edge is allowed. In a component graph,
its vertices represent components or the auxiliary parts specified
in that section; an ear there is distinguished from its expansion
in the original graph.
\end{definition}
For a cycle $D$, an \emph{external path of $D$} is an open ear of
$D$ in the ambient graph: its endpoints are distinct vertices of
$D$, its internal vertices lie outside $D$, and its edges lie
outside $E(D)$. An \emph{external neighbor} of a subgraph $H$ is a
vertex outside $V(H)$ adjacent to a vertex of $H$. In particular,
an external neighbor of a vertex on a specified cycle $D$ lies
outside $V(D)$.

\paragraph{Components and blocks.}
Two components of $S$ are adjacent if an edge of $G$ joins their
vertex sets. Their number is $\comp(S)$. A bridge is an edge whose
deletion increases the number of connected components; their number
is $\br(S)$. A 2VC block is an inclusionwise maximal 2VC subgraph.
A 2EC block is a maximal nontrivial connected subgraph with no bridge;
in a simple graph it has at least three vertices. In the 2VCSS section,
``block'' means a 2VC block of $S$; in the 2ECSS bridge-covering
arguments, it means a 2EC block of $S$. We write $\bl(S)$ for their
number under the stated convention. A complex component fails the
corresponding connectivity requirement. A lonely vertex in a complex
2ECSS component belongs to no 2EC block.

For a complex component $C$, the meaning of a \emph{leaf block}
depends on the block convention. In 2ECSS, a leaf block is a 2EC
block $B$ incident to exactly one bridge of $C$; the endpoint of
that bridge in $V(B)$ is its \emph{attachment vertex}. In 2VCSS,
a leaf block is a 2VC block $B$ containing exactly one cut vertex
of $C$; this cut vertex is its \emph{attachment vertex}.
We usually denote this vertex by $v_0$. The two block conventions
lead to different tree representations, which we define here.

\begin{definition}[Bridge tree]
\label{def:bridge-tree}
Let $H$ be a connected graph. Its \emph{bridge tree} is obtained
by contracting each nontrivial 2EC block of $H$ to one vertex,
keeping the vertices outside these blocks, and deleting loops.
Its edges correspond precisely to the bridges of $H$, and the
resulting graph is a tree. If $H$ is a complex component of a
2-edge-cover, the uncontracted vertices are its lonely vertices,
and every leaf represents a leaf block.
\end{definition}

\begin{definition}[Block tree]
\label{def:block-tree}
Let $H$ be a connected graph with at least two vertices. Its
\emph{block tree} is the bipartite incidence graph with one part
consisting of the cut vertices of $H$ and the other consisting of
its 2VC blocks and its bridges. A cut-vertex node $v$ is adjacent
to a block node $B$ when $v\in V(B)$, and to a bridge node $e$
when $v$ is an endpoint of $e$. This incidence graph is a tree.
For a one-vertex graph, the block tree is a single node.
In a complex component of a 2-edge-cover, its leaves represent
the leaf blocks defined above.
\end{definition}

For a component $C$, we write $T_C$ for its bridge tree in the
2ECSS arguments and for its block tree in the 2VCSS arguments.
The former contracts 2EC blocks; the latter records incidence
with cut vertices and does not contract 2VC blocks in $C$.

The component multigraph $G_S$ is obtained from $G$ by contracting
each component of $S$, deleting loops, and retaining parallel edges.
Its vertices are identified with the corresponding components of $S$.
A 2VC block of $G_S$ is a maximal 2VC subgraph of this multigraph;
we also allow a two-vertex block containing parallel edges. This
convention is distinct from a 2EC block of $S$. We reserve unqualified
``block'' for blocks of the selected subgraph, under the problem-specific
convention above; when discussing the component graph, we specify its
2VC blocks. In a gluing argument with a fixed 2VC block $B$ of the
component graph, references to $B$ use this latter convention.
For a cycle $A$ of
$G_S$, let $\mathcal C(A)$ be its component vertices and $F_A$ the
corresponding edges of $G$. In particular, $|F_A|=|E(A)|$.

\paragraph{Covers and matchings.}
A 2-edge-cover is an edge set in which every vertex has degree at
least two. A 2-matching has degree at most two at every vertex.
A triangle-free cover or matching has no triangle component;
a cover or matching with no short cycles has no cycle component
of length three or four. These restrictions concern components,
not all cycles in the input graph. For a family $\mathcal T$ of
triangles, $\nu(G,\mathcal T)$ and $\rho(G,\mathcal T)$ denote the
maximum size of a $\mathcal T$-free 2-matching and the minimum size
of a $\mathcal T$-free 2-edge-cover, respectively.

\begin{lemma}
\cite{KN2023,R-HartD}
\label{lem:Tfree-2match}\label{lem:trifree-2cover}\label{cor:Tfree-2cover}
A minimum triangle-free 2-edge-cover in a simple graph admitting
such a cover can be computed in polynomial time.
\end{lemma}
We also use the matching--cover correspondence with both short
component sizes excluded (compare the triangle-free formulation
in~\cite{KN2023}).

\begin{lemma}
\label{lem:restricted-matching-cover}
Let $G$ be a simple graph on $n$ vertices admitting a 2-edge-cover
with no triangle or 4-cycle component. Let $\nu_{34}(G)$ be the
maximum cardinality of a 2-matching with no cycle of length three
or four, and let $\rho_{34}(G)$ be the minimum cardinality of a
2-edge-cover with no triangle or 4-cycle component. Then
\[
 \nu_{34}(G)+\rho_{34}(G)=2n.
\]
Given any such 2-matching $M$, one can construct in polynomial time
such a cover $F$ with $|F|\le2n-|M|$. Conversely, given any such
cover $F$, one can construct in polynomial time such a 2-matching
$M$ with $|M|\ge2n-|F|$.
\end{lemma}

\begin{proof}
Call a triangle or a 4-cycle a \emph{forbidden cycle}. We prove
the two constructive statements in turn.

\smallskip
\noindent\emph{From a 2-matching to a 2-edge-cover.}
Given a 2-matching $M$ with no forbidden cycle, set $F:=M$.
The total degree deficiency of $F$ is initially
\[
  \operatorname{def}(F):=\sum_{v\in V(G)}\max\{0,2-d_F(v)\}
  =2n-2|M|.
\]
While some vertex has degree less than two in $F$, add an edge
of $E(G)\setminus F$ incident to such a vertex. This is possible
since $G$ admits a 2-edge-cover. Each addition decreases the
deficiency by at least one. If it creates a component $C$ that
is a forbidden cycle, the deficiency decreases by two, since
both endpoints of the added edge previously had degree one.

In this case, add one more edge of $E(G)\setminus F$ with at
least one endpoint in $V(C)$. Such an edge exists: otherwise
$C$ would be a component of $G$ and hence of every 2-edge-cover
of $G$, contrary to the hypothesis. The resulting component
contains a vertex of degree three and therefore is not a cycle.
Thus each iteration decreases the deficiency by at least the
number of edges added. The resulting cover has no forbidden
cycle component and satisfies
\[
  |F|\le |M|+(2n-2|M|)=2n-|M|.
\]

\smallskip
\noindent\emph{From a 2-edge-cover to a 2-matching.}
Given a 2-edge-cover $F$ with no forbidden cycle component,
set $M:=F$. The total degree excess of $M$ is initially
\[
  \operatorname{exc}(M):=\sum_{v\in V(G)}\max\{0,d_M(v)-2\}
  =2|F|-2n.
\]
While $M$ contains a forbidden cycle $C$, choose a vertex of
$C$ of degree at least three in $M$. Such a vertex exists
because $C$ is not a component of $M$. Delete an edge $e$ of
$C$ incident to this vertex. This decreases the excess by at
least one and does not disconnect the component containing $C$.

If the resulting component is itself a forbidden cycle, both
endpoints of $e$ now have degree two and hence previously had
degree three. Thus deleting $e$ decreased the excess by two.
In this case, delete one more edge of the resulting cycle,
turning it into a path. Each iteration therefore preserves the
absence of forbidden cycle components and decreases the excess
by at least the number of edges deleted.

Once no forbidden cycle remains, repeatedly delete an edge
incident to a vertex of degree at least three until all degrees
are at most two. Each deletion decreases the excess by at least
one and cannot create a cycle. The resulting 2-matching satisfies
\[
  |M|\ge |F|-(2|F|-2n)=2n-|F|.
\]

Both constructions run in polynomial time, since each step adds
or deletes an edge in the respective construction and cycles of
length three or four can be found by enumeration. Applying the
first construction to a maximum restricted 2-matching and the
second to a minimum restricted 2-edge-cover gives
\[
  \rho_{34}(G)\le 2n-\nu_{34}(G)
  \qquad\text{and}\qquad
  \nu_{34}(G)\ge 2n-\rho_{34}(G),
\]
respectively. Hence $\nu_{34}(G)+\rho_{34}(G)=2n$.
\end{proof}

In particular, if $|M|\ge\nu_{34}(G)/(1+\delta)$, where
$\delta\ge0$, the resulting cover satisfies
\begin{align*}
 |F|&\le\rho_{34}(G)+\frac{\delta}{1+\delta}\nu_{34}(G)\\
 &\le\left(1+\frac{\delta}{1+\delta}\right)\rho_{34}(G)
 \le(1+\delta)\rho_{34}(G),
\end{align*}
since $\nu_{34}(G)\le n\le\rho_{34}(G)$. Thus a PTAS for the
restricted matching problem gives a PTAS for the restricted cover
problem. For a feasible instance on at least five vertices, every
2ECSS or 2VCSS solution is an admissible restricted cover, so
\[
 \rho_{34}(G)\le\opt_E(G)
 \qquad\text{and}\qquad
 \rho_{34}(G)\le\opt_V(G).
\]
These observations apply equally to the simple auxiliary graphs
obtained by subdividing edges during initialization.
 
Replacing a cycle component by a spanning path saves one selected
edge when reconnecting that component. We specify the permitted
endpoints and paths as follows.
\begin{definition}[Shortcut pair and shortcut path]
\label{def:shortcut}
Let $D$ be a cycle component of $S$. A \emph{shortcut pair}
of $D$ is a pair of distinct vertices $x,y\in V(D)$ for which
$G[V(D)]$ contains a spanning $x$--$y$ path whose first and
last edges belong to $E(D)$. Such a path is a \emph{shortcut
path}. We write $P_D(x,y)$ for a chosen such path; this notation
does not assert uniqueness. Its internal edges may belong to $E(G)\setminus S$.
\end{definition}
Thus a shortcut path has $|V(D)|-1$ edges. Consecutive vertices
of $D$ form a shortcut pair, witnessed by deleting their common
cycle edge. Opposite vertices of a 4-cycle form a shortcut pair
if and only if its other two vertices are adjacent in $G$.

\begin{definition}[Shortcutting a cycle component]
\label{def:shortcut-operation}
To \emph{shortcut} $D$ with endpoints $x,y$ means to replace
$E(D)$ by a shortcut path $P_D$ with endpoints $x,y$, and to
add specified edges $xa,yb$ with $a,b\notin V(D)$.
The internal replacement saves one edge; together with the
two external edges, the operation adds one edge overall.
We call $\{xa,yb\}$ an \emph{external matching} only when
$a\ne b$. To shortcut $D$ into two distinct components means
that $a,b$ belong to those respective components.
\end{definition}
The surrounding exchange must establish the required connectivity;
the existence of a shortcut pair alone does not establish it.
For a block $B$ of the component graph, a \emph{shortcut pair
in $B$} has both endpoints incident to edges represented in $B$.
A component cycle $A$ \emph{shortcuts $D$} if its two edges at
$D$ meet a shortcut pair. This is stronger than merely having
a shortcut pair in $B$: those endpoints must occur on the same
chosen component cycle.

\begin{definition}[Contractible subgraph]
\label{def:contractible}
For $\beta>1$, a 2EC subgraph $H$ is $\beta$-contractible if every
feasible 2ECSS $F$ satisfies
\[
 |F\cap E(G[V(H)])|\ge |E(H)|/\beta.
\]
\end{definition}
The parameter $\alpha$ is reserved for an approximation factor;
$\delta$ denotes an error in the initial-cover hypothesis and
$\varepsilon,\eta$ denote explicitly fixed accuracy parameters.
The number of components of an auxiliary forest is denoted by
$\kappa$, never by $\alpha$.

\section{Structural tools}
\label{sec:shared-framework}

An augmentation step must find useful connections, pay for the
edges it adds, and preserve the structure needed by later steps.
This section develops the tools shared by our algorithms for
these tasks. Separator exclusions supply matchings and allow
solutions to be combined across a separator. Exchanges and credits
describe the changes and their cost, while pseudo-edges and chain
sequences organize connections through other components. The
problem-specific preprocessing assumptions, credit assignments,
and progress measures are given in the corresponding sections.

\paragraph{Separator exclusions and matchings.}
Preprocessing allows us to exclude certain small vertex cuts.
These exclusions provide flexibility when choosing edges between
different parts of the current solution. The following separator
is particularly important.

\begin{definition}[Non-trivial 2-vertex cut]
\label{def:nontrivial-two-cut}
A pair $\{u,v\}\subseteq V(G)$ is a \emph{non-trivial 2-vertex cut}
if there is a partition
\[
    V(G)\setminus\{u,v\}=X\mathbin{\dot\cup}Y
\]
such that $|X|,|Y|\ge2$ and $E_G(X,Y)=\emptyset$.
\end{definition}

Excluding such cuts yields the following matching property.
Its usefulness is that the three connecting edges have distinct
endpoints on both sides, allowing us to choose connections that
support the required exchanges. This property is a standard tool
in the approximation framework of Garg, Grandoni, and
Jabal Ameli~\cite{GGA}; see also~\cite{BGJ,BGGHAL,HLL}.

\begin{definition}[3-matching property]
\label{def:three-matching}
A graph $G$ has the \emph{3-matching property} if, for every
partition
\[
    V(G)=X\mathbin{\dot\cup}Y
    \qquad\text{with }|X|,|Y|\ge4,
\]
the cut $E_G(X,Y)$ contains a matching of size three.
\end{definition}

We use this standard consequence of the separator exclusion
without repeating its proof; see~\cite{GGA,HLL}:

\begin{lemma}[3-matching lemma]
\label{lem:3match}
A 2VC graph with no non-trivial 2-vertex cut has the
3-matching property.
\end{lemma}

\paragraph{Combining solutions across a separator.}
The preprocessing for vertex connectivity decomposes the graph
along small separators. To combine solutions on the resulting
instances, we need to describe how the vertices on one side
connect to the separator. The following definition records
the relevant condition.

\begin{definition}[2-connection to a separator]
\label{def:two-connects}
Let $X,T\subseteq V(G)$ be disjoint, with $|T|\ge2$.
An edge set $F\subseteq E(G)$ \emph{2-connects $X$ to $T$} if
every $x\in X$ has two paths in $(V(G),F)$ that meet only at
$x$ and end at distinct vertices of $T$.
%Each path is truncated at its first vertex of $T$, so all its
%internal vertices lie outside $T$.
\end{definition}

A 2VC spanning subgraph necessarily provides these connections
on each side of a separator. Conversely, they suffice to join
one side to a 2VC solution on the other side.

\begin{claim}
\label{claim:separator-attachment}
Let $T\subseteq V(G)$, where $|T|\ge2$, and let
\[
    V(G)\setminus T=X_1\mathbin{\dot\cup}X_2,
    \qquad E_G(X_1,X_2)=\emptyset.
\]
The following statements hold.
\begin{enumerate}
    \item If $H$ is a 2VC spanning subgraph of $G$, then, for
    each $i\in\{1,2\}$, the edges of $H$ having at least one
    endpoint in $X_i$ 2-connect $X_i$ to $T$.

    \item Suppose $S_1$ is the edge set of a 2VC spanning
    subgraph of $G[X_1\cup T]$. If $S_2\subseteq E(G)$
    consists of edges having at least one endpoint in $X_2$
    and 2-connects $X_2$ to $T$, then $S_1\cup S_2$ is the
    edge set of a 2VC spanning subgraph of $G$.
\end{enumerate}
\end{claim}

\begin{proof}
For the first statement, fix $x\in X_i$.
By the vertex version of Menger's theorem, $H$ contains two
paths from $x$ to distinct vertices of $T$ that meet only at
$x$. We can assume both paths have only their last vertices in $T$.
Since there are no edges between $X_1$ and $X_2$, every edge
of these paths has an endpoint in $X_i$.

For the second statement, delete an arbitrary vertex $v$.
The surviving vertices of $X_1\cup T$ remain connected by
$S_1$. For each $x\in X_2\setminus\{v\}$, at least one of its
two paths to $T$ avoids $v$ and ends at a surviving vertex of
$T$. Thus every surviving vertex is connected to the surviving
part of $S_1$. Hence $S_1\cup S_2$ is 2VC.
\end{proof}

\paragraph{Exchanges, accounting, and progress.}
An augmentation step must preserve the required structural
properties, control the number of selected edges, and make
progress toward a feasible solution. We use the following
terminology to keep these requirements explicit.

An \emph{exchange} replaces the current edge set $S$ by
\[
    S'=(S\setminus F^-)\cup F^+,
    \qquad
    F^-\subseteq S,
    \quad
    F^+\subseteq E(G)\setminus S.
\]
We regard an exchange as one update from the current solution $S$
to the next solution $S'$. Both satisfy the invariant specified by
the algorithm. A proof may describe the additions and deletions in
several steps, but the partially modified edge sets used in that
description are not successive solutions of the algorithm. Any
additional operation needed to obtain a valid $S'$ must be included
and accounted for in the exchange. If the partial solution includes auxiliary
data, the exchange also specifies its update.

For a fixed credit assignment $r$, let $\cre_r(S)$ denote
the total credit assigned to the current partial solution, and define
\[
    \cost_r(S):=|S|+\cre_r(S).
\]
When the assignment is fixed, the subscript may be omitted.
A component's \emph{own credit} is distinct from its
\emph{total contribution}, which also includes all credits
assigned to structures and vertices within that component.

Each augmentation algorithm specifies a structural invariant
and a lexicographically ordered potential $\phi$.
An exchange is \emph{successful} if it preserves the invariant,
satisfies
\[
    \cost_r(S')\le\cost_r(S),
\]
and strictly decreases $\phi$.
Algorithms A and B for 2ECSS use structural potentials,
keeping cost monotonicity separate from termination.
The 2VCSS algorithm includes cost as the first coordinate
of its potential.

% A search that only changes a chain or a choice of connecting
% edges without changing the current partial solution is not an exchange.
% Its running time is justified by a separate progress argument.
% Likewise, changing the credit assignment is an accounting
% step whose effect on the total cost must be bounded explicitly.

\paragraph{Connections through other components.}
An edge joining two vertices of a component can improve its
connectivity. More generally, the same role can be played by
a connection that leaves the component, passes through other
components, and returns. A pseudo-edge records the external
edges of such a connection without fixing the paths used
inside its intermediate components.

\begin{definition}[Pseudo-edge]
\label{def:pseudo-edge}
Let $S\subseteq E(G)$ be the current spanning subgraph, let
$C$ be a connected component of $S$, and let $u,v\in V(C)$
be distinct vertices.
A \emph{pseudo-edge} between $u$ and $v$ is a sequence
\[
    \rho=(u,e_1,C_1,e_2,C_2,\ldots,C_{k-1},e_k,v),
    \qquad k\ge1,
\]
satisfying the following properties.
\begin{enumerate}
    \item For every $i\in\{1,\ldots,k\}$,
    \[
        e_i=x_{i-1}y_i\in E(G)\setminus S,
    \]
    where $x_0=u$ and $y_k=v$.

    \item For every $i\in\{1,\ldots,k-1\}$, $C_i$ is a
    connected component of $S$ and
    \[
        x_i,y_i\in V(C_i).
    \]
    Thus the pseudo-edge enters $C_i$ at $y_i$ and leaves
    it at $x_i$. These two vertices may coincide.

    \item The components $C,C_1,\ldots,C_{k-1}$ are
    pairwise distinct.
\end{enumerate}
The components $C_1,\ldots,C_{k-1}$ are the
\emph{internal components} of $\rho$, and
\[
    E(\rho):=\{e_1,\ldots,e_k\}
\]
is its set of \emph{external edges}.
We write
\[
    u\mathrel{\overset{\rho}{\longleftrightarrow}}v
\]
to indicate that $\rho$ is a pseudo-edge between $u$ and $v$.
For $k=1$, the pseudo-edge consists of a single edge $uv$.
\end{definition}

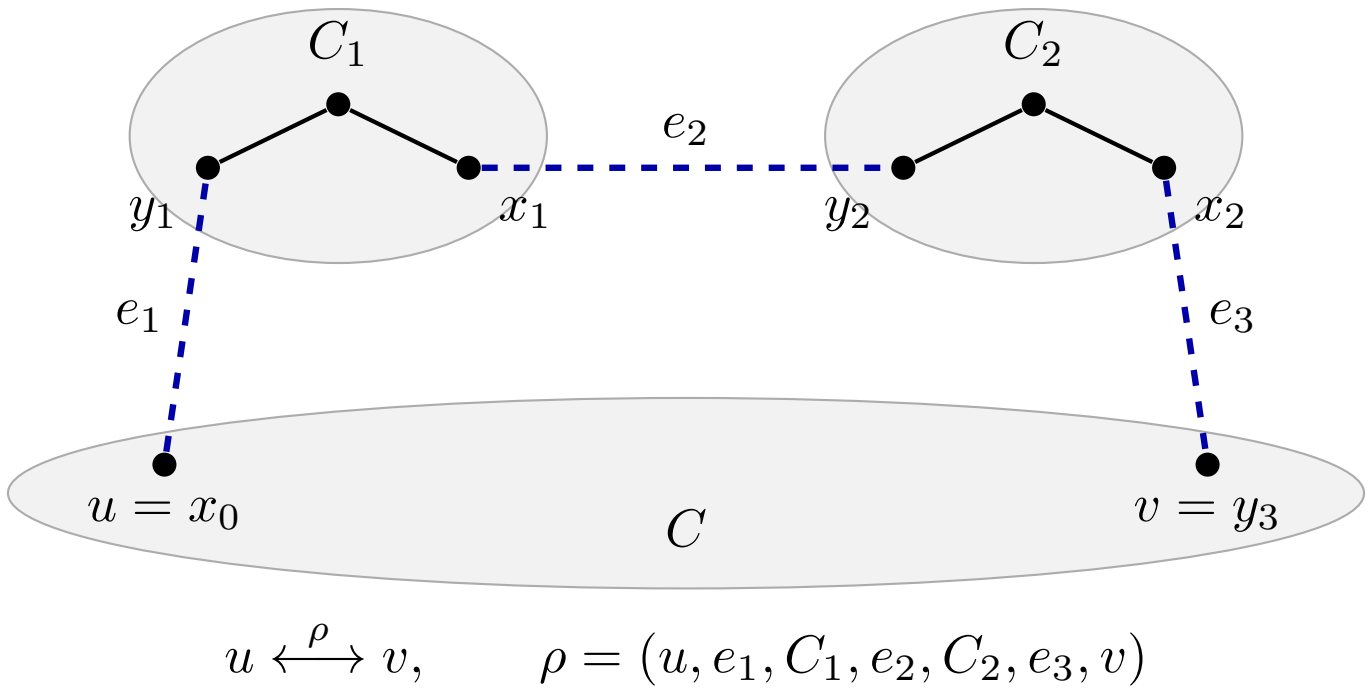
\begin{figure}[htbp]
\centering
\begin{tikzpicture}[x=1.15cm,y=1.05cm,
    vertex/.style={circle,fill=black,inner sep=1.6pt},
    external/.style={dashed,very thick,blue!65!black},
    every node/.style={font=\small}]
  \filldraw[fill=gray!10,draw=gray!65] (4,0) ellipse (3.9 and 0.6);
  \node at (4,-0.22) {$C$};
  \node[vertex,label={below:$u=x_0$}] (u) at (1,0.18) {};
  \node[vertex,label={below:$v=y_3$}] (v) at (7,0.18) {};
  \filldraw[fill=gray!10,draw=gray!65] (2,2.25) ellipse (1.2 and 0.8);
  \filldraw[fill=gray!10,draw=gray!65] (6,2.25) ellipse (1.2 and 0.8);
  \node at (2,2.83) {$C_1$};
  \node at (6,2.83) {$C_2$};
  \node[vertex,label=below left:$y_1$] (y1) at (1.25,2.05) {};
  \node[vertex,label=below right:$x_1$] (x1) at (2.75,2.05) {};
  \node[vertex] (m1) at (2,2.45) {};
  \node[vertex,label=below left:$y_2$] (y2) at (5.25,2.05) {};
  \node[vertex,label=below right:$x_2$] (x2) at (6.75,2.05) {};
  \node[vertex] (m2) at (6,2.45) {};
  \draw[thick] (y1)--(m1)--(x1);
  \draw[thick] (y2)--(m2)--(x2);
  \draw[external] (u)--node[left,black] {$e_1$}(y1);
  \draw[external] (x1)--node[above,black] {$e_2$}(y2);
  \draw[external] (x2)--node[right,black] {$e_3$}(v);
  \node at (4,-1) {$u\mathrel{\overset{\rho}{\longleftrightarrow}}v,
    \qquad \rho=(u,e_1,C_1,e_2,C_2,e_3,v)$};
\end{tikzpicture}
\caption{A pseudo-edge $\rho$ with endpoints $u,v$ in $C$ and
\emph{internal components} $C_1,C_2$. It enters $C_i$ at the
\emph{entry vertex} $y_i$ and leaves at the \emph{exit vertex} $x_i$.
The blue dashed edges are its \emph{external edges}
$E(\rho)=\{e_1,e_2,e_3\}\subseteq E(G)\setminus S$.
The solid internal paths already belong to $S$; only the external
edges are added when using this connection. Entry and exit vertices
may coincide, in which case the internal path has length zero.
The three components are distinct; their other edges are omitted.}
\label{fig:pseudo-edge}
\end{figure}

Figure~\ref{fig:pseudo-edge} shows a pseudo-edge with two internal components.

Since every internal component is connected, its entry and
exit vertices can be joined using selected edges; when they
coincide, this internal path has length zero.
Thus a pseudo-edge can be expanded into a path whose internal
vertices lie outside $C$.
The notation $E(\rho)$ includes only its external edges.
Any additional changes inside its internal components are
specified separately by the exchange.
The adaptation to the auxiliary parts used by Algorithm A
is given in its own section.

It is useful to represent all these connections by edges of
an auxiliary graph on $V(C)$. Define
\[
    H_C:=\bigl(V(C),E(C)\cup E_\rho\bigr),
    \qquad
    E_\rho:=
    \bigl\{uv:
        u\ne v \text{ and a pseudo-edge joins }u\text{ and }v
    \bigr\}.
\]
Here $E(C)$ denotes the selected edges of the component $C$;
each additional edge of $H_C$ represents the existence of
a pseudo-edge. We use the following standard separator-inheritance
property without repeating its proof; compare the reachability
argument in the bridge-covering analysis of~\cite{GGA}. It allows us to use the separator exclusion
inside $H_C$.
\begin{lemma}
\label{lem:3matchingVCSSBridgeCovering}
If $G$ has no non-trivial 2-vertex cut, neither does $H_C$.
Consequently, every partition of $V(C)$ into two sets of size at
least four has a matching of size three across it in $H_C$.
\end{lemma}

For $X\subseteq V(C)$ and $z\in V(C)\setminus X$, we say that
$X$ is \emph{joined to $z$ by a pseudo-edge} if such a pseudo-edge
has one endpoint in $X$ and the other at $z$. This is distinct from
reachability by a chain, which may use several pseudo-edges.

\paragraph{Chains supported on bridges.}
A single pseudo-edge may cover only a short part of a
component. Chain sequences coordinate several pseudo-edges
with bridge deletions, allowing an exchange to reach farther
into the component while controlling its net edge increase.

Let $C$ be a complex component, let $B$ be a connected
subgraph of $C$, and let $v_0\in V(B)$.
Fix $z\in V(C)\setminus V(B)$.
In the applications below, $B$ is a leaf block and $v_0$ is
its attachment vertex, under the conventions of
Section~\ref{sec:preliminaries}. The supporting path begins at
$v_0$, whereas the first pseudo-edge begins at a vertex $u_0$
of $B$. These starting vertices need not coincide.

\begin{definition}[Chain sequence]
\label{def:chain-sequence}
A \emph{$(B,z)$-chain sequence} is a sequence
\[
    \mathcal R
    =
    \langle B,\rho_1,v_1,\ldots,\rho_k,v_k=z\rangle,
    \qquad k\ge1,
\]
with the following properties.
\begin{enumerate}
    \item There is a supporting path $Q$ in $C$ from $v_0$
    to $z$ that meets $v_1,\ldots,v_k$ in this order.

    \item If $k\ge2$, every edge of
    $Q[v_0,v_{k-1}]$ is a bridge of $C$.
    For $k=1$, this condition imposes no restriction.

    \item Choose $u_0\in V(B)$. For every $1\le i<k$,
    let $u_i$ be the vertex immediately preceding $v_i$
    on $Q$.

    \item For every $1\le i\le k$, $\rho_i$ is a
    pseudo-edge from $u_{i-1}$ to $v_i$.
\end{enumerate}
The permitted starting vertex of the first pseudo-edge is
\[
    u_0\in
    \begin{cases}
        V(B), & \text{for 2ECSS},\\
        V(B)\setminus\{v_0\}, & \text{for 2VCSS}.
    \end{cases}
\]
In particular, a 2ECSS chain may start at $v_0$ itself.
\end{definition}

The exchange associated with the chain has the form
\[
    S'
    =
    \left(
        S\setminus\{u_iv_i:1\le i<k\}
    \right)
    \cup
    \bigcup_{i=1}^{k}E(\rho_i),
\]
together with any explicitly specified modifications inside
the internal components.
The chain definition alone does not assert that this exchange
is successful. The subsequent arguments establish the required
connectivity properties, handle internal components shared
by different pseudo-edges, account for the credits, and verify
progress.

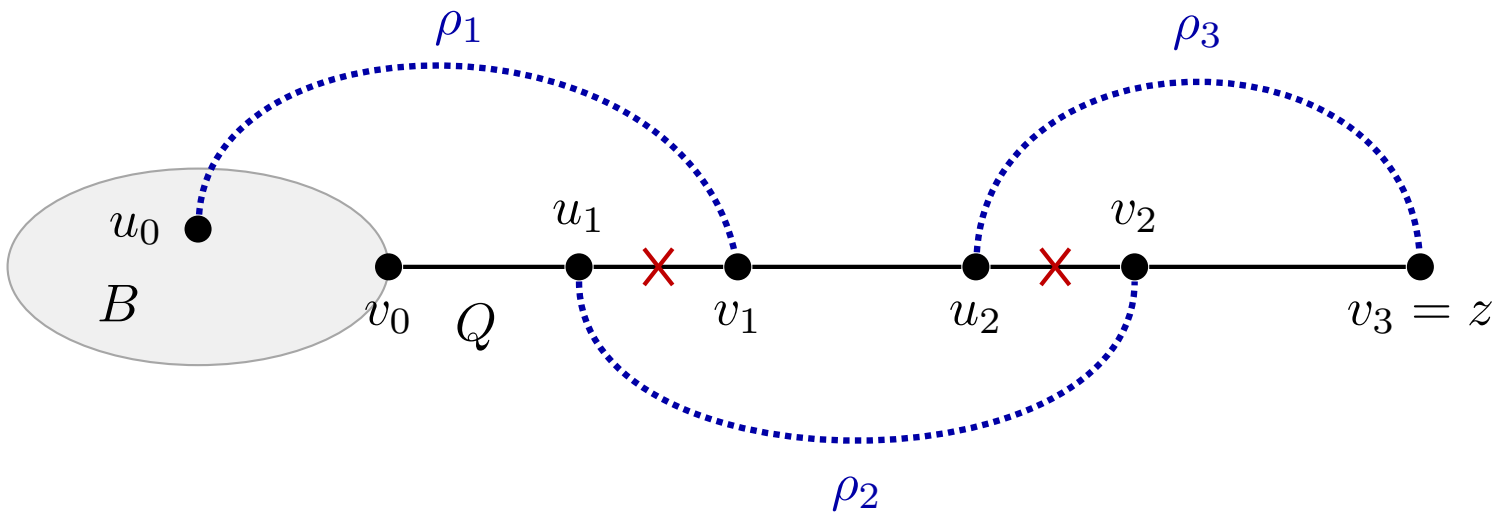
\begin{figure}[tb]
\centering
\begin{tikzpicture}[x=1.05cm,y=1cm,
    vertex/.style={circle,fill=black,inner sep=1.8pt},
    connection/.style={densely dotted,very thick,blue!65!black},
    every node/.style={font=\small}]
  \filldraw[fill=gray!12,draw=gray!70] (0.6,0) ellipse (1.2 and 0.65);
  \node at (0.1,-0.24) {$B$};
  \node[vertex,label=left:$u_0$] (u0) at (0.6,0.25) {};
  \node[vertex,label=below:$v_0$] (v0) at (1.8,0) {};
  \node[vertex,label=above:$u_1$] (u1) at (3,0) {};
  \node[vertex,label=below:$v_1$] (v1) at (4,0) {};
  \node[vertex,label=below:$u_2$] (u2) at (5.5,0) {};
  \node[vertex,label=above:$v_2$] (v2) at (6.5,0) {};
  \node[vertex,label={below:$v_3=z$}] (z) at (8.3,0) {};
  \draw[thick] (v0)--(u1)--(v1)--(u2)--(v2)--(z);
  \node at (2.35,-0.4) {$Q$};
  \draw[connection] (u0) .. controls (0.7,1.7) and (3.65,1.7) .. (v1);
  \node[blue!65!black] at (2.25,1.58) {$\rho_1$};
  \draw[connection] (u1) .. controls (3,-1.5) and (6.5,-1.5) .. (v2);
  \node[blue!65!black] at (4.75,-1.5) {$\rho_2$};
  \draw[connection] (u2) .. controls (5.6,1.6) and (8.2,1.6) .. (z);
  \node[blue!65!black] at (6.9,1.55) {$\rho_3$};
  \foreach \x in {3.5,6} {
    \draw[red!75!black,thick] (\x-0.09,-0.12)--(\x+0.09,0.12);
    \draw[red!75!black,thick] (\x-0.09,0.12)--(\x+0.09,-0.12);
  }
\end{tikzpicture}
\caption{A chain $\langle B,\rho_1,v_1,\rho_2,v_2,\rho_3,z\rangle$.
The starting block is $B$ and the solid path is the supporting
path $Q$; dotted connections represent pseudo-edges,
whose internal components are omitted. Crosses mark the deleted
bridges $u_1v_1,u_2v_2$. The exchange adds the external edges of
the three pseudo-edges. Internal edges of $B$ are not shown.
The pictured choice $u_0\ne v_0$ is required for 2VCSS; for 2ECSS,
$u_0=v_0$ is also allowed.}
\label{fig:chain-sequence}
\end{figure}

Figure~\ref{fig:chain-sequence} illustrates a chain with three
pseudo-edges and the two supporting-path bridges removed by its
associated exchange.

\providecommand{\gluingnote}[1]{\par\smallskip\noindent
  \textbf{Proof obligation.} #1\par\smallskip}
\section{Two-edge-connected spanning subgraphs}
\label{sec:ecss}
In this section, $\opt(G)=\opt_E(G)$ and a block of a component
of $S$ means a 2EC block. Blocks of $G_S$ retain the separate
2VC convention from Section~\ref{sec:preliminaries}.
We distinguish the component graph $G_S$, which contracts actual
connected components of $S$, from the auxiliary graph
$\widehat G_S$, which also identifies each designated pair of
singletons. These graphs coincide when no pairs are present;
the auxiliary graph is defined in
Section~\ref{sec:ecss-canonical-covers}.
We develop two algorithms, starting from the same canonical cover
but assigning different credits to components. Comparing their
final bounds determines the
general approximation ratio.
The final comparison is given in Section~\ref{sec:ecss-final}.
Algorithm A handles few 4-cycles using contraction and exact completion;
Algorithm B handles many 4-cycles using matroid intersection.

\paragraph{Algorithm A: few 4-cycles.}
The algorithm and its analysis have the following distinct stages.
\begin{enumerate}
\item Construct the canonical initial cover and allocate assignment A,
whose initial budget uses $2/9$ per non-4-cycle edge and $1/4$ credit
per 4-cycle edge. Bridge covering may leave isolated vertices; we record
them individually or in disjoint pairs joined by an available edge
of $G$. These partial solutions and their credits are defined below.
No initially large component is required, and bridge covering need
not preserve the existence of one.
\item Apply Claim~\ref{clm:gluing-orFindingHuge} until a component
with at least 26 vertices, called a \emph{huge} component, is
obtained, or return an exact solution. Continue profitable
component-cycle exchanges until no component cycle has length at
least $q=\lceil1/\varepsilon\rceil$, using an internal fixed
accuracy parameter $\varepsilon<1/26$.
\item Contract all ordinary large components and solve the remaining
bounded-treewidth instance exactly. Replace its selected edges by their
corresponding edges in $G$ and retain all internal edges of the
contracted components, as in
Theorem~\ref{thm:ecss-exact-completion-bound}.
\item For the analysis, increase only the credits of the remaining
5--8-cycles to $3i/13$. The gluing certificate bounds the cost of
an admissible completion and therefore the exact algorithm's output.
The resulting bounds are stated in
Theorem~\ref{thm:ecss-exact-completion-bound}; their proof is deferred
to Appendix~\ref{app:ecss-exact-completion-analysis}.
\end{enumerate}
The last item is an analysis of the solution computed in the third
item, rather than an additional algorithmic augmentation.

\paragraph{Algorithm B: many 4-cycles.}
Start with assignment B and an initial component with at least ten
vertices, whose existence is preserved as described below. Eliminate
5-cycles and 4-cycles with more
than one neighboring component, and apply bridge covering. Merge
large components until one remains. For the resulting large component
and 4-cycles adjacent only to it, compute both sequential shortcutting and the
matroid-intersection solution. Return the smallest solution produced
by either algorithm. The final analysis distinguishes initial 4-cycles
merged before this last stage from those surviving to it.

\subsection{Preprocessing, initial cover, and shared tools}
\label{sec:ecss-preprocessing}
We use the reduction of~\cite{HLL}, which extends the preprocessing framework of~\cite{GGA,BGGHAL}. We record the structural
properties used here; no new preprocessing algorithm is required.

An edge $uv$ is \emph{irrelevant} if $\{u,v\}$ is a vertex cut.
A 2-vertex cut is \emph{isolating} if its deletion gives exactly
two connected components, one consisting of a single vertex;
otherwise it is \emph{non-isolating}.
For a separator $T$, a \emph{side partition} is a partition
$V(G)\setminus T=U\mathbin{\dot\cup}W$ with $E_G(U,W)=\emptyset$;
neither side is required to be connected.

\begin{definition}[Large separators for 2ECSS]
\label{def:ecss-large-three-cut}\label{def:ecss-large-four-cut}
Fix $11/9\le\alpha<5/4$. A 3-vertex cut is \emph{large} if
it has a side partition with both sides of size at least eight.
A 4-vertex cut is \emph{large} if it has a side partition with
both sides of size at least 26.
\end{definition}
Preprocessing excludes these separators. In the stated range of
$\alpha$, its size thresholds are
$\lceil2/(\alpha-1)\rceil-1=8$ for 3-vertex cuts and
$\lceil6/(\alpha-1)\rceil-1\le26$ for 4-vertex cuts.
Thus the fixed thresholds above suffice throughout our analysis.

The size condition for 4-vertex cuts is sufficient by itself;
the additional extension criterion in~\cite[Definition 23]{HLL}
is an alternative sufficient condition, not an extra hypothesis.

\begin{lemma}
\cite[Lemma 3]{HLL}
\label{lem:ecss-preprocessing}
For fixed $6/5\le\alpha\le5/4$ and $0<\eta\le1/100$, a
polynomial-time $\alpha$-approximation for 2ECSS on
$(\alpha,\eta)$-structured graphs yields a polynomial-time
$(\alpha+4\eta)$-approximation for general 2ECSS.
\end{lemma}
In particular, the structured graphs supplied by this reduction
are simple and 2VC, have at least $8/\eta$
vertices, and exclude irrelevant edges, non-isolating 2-vertex
cuts, $\alpha$-contractible subgraphs on at most $8/\eta$ vertices
(Definition~\ref{def:contractible}), and the large 3- and 4-vertex
cuts defined above; see~\cite[Definition 1]{HLL}. Small instances are handled
in the reduction. We henceforth use $11/9\le\alpha<5/4$ and call
a component with at least 26 vertices \emph{huge}.

The structured input has the 3-matching property of
Lemma~\ref{lem:3match}; see also~\cite[Lemma 4]{HLL}.
We use that property throughout the section.

\paragraph{Initial cover and the five-vertex block property.}
We compute a minimum triangle-free 2-edge-cover using
Lemma~\ref{lem:trifree-2cover} and apply the canonicalization
in~\cite[Definition 3, Lemma 6, and Appendix B]{HLL}. This
construction gives a minimum triangle-free canonical cover
$\widetilde S$ containing a component with at least 32 vertices.
Algorithm B uses this property to maintain a component with at least
ten vertices. Algorithm A does not require an initially large component:
after bridge covering, Claim~\ref{clm:gluing-orFindingHuge} either
returns an optimal solution or supplies a huge component.
Every 2EC component with fewer than nine edges is a cycle.
Leaf blocks have at least five vertices; the stated condition on
the other blocks is at least five edges. The canonicalization uses
local exchanges that never increase the number of edges. In particular,
it stops only when no edge can be deleted while retaining a
triangle-free 2-edge-cover. This deletion condition gives the following
five-vertex bound for every block of a complex component.
\begin{lemma}
\label{lem:ecss-five-vertex-blocks}
In the cover produced by the local-search canonicalization
of~\cite[Appendix B]{HLL}, every block of a complex component
has at least five vertices.
\end{lemma}
The proof is given in Appendix~\ref{app:ecss-five-vertex-blocks}.

Thus the five-vertex strengthening requires only this observation,
not a different canonicalization algorithm. We also use the
pair-merging idea of~\cite[Definition 3 and Appendix B]{HLL},
as described below.
For the conditional result, we use the same canonicalization approach
as in the proof of~\cite[Theorem 2]{HLL}. The following formulation
records the properties needed by Algorithm A; in particular, it imposes
no initial large-component condition.

\begin{lemma}
\label{lem:ecss-restricted-canonicalization}
Let $G$ be a structured graph and let $F$ be a
$\{3,4\}$-cycle-free 2-edge-cover of $G$. In polynomial time, one
can construct a $\{3,4\}$-cycle-free 2-edge-cover $S_0$ such that
$|S_0|\le |F|$, every 2EC component with fewer than nine edges is
a cycle, and every block of a complex component has at least five
vertices.
\end{lemma}
The proof follows~\cite[Lemma 6 and Appendix B]{HLL}.
Appendix~\ref{app:ecss-restricted-canonicalization} explains the
modification that prevents the creation of 4-cycle components and
why the input need not be an optimal cover. The initial 4-cycle
merging below requires no operation for this restricted cover,
because it has no 4-cycle components. 

\paragraph{Initial 4-cycle merging before assigning credits.}
We exhaustively merge two 4-cycle components whenever their union
admits a spanning 8-cycle in $G$, replacing their edges by those of
that cycle. This preserves the size of the cover and its other
canonical properties. Since each replacement reduces the number
of 4-cycle components, and each pair involves only eight vertices,
this procedure runs in polynomial time. We denote the resulting
cover by $S_0$.

Only after initial 4-cycle merging do we define $S_0$, its edge counts
$m_4,m_{\ne4}$, and the credits. The edges of newly formed 8-cycles
belong to $m_{\ne4}$. Both algorithms start from this same
cover $S_0$; initial 4-cycle merging uses no credit argument.
For Algorithm B, the component with at least ten vertices is unchanged
by these replacements, which affect only 4-cycle components.
For the conditional bound, only Algorithm A is used. Its initial cover
is obtained from the assumed restricted-cover algorithm and
canonicalized using Lemma~\ref{lem:ecss-restricted-canonicalization}.
Algorithm A requires no initially large component. 

\subsubsection{Canonical covers and partial solutions}
\label{sec:ecss-canonical-covers}
The initial cover is an ordinary 2-edge-cover. During Algorithm A,
some vertices may become isolated, so we first define the more general
partial solution that its exchanges maintain. Algorithm B always retains minimum
degree two.

\begin{definition}[Weak 2-edge-cover and paired singletons]
\label{def:weak-cover-pairs}
A \emph{weak 2-edge-cover} is a selected spanning subgraph $S$
in which every vertex has degree zero or degree at least two.
A \emph{singleton} is an isolated vertex of $S$.
We may additionally maintain a family $\mathcal M$ of pairwise
disjoint pairs $\{u,v\}$ of singletons with $uv\in E(G)$.
Each such pair is called a \emph{pair of singletons}, and $uv$
is its \emph{available edge}. The available edge is not in $S$.
An isolated vertex not belonging to a pair is an
\emph{unpaired singleton}.
\end{definition}
A pair is auxiliary data, not a connected component of $S$.
The partial solution is $(S,\mathcal M)$; we suppress $\mathcal M$ only
when its value is clear. Credits assigned to a pair are assigned
once to the pair, with no additional credits on its two vertices.
\paragraph{The auxiliary component graph.}
Let $\mathcal Q(S,\mathcal M)$ consist of the nontrivial connected
components of $S$, the unpaired singletons, and the pairs in
$\mathcal M$. These objects partition $V(G)$.
Write $\widehat G_S=\widehat G_{S,\mathcal M}$ for the multigraph obtained
from $G$ by identifying each member of this partition, deleting
loops, and retaining parallel edges. This is equivalently the
component graph of $S\cup\{uv:\{u,v\}\in\mathcal M\}$, but
the available edges are still not selected edges.
In the 2ECSS section, a \emph{component cycle} or a pseudo-edge
with paired singletons uses this auxiliary graph. We call the members of $\mathcal Q(S,\mathcal M)$ \emph{parts}
and identify them with the vertices of $\widehat G_S$; ordinary components are parts,
whereas a pair represents two components of $S$.
When $\mathcal M=\emptyset$, this graph is the usual $G_S$.
The quantity $\comp(S)$ always counts actual connected components
of the selected subgraph, not parts of this partition.
Singletons and pairs are not called complex or 2EC components.

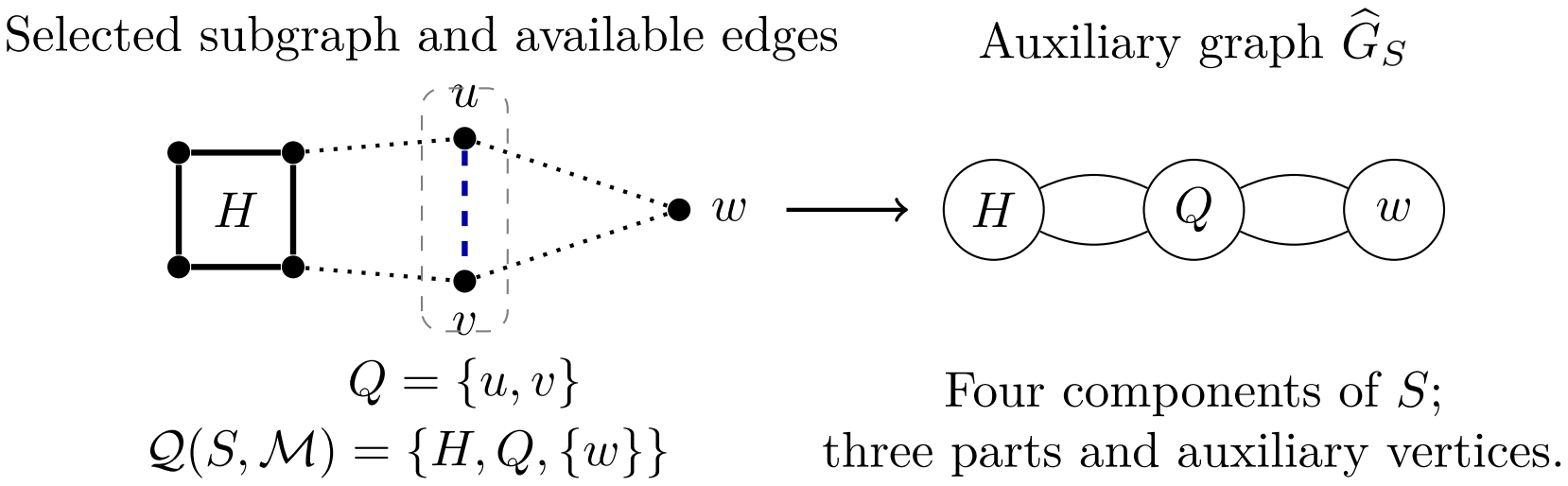
\begin{figure}[tb]
\centering
\begin{tikzpicture}[x=1cm,y=1cm,
  vertex/.style={circle,fill=black,inner sep=1.6pt},
  part/.style={circle,draw,fill=white,minimum size=7mm,inner sep=1pt},
  every node/.style={font=\small}]
  \node at (1.7,1.4) {Selected subgraph and available edges};
  \node[vertex] (a) at (0,0.6) {};
  \node[vertex] (b) at (0.8,0.6) {};
  \node[vertex] (c) at (0.8,-0.2) {};
  \node[vertex] (d) at (0,-0.2) {};
  \draw[very thick] (a)--(b)--(c)--(d)--(a);
  \node at (0.4,0.2) {$H$};
  \node[vertex,label=above:$u$] (u) at (2,0.7) {};
  \node[vertex,label=below:$v$] (v) at (2,-0.3) {};
  \node[vertex,label=right:$w$] (w) at (3.5,0.2) {};
  \draw[dashed,very thick,blue!65!black] (u)--(v);
  \draw[dotted,thick] (b)--(u) (c)--(v) (u)--(w) (v)--(w);
  \draw[dashed,rounded corners,gray] (1.7,-0.65) rectangle (2.3,1.05);
  \node[below] at (2,-0.7) {$Q=\{u,v\}$};
  \node at (1.6,-1.5) {$\mathcal Q(S,\mathcal M)=\{H,Q,\{w\}\}$};
  \draw[->,thick] (4.25,0.2)--(5.1,0.2);
  \node[above] at (4.68,0.3) {};
  \node at (7.1,1.4) {Auxiliary graph $\widehat G_S$};
  \node[part] (H) at (5.7,0.2) {$H$};
  \node[part] (Q) at (7.1,0.2) {$Q$};
  \node[part] (W) at (8.5,0.2) {$w$};
  \draw (H) to[bend left=25] (Q);
  \draw (H) to[bend right=25] (Q);
  \draw (Q) to[bend left=25] (W);
  \draw (Q) to[bend right=25] (W);
  \node[align=center] at (7.1,-1.3) {Four components of $S$;\\three parts and auxiliary vertices.};
\end{tikzpicture}
\caption{A weak cover with a cycle component $H$, paired singletons
$u,v$, and an unpaired singleton $w$. On the left, thick solid edges
belong to $S$, the blue dashed edge $uv$ is available but unselected,
and dotted edges join different parts in $G$. Identifying parts
retains parallel edges. The pair $Q$ is one auxiliary vertex but
represents two connected components of $S$.}
\label{fig:ecss-parts-and-auxiliary}
\end{figure}

Figure~\ref{fig:ecss-parts-and-auxiliary} illustrates the distinction
between connected components of $S$, parts, and auxiliary vertices.

After bridge covering, $S$ is genuinely bridgeless, although its
isolated vertices still have to be absorbed into the final 2ECSS.

A component containing a bridge is called \emph{complex}.
The following two definitions specify the permitted partial solutions; their
conditions are required after every complete augmentation exchange.

\begin{definition}[Canonical weak 2-edge-cover for Algorithm A]
\label{def:ecss-canonical-A}
A partial solution $(S,\mathcal M)$ is a \emph{canonical weak 2-edge-cover}
for Algorithm A if $S$ is a weak 2-edge-cover,
$\mathcal M$ is a family of pairs as in
Definition~\ref{def:weak-cover-pairs}, and each nontrivial
connected component of $S$ is one of the following:
\begin{enumerate}
\item a cycle of length $4,5,6,7$, or $8$;
\item a \emph{large 2EC component}, meaning a non-cycle 2EC
component or a cycle of length at least nine;
\item a complex component whose every 2EC block has at least
five vertices.
\end{enumerate}
Thus the parts of $\mathcal Q(S,\mathcal M)$ consist of these
components, unpaired singletons, and pairs of singletons.
No large component is required to exist.
\end{definition}

\begin{definition}[Canonical 2-edge-cover for Algorithm B]
\label{def:ecss-canonical-B}
A spanning subgraph $S$ is a \emph{canonical 2-edge-cover} for
Algorithm B if it has minimum degree at least two, has a connected
component with at least ten vertices, and each connected component
is one of the following:
\begin{enumerate}
\item a 4-cycle or a 5-cycle;
\item a \emph{large 2EC component}, meaning a non-cycle 2EC
component or a cycle of length at least six;
\item a complex component whose every 2EC block has at least
five vertices.
\end{enumerate}
The component with at least ten vertices may be complex; it need
not yet be 2-edge-connected.
\end{definition}

When the algorithm is fixed, we omit its name from ``canonical.''
A pair of singletons is auxiliary data, not a two-vertex connected
component. In both algorithms, a non-cycle 2EC component is large
even if it has fewer than nine edges.
The stronger condition that every initial non-cycle 2EC component
has at least nine edges is used only to establish the initial
assignment-A budget; it is not part of the augmentation invariant.
The initial cover $S_0$ satisfies both canonical definitions, with
$\mathcal M=\emptyset$, in the unconditional construction.
For the conditional result only the Algorithm-A definition is needed.

\paragraph{Surviving initial 4-cycles.}
The five-vertex block condition ensures that an eligible bridge
deletion cannot expose a 4-cycle as a new component.
\begin{claim}
\label{clm:ecss-four-cycle-provenance}
Let $S$ be canonical for either algorithm. Deleting a bridge of
a complex component, when both resulting components have minimum
degree at least two, produces two components with at least five
vertices. In particular, it creates no 4-cycle component.
\end{claim}
\begin{proof}
Each resulting component contains a cycle. This cycle belongs to
a block of the original component, and deleting a bridge preserves
that entire block. By canonicality, the block has at least five vertices.
\end{proof}

A 4-cycle component is \emph{primitive} if it is an unchanged
4-cycle component of the initial cover $S_0$.
Our exchanges maintain that every 4-cycle component is primitive.
Consequently, the exclusion ensured by initial 4-cycle merging
continues to hold:
any proposed 8-cycle spanning two surviving 4-cycles would already
have been available on those same components in $S_0$.
This is a preservation requirement on exchanges, additional to
the definitions of canonical covers. No analogous primitivity requirement
is imposed on 5-cycle blocks.

\subsubsection{Credit assignments}
\label{sec:ecss-credits}
For the initial cover $S_0$, let $m_4$ be the number of its edges
in 4-cycle components and let $m_{\ne4}=|S_0|-m_4$. These are
edge counts. They are not the numbers of components.
The credits below are assigned to canonical covers. They depend on
the current component types, whereas $m_4$ and $m_{\ne4}$ always
refer to the initial cover $S_0$, after initial 4-cycle merging.
For a complex component $C$, let $b(C)$ be its number of 2EC
blocks and let $\ell(C)$ be its number of lonely vertices.

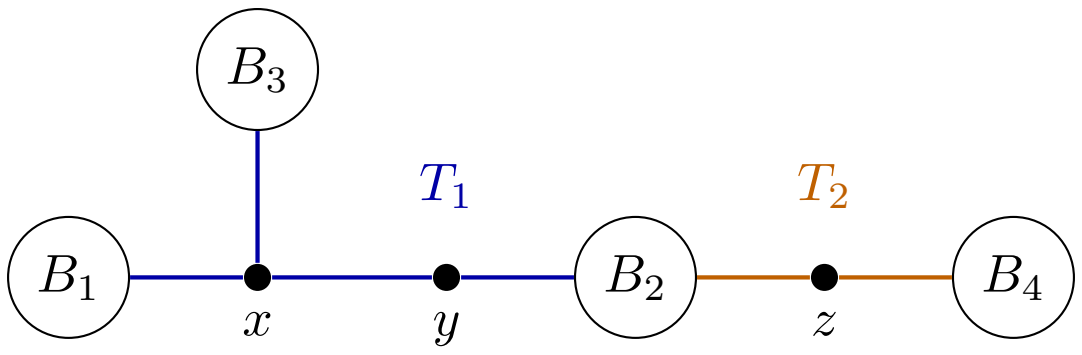
\begin{figure}[tb]
\centering
\begin{tikzpicture}[
    x=1.25cm,y=1.1cm,
    block/.style={circle,draw,fill=white,minimum size=8mm,inner sep=0pt},
    lonely/.style={circle,fill=black,inner sep=1.8pt},
    every node/.style={font=\small}]
  \node[block] (b1) at (0,0) {$B_1$};
  \node[lonely,label=below:$x$] (x) at (1,0) {};
  \node[lonely,label=below:$y$] (y) at (2,0) {};
  \node[block] (b2) at (3,0) {$B_2$};
  \node[block] (b3) at (1,1.25) {$B_3$};
  \node[lonely,label=below:$z$] (z) at (4,0) {};
  \node[block] (b4) at (5,0) {$B_4$};
  \draw[thick,blue!65!black] (b1)--(x)--(y)--(b2);
  \draw[thick,blue!65!black] (x)--(b3);
  \draw[thick,orange!75!black] (b2)--(z)--(b4);
  \node[blue!65!black] at (2,0.55) {$T_1$};
  \node[orange!75!black] at (4,0.55) {$T_2$};
\end{tikzpicture}
\caption{Bridge segments, shown after contracting each 2EC block.
Hollow vertices represent blocks and filled vertices represent lonely
vertices. All solid edges are bridges. The four-edge segment $T_1$
branches at $x$; the two-edge segment $T_2$ meets $T_1$ only at
the block $B_2$.}
\label{fig:ecss-bridge-segments}
\end{figure}

\paragraph{Assignment A: fewer 4-cycles.}
\label{sec:ecss-credit-A}
We describe the credit assignment used when relatively few
initial edges belong to 4-cycle components. To assign credit
to complex components, we first define bridge segments and one
exceptional configuration. Their role in the budget is explained
after the assignment is specified.
\begin{definition}[Bridge segment]
\label{def:ecss-bridge-segment}
A bridge segment of a complex component is an inclusionwise
maximal tree with at least one edge, all of whose edges are bridges
and all of whose non-leaf vertices are lonely vertices. 
\end{definition}
These segments partition its bridges. They may share vertices in
blocks, but they share neither edges nor lonely vertices. Their
leaves lie in blocks because the complex component has minimum
degree at least two.
Figure~\ref{fig:ecss-bridge-segments} shows how bridge segments
partition the bridges and may meet at a block.

We will also distinguish the following configuration.
\begin{definition}[Exceptional complex component]
\label{def:ecss-special-component}

An exceptional complex component consists of two vertex-disjoint
5-cycles joined by a path of seven edges with its six internal
vertices outside the cycles.
\end{definition}
Set $c=2/9$. Under assignment $A$, an unpaired singleton receives $2+2c=22/9$
credits, a pair of singletons receives $3+3c=11/3$, a 4-cycle receives one,
and a $t$-cycle with $5\le t\le8$ receives $2t/9$.
Every other 2EC component receives two credits. An exceptional complex
component receives $34/9$. Every remaining complex component $C$
receives
\[
 1+b(C)+\sum_{T\in\mathcal T(C)}f(|E(T)|),
 \qquad
 f(q)=\begin{cases}0,&q\le6,\\1,&7\le q\le12,\\(q-1)/6,&q\ge13,
 \end{cases}
\]
where $\mathcal T(C)$ is its set of bridge segments.
Set $\cost_A(S)=|S|+\cre_A(S)$.

\begin{figure}[tb]
\centering
\begin{tikzpicture}[x=1.1cm,y=1cm,
 vertex/.style={circle,fill=black,inner sep=1.7pt},
 every node/.style={font=\small}]
 \foreach \name/\x/\y in {a/0.9/0,b/0.2/0.95,c/-0.9/0.6,d/-0.9/-0.6,e/0.2/-0.95,
 f/7.2/0,g/7.9/0.95,h/9/0.6,i/9/-0.6,j/7.9/-0.95}
  \node[vertex] (\name) at (\x,\y) {};
 \draw[thick] (a)--(b)--(c)--(d)--(e)--(a);
 \draw[thick] (f)--(g)--(h)--(i)--(j)--(f);
 \foreach \k in {1,...,6}
  \node[vertex,label=below:$x_{\k}$] (x\k) at ({0.9+0.9*\k},0) {};
 \draw[very thick,blue!65!black] (a)--(x1)--(x2)--(x3)--(x4)--(x5)--(x6)--(f);
 \node at (-0.05,0) {$B_1$};
 \node at (8.15,0) {$B_2$};
\end{tikzpicture}
\caption{An exceptional complex component: two 5-cycle blocks joined
by seven bridges. The six internal vertices $x_1,\ldots,x_6$ are
lonely vertices. Its seventeen edges supply $34/9$ initial credits.
The ordinary assignment would require four credits: one for the
component, one for each block, and one for the bridge segment.
The exceptional assignment is therefore smaller by $2/9$.}
\label{fig:exceptional-component}
\end{figure}
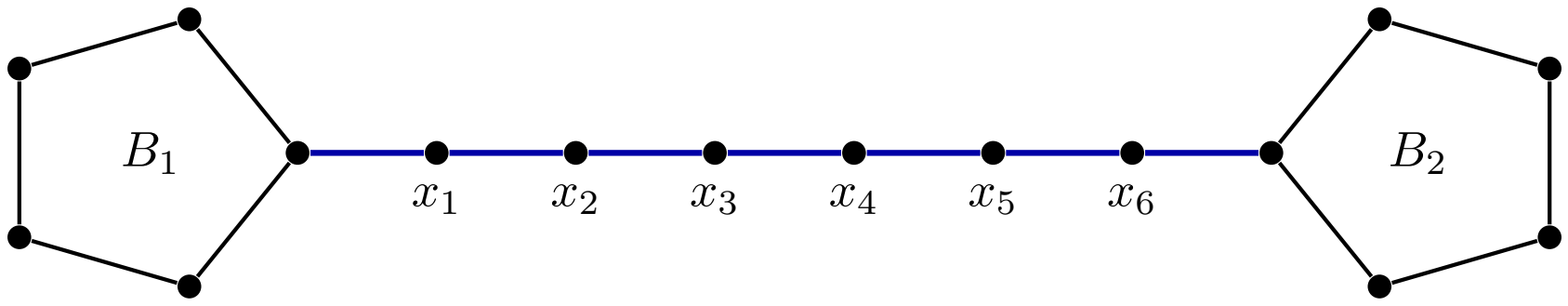

The exceptional component has seventeen edges. Its
initial edge credits provide $17\cdot\frac29=34/9$ credits, whereas
the ordinary component, block, and segment assignment would
require $1+2+1=4$. We therefore assign this component $34/9$
credits and handle it separately in the bridge-covering exchanges.
Figure~\ref{fig:exceptional-component} illustrates this configuration
and the resulting $2/9$ deficit.
The initial rate of $2/9$ credit per edge is dictated by the nine-edge threshold: nine
initial edges can pay the two credits of a large component. This
budget also gives the reusable bridge-covering cost bound discussed in the
introduction. The later increase to $3/13$ is confined to the gluing
certificate and is not charged to the edges retained inside the
contracted components.

\begin{lemma}
\label{lem:ecss-initial-A}
From an initial canonical cover $S_0$ with the properties stated
above, one can obtain, in polynomial time, a spanning subgraph $S$
that, together with a pairing $\mathcal M$, is a canonical weak
2-edge-cover for Algorithm A and satisfies
\[
 \cost_A(S)\le\frac54m_4+\frac{11}{9}\cdot m_{\ne4}.
\]
\end{lemma}
\begin{proof}
Assign $1/4$ credit per initial 4-cycle edge and $c=2/9$ per
other initial edge. First delete any bridge whose deletion leaves
minimum degree at least two at both endpoints. Its two endpoints
therefore have degree at least three before deletion. The number
of such deletions is at most $|S_0|$; their saved edges pay for
the additional component credits when necessary, as quantified
by the component budgets below.

Cycles of lengths four through eight have their required budgets.
Every remaining 2EC component has at least nine edges and thus
at least two credits. Consider a complex component with $b\ge2$
blocks of sizes $a_1,\ldots,a_b\ge5$ edges and bridge-segment
lengths $q_1,\ldots,q_j$. Put $q=\sum q_i$. After paying the block
and segment credits, the remaining credit is
\[
 R=\sum_{i=1}^b(2a_i/9-1)+\sum_{i=1}^j(2q_i/9-f(q_i)).
\]
The inequalities for $f$ proved in
Claim~\ref{clm:ecss-segment-inequalities} imply
$\sum_i f(q_i)\le f(q)$.
If $q\ge8$, then $2q/9-f(q)\ge7/9$, so $R\ge1$.
If $4\le q\le6$, then $R\ge2/9+2q/9>1$.
For $q=7$, the same conclusion holds if some block has six
edges, if $b\ge4$, or if there is more than one bridge segment.
If $b=2$ and both blocks are 5-cycles, the component is exceptional
and its seventeen-edge budget is exactly $34/9$.

The remaining $q=7$ case has three 5-cycle blocks and one bridge
segment. Contracting the blocks gives a tree with three leaves.
It has one vertex of degree three, and its three paths to the
blocks have positive lengths summing to seven. None has length
one, since the first deletion step would then apply. The lengths
are therefore $2,2,3$. Delete the two edges on one of the
length-two paths. This creates a singleton, a 5-cycle, and a
complex component with fifteen edges, two blocks, and a bridge
segment of length five. Their credits total
$22/9+10/9+3=59/9$. The twenty-two original edges and their
credits supply $22+44/9$, whereas the resulting twenty edges
and their credits cost $20+59/9\le22+44/9$.

For $q\le3$, no one-edge segment remains after the first step.
Thus there is one segment with $q\in\{2,3\}$ and two blocks.
If the total number of edges is at least fourteen, the budget
pays the three component and block credits. Otherwise, for
$q=2$ delete both bridge edges and leave their internal vertex
as an unpaired singleton. For $q=3$, delete all three edges
and pair the two internal vertices, recording the middle edge
as their available edge. In both cases, the blocks that
become separate components have five or six edges; the original
edge budgets pay their cycle credits. For $q=2$, the two saved
edges and $2c$ pay the singleton credit $2+2c$. For $q=3$,
the three deleted bridge edges and $3c$ pay the pair credit
$3+3c$ exactly; no selected edge remains between the pair. Every remaining component
has its assigned credit, and the total cost is bounded by the
initial edge count plus the allocated initial budget.
Only bridges have been deleted, so all original blocks remain intact.
The separated nontrivial components have at least five vertices;
the remaining vertices are the specified singletons or pairs.
Thus the output satisfies Definition~\ref{def:ecss-canonical-A}.
\end{proof}
The next lemma shows that either traversal of a paired singleton
pays for at least one external edge while funding any vertex left isolated.
\begin{lemma}
\label{lem:paired-singleton-accounting}\label{rem:duet-credit-correction}
Suppose an exchange uses a pair $Q=\{u,v\}\in\mathcal M$ as
an internal part of a path or component cycle.
If its two external edges meet different vertices, add $uv$ and
remove $Q$ from $\mathcal M$. If they both meet $u$, remove $Q$
from $\mathcal M$, leave $uv$ unselected, and make $v$ an unpaired
singleton. After paying for this local change, the available
credit is, respectively,
\[
 (3+3c)-1=2+3c=\frac83,
 \qquad
 (3+3c)-(2+2c)=1+c=\frac{11}{9}.
\]
Thus either use pays at least one external edge. The unused
vertex in the second case retains its full singleton credit.
\end{lemma}
\begin{proof}
The first operation adds one edge and absorbs both vertices.
The second adds no internal edge and must retain $2+2c$ credits
on the unused vertex. Subtracting these respective charges from
the pair credit proves the bounds. In the first case, the available
edge lies on the expanded path or cycle, so it is not left as a
bridge after the stated merge. In the second case, the unused
vertex is isolated. Both operations preserve the weak-cover
condition whenever the surrounding exchange is feasible.
\end{proof}

For a specified exchange, write $\gamma(Q)$ for its
\emph{available credit}: this is $8/3$ or $11/9$ for a pair
according to the two cases above, and its full released credit
for an absorbed ordinary component or unpaired singleton.
Every edge-count calculation using $\gamma$ excludes the added
available edges, since their cost has already been deducted.
In particular, every unpaired singleton or pair of singletons pays at least $11/9$.

\paragraph{Expansion convention.}
Whenever an exchange below adds the external edges of a
pseudo-edge or component cycle, it also performs the operation
of Lemma~\ref{lem:paired-singleton-accounting} at each pair it
uses. The available edge is added only when both vertices of the pair
are used. Our cost calculations either account explicitly for
that edge and any unused singleton, or use the available credit
$\gamma$, which already includes these charges. If $k\ge2$ distinct parts are joined into one
component, this expansion decreases $\comp(S)$: with $f$ pairs
used at both vertices and $p$ used at one vertex, it replaces
$k+f+p$ old connected components by $1+p$ components.

\paragraph{Assignment B: more 4-cycles.}
\label{sec:ecss-credit-B}
Under assignment $B$, a 4-cycle receives $4/5$ credit, a
5-cycle receives $17/10$ credits, and any other 2EC component
receives two credits. A complex component $C$ receives one
component credit, one credit for each 2EC block, and $1/5$
credit for each lonely vertex. Its total contribution is
$1+b(C)+\ell(C)/5$. Set $\cost_B(S)=|S|+\cre_B(S)$.
In the assignment-$B$ arguments, a large 2EC component means
one that is neither a 4-cycle nor a 5-cycle.

\begin{lemma}\label{lem:ecss-initial-B}
The initial cover satisfies
\[
 \cost_B(S_0)\le \frac65 m_4+\frac{67}{50}\cdot m_{\ne4}.
\]
\end{lemma}
\begin{proof}
Allocate $1/5$ per edge of a 4-cycle and $17/50$ per other edge.
The cycle budgets pay their assigned credits. Every other 2EC
component has at least six edges and hence receives at least
$6\cdot17/50>2$ credits. A block of a complex component has at
least five edges, so its budget is at least $17/10$: one credit
pays the block and at least $7/10$ remains. There are at least
two blocks, so their remainders pay the component credit.
After contracting the blocks, the bridges form a tree with
$b(C)+\ell(C)$ vertices and $b(C)+\ell(C)-1\ge\ell(C)$ edges.
Their budget pays the lonely-vertex credits.
\end{proof}

For example, the component in Figure~\ref{fig:ecss-bridge-segments}
has four blocks, three lonely vertices, and bridge segments of
four and two edges. Assignment A gives it
$1+4+f(4)+f(2)=5$ credits: one for the component, one per block,
and none for either segment. Assignment B instead gives it
$1+4+3/5=28/5$ credits, with $1/5$ on each lonely vertex.

The common bridge-covering tools use both assignments. The
algorithm-specific sections fix their indicated assignment throughout.

\paragraph{Preservation requirements and structural progress.}
\label{par:ecss-exchange-invariants}
Canonicality describes a single partial solution. The augmentation also imposes
requirements relating the input and output of an exchange: every
4-cycle component remains primitive, and the following block
preservation conditions hold.
All blocks in the following paragraph are nontrivial 2EC blocks;
bridges and lonely vertices are counted separately. These blocks
have pairwise disjoint vertex sets. Preserving a block means that
its entire vertex set lies in a single block after the exchange.
This does not by itself require retaining its edges.

Let $\mathcal B(S)$ be the family of these blocks, and let
\[
 \mathcal L(S):=\{B\in\mathcal B(S):
       B\text{ is neither a 4-cycle nor a 5-cycle}\}.
\]
For Algorithm A, each $B\in\mathcal B(S)$ must satisfy
$V(B)\subseteq V(B')$ for some $B'\in\mathcal B(S')$.
For Algorithm B, the same requirement holds for
$B\in\mathcal L(S)$ with $B'\in\mathcal L(S')$; small cycle
components may instead be replaced by shortcut paths. In particular, Algorithm B may turn a 4-cycle
into a path of bridges. The exchanges retain at least five vertices
in every block of a complex component. They need not preserve
five-vertex blocks as primitive objects.

We keep the same block convention in both algorithms: isolated
vertices do not count as blocks. Define
\begin{align*}
 W_A(S)&:=\sum_{B\in\mathcal B(S)}|V(B)|^2,
 &\phi_A(S)&:=\bigl(-W_A(S),\br(S)\bigr),\\
 W_B(S)&:=\sum_{B\in\mathcal L(S)}|V(B)|^2,
 &\phi_B(S)&:=\bigl(-W_B(S),s_B(S),\br(S)\bigr),
\end{align*}
where $s_B(S)$ counts all blocks that are 4-cycles or 5-cycles,
including blocks inside complex components. It does not count
only cycle components. Both potentials are ordered lexicographically. Equivalently, the
structural progress required of an Algorithm-A exchange is
\begin{equation}\label{eq:progress-A}
 W_A(S')>W_A(S)
 \quad\text{or}\quad
 \bigl(W_A(S')=W_A(S)\ \text{and}\ \br(S')<\br(S)\bigr).
\end{equation}
For Algorithm B, it is one of the following three alternatives:
\begin{equation}\label{eq:progress-B}
\begin{aligned}
 &W_B(S')>W_B(S);\quad\text{or}\\
 &W_B(S')=W_B(S),\quad s_B(S')<s_B(S);\quad\text{or}\\
 &W_B(S')=W_B(S),\quad s_B(S')=s_B(S),\quad
   \br(S')<\br(S).
\end{aligned}
\end{equation}
In particular, a reduction in the number of small \emph{components}
alone is not the second alternative: $s_B$ counts small cycle
\emph{blocks}, including those inside complex components.
The pairing of singletons is part of the partial solution in Algorithm A but
does not enter $W_A$: the local pairing operation is performed as
part of the enclosing exchange.

Block preservation makes the relevant $W$ nondecreasing. It
strictly increases when a counted block gains vertices, when
several counted blocks merge, or when a new counted block is
created. Indeed, for positive integers $a,b$,
$(a+b)^2>a^2+b^2$. A bridge deletion preserves every block and
strictly decreases $\br$. Under Algorithm B, replacing a small
cycle by a path may create bridges, but decreases $s_B$ if it
does not already increase $W_B$.

\paragraph{Successful exchanges.}
For $r\in\{A,B\}$, a successful exchange produces a canonical cover
for Algorithm $r$, satisfies the preservation requirements above, and
obeys
\[
 \cost_r(S')\le\cost_r(S),\qquad \phi_r(S')<\phi_r(S).
\]
The notation includes the updated pairing in Algorithm A.
For the gluing certificate of Algorithm A, we use assignment $A'$
from Appendix~\ref{sec:ecss-gluing-budget}; the first inequality then
uses $\cost_{A'}$ instead of $\cost_A$. The canonicality requirements and potential
are unchanged. Additional conditions needed by a particular phase
are stated when that phase is introduced. In particular, the absence
of 5-cycle components and the unique-neighbor condition on 4-cycles
are assumptions of Algorithm B's bridge-covering phase, not of its
definition of a canonical cover.

Every current solution satisfies the component conditions in
Definition~\ref{def:ecss-canonical-A} or
Definition~\ref{def:ecss-canonical-B}, as appropriate. These conditions
are the component invariant: for Algorithm A they allow the specified
singleton parts, and for Algorithm B they include the existence of a
component with at least ten vertices. The block-preservation conditions
above relate consecutive solutions and are additional requirements.

Unless a statement concerns only an auxiliary search or an accounting
identity, it returns an exchange from one such canonical solution to
another. A temporary edge set appearing while describing that exchange
is not a separate partial solution produced by the algorithm. For example, replacing a cycle
by a shortcut path and adding the connecting edges is a single update;
the path alone need not satisfy the component invariant. In every exchange lemma, the term \emph{successful} includes
canonicality, nonincreasing cost, and strict progress of the
appropriate potential. The proof must verify these requirements
for the resulting $S'$. There is no implicit canonicalization step.
If an exchange changes a phase-specific condition, the explicitly
stated restoration exchanges must re-establish it before the next
application of a lemma that requires that condition.

\begin{lemma}\label{lem:ecss-structural-progress}
Suppose each exchange preserves the invariant of Algorithm A or B,
does not increase its cost, and strictly decreases the corresponding
potential. Any sequence of such exchanges has polynomial length.
\end{lemma}
\begin{proof}
Disjointness of the block vertex sets gives $0\le W_A,W_B\le n^2$.
Also $0\le s_B\le n$ and $0\le\br\le n-1$. The coordinates are
integers, so there are only $O(n^3)$ or $O(n^4)$ possible tuples.
Each exchange strictly decreases its tuple. Cost monotonicity
separately bounds the final cost by the initial cost. The argument
does not rely on a minimum positive decrease in cost.
\end{proof}

In the exchange proofs below, it suffices to identify the structural
change giving the strict decrease. A strict cost decrease alone is
not a substitute for this check. If phase assumptions must be
restored, the restoration is included in the complete exchange;
each restoration operation is itself charged and makes structural
progress.
\paragraph{An example of a successful exchange.}
The following example illustrates how an exchange changes a complex
component, the pairing of singletons, and their credits under assignment A.
Let $C_{\mathrm{exc}}$ be an exceptional component with 5-cycle blocks
$B,B'$ joined by the seven-edge path
$x_0v_1v_2v_3v_4v_5v_6y_0$, where $x_0\in V(B)$ and
$y_0\in V(B')$. Suppose also that the current partial solution contains
a pair of singletons $\{a,b\}$, an unpaired singleton $w$, and a
4-cycle component $C'$. Assume that $xa,aw,wz,zv_3\in E(G)\setminus S$,
where $x\in V(B)$ and $z\in V(C')$. Set
\[
 S'=S\cup\{xa,aw,wz,zv_3\},
\]
remove $\{a,b\}$ from the pairing, and leave $b$ as an unpaired
singleton. In particular, we do not add $ab$, as prescribed by
Lemma~\ref{lem:paired-singleton-accounting}.

On the vertices involved in the exchange, $S'$ has two components:
the singleton $b$ and a complex component $H$. Its first block contains
$B,C',a,w,v_1,v_2,v_3$, and its second block is $B'$.
The remaining four bridges form the segment $v_3v_4v_5v_6y_0$.
Thus $H$ receives $1+2+f(4)=3$ credits, and
\begin{align*}
 \cost_A(S')-\cost_A(S)
 &=4+\left(3+\frac{22}{9}\right)
   -\left(\frac{34}{9}+\frac{11}{3}+\frac{22}{9}+1\right)\\
 &=-\frac{13}{9}<0.
\end{align*}
Every old block is preserved, and the new block contains both $B$
and $C'$ together with additional vertices. Hence $W_A(S')>W_A(S)$,
so $\phi_A(S')<\phi_A(S)$. The output is canonical: its complex
component has two blocks with at least five vertices, and $b$ has
its full unpaired-singleton credit. All other parts are unchanged.

\subsubsection{Common bridge-covering tools}
\label{sec:ecss-bridge-covering}

We now aim to cover the bridges of complex components. We use the
pseudo-edges and chain sequences of Section~\ref{sec:shared-framework},
but work with 2-edge-connected blocks and the bridge tree of
Definition~\ref{def:bridge-tree}, rather than the 2VC block tree
of Definition~\ref{def:block-tree}.
We distinguish the credit assignment of Section~\ref{sec:ecss-credit-B}, called
assignment $B$, from that of Section~\ref{sec:ecss-credit-A}, called assignment $A$.
Their cost functions are denoted by $\cost_B$ and $\cost_A$.

We use the following preprocessing assumptions explicitly.
The graph $G$ is simple and 2-vertex-connected, has no nontrivial
2-vertex cut, and satisfies the 3-matching property.
The current partial solution is canonical for the chosen algorithm, so the
five-vertex condition on blocks is already part of the hypothesis.
Under assignment $B$, there is no 5-cycle component and every
4-cycle component has exactly one neighboring component.
Under assignment $A$, unpaired singletons and pairs of singletons are
allowed as in Definition~\ref{def:ecss-canonical-A}.
For the final separator argument,
$|V(G)|\ge27$, there is no large 3-vertex cut, and the
$11/10$-contractible subgraphs specified below have been excluded.
Inputs below the constant size threshold are handled by the
preprocessing algorithm before this procedure is invoked.

We use the block-preservation convention and potentials from
Lemma~\ref{lem:ecss-structural-progress}. Edges of a shortcut cycle
may change, but preservation of a block always refers to its full
vertex set. In Algorithm A, blocks are preserved even when an
exchange separates off lonely vertices or changes their pairing.
In Algorithm B, the stated small-cycle replacements are the
exceptions to block preservation.

\paragraph{Bridge segments and the bridge tree.}
We use Definitions~\ref{def:ecss-bridge-segment}, \ref{def:ecss-special-component}, and~\ref{def:ecss-large-three-cut}.

For a complex component $C$, let $T_C$ be its bridge tree
(Definition~\ref{def:bridge-tree}). Its block nodes represent 2EC
blocks, its other nodes are lonely vertices, and its edges are
the bridges of $C$. If $B$ is a leaf block, let $v_0\in V(B)$
be the endpoint of its unique incident bridge.

Relative to a fixed path $P$ in $T_C$, a \emph{branch at}
$a\in V(P)$ is an edge from $a$ to a component of
$T_C-V(P)$, together with that entire component. Its expansion
in $C$ replaces each block vertex by its original block. A
branch of depth $d$ has maximum distance $d$ from $a$ in $T_C$.

For assignment $B$, a complex component has credit
\[
 1+b(C)+\ell(C)/5,
\]
where $b(C)$ and $\ell(C)$ count its blocks and lonely vertices.
For assignment $A$, a non-exceptional complex component has credit
\[
 1+b(C)+\Phi(C),\qquad
 \Phi(C):=\sum_{T\in\mathcal T(C)} f(|E(T)|),
\]
where $\mathcal T(C)$ is its family of bridge segments and
\[
 f(q)=
 \begin{cases}
 0,&0\le q\le6,\\
 1,&7\le q\le12,\\
 (q-1)/6,&q\ge13.
 \end{cases}
\]
An exceptional component has $2/9$ less credit than this formula,
since $1+2+f(7)=4$.

The following inequalities quantify how segment credits change when
bridges are covered or a segment is split.
\begin{claim}
\label{clm:ecss-segment-inequalities}
The function $f$ is nondecreasing and, for integer parameters,
\begin{align}
 f(a)+f(b)&\le f(a+b) &&(a,b\ge0),\\
 1+f(q-6)&\le f(q) &&(q\ge7),\label{eq:ecss-six-bridges}\\
 1+f(a)+f(b)&\le f(a+b+d)
 &&(a,b\ge1,\ d\ge5).\label{eq:ecss-five-split}
\end{align}
\end{claim}
\begin{proof}
For $s\ge1$, $f(s)\le(s-1)/6$.
For the first inequality, a zero parameter is immediate;
if $a+b\le6$, both terms vanish; if $7\le a+b\le12$,
their sum is at most one. For $a+b\ge13$, use the displayed
bound on $f(s)$.
The second inequality follows by considering $7\le q\le12$,
$13\le q\le18$, and $q\ge19$.
For the third, take $d=5$ by monotonicity. If $a+b\le7$,
both terms $f(a),f(b)$ vanish and $f(a+b+5)=1$.
Otherwise,
\[
 1+f(a)+f(b)\le(a+b+4)/6=f(a+b+5).
\]
\end{proof}

Thus six removed bridges release one credit when their segment
has at least seven edges. Five removed bridges also suffice
when at least two nonempty segments remain: group the remaining
segments into two nonempty sets and apply the first and third
inequalities. Splitting a segment at a newly covered lonely
vertex can only decrease its credit.

\paragraph{Pseudo-edges and their accounting.}
We retain Definition~\ref{def:pseudo-edge} and write
$u\mathrel{\overset{\rho}{\longleftrightarrow}}v$.
Under assignment $B$, only the external edges $E(\rho)$ are
added. Under assignment $A$, use parts of
$\mathcal Q(S,\mathcal M)$ for the internal objects in
Definition~\ref{def:pseudo-edge}, and expand each pair according
to Lemma~\ref{lem:paired-singleton-accounting}. Paths through a
pair may use its available edge, which is then selected and paid
for. Let $H_C$ have
vertex set $V(C)$ and edges $E(C)$ together with all pairs
joined by pseudo-edges. An edge of $E(G)\setminus S$ with both endpoints in $C$ is a pseudo-edge with no internal component; the edges of $C$ are included in $H_C$ separately. The separator argument of
Lemma~\ref{lem:3matchingVCSSBridgeCovering} applies unchanged:
a separator of at most two vertices in $H_C$ separating two
sets of size at least two would give such a separator in $G$.
For a leaf block with at least five vertices, the following consequence is used:
\begin{equation}
 \label{eq:ecss-three-neighbors}
 |N_{H_C}(V(B))\setminus V(B)|\ge3
\end{equation}
for every leaf block $B$.

In this section, a chain is \emph{normalized with respect to its
internal parts}, or simply \emph{normalized}, if no internal part
occurs more than once among all its pseudo-edges. Under assignment A,
parts are the members of $\mathcal Q(S,\mathcal M)$; under assignment B,
they are the connected components of $S$. This definition concerns
the chain, not canonicality of the current cover or the initial
merging of pairs of 4-cycle components.
Claim~\ref{clm:ecss-normalize} supplies the required normalization.

We use bridge-covering chains
\[
 \mathcal R=\langle B,\rho_1,v_1,\ldots,\rho_k,v_k=z\rangle
\]
as in Definition~\ref{def:chain-sequence}. Here the first
pseudo-edge may start at any $u_0\in V(B)$, including $v_0$;
the restriction $u_0\ne v_0$ is specific to 2VCSS.
On their supporting path, $u_i$ immediately precedes $v_i$,
and $\rho_i$ joins $u_{i-1}$ to $v_i$.
Their exchange is
\begin{equation}
 \label{eq:ecss-chain-exchange}
 S_{\mathcal R}=
 \left(S\cup\bigcup_{i=1}^k E(\rho_i)\right)
 \setminus\{u_iv_i:1\le i<k\}.
\end{equation}
All internal components are retained, except for the explicitly
paired-singleton modifications of Lemma~\ref{lem:paired-singleton-accounting}.
Once internal components are distinct, the external paths and
the remaining pieces of the supporting path form a cycle.
Thus the exchange preserves degrees in $C$, covers the retained
supporting-path bridges, and preserves the old blocks.

The following claim allows us to assume that every bridge-covering
chain is normalized.
\begin{claim}
\label{clm:ecss-normalize}
A chain can be replaced in polynomial time by one with the
same starting block and terminal vertex, the same supporting
path, and pairwise distinct internal parts; that is, the new chain
is normalized.
Moreover, if two pseudo-edges starting in distinct blocks of
$C$ share an internal component, there is a pseudo-edge joining
those blocks using only their internal components.
\end{claim}
\begin{proof}
If a component occurs in $\rho_i$ and $\rho_j$, $i<j$, join
the prefix of $\rho_i$ to the suffix of $\rho_j$ through that
component. The resulting pseudo-edge joins $u_{i-1}$ to $v_j$
and replaces $\rho_i,\ldots,\rho_j$.
The intermediate supporting-path bridges are now retained
rather than deleted, and are covered by the resulting cycle.
Remove any repetitions within the new pseudo-edge by the
same shortcutting operation.
Each operation decreases the number of component occurrences.
For two pseudo-edges starting in distinct blocks, join their
prefixes at a common internal component and remove repetitions.
\end{proof}
Normalization ensures that each internal component is charged only
once. The following claim bounds the cost remaining after these
components contribute their credits.
\begin{claim}
\label{clm:ecss-internal-accounting}
Suppose an exchange adds $q$ pseudo-edges with pairwise
distinct internal components and deletes $d$ bridges of $C$.
Suppose every resulting new block meets an original block
of $C$.
Under assignment $B$, assume no internal component is a
4-cycle or a 5-cycle. Under assignment $A$, arbitrary internal
components are allowed, with the modification below for a
pair of singletons entered and left at the same vertex.
After accounting for internal components, at most $q-d$
units remain to be paid by the credits of $C$.
\end{claim}
\begin{proof}
With $t$ internal components, the pseudo-edges add $t+q$
external edges. We show that every internal component pays
at least one unit, after retaining the credits needed for
its parts outside the new blocks.

For an ordinary complex component, its component credit pays
one unit. Old blocks can retain their credits, and neither
lonely-vertex credits nor segment credits increase.
An ordinary 2-edge-connected component is absorbed into a
new block and provides two credits.

Under assignment $A$, a retained $i$-cycle, $4\le i\le8$,
is absorbed into a new block and provides at least one credit.
An unpaired singleton provides $22/9$ credits.
For a pair of singletons, apply
Lemma~\ref{lem:paired-singleton-accounting}: distinct endpoints
release $8/3$ after adding the available edge; coincident endpoints
release $11/9$ after funding the unused singleton. In both cases
at least one unit is available.

Finally, under assignment A, let an internal component be exceptional.
It has $34/9$ credits. If a new block meets one of its old blocks,
at most one old block credit and one segment credit remain to be paid.
Otherwise a new block contains a lonely vertex of this component.
Its seven-edge bridge segment splits into pieces of at most six
edges, which require no segment credit; the two old blocks retain
two credits in total. In either case, at most two credits are retained,
so the available credit is at least
\[
 \frac{34}{9}-2=\frac{16}{9}>1.
\]
The $t$ units so obtained pay for $t$ added edges.
\end{proof}

The preceding accounting includes exceptional components internal to
a pseudo-edge: under assignment A they already supply the required
unit, so they incur no correction in the bounds below. Assignment B
uses its ordinary component, block, and lonely-vertex credits for the
same configuration.

For an ordinary target component $C$, merging $\mu$ of its
blocks releases $\mu-1$ block credits. Consequently, an
exchange covered by the claim has cost change at most
\begin{align}
 q-d-(\mu-1)-h/5
 &\quad\text{under assignment }B,\label{eq:ecss-B-budget}\\
 q-d-(\mu-1)+\Phi(C_{\rm rem})-\Phi(C)
 &\quad\text{under assignment }A,\label{eq:ecss-A-budget}
\end{align}
where $h$ counts covered lonely vertices of $C$ and
$\Phi(C_{\rm rem})$ denotes the credits of its remaining
bridge segments. Newly formed exceptional components can
only improve these bounds. The additional $2/9$ in assignment A
is needed only when the target component $C$ is exceptional, since
its $34/9$ credits are $2/9$ below the ordinary assignment of four.
In that case, add $2/9$ to~\eqref{eq:ecss-A-budget} and account
separately for any component split off.

Before constructing covering chains, we remove any bridge whose
deletion preserves the required invariant. This simple exchange
significantly reduces the configurations that remain.
\begin{claim}
\label{clm:ecss-delete-bridge}

Let $xy$ be a bridge of $C$ with $d_C(x),d_C(y)\ge3$.
Deleting $xy$ is a successful exchange for Algorithm A. It is also
successful for Algorithm B if a component with at least ten vertices
remains; otherwise, Lemma~\ref{lem:ecss-last-bridge} applies.
The deletion leaves all blocks unchanged and removes one bridge.
\end{claim}
\begin{proof}
The saved edge pays for the additional component credit.
A side that becomes a non-cycle 2EC component receives two credits:
its one component credit and its surviving block credit. This pays
for it even when it has fewer than nine edges. By
Claim~\ref{clm:ecss-four-cycle-provenance}, each side has at least
five vertices.
Blocks and lonely vertices do not change. The affected segment
splits into pieces of total size one smaller, so its total
credit does not increase.
Under assignment $B$, newly separated small cycles receive
at most two credits each.
Under assignment $A$, $C$ cannot be exceptional, because every
bridge of an exceptional component has an endpoint of degree two.
New small cycles receive at most two credits, and a new exceptional
component receives $34/9<4$. Neither resulting component can
be a singleton or a pair of singletons. All blocks are unchanged,
while $\br$ decreases by one. Thus the exchange strictly decreases
both $\phi_A$ and $\phi_B$, irrespective of the increase in the
number of connected components.
\end{proof}

\begin{lemma}
\label{lem:ecss-last-bridge}

If a complex component $C$ has exactly one bridge, one can find
in polynomial time a successful exchange that covers it and keeps
all vertices of $C$ in one component. This component has at least
ten vertices.
\end{lemma}
\begin{proof}
Let $B_1,B_2$ be the two blocks and let $e$ be their joining bridge.
Since $G$ is 2-edge-connected, $G-e$ contains a path from $V(B_1)$
to $V(B_2)$. This yields a
pseudo-edge $\rho$ between the two blocks. All old edges of $C$
are retained, so adding the expanded pseudo-edge covers $e$ and
joins its two blocks into a single block.

For assignment A, apply Claim~\ref{clm:ecss-internal-accounting}
with one pseudo-edge and no deleted bridge. After paying for internal
parts, at most one unit remains. Merging the two target blocks
releases one block credit, which pays this unit. The target is not
an exceptional complex component, and its one-edge segment has zero
segment credit.

For assignment B, there are no 5-cycle components and every
4-cycle has only one neighboring component. If a normalized
pseudo-edge between $B_1$ and $B_2$ uses a 4-cycle, that cycle's
unique neighbor is $C$: its preceding and following components
must both be $C$. Thus it has neighbors in both $B_1$ and $B_2$.
Apply Claim~\ref{clm:ecss-local-four-cycle}, which absorbs that
cycle and covers the joining bridge. Otherwise the pseudo-edge
has no internal 4- or 5-cycle, and
Claim~\ref{clm:ecss-internal-accounting} applies exactly as above.
In all cases the new component contains $V(B_1)\cup V(B_2)$,
which has at least ten vertices by canonicality. The exchange joins
the two old blocks, preserves the required blocks and primitive
4-cycles, and leaves every new complex-component block with at least
five vertices. Thus its output is canonical and the corresponding
potential strictly decreases.
\end{proof}

\paragraph{Preserving a component with at least ten vertices in Algorithm B.}
Algorithm B maintains the existence of such a component, without
designating fixed vertices that must stay together throughout the algorithm.
A merge that retains the vertices of its input components preserves
this property. A bridge deletion leaving two 2-edge-covers also
preserves it whenever one resulting side is complex: that side has
at least two leaf blocks, each with at least five vertices, and so
contains at least ten vertices. If both sides are bridgeless, the
removed edge was the only bridge of $C$.

Accordingly, in Algorithm B, before using
Claim~\ref{clm:ecss-delete-bridge}, check
whether its deletion preserves a ten-vertex component. If it does
not, apply Lemma~\ref{lem:ecss-last-bridge} instead. This alternative
covers a bridge without increasing cost and retains all vertices of
$C$ in one component. It fits the same progress argument.
Algorithm A imposes no such restriction on bridge deletion. Its
singleton and paired-singleton operations need not preserve a large
component; they preserve the block invariant and decrease $\phi_A$.
Only after bridge covering do we obtain a huge component, or an exact
solution, using Claim~\ref{clm:gluing-orFindingHuge}.

\paragraph{Reduction to a path of lonely vertices.}
Recall that a lonely vertex belongs to no 2EC block of its complex
component (Section~\ref{sec:preliminaries}); it therefore remains
an individual vertex in the bridge tree.
The following lemma is central to our bridge-covering argument:
unless an exchange is already available, it reduces the remaining
configuration to a path of lonely vertices.
\begin{lemma}
\label{lem:ecss-longest-path}
After the preceding reductions, either a cost-nonincreasing
exchange is available, or a longest path of $T_C$ starts at a
leaf block $B$ and has the initial sequence
\[
 B,v_1,v_2,v_3,\ldots,
\]
where $v_1,v_2,v_3$ are lonely vertices of degree two in $C$.
Moreover, every pseudo-edge from $B$ to another vertex of $C$
ends on this path. A pseudo-edge whose supporting path meets
another block already gives an exchange.
These statements hold under both assignments.
Any exchange returned here has canonical output and preserves
the required old blocks. In addition to nonincreasing cost,
it satisfies the Algorithm-A alternatives in~\eqref{eq:progress-A}
or the Algorithm-B alternatives in~\eqref{eq:progress-B}, respectively.
\end{lemma}
\begin{proof}
A pseudo-edge joining two blocks gives $q=1,d=0,\mu\ge2$
in~\eqref{eq:ecss-B-budget}--\eqref{eq:ecss-A-budget}.
For an exceptional target it also covers its seven bridges,
so its cost change is at most $1+2-34/9<0$ after paying
for internal components.

We may therefore assume that no pseudo-edge joins two blocks.
Choose a longest path $\mathcal P$ of $T_C$, and denote its initial
leaf block by $B$.

\medskip\noindent
\emph{Case 1: a pseudo-edge ends outside $\mathcal P$.}
Suppose a pseudo-edge from $B$ ends at a lonely vertex $z$
off $\mathcal P$. Let $v_b$ be the first vertex of $\mathcal P$
reached by the unique path in $T_C$ from $z$ to $\mathcal P$,
and put $a=d_{T_C}(z,v_b)$. If the supporting path
meets another block, use the preceding exchange.
Otherwise all its vertices outside $B$ are lonely.
A leaf beyond $z$ has distance at least $a+1$ from $v_b$;
maximality of $\mathcal P$ therefore gives $b\ge a+1$. Figure~\ref{fig:ecss-off-path} illustrates these distances.

\medskip\noindent
\emph{Case 1a: $a\ge2$ or $b\ge4$.}
The supporting path contains
$a+b\ge5$ lonely vertices. Under assignment $B$ they pay
the remaining unit. Under assignment $A$, after covering
this path, a nonempty segment remains toward the far end
of $\mathcal P$ and another remains beyond $z$.
Equation~\eqref{eq:ecss-five-split} pays the unit.
The target is not exceptional, since its bridge tree branches.

\medskip\noindent
\emph{Case 1b: $a=1$ and $b\in\{2,3\}$.}
These are the only possibilities left after Case~1a.
Write the branch as $v_bu_1\cdots B'$ with $z=u_1$.
Its depth is at most $b$. The bridge-deletion claim implies
that its lonely internal vertices have degree two:
a branching vertex immediately adjacent to either $v_b$
or a block would give a deletable bridge.
Thus its depth is two or three.

If the branch has depth two, choose a pseudo-edge from $B'$ to a vertex
outside $B'\cup\{u_1\}$, using~\eqref{eq:ecss-three-neighbors}.
Add it and the pseudo-edge from $B$ to $u_1$, and delete
$v_bu_1$. The resulting cycle joins $B$ and $B'$:
$q=2,d=1,\mu=2$, so the cost does not increase.
If the pseudo-edges intersect internally, instead use
Claim~\ref{clm:ecss-normalize} to join $B$ and $B'$ directly.

Otherwise its depth is three, and necessarily $b=3$. Write the branch as
$v_3u_1u_2B'$ and choose a pseudo-edge from $B'$ to a vertex
outside $B'\cup\{u_1,u_2\}$. Add both pseudo-edges.
Their cycles meet and join the two blocks. They cover the
six bridges between $B$ and $B'$, and the five lonely
vertices $v_1,v_2,v_3,u_1,u_2$.
The relevant segment has at least seven edges, since it
continues along $\mathcal P$ past $v_3$.
Thus $q=2,d=0,\mu=2$ is paid by either five lonely-vertex
credits or~\eqref{eq:ecss-six-bridges}.
An internal intersection again gives a direct block-to-block
pseudo-edge.

We may now exclude every pseudo-edge from $B$ with an endpoint
outside $\mathcal P$. The bridge-deletion claim also implies that
$v_1$ has degree two.

\medskip\noindent
\emph{Case 2: $v_2$ has a branch outside $\mathcal P$.}
Figure~\ref{fig:ecss-branch-at-v2} illustrates the exchange using
pseudo-edges from $B$ to $v_3$ and from $B'$ to $v_4$.
\begin{figure}[tb]
\centering
\begin{minipage}[t]{0.48\textwidth}
\centering
\vspace{0pt}
\begin{tikzpicture}[x=1cm,y=1cm,
 block/.style={circle,draw,fill=white,minimum size=6.5mm,inner sep=0pt},
 lonely/.style={circle,fill=black,inner sep=1.7pt},
 every node/.style={font=\small}]
 \node[block] (B) at (0,0) {$B$};
 \node[lonely,label=above:$v_b$] (vb) at (2.5,0) {};
 \node[block] (R) at (5,0) {$R$};
 \node[lonely,label=below left:$z$] (z) at (2.5,-1.2) {};
 \node[block] (Bp) at (2.5,-2.4) {$B'$};
 \draw[thick,blue!65!black] (B)--node[above]{$\cdots$}(vb)
  --node[above]{$\mathcal P$}(R);
 \draw (vb)--(z)--(Bp);
 \draw[<->] (0,-0.5)--node[below]{$b$}(2.5,-0.5);
 \draw[<->] (3.1,0)--node[right]{$a$}(3.1,-1.2);
 \node[right] at (2.5,-1.8) {$\ge1$};
 \draw[densely dotted,thick] (B) to[out=-90,in=180]
  node[above left,pos=0.45,xshift=-2pt,yshift=3pt]{$\rho$} (z);
\end{tikzpicture}
\caption{Case 1. The longest bridge-tree path $\mathcal P$ runs
from the leaf block $B$ to a leaf block $R$. The path from the off-path vertex
$z$ to $\mathcal P$ first meets $\mathcal P$ at $v_b$, with 
$b=d_{T_C}(B,v_b)$ and $a=d_{T_C}(v_b,z)$.
Solid segments may represent paths of several bridges; the
dotted curve represents a pseudo-edge from $B$ to $z$.
A leaf block $B'$ beyond $z$ is at distance at least $a+1$
from $v_b$. Comparing the paths $B$--$R$ and $B'$--$R$
therefore gives $b\ge a+1$.}
\label{fig:ecss-off-path}
\end{minipage}\hfill
\begin{minipage}[t]{0.48\textwidth}
\centering
\vspace{0pt}
\begin{tikzpicture}[
    x=1cm,y=1.0cm,
    block/.style={circle,draw,fill=white,minimum size=6.5mm,inner sep=0pt},
    lonely/.style={circle,fill=black,inner sep=1.7pt},
    every node/.style={font=\small}]
  \node[block] (B) at (0,0) {$B$};
  \node[lonely,label=above:$v_1$] (v1) at (1,0) {};
  \node[lonely,label=above:$v_2$] (v2) at (2,0) {};
  \node[lonely,label=above:$v_3$] (v3) at (3,0) {};
  \node[lonely,label=above:$v_4$] (v4) at (4,0) {};
  \node[lonely,label=left:$u_1$] (u1) at (2,-1) {};
  \node[block] (Bp) at (2,-2) {$B'$};
  \draw (B)--(v1)--(v2)--(v3)--(v4)--(4.7,0);
  \node[right] at (4.7,0) {$\cdots$};
  \draw (v2)--(u1)--(Bp);
  \draw[densely dotted,thick] (B) to[out=60,in=120]
      node[above] {$\rho$} (v3);
  \draw[densely dotted,thick] (Bp) to[out=0,in=-90]
      node[right,pos=0.55] {$\rho'$} (v4);
  \draw[thick] (2.42,-0.10)--(2.58,0.10);
  \draw[thick] (2.42,0.10)--(2.58,-0.10);
\end{tikzpicture}
\caption{Case 2 in the bridge tree. Hollow vertices represent blocks,
filled vertices represent lonely vertices, and solid edges represent
bridges. The dotted curves represent pseudo-edges. Add their external
edges and delete the crossed bridge $v_2v_3$. The two blocks are joined
in a new 2EC block. The picture illustrates internally disjoint
pseudo-edges; an intersection is handled by normalization.}
\label{fig:ecss-branch-at-v2}
\end{minipage}
\end{figure}

Longest-path maximality bounds the depth of every such branch by two.
A branch of depth one would give a deletable bridge between $v_2$
and a block. Thus its depth is two, and it ends in a block $B'$
with one internal lonely vertex $u_1$.
The path starting at $B'$ toward the other end of $\mathcal P$
is also longest, so the preceding off-path argument applies
from either block. By~\eqref{eq:ecss-three-neighbors}, each block
is joined by pseudo-edges to at least three vertices outside it.
Case~1 excludes endpoints outside the corresponding longest path.
If one block is joined to $v_3$, the other is joined to some
$v_j$ with $j\ge3$. 
Add these two pseudo-edges and delete $v_2v_3$.
This gives $q=2,d=1,\mu=2$.
If neither block is joined to $v_3$, the same separator consequence
and the exclusion of Case~1 force each to be joined to a vertex
$v_j$ with $j\ge4$.
Adding the two pseudo-edges covers at least six bridges and
five lonely vertices, with $q=2,d=0,\mu=2$.
Internal intersections give a direct block-to-block exchange.

\medskip\noindent
\emph{Case 3: $v_3$ has a branch outside $\mathcal P$.}
By the preceding cases, $v_1,v_2$ have degree two and pseudo-edge
endpoints from the initial leaf block lie on the chosen path.
Suppose $v_3$ branches.
A branch of depth three ends in a block $B'$ from which the
alternative path is longest. Both $B$ and $B'$ are joined by pseudo-edges to $v_3$
or a later vertex. Their two pseudo-edges again cover six
bridges and five lonely vertices.
For a branch $v_3u_1B'$ of depth two, if $B$ has a pseudo-edge to a vertex beyond
$v_3$, combine that pseudo-edge with one from $B'$ to outside
$B'\cup\{u_1\}$; the same counts apply.
Otherwise the endpoints outside $B$ of its pseudo-edges are
precisely $v_1,v_2,v_3$.
Choose a pseudo-edge from $B'$ to outside
$B'\cup\{u_1,v_3\}$.
If it ends at $v_i$, $i\in\{1,2\}$, combine it with one
from $B$ to $v_{i+1}$ and delete $v_iv_{i+1}$.
Otherwise combine it with one from $B$ to $v_3$.
The former has $q=2,d=1,\mu=2$; the latter covers six
bridges and five lonely vertices, or reaches a third block.
These exchanges exclude every branch at $v_3$.
\end{proof}

\paragraph{Escaping a short prefix.}
Call $v_j$ \emph{reachable} if a bridge-covering chain from
$B$ ends at $v_j$, with supporting path the corresponding
prefix of $\mathcal P$. A pseudo-edge from $B$ supplies
such a chain. If $v_j$ is reachable and $H_C$ has an edge
from $v_{j-1}$ to a later vertex $z$, append that pseudo-edge
and normalize using Claim~\ref{clm:ecss-normalize}.
Reachability along a prefix of constant length can therefore
be computed in polynomial time.

\begin{claim}
\label{clm:ecss-escape-four}
Let $r$ be the largest index such that every vertex in the initial
sequence $v_1,\ldots,v_r$ on the chosen longest path is lonely,
and set $a=\min\{4,r\}$.
There is a chain from $B$ to a vertex outside
$V(B)\cup\{v_1,\ldots,v_a\}$, unless an earlier exchange
already applies. It can be chosen with at most two pseudo-edges.
\end{claim}
\begin{proof}
If a pseudo-edge from $B$ already leaves this set, use it.
Otherwise let
\[
 R=N_{H_C}(V(B))\setminus V(B)
 \subseteq\{v_1,\ldots,v_a\}.
\]
The bridge $Bv_1$ gives $v_1\in R$, and $|R|\ge3$.
Put $U=\{v_{j-1}:v_j\in R,\ j\ge2\}$, so $|U|\ge2$.
If no edge of $H_C$ joined $U$ to outside the displayed
set, deleting $\{v_1,\ldots,v_a\}\setminus U$ would
separate $B\cup U$ from the remainder of $C$.
This is a forbidden separator of at most two vertices.
Thus some $v_{j-1}\in U$ has a pseudo-edge to such a vertex
$z$. Combine it with a pseudo-edge from $B$ to $v_j$.
The degree-two prefix ensures their supporting path is valid.
\end{proof}
We now combine the preceding structural reductions and credit bounds
to prove the bridge-covering theorem for both assignments.
\begin{theorem}
\label{thm:ecss-bridge-covering}
Let $S$ be canonical for Algorithm $r\in\{A,B\}$ and satisfy the
bridge-covering assumptions stated at the start of
Section~\ref{sec:ecss-bridge-covering}. In polynomial time, a sequence
of successful exchanges
produces a bridgeless canonical cover $S'$ with
$\cost_r(S')\le\cost_r(S)$. If $S$ has a bridge, then
$\phi_r(S')<\phi_r(S)$.
For Algorithm A the output is a canonical weak 2-edge-cover and may
contain unpaired singletons and pairs of singletons. For Algorithm B
it is a canonical 2-edge-cover with no 5-cycle component, and every
4-cycle component has exactly one neighboring component.
For each complete exchange, Algorithm A either increases $W_A$
or leaves $W_A$ unchanged and decreases $\br$. Algorithm B either
increases $W_B$, or leaves $W_B$ unchanged and decreases $s_B$,
or leaves both unchanged and decreases $\br$. 
\end{theorem}

\begin{proof}
The common exchanges above, completed by the assignment-specific
arguments in Sections~\ref{sec:ecss-A-bridge} and~\ref{sec:ecss-B-bridge},
handle a complex component whenever one is present. It remains to justify restoration of the hypotheses,
termination, and the running time.
Use the structural potentials of
Lemma~\ref{lem:ecss-structural-progress}, with cost monotonicity
proved separately by the displayed credit bounds.
Every bridge-covering exchange in Algorithm A preserves the old
blocks and enlarges a block or joins blocks, so it increases $W_A$.
An allowed bridge deletion leaves $W_A$ unchanged and decreases
$\br$, even if a newly separated component is a small cycle.
The transformation that separates singletons deletes only bridges;
later pairing changes are included in the surrounding merge.
Thus each complete exchange strictly decreases $\phi_A$.

Under Algorithm B, retained blocks in $\mathcal L(S)$ never split.
An exchange that joins or enlarges such blocks increases $W_B$.
The small-cycle exchanges either create a block in $\mathcal L$
or eliminate a small-cycle block. The replacement of a 4-cycle by
a path decreases $s_B$, even though it may create bridges.
Bridge deletion changes neither $W_B$ nor $s_B$ and decreases
$\br$. Hence these exchanges strictly decrease $\phi_B$.
Here it is essential that $s_B$ counts blocks: exposing a 5-cycle
block as a component does not create a new block or increase $s_B$.

In Algorithm B, use Lemma~\ref{lem:ecss-last-bridge} instead of a
bridge deletion that would destroy the ten-vertex condition. This
exchange merges blocks and therefore strictly decreases $\phi_B$.
Algorithm A may use any eligible bridge deletion, including deletion
of the last bridge of a component; no large-component condition is
imposed at this stage.
If an Algorithm-B exchange exposes a 5-cycle component or makes
a 4-cycle adjacent to several components, restore the phase
assumptions using Sections~\ref{subsec:eliminating-five-cycles}
and~\ref{subsec:four-cycle-chains}. Those exchanges create a
counted block or eliminate a small-cycle block and do not increase
cost. A newly created five-vertex block inside a complex component
would not itself violate the block-size invariant; no primitivity
assumption about such blocks is used.

The stated cases verify progress even when their cost inequality
is strict; a cost decrease is never used as the sole termination
argument for Algorithm A or B. Every operation is polynomial:
pseudo-edges are obtained by searches through components, and the
reachability calculations use prefixes of at most five vertices. Apply
Lemma~\ref{lem:ecss-structural-progress} to conclude that the
process terminates after polynomially many exchanges. The output
has no complex component containing a bridge and satisfies the
restored phase assumptions, with no increase in cost.
\end{proof}

%---------------------------------
\providecommand{\gluingnote}[1]{\par\smallskip\noindent
  \textbf{Proof obligation.} #1\par\smallskip}

\subsection{Algorithm A: few 4-cycles}
\label{sec:ecss-algorithm-A}
Fix assignment A from Section~\ref{sec:ecss-credit-A}. We first
remove the bridges using the exchanges in
Section~\ref{sec:ecss-A-bridge}. Starting from the resulting
bridgeless cover, Section~\ref{sec:gluing-few-four-cycles} either
solves the instance exactly or creates a huge component, and then
continues merging components while a sufficiently long component
cycle exists. Once no such cycle remains,
Section~\ref{sec:ecss-exact-completion} contracts the large
components and solves the remaining instance exactly using its
bounded treewidth. The small-cycle gluing exchanges in
Appendix~\ref{app:ecss-exact-completion-analysis} certify the cost
of this exact completion; they are used for the analysis rather
than performed by the algorithm.

Throughout its iterative stages, Algorithm A maintains a canonical
weak 2-edge-cover as in Definition~\ref{def:ecss-canonical-A}.
Every complete exchange satisfies the preservation requirements in
Paragraph~\ref{par:ecss-exchange-invariants} and strictly decreases
$\phi_A$. Cost is monotone
within each fixed assignment. The passage to the gluing credits
is a separately bounded increase, not an exchange.

\subsubsection{Bridge covering under assignment A}
\label{sec:ecss-A-bridge}
We use the common tools of Section~\ref{sec:ecss-bridge-covering}.
The following arguments supply the assignment-A cases in
Theorem~\ref{thm:ecss-bridge-covering}.

\paragraph{Preparations for assignment $A$.}
\begin{claim}
\label{clm:ecss-small-neighbor-B}
Under assignment $A$, if a block of $C$ is adjacent to a
singleton or a pair of singletons, there is a strictly
cost-decreasing exchange.
Its output is canonical for Algorithm A, preserves every old block
inside a new block, and satisfies $W_A(S')>W_A(S)$.
Thus it also strictly decreases $\phi_A$.
\end{claim}
\begin{proof}
Let $D$ be that part and fix an edge from the block to $D$.
For a singleton, 2-vertex-connectivity gives a return path to
$C$ using another edge at its vertex.
For $D=vw$, with the fixed edge incident with $v$, use
connectivity of $G-v$ to obtain a path from $w$ to $C$,
and add its available edge $vw$. Stop on first reaching $C$.
Shortcut repeated components on the return path.
The resulting cycle through parts contains all vertices of $D$
and meets the original block. Obtain $S'$ by adding its external
edges to $S$, retaining the old components, and expanding every pair
of singletons as in Lemma~\ref{lem:paired-singleton-accounting}.

If it has $t$ internal components, its $t+1$ external edges
are paid for by one unit from each of the other $t-1$
components and by the credit of $D$.
For an ordinary target $C$, the remaining cost satisfies
\[
 \cost_A(S')-\cost_A(S)\le2-\gamma(D)<0.
\]
The distinguished pair is used at both vertices, so its available
credit is $\gamma(D)=8/3$; an unpaired singleton supplies
$\gamma(D)=22/9$. Other internal parts, including exceptional
components, have already been paid for by
Claim~\ref{clm:ecss-internal-accounting}.

If the target $C$ is exceptional, it consists of two 5-cycles
joined by seven bridges, with six internal lonely vertices.
Its credit deficit relative to the ordinary assignment is
$4-34/9=2/9$. Adding this correction still gives
\[
 \cost_A(S')-\cost_A(S)
 \le2+\frac29-\gamma(D)
 \le2+\frac29-\frac{22}{9}
 =-\frac29<0.
\]
In both cases the new block contains an old block and the vertices
of $D$, so $W_A(S')>W_A(S)$ as required.
\end{proof}

\begin{claim}
\label{clm:ecss-special-target}
If a normalized chain in an exceptional target component reaches
the sixth lonely vertex from one end, or the opposite block,
there is a strictly cost-decreasing exchange.
Its output is canonical for Algorithm A, preserves every old block
inside a new block, and satisfies $W_A(S')>W_A(S)$.
Thus it also strictly decreases $\phi_A$.
\end{claim}
\begin{proof}
Write its path as
$p v_1\cdots v_6 q$, with $p\in B$, $q\in B'$.
If the chain reaches $v_6$, also delete $v_6q$.
After paying for internal components, the edge increase is
zero, and the remaining target credits are at most
$2+10/9$. Thus the cost change is at most $-2/3$.
If it reaches $B'$, the bound is
$1+2-34/9=-7/9$.
The same calculations apply to a three-pseudo-edge exchange
with two prescribed bridge deletions, since its effective
edge increase is also one.
\end{proof}

Under assignment $A$, Claim~\ref{clm:ecss-escape-four}
therefore settles the case unless its endpoint is $v_5$.
If $v_4$ or $v_5$ branches, covering the five-edge prefix
leaves at least two nonempty segments and
\eqref{eq:ecss-five-split} applies. If a block is reached,
use its block credit. Thus we may assume that
$v_1,\ldots,v_5$ are lonely vertices of degree two.

Compute all endpoints reachable by chains along this prefix.
Reaching outside it gives either another block or at least
six covered bridges; in the latter case the segment has at
least seven edges. Use~\eqref{eq:ecss-six-bridges}, or
Claim~\ref{clm:ecss-special-target} for an exceptional target.

\begin{claim}
\label{clm:ecss-final-patterns}
If none of these exchanges applies, the reachable vertices,
together with $v_1$, are precisely one of
\[
 \{v_1,v_3,v_5\},\qquad \{v_1,v_4,v_5\}.
\]
In either case this is also $N_{H_C}(B)\setminus B$.
\end{claim}
\begin{proof}
Let $R$ be the reachable set with $v_1$ added.
It contains at least three vertices and contains $v_5$.
For every $v_j\in R$, $j\ge2$, no pseudo-edge from
$v_{j-1}$ leaves $B\cup\{v_1,\ldots,v_5\}$; otherwise
the chain extends outside the prefix.
It also cannot reach a later vertex not in $R$.

If $|R|\ge4$, deleting the complement in the prefix of
$\{v_{j-1}:v_j\in R,\ j\ge2\}$ is a separator of size
at most two, a contradiction.
Thus $|R|=3$.
If $R=\{v_1,v_2,v_5\}$, the closure rule gives
$N_{H_C}(v_1)\subseteq B\cup\{v_2,v_5\}$.
Then $\{v_2,v_5\}$ separates $B\cup\{v_1\}$ from the
rest of $C$, again a contradiction.
The asserted two possibilities follow.
Finally, $N_{H_C}(B)\setminus B$ is a subset of $R$ with
at least three vertices, hence equals $R$.
\end{proof}

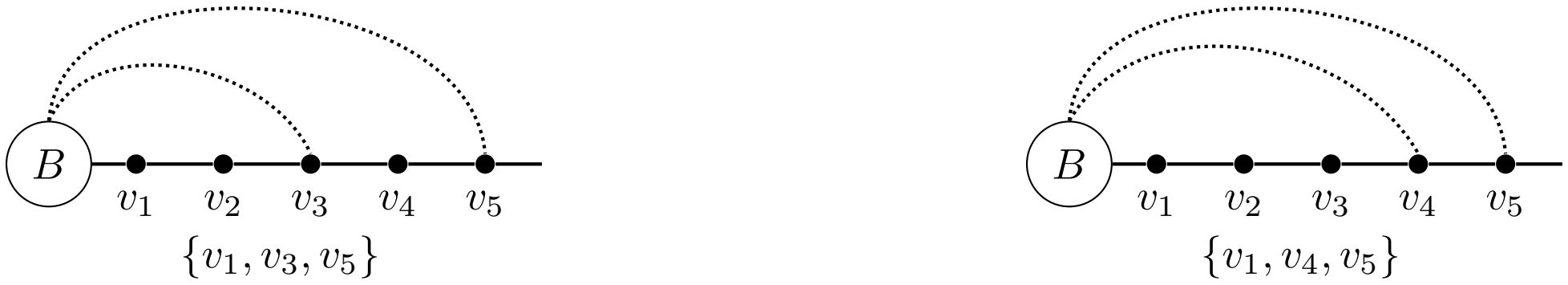
\begin{figure}[tb]
\centering
\begin{minipage}{0.49\linewidth}
\centering
\begin{tikzpicture}[
    x=0.72cm,y=0.85cm,
    block/.style={circle,draw,fill=white,minimum size=7mm,inner sep=0pt},
    lonely/.style={circle,fill=black,inner sep=1.6pt},
    every node/.style={font=\small}]
  \node[block] (b) at (0,0) {$B$};
  \foreach \i in {1,...,5}
    \node[lonely,label=below:$v_{\i}$] (v\i) at (\i,0) {};
  \draw[thick] (b)--(v1)--(v2)--(v3)--(v4)--(v5)--(5.65,0);
  \draw[thick,densely dotted] (b.north) to[out=65,in=115] (v3.north);
  \draw[thick,densely dotted] (b.north) to[out=85,in=95] (v5.north);
  \node at (2.65,-0.9) {$\{v_1,v_3,v_5\}$};
\end{tikzpicture}
\end{minipage}\hfill
\begin{minipage}{0.49\linewidth}
\centering
\begin{tikzpicture}[
    x=0.72cm,y=0.85cm,
    block/.style={circle,draw,fill=white,minimum size=7mm,inner sep=0pt},
    lonely/.style={circle,fill=black,inner sep=1.6pt},
    every node/.style={font=\small}]
  \node[block] (b) at (0,0) {$B$};
  \foreach \i in {1,...,5}
    \node[lonely,label=below:$v_{\i}$] (v\i) at (\i,0) {};
  \draw[thick] (b)--(v1)--(v2)--(v3)--(v4)--(v5)--(5.65,0);
  \draw[thick,densely dotted] (b.north) to[out=60,in=120] (v4.north);
  \draw[thick,densely dotted] (b.north) to[out=85,in=95] (v5.north);
  \node at (2.65,-0.9) {$\{v_1,v_4,v_5\}$};
\end{tikzpicture}
\end{minipage}
\caption{The two configurations of Claim~\ref{clm:ecss-final-patterns},
with the leaf block $B$ represented by a hollow vertex and lonely
vertices filled. Solid edges are selected bridges; dotted connections
represent pseudo-edges. In both configurations, the neighbor $v_1$
is supplied by the selected bridge incident to $B$, so no additional
pseudo-edge from $B$ to $v_1$ is assumed. The drawings record the
connections in $H_C$, not disjointness of their expansions.}
\label{fig:ecss-final-patterns}
\end{figure}

Figure~\ref{fig:ecss-final-patterns} depicts the two remaining
reachability patterns.
\paragraph{The alternating pattern.}
Suppose the first pattern of Claim~\ref{clm:ecss-final-patterns}
holds and put $X=\{v_1,v_3,v_5\}$.
The closure rule gives
\[
 N_{H_C}(v_2)\cup N_{H_C}(v_4)\subseteq X.
\]
In particular, $v_2v_4$ is absent: it would extend a chain
ending at $v_3$ to $v_4$.
Deleting $X$ in $G$ therefore separates the part containing
$B$, the part containing the remainder of $C$, and parts
containing $v_2,v_4$. Let their vertex sets, grouping any
additional components with the third part, be $U,W,Z$.
Then
\[
 |U|,|W|\ge5,\qquad |Z|\ge2,\qquad
 |U|+|W|+|Z|=|V(G)|-3.
\]
No edges join these three sets in $G-X$.

The absence of a large 3-vertex cut forces, after interchanging
the two ends if necessary,
\[
 |U|=5,\qquad |Z|=2.
\]
Indeed, $|Z|\ge8$ immediately gives a large cut.
If $|Z|\le7$, the assumption $|V(G)|\ge27$ ensures that
one of $U,W$ has at least eight vertices.
The other set together with $Z$ must have size at most seven;
their lower bounds force sizes five and two.
If the smaller side is $W$, it consists of a five-vertex
leaf block at the opposite end; the argument is symmetric.

Thus $U=V(B)$ and $Z=\{v_2,v_4\}$.
No external component is incident with $B$, and all its
pseudo-edges are ordinary edges.

Note that $B$ is a 5-cycle.
An edge from $B$ to $v_5$, together with the path from
$B$ through $v_1,\ldots,v_5$, gives a 2-edge-connected
subgraph $J$ on $V(B)\cup\{v_1,\ldots,v_5\}$ with eleven edges.

Every feasible 2ECSS has at least six edges incident with
$V(B)$: its degree sum there is at least ten and at least
two edges leave $B$.
All these edges lie in $G[V(J)]$.
The independent vertices $v_2,v_4$ force four further
distinct edges in that induced subgraph, disjoint from the
first group because their neighbors belong to $X$.
Hence every feasible solution uses at least ten edges in
$G[V(J)]$. The subgraph $J$ is $11/10$-contractible,
contrary to preprocessing.

\paragraph{The second pattern.}
Suppose now
$N_{H_C}(B)\setminus B=\{v_1,v_4,v_5\}$.
The closure rule excludes pseudo-edges from $v_3$ or $v_4$
to outside $B\cup\{v_1,\ldots,v_5\}$.
There is a pseudo-edge $\sigma$ from $v_1$ to a vertex $z$
outside this set: otherwise $\{v_2,v_5\}$ separates
$B\cup\{v_1,v_3,v_4\}$ from the remainder.

Put $X=\{v_1,v_4,v_5\}$, and let $U$ be the component of
$G-X$ containing $B$.
If $|U|\le7$ and $U$ contains a vertex outside $C$,
the first component encountered on a path leaving $B$ in
$G-X$ has at most two vertices, since $|V(B)|\ge5$.
It is adjacent to $B$, so
Claim~\ref{clm:ecss-small-neighbor-B} applies.

If $|U|\le7$ and $U$ contains no vertex outside $C$,
then $U=V(B)$ and the pseudo-edges from $B$ to $v_4,v_5$
are ordinary edges, say $x_4v_4,x_5v_5$.
Set
\(
 S'=(S\setminus\{v_0v_1,v_4v_5\})
       \cup\{x_4v_4,x_5v_5\}\cup E(\sigma),
\)
including the paired-singleton modifications from
Claim~\ref{clm:ecss-internal-accounting}.
The resulting cycle contains $B$, all five prefix vertices,
and the path from $v_5$ to $z$.
It therefore meets another block or removes at least six
bridges from a segment of size at least seven.
Its effective edge increase is one, so the cost does not
increase. For an exceptional target, use
Claim~\ref{clm:ecss-special-target}.

Finally let $|U|\ge8$.
Since $X$ is not a large cut, at most seven vertices lie
outside $U\cup X$.
These include $v_2,v_3$ and a block $B'$ with at least five
vertices. Thus there are exactly seven: $v_2,v_3$ and the
five vertices of $B'$. In particular, $v_5q$ is a bridge
with $q\in B'$, and $B'$ has no neighboring component
outside $C$.

The closure rule excludes edges from $B'$ to $v_3,v_4$,
and the specified neighbor set of $B$ excludes an edge
between $B$ and $B'$.
By~\eqref{eq:ecss-three-neighbors}, $B'$ has edges
$y_1v_1,y_2v_2$ as well as its bridge to $v_5$.
Choose a pseudo-edge $\rho$ from $B$ to $v_5$ and set
\[
 S'=(S\setminus\{v_1v_2,v_5q\})
       \cup E(\rho)\cup\{y_1v_1,y_2v_2\}.
\]
The resulting cycle joins $B$ and $B'$, preserves their
vertex sets, and has effective edge increase one.
The released block credit pays this unit. Since the two blocks
merge, $W_A$ strictly increases and $\phi_A$ strictly decreases.
This target component is not exceptional, since its path between
the two blocks has six, rather than seven, bridges.
Every non-deletion exchange above enlarges a block or joins
blocks, preserving all old block vertex sets. It therefore strictly
decreases $\phi_A$. All cases of assignment $A$ are now settled.

\subsubsection{Finding a huge component}
\label{sec:gluing-few-four-cycles}

Throughout this subsection, the current partial solution is bridgeless. We use
the credit assignment for the
case with few 4-cycles. In particular, each 4-cycle component
receives one credit, whereas every other permitted component
receives at least $10/9$ credits.

Our first objective is to obtain a component with at least
$1/\varepsilon$ vertices. We show that, until such a component
exists, we can either solve the instance optimally or merge
components without increasing the cost.

Use the auxiliary component graph $\widehat G_S$ from
Definition~\ref{def:weak-cover-pairs} and the paragraph following
it. Its vertices are the parts of $\mathcal Q(S,\mathcal M)$;
in particular, a paired singleton is represented by one vertex
although it consists of two isolated vertices of $S$.

For a cycle $A$ in $\widehat G_S$, let $F_A$ denote the corresponding
set of edges of $G$. We say that $A$ \emph{shortcuts} a
cycle component $C$ if the two edges of $F_A$ incident
to $C$ have endpoints in $C$ that form a shortcut pair.
In this case, we can replace $E(C)$ by the corresponding
spanning path, with $|V(C)|-1$ edges, when merging the components of $A$.

We use the following simultaneous-shortcutting property.

\begin{lemma}
\label{lem:simultaneous-four-cycle-shortcuts}

Let $C$ and $D$ be distinct 4-cycle components of $S$
represented in the same 2VC block $B$ of $\widehat G_S$.
Then, in polynomial time, one can find a cycle $A'$ of $B$
containing $C,D$ that shortcuts both of them.
%Here a pair of vertices joined by parallel edges is
%allowed as a block, and two parallel edges form a cycle.
\end{lemma}

\begin{proof}
Write
\[
    C=c_1c_2c_3c_4c_1,
    \qquad
    D=d_1d_2d_3d_4d_1.
\]
We will find a component cycle whose incident edges
at each of $C,D$ meet consecutive vertices of that
4-cycle. Such vertices form a shortcut pair.

\paragraph{Edges leaving the 4-cycles within $B$.}
We first show that at least three distinct vertices
of each of $C,D$ are incident to edges represented
in $B$.

Fix $F\in\{C,D\}$. Since $B-F$ is connected, all its
vertices belong to a single connected component $K$
of $\widehat G_S-F$. Let $W$ be the union of the original
vertex sets represented in $K$, and put
\[
    U:=V(G)\setminus W.
\]
The set $U$ contains $V(F)$, and $W$ contains the
other prescribed 4-cycle. Thus $|U|,|W|\ge4$.

By the block decomposition of $\widehat G_S$, every edge
between $U$ and $W$ has its endpoint in $U$ in
$V(F)$ and is represented in $B$. Applying the
3-matching property to this partition gives three
such edges with distinct endpoints in $F$.

Consequently, each of the two opposite pairs
\[
    \{c_1,c_3\},\quad \{c_2,c_4\}
\]
has an edge represented in $B$. The same holds for
$\{d_1,d_3\}$ and $\{d_2,d_4\}$.

\paragraph{An auxiliary graph enforcing both shortcuts.}
Construct a multigraph $\widehat B$ from $B$ as follows.
Replace the component vertex $C$ by two vertices
$c_{\mathrm{o}},c_{\mathrm{e}}$. An edge formerly
incident to $C$ is made incident to $c_{\mathrm{o}}$
if its original endpoint lies in $\{c_1,c_3\}$,
and to $c_{\mathrm{e}}$ otherwise. Add the auxiliary
edge
\[
    f_C=c_{\mathrm{o}}c_{\mathrm{e}}.
\]
Similarly, replace $D$ by
$d_{\mathrm{o}},d_{\mathrm{e}}$, assigning its
incident edges according to the opposite pairs
$\{d_1,d_3\}$ and $\{d_2,d_4\}$, and add
\[
    f_D=d_{\mathrm{o}}d_{\mathrm{e}}.
\]
All other part vertices and edges are retained.

We claim that $\widehat B$ is 2VC. More generally,
splitting a vertex $v$ of a 2VC graph into adjacent
vertices $v_0,v_1$ preserves 2VC whenever each new
vertex receives at least one of the old incident
edges. Indeed, after deleting any other vertex,
connectivity follows from connectivity of the
original graph after that deletion and the edge
$v_0v_1$. After deleting $v_i$, the remaining graph
consists of the connected graph obtained by deleting
$v$ from the original graph, together with
$v_{1-i}$ and at least one edge joining it to that
graph. Applying this observation first to $C$ and
then to $D$ proves the claim.

\paragraph{Finding the required cycle.}
Any two distinct edges of a 2VC graph belong to a
common cycle. For completeness, subdivide $f_C$
and $f_D$ once, with new vertices $x_C$ and $x_D$.
The resulting graph remains 2VC. Two internally
vertex-disjoint $x_C$--$x_D$ paths therefore exist
and can be found in polynomial time. Their union
is a cycle containing both subdivided edges.
Suppressing $x_C,x_D$ gives a cycle $\widehat A$
of $\widehat B$ containing $f_C,f_D$.

Contract $f_C$ and $f_D$ in $\widehat A$, obtaining
a cycle $A'$ of $B$ containing $C,D$. Because
$\widehat A$ traverses $f_C$, its two other incident
edges at $c_{\mathrm{o}},c_{\mathrm{e}}$ meet one
vertex of $\{c_1,c_3\}$ and one vertex of
$\{c_2,c_4\}$. These vertices are consecutive on
$C$. Thus $A'$ shortcuts $C$. The identical
argument shows that it shortcuts $D$.

The auxiliary graph has only two more vertices than $B$, and
all constructions and path searches take polynomial time.
\end{proof}

Recall from Section~\ref{sec:ecss-canonical-covers} that a part of
$\mathcal Q(S,\mathcal M)$ is a nontrivial component, an unpaired
singleton, or a pair of singletons. A pair is one auxiliary part,
although its two vertices are separate connected components of $S$.
The next lemma specifies how a component cycle can use both vertices
of a pair.
\begin{lemma}
\label{lem:paired-singleton-cycle}
Assume $G$ is 2VC. Let $B$ be a 2VC block of
$\widehat G_S$ and let $Q=\{u,v\}\in\mathcal M$ be represented in $B$.
For any other part $D$ of $B$, one can find a component cycle
through $D,Q$ using both vertices of $Q$.
Moreover, if $x\in V(D)$ is incident to an edge represented in
$B$, and $|V(D)|\ge2$, the cycle can be chosen to meet $D$ at
$x$ and a different vertex. Both constructions are polynomial.
\end{lemma}
\begin{proof}
First, each of $u,v$ has an edge represented in $B$.
Indeed, let $W$ be the union of the vertex sets of the parts
on the side of $Q$ containing $B-Q$. The only edges from $W$
to its complement meet $Q$ and are represented in $B$.
If all these edges met $u$, deleting $u$ would separate $W$
from $v$, contrary to 2-vertex-connectivity of $G$.
The argument for $v$ is symmetric.

Split the vertex $Q$ into $u,v$, distribute its incident edges
according to their original endpoints, and add the available
edge $uv$ in this auxiliary graph. The resulting graph is 2VC:
splitting a vertex into two adjacent vertices preserves 2VC
when both new vertices receive an old incident edge, as proved
in Lemma~\ref{lem:simultaneous-four-cycle-shortcuts}.
A cycle through $uv$ and $D$ exists, by subdividing $uv$ and
finding two internally vertex-disjoint paths to $D$.

For the second assertion, split $D$ as well, separating the
edges incident to $x$ from those incident to $V(D)\setminus\{x\}$,
and join the two new vertices by an auxiliary edge $f_D$.
Both classes of edges are nonempty: otherwise $x$ would separate
the side of $B-D$ from $D-x$ in $G$.
The graph remains 2VC, so a cycle containing $uv$ and $f_D$
exists and is found by the same disjoint-path construction as
in Lemma~\ref{lem:simultaneous-four-cycle-shortcuts}.
Contracting the split vertices gives the required component
cycle. No condition is imposed on other pairs along this cycle;
their possible unused vertices are handled by
Lemma~\ref{lem:paired-singleton-accounting}.
\end{proof}

The same prescribed-endpoint construction applies when $Q$ is
an unpaired singleton: split only $D$ and find a cycle through
the singleton and the auxiliary edge $f_D$.

\begin{claim}
\label{clm:gluing-orFindingHuge}
Fix $0<\varepsilon<1/26$ and put $q=\lceil1/\varepsilon\rceil$.
Let $S$ be a bridgeless canonical weak 2-edge-cover for Algorithm A,
and suppose that every part of $\mathcal Q(S,\mathcal M)$ has fewer
than $q$ vertices. In polynomial time, one can either compute an
optimal 2ECSS or find a successful exchange under assignment A
whose output is bridgeless and has fewer connected components.
In the exchange alternative, every old block vertex set is preserved
and $W_A(S')>W_A(S)$.
\end{claim}
\begin{proof}
For fixed $q$, we can find a cycle of $\widehat G_S$ with at least $q$
vertices, or certify that none exists, in polynomial time.
Enumerate all simple paths with $q$ vertices and test whether
their endpoints can be joined while avoiding the internal
vertices. Every cycle of length at least $q$ contains such a
path, and every successful test produces such a cycle.

Recall that the \emph{circumference} of a graph is the maximum
length of a simple cycle (zero for a forest). A \emph{tree
decomposition} consists of a tree and a vertex set, called a bag,
at each tree vertex: every graph vertex belongs to a bag, every
edge has both endpoints in a bag, and the bags containing a fixed
graph vertex induce a connected subtree. Its width is the maximum
bag size minus one; the \emph{treewidth}, denoted by
$\operatorname{tw}$, is the minimum width of a tree decomposition.
We apply these definitions to the underlying simple graph when
parallel edges are present.

Suppose no such cycle exists. The underlying simple graph of
$\widehat G_S$ has treewidth at most $q-2$ by the circumference bound
of~\cite{Birmele2003}; forests satisfy the same bound.
Compute a tree decomposition of that fixed width and replace
each component vertex in each bag by its original vertices.
Every edge of $G$ is then contained in a bag, and the bags
containing an original vertex remain connected. Here the bound on the size of each part is essential: the expanded
bags have at most $(q-1)^2$ vertices. Thus
\[
 \operatorname{tw}(G)\le(q-1)^2-1.
\]
Since the treewidth is bounded for fixed $q$, we can compute an
optimal 2ECSS in polynomial time using the deterministic algorithm
of Berger and Grigni~\cite[Theorem~2]{BG2007}.
Jabal Ameli, Koana, Nederlof, and Wang~\cite[Corollary~1.2]{JKNW2026}
give a Monte Carlo algorithm with a single-exponential dependence
on the treewidth.

Now let $A$ be a component cycle of length at least $q$.
Expand every component cycle according to
Lemma~\ref{lem:paired-singleton-accounting}. Retain the ordinary
2EC components, except for the stated shortcut replacements.
The expansion is 2EC on the vertices it uses, and each unused
vertex of a pair remains an unpaired singleton.

If $A$ contains two 4-cycles, use
Lemma~\ref{lem:simultaneous-four-cycle-shortcuts} to obtain a
cycle $A'$ shortcutting both. Write $k=|E(A')|$.
Each part provides at least one unit of available credit, including
the charges for added available edges and unused singleton vertices.
The two shortcuts save two edges, so
\[
 \cost_A(S')-\cost_A(S)\le k-2+2-k=0.
\]
The expansion convention following
Lemma~\ref{lem:paired-singleton-accounting} shows that
$\comp(S')<\comp(S)$.

Otherwise, $A$ contains at most one 4-cycle; let its number
be $r\in\{0,1\}$ and write $k=|E(A)|\ge q$. Add $F_A$ and
make the pair modifications just described. Every component
other than a 4-cycle pays at least $10/9$ towards this exchange.
A pair used at one vertex pays $11/9$ after funding the
unused singleton; a pair used at both pays $8/3$ after adding
its available edge. All other payments follow
directly from assignment $A$. Hence
\[
 \cost_A(S')-\cost_A(S)
 \le k+2-r-\frac{10}{9}\cdot (k-r)
 =2-\frac{k-r}{9}
 \le2-\frac{q-1}{9}<0.
\]
The merged component contains at least one vertex from each
of the $k$ old components. It therefore has at least $q$
vertices. The number of actual connected components also
decreases by the expansion convention. All operations are polynomial for fixed $q$.
\end{proof}

This procedure does not require a large component in its input.
If no component has at least $q$ vertices, repeatedly apply the
nonoptimal alternative until an optimal solution is returned or such
a component is obtained. Since $\varepsilon<1/26$, we have $q>26$,
so the resulting component is huge. If a component with at least $q$
vertices is already present, this initial step is unnecessary.
The same component-cycle exchanges remain applicable after a huge
component has appeared: their credit estimates do not require an
upper bound on the sizes of retained 2EC components. Each exchange
reduces the number of actual components. Continue until the auxiliary
component graph has no cycle of length at least $q$.

The long-cycle step also works with other credit assignments.
If every part supplies at least one unit of available credit and
every part other than a 4-cycle supplies at least $1+\gamma$, then
a cycle of length $k\ge\lceil1+2/\gamma\rceil$ with at most one
4-cycle supplies at least
\[
 k+\gamma(k-1)\ge k+2.
\]
This pays for its merge; two 4-cycles instead provide the two
shortcut savings above. Available credit here is measured after
paying for any selected available edge or unused singleton.
Thus improved bridge-covering budgets can be combined with the
same completion method, provided the uncontracted parts have
bounded size. The final ratio still requires the corresponding
initial-budget and completion analysis.

\subsubsection{Contraction and exact completion}
\label{sec:ecss-exact-completion}
Let $C_1,\ldots,C_k$ be all ordinary large 2EC components at
termination; that is, all ordinary 2EC components other than the
cycle components of lengths four through eight. Put
\[
 L:=\sum_{i=1}^k|E(C_i)|.
\]
Contract each $V(C_i)$ to one vertex, discard loops, and retain
parallel edges with their original edge identities. Denote the resulting
multigraph by $G'$. All vertices outside the contracted components
remain as distinct vertices of $G'$, including both vertices of
each paired singleton.
Its available edge is an ordinary selectable edge of $G'$, not a
forced edge. Let $q':=\opt_E(G')$; if $G'$ has one vertex, put $q'=0$.

The absence of long component cycles bounds the treewidth of
$G'$ by a constant depending only on $q$: the remaining parts
have at most eight vertices. We solve 2ECSS on $G'$ exactly using
the bounded-treewidth algorithm of~\cite[Theorem~2]{BG2007};
see also~\cite[Corollary~1.2]{JKNW2026}. To obtain $F_A$,
replace the selected edges by their corresponding edges in $G$
and retain every edge of each $C_i$.

Let $m_4$ and $m_{\ne4}$ be the initial edge counts defined in
Section~\ref{sec:ecss-credits}, and put
\[
 K_A:=\frac54m_4+\frac{11}{9}\cdot m_{\ne4}.
\]
At the contraction stage, let $R$ count the edges in the remaining
5--8-cycle components. The next theorem gives the bounds on the
exact completion used in Section~\ref{sec:ecss-final}.

\begin{theorem}
\label{thm:ecss-exact-completion-bound}
Let $S$ be the bridgeless canonical weak 2-edge-cover obtained by Algorithm A
on a structured instance $G$, at its contraction stage. For fixed
accuracy parameters, the exact-completion algorithm returns in
polynomial time a 2ECSS $F_A$ satisfying
\[
 |F_A|=\opt_E(G')+L,\qquad \opt_E(G')\le\opt_E(G),
\]
and
\begin{equation}
\label{eq:ecss-completion-cost-bound}
 |F_A|\le\cost_A(S)+\frac{R}{117}-2
          \le K_A+\frac{R}{117}-2.
\end{equation}
Moreover, $R\le m_{\ne4}$, and the output satisfies both
\begin{align}
 |F_A|&\le\frac54m_4+\frac{16}{13}\cdot m_{\ne4}-2,
 \label{eq:ecss-few-four-bound}\\
 |F_A|&\le K_A+\frac{\opt_E(G)}{144}.
 \label{eq:ecss-exact-combined}
\end{align}
\end{theorem}
We defer the proof of Theorem~\ref{thm:ecss-exact-completion-bound}
to Appendix~\ref{app:ecss-exact-completion-analysis}.

Algorithm~\ref{alg:full-A} collects these steps. The parameter $q$
and the long-cycle exchanges are as in
Claim~\ref{clm:gluing-orFindingHuge}; a long cycle has at least $q$
vertices. The pair expansions use
Lemma~\ref{lem:paired-singleton-accounting} throughout.
\begin{algorithm}[tb]
\SetAlgoRefName{A (full version)}
\caption{Computing a 2ECSS in the few-4-cycles case}
\label{alg:full-A}
\KwIn{An initial canonical 2-edge-cover $S$ as in Section~\ref{sec:ecss-preprocessing}.}
Transform $S$ into a canonical weak 2-edge-cover using
Lemma~\ref{lem:ecss-initial-A}\;
\While{$S$ contains a bridge}{
 Find a successful exchange by applying
 Theorem~\ref{thm:ecss-bridge-covering} under assignment A\;
}
\While{two 4-cycles lie in one 2VC block of $\widehat G_S$}{
 Find a successful exchange by applying
 Lemma~\ref{lem:simultaneous-four-cycle-shortcuts}\;
}
\While{$\widehat G_S$ contains a long cycle}{
 Find a successful exchange using the component-cycle construction
 of Claim~\ref{clm:gluing-orFindingHuge}\;
}
\KwRet{the exact completion of
Theorem~\ref{thm:ecss-exact-completion-bound}}\;
\end{algorithm}

\subsection{Algorithm B: many 4-cycles}
\label{sec:ecss-algorithm-B}

Fix assignment B from Section~\ref{sec:ecss-credit-B}. Starting
from the initial cover $S_0$, we eliminate 5-cycle components and
4-cycle components with more than one neighbor, using the chain
exchanges developed in Sections~\ref{subsec:four-cycle-chains}
and~\ref{subsec:eliminating-five-cycles}. We then cover the
remaining bridges in Section~\ref{sec:ecss-B-bridge}, restoring
the preceding small-cycle conditions whenever an exchange makes
this necessary. Finally, Section~\ref{sec:finishing-many-four-cycles}
merges the large components and compares two ways to incorporate
the remaining 4-cycles: shortcutting them into the large component
one by one, and using matroid intersection to choose their
connections jointly.

Algorithm B maintains a canonical 2-edge-cover as in
Definition~\ref{def:ecss-canonical-B}, including the existence of
a component with at least ten vertices. Its successful exchanges
maintain primitive 4-cycle components and preserve
every block that is neither a 4-cycle nor a 5-cycle inside a block
of the same class. Small cycles may be shortcut into blocks or
replaced by paths; their vertices can become lonely. We use
$\phi_B=(-W_B,s_B,\br)$ throughout, with cost monotonicity proved
separately. In particular, a bridge deletion may expose a 5-cycle
as a component without increasing $s_B$, since it was already a
block. We then eliminate that component before resuming the
phase that excludes 5-cycle components.

We do not assume that five-vertex blocks are primitive. What is
required is the five-vertex lower bound on blocks of complex
components and strict progress of $\phi_B$ in every completed
exchange. The chain searches below may change their auxiliary
sequence without changing $S$; those searches have their own
explicit polynomial termination arguments.

The initial pair-merging exclusion persists by
the primitive-cycle invariant stated after
Claim~\ref{clm:ecss-four-cycle-provenance}.

\subsubsection{Chains through 4-cycle components}
\label{subsec:four-cycle-chains}

Our aim is to eliminate 4-cycle components that have at least two
distinct neighbors in the component graph $G_S$. We build paths
through sequences of small cycles, using a spanning shortcut path
inside each intermediate cycle. This develops the small-component
elimination approach introduced for 2VCSS in~\cite{BGJ}
and used subsequently in~\cite{KN2026,JKN2026}. Here each 4-cycle has only $4/5$ credit,
less than in those 2VCSS algorithms. The exchanges must therefore
obtain additional savings rather than relying on the earlier credit
budgets. The following chains organize these paths and their returns
to previously visited components.

Throughout this subsection and the next, all costs use assignment B
from Section~\ref{sec:ecss-credit-B}.
We use the shortcut paths of Definition~\ref{def:shortcut}, the
3-matching property supplied by preprocessing, and the initial
4-cycle merging described in Section~\ref{sec:ecss-preprocessing}.
The contractibility exclusions are those of
Section~\ref{sec:ecss-preprocessing}, with contractibility defined
in Definition~\ref{def:contractible}.

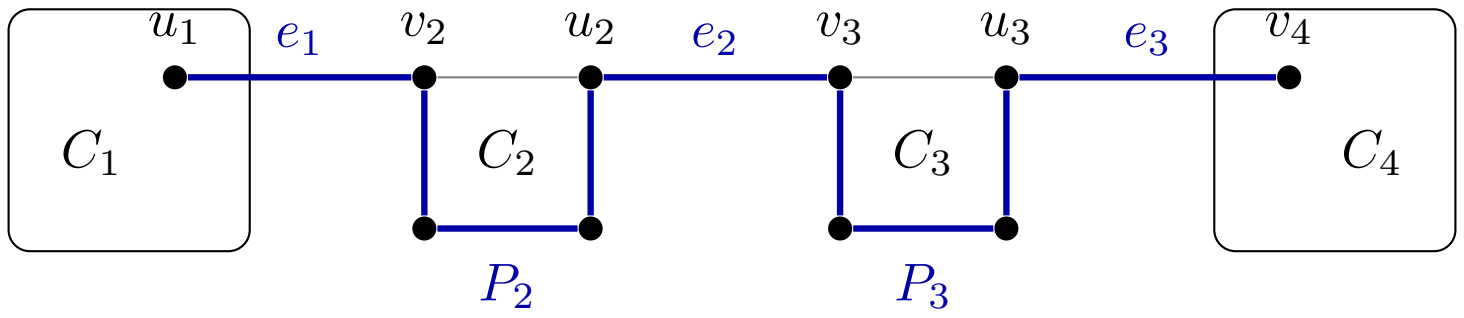
\begin{figure}[!hb]
\centering
\begin{tikzpicture}[x=1.1cm,y=1cm,
 vertex/.style={circle,fill=black,inner sep=1.6pt},
 every node/.style={font=\small}]
 \draw[rounded corners] (-0.2,-0.65) rectangle (1.25,0.95);
 \node at (0.3,0) {$C_1$};
 \node[vertex,label=above:$u_1$] (u1) at (0.8,0.5) {};
 \node[vertex,label=above:$v_2$] (v2) at (2.3,0.5) {};
 \node[vertex] (a2) at (2.3,-0.5) {};
 \node[vertex] (b2) at (3.3,-0.5) {};
 \node[vertex,label=above:$u_2$] (u2) at (3.3,0.5) {};
 \node[vertex,label=above:$v_3$] (v3) at (4.8,0.5) {};
 \node[vertex] (a3) at (4.8,-0.5) {};
 \node[vertex] (b3) at (5.8,-0.5) {};
 \node[vertex,label=above:$u_3$] (u3) at (5.8,0.5) {};
 \draw[rounded corners] (7.05,-0.65) rectangle (8.5,0.95);
 \node at (8.0,0) {$C_4$};
 \node[vertex,label=above:$v_4$] (v4) at (7.5,0.5) {};
 \draw[gray] (v2)--(u2) (v3)--(u3);
 \draw[very thick,blue!65!black] (u1)--node[above]{$e_1$}(v2);
 \draw[very thick,blue!65!black] (v2)--(a2)--(b2)--(u2);
 \draw[very thick,blue!65!black] (u2)--node[above]{$e_2$}(v3);
 \draw[very thick,blue!65!black] (v3)--(a3)--(b3)--(u3);
 \draw[very thick,blue!65!black] (u3)--node[above]{$e_3$}(v4);
 \node at (2.8,0) {$C_2$};
 \node at (5.3,0) {$C_3$};
 \node[blue!65!black,below] at (2.8,-0.6) {$P_2$};
 \node[blue!65!black,below] at (5.3,-0.6) {$P_3$};
\end{tikzpicture}
\caption{A type-1 chain $(C_1,e_1,C_2,e_2,C_3,e_3,C_4)$.
The highlighted path is $e_1+P_2+e_2+P_3+e_3$.
The intermediate components $C_2,C_3$ are 4-cycles; their thin
edges complete the cycles but are not part of the associated path.
The initial component, $C_1$, is not a 4-cycle, but the terminal component
is not restricted. The enclosing boxes indicate components, not
additional selected edges.}
\label{fig:type-one-chain}
\end{figure}

\begin{definition}[Type-1 chain]
\label{def:type-one-sequence}
A \emph{type-1 chain} is a sequence
\[
 \mathcal A=(C_1,e_1,C_2,\ldots,e_{k-1},C_k),\qquad k\ge2,
\]
of pairwise distinct components of $S$, where $C_1$ is not a
4-cycle, $C_i$ is a 4-cycle for $2\le i<k$, and
\[
 e_i=u_iv_{i+1},\qquad u_i\in V(C_i),\quad v_{i+1}\in V(C_{i+1}).
\]
For each $2\le i<k$, the pair $\{v_i,u_i\}$ has a shortcut path
$P_i$ in $G[V(C_i)]$. The \emph{root} is $u_1$, and the
\emph{associated path} is
\[
 P(\mathcal A)=e_1+P_2+e_2+\cdots+P_{k-1}+e_{k-1}.
\]
It starts at $u_1$ and ends at $v_k$; when $k=2$, it consists
only of $e_1$. We call $C_1$ and $C_k$ the \emph{initial} and
\emph{terminal} components, respectively, and the edges $e_i$
the \emph{connecting edges}. The \emph{length} of the chain is
its number $k$ of components. No restriction is imposed on $C_k$.
\end{definition}
The associated path contains no vertex of $C_1$ other than its
root $u_1$, so the initial component may be complex.
Figure~\ref{fig:type-one-chain} shows a chain with four components.

\begin{definition}[Back-edge]
\label{def:back-edge}
Suppose that the terminal component $C_k$ of a type-1 chain is
a 4-cycle. An edge $xy$ is a \emph{back-edge} if
$x\in V(C_k)$, the pair $\{v_k,x\}$ has a shortcut path in $C_k$,
and $y$ belongs to an earlier component of the chain.
\end{definition}

\begin{definition}[Type-2 chain]
\label{def:type-two-sequence}
Let $C$ be a 5-cycle. A \emph{type-2 chain} consists of two type-1 chains
\[
\begin{aligned}
 \mathcal A_L&=(C,e^L_1,C^L_2,\ldots,e^L_{k_L-1},C^L_{k_L}),\\
 \mathcal A_R&=(C,e^R_1,C^R_2,\ldots,e^R_{k_R-1},C^R_{k_R}),
\end{aligned}
\]
whose only common component is $C$, together with a shortcut
path $P_C$ in $G[V(C)]$ between their distinct roots
$a,b\in V(C)$. Write $P_L=P(\mathcal A_L)$ and
$P_R=P(\mathcal A_R)$. The associated path of the type-2 chain is
\[
 P_L^{-1}+P_C+P_R.
\]
It traverses $C$ exactly once. The \emph{terminal components} of
the type-2 chain are $C^L_{k_L}$ and $C^R_{k_R}$.
When counting the 4-cycle components in either type-1 chain,
we include its terminal component if that component is a 4-cycle.
\end{definition}

\begin{figure}[tb]
\centering
\begin{tikzpicture}[x=1cm,y=1cm,
 vertex/.style={circle,fill=black,inner sep=1.6pt},
 every node/.style={font=\small}]
 \draw[rounded corners] (-0.2,-0.6) rectangle (1.1,1.2);
 \draw[rounded corners] (10.9,-0.6) rectangle (12.2,1.2);
 \node at (0.45,-0.1) {$C^L_3$};
 \node at (11.55,-0.1) {$C^R_3$};
 \node[vertex,label=above:$v^L_3$] (l3) at (0.65,0.55) {};
 \node[vertex,label=above:$v^R_3$] (r3) at (11.35,0.55) {};
 \foreach \name/\x/\y in {lu/2.2/0.55,lv/3.3/0.55,lc/2.2/-0.55,ld/3.3/-0.55,
 rv/8.7/0.55,ru/9.8/0.55,rc/8.7/-0.55,rd/9.8/-0.55,
 a/5.25/0.55,b/6.75/0.55,c/7/-0.5,d/6/-1.15,e/5/-0.5}
  \node[vertex] (\name) at (\x,\y) {};
 \node[above] at (lu) {$u^L_2$}; \node[above] at (lv) {$v^L_2$};
 \node[above] at (rv) {$v^R_2$}; \node[above] at (ru) {$u^R_2$};
 \node[above] at (a) {$a$}; \node[above] at (b) {$b$};
 \draw[gray] (lu)--(lv) (rv)--(ru) (a)--(b);
 \draw[very thick,blue!65!black] (lv)--(ld)--(lc)--(lu);
 \draw[very thick,orange!80!black] (rv)--(rc)--(rd)--(ru);
 \draw[very thick,green!45!black] (a)--(e)--(d)--(c)--(b);
 \draw[thick,dashed,blue!65!black] (a)--node[above]{$e^L_1$}(lv)
  (lu)--node[above]{$e^L_2$}(l3);
 \draw[thick,dashed,orange!80!black] (b)--node[above]{$e^R_1$}(rv)
  (ru)--node[above]{$e^R_2$}(r3);
 \node at (2.75,0) {$C^L_2$}; \node at (9.25,0) {$C^R_2$};
 \node at (6,-0.15) {$C$};
 \node[blue!65!black,below] at (2.75,-0.65) {$P^L_2$};
 \node[orange!80!black,below] at (9.25,-0.65) {$P^R_2$};
 \node[green!45!black,below] at (6,-1.25) {$P_C$};
\end{tikzpicture}
\caption{A type-2 chain with $k_L=k_R=3$. The two type-1 chains
have roots $a,b$ in their only common component, the 5-cycle $C$.
The green spanning shortcut path $P_C$ joins these roots.
Together with the blue and orange paths, it forms the associated
path $P_L^{-1}+P_C+P_R$ between the two terminal endpoints.
Dashed edges are connecting edges outside $S$; thin gray edges
complete the cycles and are not in the associated path.
The intermediate components are 4-cycles, while the terminal
components are unrestricted. Boxes indicate components, not edges. }
\label{fig:type-two-chain}
\end{figure}
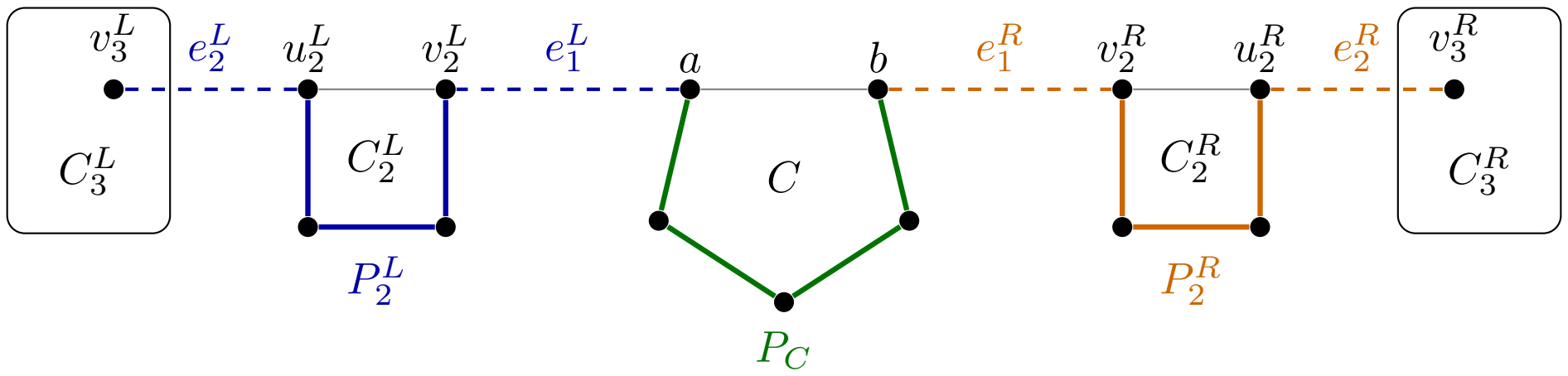

Figure~\ref{fig:type-two-chain} illustrates how the two type-1
chains are joined by the shortcut path in their common 5-cycle.

For a 4-cycle $D$, put
\[
 Q_D(v)=\bigl\{x\in V(D)\setminus\{v\}:
 G[V(D)]\text{ has a Hamiltonian }v\text{--}x\text{ path}\bigr\}.
\]
This notation describes the internal path condition; the entering
and leaving edges will be specified separately. Both cycle neighbors
of $v$ belong to $Q_D(v)$. The opposite vertex belongs to $Q_D(v)$
exactly when the other two vertices are adjacent in $G$. Consequently,
\begin{equation}
\label{eq:shortcut-neighborhood-union}
 x\in Q_D(v)\quad\Longrightarrow\quad
 Q_D(v)\cup Q_D(x)=V(D).
\end{equation}

The following claim drives the chain construction: it either extends
the chain to a new component or finds a return connection that can
be used in an exchange.
\begin{claim}[Extension or return]
\label{clm:type-one-extension}
Let $\mathcal A$ be a type-1 chain with terminal component $C_k$
a 4-cycle. In polynomial time one can obtain either a longer chain
containing the same components and one new terminal component, or
a chain on the same components with a back-edge $xy$ satisfying
\[
\begin{cases}
 y\in\left(\displaystyle\bigcup_{i=1}^{k-2}V(C_i)\right)
          \setminus\{u_{k-2}\},&k\ge3,\\[2mm]
 y\in V(C_1)\setminus\{u_1\},&k=2.
\end{cases}
\]
The root remains fixed. For $k\ge3$, only the last two connecting
edges, the shortcut path between them, and the order of the last
two components need change. The prefix ending at $u_{k-2}$ is fixed.
For $k=2$, only the endpoint of $e_1$ in $C_2$ need change.
\end{claim}

\begin{proof}
Suppose first that $k\ge3$, and put
\[
 p=u_{k-2},\quad A=C_{k-1},\quad B=C_k,\quad
 X=\{p\}\cup V(A)\cup V(B).
\]
Consider all paths of the form
\[
 R=pa+P_D+uv,
\]
where $(D,D')$ is either $(A,B)$ or $(B,A)$, $a,u\in V(D)$,
$v\in V(D')$, $pa,uv\in E(G)$, and $P_D$ is a shortcut
$a$--$u$ path in $G[V(D)]$. In this proof, call such a path
an \emph{admissible path}, and call $D'$ its terminal component.
We seek an admissible path $R$ and an edge $xy$ such that
\[
 x\in Q_{D'}(v),\qquad y\notin X.
\]
We call $xy$ an \emph{exit edge for $R$}. These two terms are
used only in this proof.

Assume that no exit edge exists. First suppose some admissible path
$pa+P_A+uv$, in the order $A,B$, admits an edge $xy$ with
$x\in Q_B(v)$ and $y\in V(A)\setminus\{u\}$.
If $\{u,y\}$ had a shortcut path, the edges $uv,xy$ and the two
shortcut paths would merge $A,B$ into an 8-cycle, contradicting
the initial 4-cycle merging because both cycles are primitive. Thus $u,y$ are
opposite in $A$, and, writing
\[
 A=audya,
\]
we have $ad\notin E(G)$. Both $u$ and $y$ belong to $Q_A(a)$.
We can therefore enter $B$ at either $v$ or $x$, keeping $pa$ fixed.
Equation~\eqref{eq:shortcut-neighborhood-union} and the absence of an
exit imply that every neighbor of $B$ lies in $X$.
There is no edge from $\{a,d\}$ to $B$: any such edge, together
with either $uv$ or $yx$, would again give an 8-cycle.
Hence all external neighbors of $B$ belong to $\{p,u,y\}$.

A 3-matching leaving $B$ consequently has the form
$\{pr,us,yt\}$, with $r,s,t$ distinct in $B$.
At least one of $s,t$ belongs to $Q_B(r)$. Thus, we can traverse
$B$ from $p$ and enter $A$ at a vertex $z\in\{u,y\}$.
The absence of an exit now implies that $a,d$ have no neighbors
outside $X$. This reverse traversal, a spanning $z$--$a$ path
in $A$, and $ap$ form a 9-cycle on $X$.

Every feasible 2ECSS uses at least four edges incident with $B$,
all inside $X$, because its four vertices have degree at least two.
It also uses at least four distinct edges incident with $a,d$.
These are inside $X$, are distinct because $ad\notin E(G)$, and
are disjoint from the first group because neither $a$ nor $d$
has a neighbor in $B$. Thus every feasible solution uses at least
eight edges inside $X$. The 9-cycle is $9/8$-contractible,
a contradiction.

We may therefore assume that, for every admissible path ending
with $uv$ in a component $D$, no edge $xy$ with $x\in Q_D(v)$
returns to the first component at a vertex other than $u$.
Thus every edge $xy$ with $x\in Q_D(v)$ and $y\notin V(D)$
has $y\in\{p,u\}$.
In fact, none goes to $u$. Otherwise, an edge $ux$ with
$x\in Q_D(v)$ permits us to change the entry from $v$ to $x$.
By~\eqref{eq:shortcut-neighborhood-union}, all external neighbors
of $D$ would then lie in $\{p,u\}$, contradicting its 3-matching.

Thus every edge $xy$ with $x\in Q_D(v)$ and $y\notin V(D)$
has $y=p$. A 3-matching shows
that such an edge exists and that $|Q_D(v)|=2$: if the set had
three vertices, at least two matching edges would end at $p$.
Its two vertices are therefore nonadjacent in $G$.
Applied to the original traversal, this gives an edge $px$
with $x\in Q_B(v)$. It permits the reverse traversal through $B$
and into $A$ at $u$. Applying the same argument there shows that
$Q_A(u)$ consists of two nonadjacent vertices with all external
neighbors at $p$.

Consequently, $Q_A(u)\cup Q_B(v)$ is an independent set of four
vertices with no neighbors outside $X$. Its degree requirements
force eight distinct edges inside $X$ in every feasible 2ECSS.
The original traversal, a spanning $v$--$x$ path in $B$, and $xp$
form a 9-cycle. This is again a forbidden $9/8$-contractible
subgraph. Hence an exit exists.

Use its admissible path as the new suffix. Its endpoint outside
$X$ either belongs to a new component or is the required return
vertex in an earlier component.

For $k=2$, write $e_1=u_1v_2$ and take a 3-matching leaving $C_2$.
One matching edge $xy$ starts at a cycle neighbor of $v_2$.
If $y\ne u_1$, use it. If $y=u_1$, replace $e_1$ by $u_1x$.
Of the other two matching endpoints in $C_2$, at least one, say $z$,
is adjacent to $x$. Its matching edge $zw$ satisfies $w\ne u_1$.
This gives either an extension or the asserted back-edge.
All admissible paths and exits can be enumerated in polynomial time.
\end{proof}

\begin{remark}
\label{rem:ten-covered-vertices}
If the return in Claim~\ref{clm:type-one-extension} lands in an
earlier shortcut 4-cycle, the resulting cycle contains all eight
vertices of the final two 4-cycles and at least two vertices of
the earlier path. The latter follows from the exclusion of the
departure vertex $u_{k-2}$. Thus at least ten path vertices lie
in the resulting block. The same count applies when the prefix
is the central path of a type-2 chain.
\end{remark}

\begin{theorem}
\label{thm:eliminate-branching-four-cycles}
Let $S$ be a canonical 2-edge-cover for Algorithm B with no
5-cycle component. Suppose that a 4-cycle component has at least
two distinct neighbors in $G_S$. In polynomial time, one can construct a canonical
2-edge-cover $S'$ for Algorithm B that preserves the blocks in
$\mathcal L(S)$ inside blocks of $\mathcal L(S')$, preserves the
primitivity of every surviving 4-cycle, and satisfies
\[
 \cost_B(S')\le\cost_B(S),\qquad
 W_B(S')\ge W_B(S),\qquad s_B(S')<s_B(S).
\]
Moreover, $S'$ has fewer 4-cycle components and no 5-cycle component.
The decrease in $s_B$ counts all 4-cycle and 5-cycle blocks,
including those inside complex components.
Thus $\phi_B(S')<\phi_B(S)$, even if the exchange creates bridges.
\end{theorem}

\begin{proof}
The component multigraph $G_S$ defined in the preliminaries is
connected. By taking a shortest
path from a non-4-cycle component to a branching 4-cycle, we find
a branching 4-cycle adjacent to a non-4-cycle component $D$.
Let this 4-cycle be $L$. Choose edges $ax$ and $by$ with
$a,b\in V(L)$, $x\in V(D)$, and $y$ in a component other than
$D,L$. If $b\in Q_L(a)$, these edges give the required shortcut.
If $a\ne b$ and $b\notin Q_L(a)$, then $a,b$ are opposite.
A 3-matching leaving $L$ supplies an edge $cz$ at a cycle
neighbor $c$ of $a$. If $z\in V(D)$, pair $cz$ with $by$;
otherwise pair $cz$ with $ax$.
If $a=b$, again take a matching edge $cz$ at a cycle neighbor of
$a$. Pair it with $by$ if $z\in V(D)$ and with $ax$ otherwise.
In every case the two external endpoints lie in distinct components.
Thus we obtain a type-1 chain of length at least three rooted in $D$.
Repeatedly apply Claim~\ref{clm:type-one-extension} until reaching
a non-4-cycle component or obtaining a back-edge.

If the terminal component is not a 4-cycle, retain both endpoint
components and replace the internal 4-cycles by their shortcut paths.
If there are $t$ such cycles, the number of edges increases by one,
the merge releases one component credit, and their $4t$ vertices
receive at most $4t/5$ lonely-vertex credits. Hence
\[
 \cost_B(S')-\cost_B(S)\le1-1+\frac{4t}{5}-\frac{4t}{5}=0.
\]

Otherwise, also shortcut the terminal 4-cycle and add its back-edge.
Again the edge count increases by one. If the return is to an
earlier 4-cycle, the new block covers at least ten new path vertices,
by Remark~\ref{rem:ten-covered-vertices}. The component containing
$D$ retains its component credit, and at most one new block credit
is needed. Therefore
\[
 \cost_B(S')-\cost_B(S)\le1+1-\frac{10}{5}=0.
\]
If the return is to $D$, it reaches a vertex different from the root.
At least two 4-cycles are fully absorbed. If a block of $D$ is
absorbed, its credit pays for the resulting block, giving a bound
$1-8/5<0$. Otherwise, the two distinct endpoints in $D$ of the added path are
lonely and become covered, giving
\[
 \cost_B(S')-\cost_B(S)\le1+1-\frac85-\frac25=0.
\]
In every case, at least one primitive 4-cycle is replaced by a
path or absorbed into a larger block. Every old block in
$\mathcal L(S)$ remains inside a block in $\mathcal L(S')$.
Every newly created block has at least six vertices; in particular,
no new 4-cycle or 5-cycle block is created. Consequently,
$W_B(S')\ge W_B(S)$ and $s_B(S')<s_B(S)$, where the latter
inequality counts blocks inside complex components as well as
cycle components. This proves the claimed decrease of $\phi_B$.
The exchange joins components without splitting the existing
ten-vertex component, so canonicality is preserved. No 5-cycle
component is created.
\end{proof}

\subsubsection{Eliminating 5-cycle components}
\label{subsec:eliminating-five-cycles}

A cycle component $C$ \emph{can be shortcut into two distinct
components} if there are edges $ax,by$ with $a,b\in V(C)$,
a shortcut $a$--$b$ path in $G[V(C)]$, and distinct components
$D_1,D_2\ne C$ containing $x,y$, respectively.
We first handle a 5-cycle for which no such edges exist.
In that case, the two selected edges from $C$ go to the same
component. We retain the second edge for a further modification
after constructing a type-1 chain. We then use type-2 chains
for the remaining 5-cycles.

In the following exchanges, a cycle is \emph{replaced by a shortcut
path} by deleting all its edges and adding the edges of the chosen
shortcut path. The path may use chords of the original cycle.
This replacement decreases the number of selected edges by one.
When counting \emph{covered vertices} of the replaced cycles, we
mean their vertices that belong to a 2-edge-connected block in
the resulting subgraph. The remaining vertices of those cycles
are lonely vertices in that subgraph.

\begin{claim}
\label{clm:extra-five-cycle-attachment}
Let $C=abu_3u_4u_5a$ be a 5-cycle and
$L=v_1v_2v_3v_4v_1$ a 4-cycle, with edges $av_1,bv_3$.
Suppose that $C$ cannot be shortcut into distinct components and
that no vertex of $\{a,b,u_3,u_5\}$ is adjacent to $v_2$ or $v_4$.
If $v_2$ or $v_4$ has a neighbor in a third component, then a
2-edge-cover of no greater cost and with fewer 5-cycle components
can be computed in polynomial time.
The output is canonical for Algorithm B, preserves the old blocks
in $\mathcal L$ and the primitivity of surviving 4-cycles, and
satisfies $W_B(S')>W_B(S)$ and $s_B(S')<s_B(S)$.
Thus it strictly decreases $\phi_B$.
\end{claim}

\begin{proof}
Start a type-1 chain $(C,av_1,L,wz,D)$, where
$w\in\{v_2,v_4\}$ and $D$ is a third component.
Extend it using Claim~\ref{clm:type-one-extension}.
Keep $C$ intact for now.

Every neighbor of $a$ outside $C$ lies in $L$: an edge from $a$
to another component, together with $bv_3$, would shortcut $C$
into distinct components. Thus $L$ remains the first component
after $C$, even when the last two components are reordered.
The endpoint in $L$ of the first connecting edge is either $v_1$ or $v_3$.
If it is $v_3$, replace the first edge $av_3$ by $bv_3$ and
interchange the roles of $a,b$ and of $v_1,v_3$.
This change of the root and first connecting edge is made only after
the chain construction has terminated.

We may therefore assume that the first edge is $av_1$, with
$bv_3$ available as the second edge from $C$ to $L$.
Since $v_2v_4\in E(G)$ would imply $v_3\in Q_L(v_1)$ and
immediately give a 9-cycle with $C$,
we may assume $v_2v_4\notin E(G)$.
Every spanning shortcut path in $L$ beginning at $v_1$ and
ending at a vertex of $Q_L(v_1)$ has $v_3$ as its third vertex.

Write the resulting chain as
$\mathcal A=(C_1,e_1,\ldots,e_{k-1},C_k)$, where $C_1=C$.
If $C_k$ is not a 4-cycle, put $I=\{2,\ldots,k-1\}$ and
$F=\emptyset$. Otherwise let $f=xy$ be the back-edge,
choose a shortcut $v_k$--$x$ path $P_k$ in $C_k$, and put
$I=\{2,\ldots,k\}$ and $F=\{f\}$. Define
\[
 S_{\rm chain}:=
 \left(S\setminus\bigcup_{i\in I}E(C_i)\right)
 \cup\bigcup_{i\in I}E(P_i)
 \cup\{e_1,\ldots,e_{k-1}\}\cup F.
\]
Now delete $ab$ and add $bv_3$:
\[
 \widehat S=(S_{\rm chain}\setminus\{ab\})\cup\{bv_3\}.
\]
This additional modification has zero net edge cost. It creates
an 8-cycle containing all five vertices of $C$ and the first
three vertices of the shortcut path in $L$.
In particular, it covers three newly lonely vertices of $L$.

Suppose first that the chain ends at a non-4-cycle component $D$.
Let $t$ be the number of 4-cycles replaced by shortcut paths. The total net increase
in edges is one, and at most $4t-3$ new lonely vertices remain.
The new block containing the vertices of $C$ receives one credit. The change in the credit assigned to the retained terminal
component $D$, before identifying its component credit with that
of the resulting component, is at most $\delta_D$, where
\[
 \delta_D=
 \begin{cases}
 3/10,&D\text{ is a 5-cycle},\\
 0,&D\text{ is complex or a 2EC component other than a 4- or 5-cycle}.
 \end{cases}
\]
Keeping the component credit of $D$, we obtain
\[
 \cost_B(\widehat S)-\cost_B(S)
 \le1+1+\delta_D+\frac{4t-3}{5}
       -\frac{17}{10}-\frac{4t}{5}
 =\delta_D-\frac3{10}\le0.
\]

Otherwise the chain closes by a back-edge. There are $t\ge2$
4-cycles replaced by shortcut paths. If the return reaches $C$, the cycle closed
by the return intersects the 8-cycle containing $C$, and their union covers
the entire modified path. The result is 2EC, so
\[
 \cost_B(\widehat S)-\cost_B(S)
 \le1+2-\frac{17}{10}-\frac{4t}{5}
 =\frac{13}{10}-\frac{4t}{5}\le-\frac3{10}.
\]
The same bound applies whenever the two cycles intersect.
If they are disjoint, the terminal cycle covers at least ten
path vertices and the 8-cycle containing $C$ contains eight vertices. At most two block
credits are needed, and at most $5+4t-18$ lonely vertices remain.
Consequently,
\[
 \cost_B(\widehat S)-\cost_B(S)
 \le1+3+\frac{5+4t-18}{5}
       -\frac{17}{10}-\frac{4t}{5}
 =-\frac3{10}.
\]
The original 5-cycle disappears and no new 5-cycle component is
created. The new block containing the displayed 8-cycle belongs to
$\mathcal L$, while every old block in $\mathcal L$ is preserved.
Hence $W_B$ increases and $\phi_B$ strictly decreases.
\end{proof}

\begin{lemma}
\label{lem:five-cycle-one-component}
Let $S$ be canonical for Algorithm B. If a 5-cycle component $C$
cannot be shortcut into two distinct components, one can compute
in polynomial time a canonical 2-edge-cover $S'$ for Algorithm B
such that
\[
 \cost_B(S')\le\cost_B(S),\qquad
 W_B(S')\ge W_B(S),\qquad s_B(S')<s_B(S).
\]
Every old block in $\mathcal L(S)$ remains inside a block in
$\mathcal L(S')$, and every surviving 4-cycle is primitive.
The exchange eliminates $C$ as a component and creates no new
5-cycle component. In particular, $\phi_B(S')<\phi_B(S)$.
\end{lemma}

\begin{proof}
A 3-matching leaving $C$ contains two edges $ax,by$ whose endpoints
$a,b$ are consecutive on $C$. Their distinct external endpoints
$x,y$ must lie in the same component $D$.
Put $P=C-ab$.

If $D$ is 2EC with at least five vertices, set
$S'=(S\setminus\{ab\})\cup\{ax,by\}$.
The new component is 2EC, and
\[
 \cost_B(S')-\cost_B(S)\le1+2-2\cdot\frac{17}{10}=-\frac25.
\]
If $D$ is complex, use the same exchange. When $x$ (or $y$) lies
in a block, that block's credit pays for the resulting block:
\[
 \cost_B(S')-\cost_B(S)\le1+1-1-\frac{17}{10}=-\frac7{10}.
\]
Otherwise they are distinct lonely vertices and
\[
 \cost_B(S')-\cost_B(S)\le1+1-\frac{17}{10}-\frac25=-\frac1{10}.
\]

It remains that $D$ is a 4-cycle. If $y\in Q_D(x)$, replace
$C,D$ by the 9-cycle consisting of $P$, a spanning $x$--$y$
path in $D$, and $ax,by$. Its cost change is
$2-17/10-4/5=-1/2$.
Otherwise, label
\[
 C=u_1u_2u_3u_4u_5u_1,\quad
 D=v_1v_2v_3v_4v_1,\quad
 a=u_1,\ b=u_2,\ x=v_1,\ y=v_3.
\]
We have $v_2v_4\notin E(G)$. Put
$U=\{u_5,u_1,u_2,u_3\}$ and $W=\{v_2,v_4\}$.
An edge from $W$ to $U$, paired with either $u_1v_1$ or $u_2v_3$,
again gives a 9-cycle. Hence assume $E_G(U,W)=\emptyset$.
If a vertex of $W$ has a neighbor in a third component,
Claim~\ref{clm:extra-five-cycle-attachment} applies.

Otherwise put $X=V(C)\cup V(D)$. No vertex of $W$ has a neighbor
outside $X$. Neither does any vertex of $U$: such an edge, paired
with $u_1v_1$ or $u_2v_3$, would shortcut $C$ into distinct
components. The subgraph
\[
 E(H)=\bigl(E(C)\setminus\{u_1u_2\}\bigr)
       \cup E(D)\cup\{u_1v_1,u_2v_3\},\qquad V(H)=X
\]
is 2EC and has ten edges.
In every feasible 2ECSS $F$, the four vertices of $U$ have degree
at least two and $|\delta_F(U)|\ge2$. Thus at least
\[
 \frac12\left(\sum_{u\in U}d_F(u)+|\delta_F(U)|\right)\ge5
\]
edges are incident with $U$, all inside $X$.
The nonadjacent vertices of $W$ force four further edges inside $X$.
These are disjoint from the first group because $E_G(U,W)=\emptyset$.
Hence $|E(F)\cap E(G[X])|\ge9$, making $H$ a forbidden
$10/9$-contractible subgraph.
For the block count, the replaced 4- and 5-cycles cease to be
blocks, while every new block created by these exchanges has at
least six vertices. Any terminal 5-cycle that is left unchanged
is still the same block, even if it becomes part of a complex
component. Thus $s_B(S')<s_B(S)$, not merely a decrease in the
number of 5-cycle components. The old blocks in $\mathcal L(S)$
are preserved, so $W_B$ does not decrease. No component is split,
and the ten-vertex condition and the other canonical conditions
are preserved.
\end{proof}

\paragraph{Type-2 chains and their accounting.}
Start with a type-2 chain $(\mathcal A_L,\mathcal A_R)$ whose
common initial component is a 5-cycle $C$. Its roots are denoted
by $a,b$, respectively. Extend each type-1 chain through
4-cycle components using Claim~\ref{clm:type-one-extension},
while keeping the other chain fixed. For a chain containing
exactly one 4-cycle, use the $k=2$ case of the claim. Otherwise,
use the $k\ge3$ case, which may change the last two connecting
edges and interchange the last two components. The roots $a,b$
remain fixed.

If an edge supplied by the claim reaches a component of the other
chain, record that edge instead of appending a repeated component.
Stop extending a chain when its terminal component is not a
4-cycle, or when an edge supplied by the claim returns to a
component already in either chain. Each extension adds a new
component, so this procedure terminates in polynomial time.

For $i\in\{L,R\}$, write $D_i$ for the terminal component of
$\mathcal A_i$ and $v_i$ for the terminal vertex of $P(\mathcal A_i)$.
If $D_i$ is a 4-cycle, denote its recorded edge by
\[
 f_i=x_i y_i,\qquad x_i\in Q_{D_i}(v_i),
\]
and choose a shortcut $v_i$--$x_i$ path in $D_i$. Append this
path to $P(\mathcal A_i)$ to obtain $\widetilde P_i$.
If $D_i$ is not a 4-cycle, put
$\widetilde P_i=P(\mathcal A_i)$.
Thus
\[
 R:=\widetilde P_L^{-1}+P_C+\widetilde P_R
\]
is a path containing all vertices of $C$ and of the 4-cycle
components in the two chains.

Let $\mathcal D$ be the set of these 4-cycle components, put
$t:=|\mathcal D|$, and let $P_D$ be the chosen shortcut path
in each $D\in\mathcal D$. Let $E_{\mathrm{con}}$ be the set of
connecting edges in $\mathcal A_L,\mathcal A_R$, and put
\[
 F_{\mathrm{add}}:=\{f_i:i\in\{L,R\},\ D_i\text{ is a 4-cycle}\}.
\]
The exchange produces the edge set
\[
 \begin{split}
 S':={}&
 \left(S\setminus
 \left(E(C)\cup\bigcup_{D\in\mathcal D}E(D)\right)\right)\\
 &{}\cup E(P_C)\cup\bigcup_{D\in\mathcal D}E(P_D)
 \cup E_{\mathrm{con}}\cup F_{\mathrm{add}}.
 \end{split}
\]
In particular, non-4-cycle terminal components are retained.
Replacing the $t+1$ cycles by paths removes $t+1$ edges in net,
and at most $t+2$ edges are added between components.
Thus $|S'|-|S|\le1$, and $S'$ is a 2-edge-cover.

For each recorded edge $f_i$, define a cycle $K_i$ as follows.
If $y_i\in V(R)$, use $f_i$ together with the subpath of $R$
from $x_i$ to $y_i$. Otherwise, $y_i$ lies in a retained terminal
component $D_j$. Use the subpath of $R$ from $x_i$ to $v_j$,
a simple $v_j$--$y_i$ path in $D_j$, and $f_i$.
This specifies which cycle is used in each vertex count below.

Put
\[
 Z:=V(C)\cup\bigcup_{D\in\mathcal D}V(D).
\]
Let $r\in\{0,1,2\}$ be the number of 4-cycle terminal components,
let $h$ be the number of vertices of $Z$ belonging to blocks of
$S'$, and let $\delta$ be $3/10$ times the number of retained
5-cycle terminal components. There are $2-r$ retained terminal
components. Allowing one new block per recorded edge gives
\begin{equation}
\label{eq:type-two-ledger}
 \cost_B(S')-\cost_B(S)\le-\frac7{10}+2r+\delta-\frac h5.
\end{equation}
Indeed, the selected-edge increase is at most one. The resulting
component requires one component credit, the retained terminal
components release $2-r$ component credits, and at most $r$ new
block credits are needed. The $5+4t-h$ remaining vertices of $Z$
receive $(5+4t-h)/5$ lonely-vertex credits, whereas the removed
cycle credits total $17/10+4t/5$. A retained 5-cycle requires an
additional $3/10$ credit when accounted for as a component and
a block. Combining these terms gives~\eqref{eq:type-two-ledger}.
Any absorbed old blocks only improve the bound.

\begin{claim}
\label{clm:affordable-type-two}
The type-2 exchange satisfies $\cost_B(S')\le\cost_B(S)$ in each of
the following cases:
\begin{enumerate}
 \item neither terminal component is a 4-cycle;
 \item exactly one terminal component $D_i$ is a 4-cycle, and
 $K_i$ contains at least eight vertices of $Z$, or at least seven
 if the other terminal component is not a 5-cycle;
 \item both terminal components are 4-cycles, and each chain
 containing exactly one 4-cycle either permits replacing that
 4-cycle and $C$ by a 9-cycle, or has
 $|V(K_i)\cap Z|\ge7$.
\end{enumerate}
In the third case, if the indicated 9-cycle exists, that replacement
alone may be used instead of the full type-2 exchange.
In each case the chosen exchange produces a canonical 2-edge-cover for
Algorithm B, preserves the blocks in $\mathcal L$ and surviving
primitive 4-cycles, and satisfies
$W_B(S')\ge W_B(S)$ and $s_B(S')<s_B(S)$.
Hence it strictly decreases $\phi_B$.
\end{claim}

\begin{proof}
In the first case, $r=0$ and $\delta\le3/5$, so the right-hand
side of~\eqref{eq:type-two-ledger} is at most $-1/10$.
In the second case, it is at most $8/5-h/5$ if the other terminal
component is a 5-cycle, and at most $13/10-h/5$ otherwise.

For the third case, replacing $C$ and a 4-cycle by a 9-cycle
decreases cost by $1/2$. Assume neither such replacement applies.
For each chain containing at least two 4-cycles, its cycle $K_i$
contains at least ten vertices of $Z$, by
Remark~\ref{rem:ten-covered-vertices}.
If $K_L$ and $K_R$ share a vertex, their union contains the
entire path $R$, and all involved components become one
2-edge-connected component. With $t\ge2$,
\[
 \cost_B(S')-\cost_B(S)
 \le1+2-\frac{17}{10}-\frac{4t}{5}\le-\frac3{10}.
\]
Otherwise, $K_L$ and $K_R$ are vertex-disjoint. At least one
chain contains two 4-cycles: if both contained exactly one,
the cycles would require at least $7+7=14$ distinct vertices,
whereas $|Z|=13$. Thus $h\ge10+7=17$. With $r=2$ and
$\delta=0$,~\eqref{eq:type-two-ledger} gives
$33/10-17/5=-1/10$.
The central 5-cycle ceases to be a block. Unmodified terminal
components keep their blocks, and every new block described above
has at least seven vertices. Replaced 4-cycles become paths or
parts of these larger blocks. Hence $s_B$ strictly decreases and
$W_B$ does not decrease. The exchanges join components without
splitting the ten-vertex component and preserve canonicality.
\end{proof}

\begin{lemma}
\label{lem:five-cycle-two-components}
Let $S$ be canonical for Algorithm B. If a 5-cycle component $C$
can be shortcut into two distinct components, one can compute
in polynomial time a canonical 2-edge-cover $S'$ for Algorithm B
such that
\[
 \cost_B(S')\le\cost_B(S),\qquad
 W_B(S')\ge W_B(S),\qquad s_B(S')<s_B(S).
\]
Every old block in $\mathcal L(S)$ remains inside a block in
$\mathcal L(S')$, and every surviving 4-cycle is primitive.
The exchange eliminates $C$ as a component and creates no new
5-cycle component. In particular, $\phi_B(S')<\phi_B(S)$.
\end{lemma}

\begin{proof}
Construct a type-2 chain and the edge set $S'$ as above.
Use the notation $\mathcal A_L,\mathcal A_R,D_i,f_i,K_i,Z$
from that construction. If $\mathcal A_i$ contains at least
two 4-cycles and $D_i$ is a 4-cycle, then $K_i$ contains at
least ten vertices of $Z$.

Consider a chain containing exactly one 4-cycle; by symmetry,
write it as $\mathcal A_L=(C,ax,L)$, where $a$ is the first
vertex of $P_C$. Its recorded edge $f_L$ does not return to $a$.
If it reaches a component of $\mathcal A_R$ other than $C$,
the cycle $K_L$ contains all five vertices of $C$ and all four
vertices of $L$. Thus $|V(K_L)\cap Z|\ge9$.

Otherwise, $f_L$ returns to a vertex
$y\in V(C)\setminus\{a\}$. If $\{a,y\}$ is a shortcut pair
in $C$, the two edges between $C$ and $L$, together with the
corresponding shortcut paths, form a 9-cycle. Replacing $C,L$
by that cycle decreases cost by $1/2$.

Assume this replacement is unavailable. The second vertex of
$P_C$ is a cycle neighbor of $a$, and its final vertex forms a
shortcut pair with $a$. Neither can therefore be $y$.
Consequently, $y$ is the third or fourth vertex of $P_C$,
and $K_L$ contains respectively seven or eight vertices of $Z$.

Claim~\ref{clm:affordable-type-two} handles every case except
the following: $\mathcal A_L$ contains exactly one 4-cycle $L$,
$|V(K_L)\cap Z|=7$, and $D_R$ is a 5-cycle.

Write
\[
 P_C=u_1u_2u_3u_4u_5,
\]
so that $\mathcal A_L$ has root $u_1$ and $f_L$ returns to $u_3$.
Since $\{u_1,u_3\}$ is not a shortcut pair, these vertices are
nonconsecutive on the original 5-cycle. The first three vertices
$u_1,u_2,u_3$ occur consecutively on that cycle. Indeed, $u_2$
is a cycle neighbor of $u_1$; choosing the other neighbor instead
of their common cycle neighbor would leave two nonconsecutive
vertices for the final edge of $P_C$, which is impossible.
The remaining two vertices may occur in either order. Thus the
cyclic order is $u_1,u_2,u_3,u_4,u_5$ or
$u_1,u_2,u_3,u_5,u_4$.

Consider every edge $u_1v$ with $v\in V(L)$, and every edge $xy$
with $x\in Q_L(v)$ and $y\notin V(L)$.
If $y$ lies in a component outside the current type-2 chain, we
can extend $\mathcal A_L$. If $y$ lies in a component of
$\mathcal A_R$ other than $C$, the resulting cycle $K_L$
contains at least nine vertices of $Z$.
If $y\in\{u_2,u_5\}$, we obtain a 9-cycle replacing $C,L$;
if $y=u_4$, the resulting $K_L$ contains eight vertices of $Z$.
These alternatives give an exchange of nonincreasing cost after
completing the construction for the other chain.
We may therefore assume that
\[
 \begin{gathered}
 u_1v,xy\in E(G),\quad v\in V(L),\quad
 x\in Q_L(v),\quad y\notin V(L)\\
 \Longrightarrow\quad y\in\{u_1,u_3\}.
 \end{gathered}
\]

Fix an edge $u_1v_1$. No vertex of $Q_L(v_1)$ is adjacent to
$u_1$: otherwise an edge $u_1x$ with $x\in Q_L(v_1)$,
together with~\eqref{eq:shortcut-neighborhood-union}, would
imply that all neighbors of $V(L)$ outside $L$ lie in
$\{u_1,u_3\}$, contradicting the 3-matching property.
Hence every edge from $Q_L(v_1)$ to $V(G)\setminus V(L)$
ends at $u_3$.
The 3-matching property implies that $|Q_L(v_1)|=2$ and that
at least one vertex of this set is adjacent to $u_3$.
Label
\[
 L=v_1v_2v_3v_4v_1
\]
so that $u_3v_2\in E(G)$. Then $v_2v_4\notin E(G)$, and
neither $v_2$ nor $v_4$ has a neighbor outside
$V(L)\cup\{u_3\}$.

If $u_2u_4$ or $u_2u_5$ exists, then $\{u_1,u_3\}$ is a
shortcut pair, giving the 9-cycle replacement already excluded.
If $u_2$ has a neighbor in $L$, that edge, paired with
$u_1v_1$ or $u_3v_2$, also gives a 9-cycle replacing $C,L$.

Suppose that $u_2$ has a neighbor in a component other than
$C,L$. Reconstruct $\mathcal A_R$ starting with that edge.
Keep $\mathcal A_L=(C,u_1v_1,L)$ and the edge
$f_L=v_2u_3$ fixed, and replace $P_C$ by $C-u_1u_2$,
oriented from $u_1$ to $u_2$.
This reconstruction changes the auxiliary chain; it does not
yet modify $S$. In either cyclic order above, $u_3$ is the
fourth vertex of the new $P_C$. Hence $K_L$ now contains
eight vertices of $Z$.

Extend $\mathcal A_R$ and, if its terminal component is a
4-cycle, obtain its recorded edge as before, keeping
$\mathcal A_L$ and $f_L$ fixed.
If $D_R$ is not a 4-cycle,
Claim~\ref{clm:affordable-type-two}(2) applies.
If $\mathcal A_R$ contains at least two 4-cycles and $D_R$
is a 4-cycle, then $K_R$ contains at least ten vertices of $Z$.
If $K_L,K_R$ are vertex-disjoint, at least eighteen vertices
are covered; if they intersect, all involved components become
one 2-edge-connected component.
Finally, if $\mathcal A_R$ contains exactly one 4-cycle,
$K_R$ contains at least six vertices of $Z$.
It cannot be vertex-disjoint from $K_L$, since $|Z|=13$.
Again, all involved components become one 2-edge-connected
component. In every case, the cost does not increase.

We may therefore assume that $u_2$ has degree two in $G$.
Put
\[
 Y:=V(L)\cup\{u_1,u_2,u_3\}.
\]
The cycle
\[
 u_1u_2u_3v_2v_3v_4v_1u_1
\]
has seven edges and spans $Y$.
The vertices $u_2,v_2,v_4$ form an independent set and have no
neighbors outside $Y$. Their degree requirements force at least
six distinct edges inside $Y$ in every feasible 2ECSS.
Hence this 7-cycle is $7/6$-contractible, contrary to preprocessing.

All cases therefore produce an exchange of nonincreasing cost.
The original 5-cycle disappears, and all new blocks created
in these exchanges have at least six vertices. The retained blocks
in $\mathcal L$ remain intact; a new block increases $W_B$, and
an exchange without a new such block decreases $s_B$. Hence
$\phi_B$ strictly decreases. No new 5-cycle component is created.
The chain extensions and the
single reconstruction of $\mathcal A_R$ take polynomial time.
For the block count, the replaced 4- and 5-cycles cease to be
blocks, while every new block created by these exchanges has at
least six vertices. Any terminal 5-cycle that is left unchanged
is still the same block, even if it becomes part of a complex
component. Thus $s_B(S')<s_B(S)$, not merely a decrease in the
number of 5-cycle components. The old blocks in $\mathcal L(S)$
are preserved, so $W_B$ does not decrease. No component is split,
and the ten-vertex condition and the other canonical conditions
are preserved.
\end{proof}

\begin{theorem}
\label{thm:remove-small-cycle-components}
Let $S$ be canonical for Algorithm B in a structured graph.
In polynomial time one can construct a canonical 2-edge-cover $S'$
with no 5-cycle component and with exactly one neighboring
component for every 4-cycle component, such that
$\cost_B(S')\le\cost_B(S)$.
Every completed exchange preserves the blocks in $\mathcal L$
inside blocks of the same class, preserves surviving primitive
4-cycles and a component with at least ten vertices, and satisfies
\[
 W_B(S')\ge W_B(S),\qquad s_B(S')<s_B(S),
\]
where $S,S'$ in this display denote its input and output.
Thus each exchange strictly decreases $\phi_B$. If the input
already has the required properties, the algorithm returns it unchanged.
\end{theorem}

\begin{proof}
Apply Lemmas~\ref{lem:five-cycle-one-component} and
\ref{lem:five-cycle-two-components} until no 5-cycle remains.
Each application reduces their number and creates none.
Then apply Theorem~\ref{thm:eliminate-branching-four-cycles}.
Each of these applications reduces the number of 4-cycle
components and creates no 5-cycle. More specifically, the three
invoked results all strictly decrease $s_B$, counting cycle
blocks rather than just components, and never decrease $W_B$.
They preserve canonicality and the stated block conditions.
There are therefore at most $s_B(S)$ such exchanges.
\end{proof}

\subsubsection{Bridge covering under assignment B}
\label{sec:ecss-B-bridge}
We now aim to cover the remaining bridges. The argument uses
the common tools of Section~\ref{sec:ecss-bridge-covering}, with
additional exchanges for the 4-cycles retained by Algorithm B.
Because several technical steps parallel bridge covering under
assignment A, we state the result here and defer the detailed
proof to Appendix~\ref{app:ecss-B-bridge-covering}.

\begin{theorem}
\label{lem:ecss-cover-A}

Suppose $S$ satisfies the augmentation invariant of Algorithm B,
contains a bridge, has no 5-cycle component, and every 4-cycle
component is adjacent to exactly one other component. In polynomial time,
one can construct a canonical 2-edge-cover $S'$ that preserves the
augmentation invariant, including the old blocks in $\mathcal L$,
the surviving primitive 4-cycles, and a component with at least
ten vertices, such that
\[
 \cost_B(S')\le\cost_B(S),\qquad \phi_B(S')<\phi_B(S).
\]
More precisely, one of the following holds:
\begin{enumerate}
\item $W_B(S')>W_B(S)$;
\item $W_B(S')=W_B(S)$ and $s_B(S')<s_B(S)$;
\item $W_B(S')=W_B(S)$, $s_B(S')=s_B(S)$, and
      $\br(S')<\br(S)$.
\end{enumerate}

\end{theorem}
Together with the progress bound for $\phi_B$, this theorem
allows us to repeat successful exchanges until no bridge remains.
We then apply the final gluing procedure below.

\subsubsection{Finishing the case with more 4-cycles}
\label{sec:finishing-many-four-cycles}

We now consider the credit assignment for the case with more
4-cycles. By the preceding transformations, every component of $S$
is either a large 2-edge-connected component or a 4-cycle with one neighboring component.
Each remaining 4-cycle is adjacent to exactly one other component of $S$. Each large component receives two credits,
and each 4-cycle receives $4/5$ credits.

\paragraph{Merging the large components.}
Suppose that $S$ contains at least two large components.
Contract every component of $S$ to a single vertex, retaining
parallel edges and deleting loops. Since every 4-cycle has one neighboring component,
and $G$ is 2-edge-connected, the multigraph induced by the vertices
corresponding to large components is connected and has no bridges.
Consequently, it contains a cycle of length $k\ge2$, where a cycle
of length two consists of two parallel edges.

Let $F$ be the corresponding set of $k$ edges of $G$, and set
\[
    S':=S\cup F.
\]
The $k$ large components on this cycle become a single
2-edge-connected component. Therefore,
\[
    \cost_B(S')-\cost_B(S)
    =k+2-2k
    =2-k
    \le0.
\]
The merge strictly increases $W_B$, hence decreases $\phi_B$.
Moreover, the number of components decreases, and every remaining
4-cycle is primitive and still has one neighboring component. Repeating this operation yields a
2-edge-cover consisting of one large component $L$ and
4-cycles $C_1,\ldots,C_s$, each adjacent only to $L$.
This parallels the core-triangle configuration of~\cite[Definition 6]{GGA},
which consists of one 2EC component and triangles with no edges
between distinct triangles. Here the remaining small components
are 4-cycles, and we use their spanning shortcut paths in the
colored artificial-edge construction below.

Write
\[
    h:=|V(L)|,
    \qquad
    n=h+4s.
\]

\paragraph{Artificial edges.}
We use a matroid-intersection construction in the spirit
of~\cite{GGA,HJS}.
For each $i\in\{1,\ldots,s\}$, consider every choice of edges
\[
    ax,\;yb\in E(G),
    \qquad
    a,b\in V(L),
    \qquad
    x,y\in V(C_i),
\]
such that $\{x,y\}$ is a shortcut pair of $C_i$.
Let $P_i^{xy}$ be the corresponding spanning $x$--$y$ path
in $G[V(C_i)]$.
The edge set
\[
    Q_i:=\{ax,yb\}\cup E(P_i^{xy})
\]
has five edges and forms an $a$--$b$ path whose internal vertices
are precisely the vertices of $C_i$.
If $a=b$, it instead forms a cycle through $a$.

\begin{figure}[htbp]
\centering
\begin{tikzpicture}[x=1cm,y=1cm,
    vertex/.style={circle,fill=black,inner sep=1.7pt},
    every node/.style={font=\small},
    colone/.style={draw=blue!75!black},
    coltwo/.style={draw=orange!80!black}]
  \node at (2.4,3.65) {(a) One large component and two 4-cycles};
  \filldraw[fill=gray!10,draw=gray!60] (2.4,0.35) ellipse (2.35 and 0.8);
  \node at (2.4,-0.08) {$L$};
  \node[vertex,label=below:$a$] (a) at (0.6,0.65) {};
  \node[vertex,label=below:$b$] (b) at (2.4,0.65) {};
  \node[vertex,label=below:$c$] (c) at (4.2,0.65) {};
  \node[vertex,label=left:$x$] (x1) at (0.65,2.2) {};
  \node[vertex,label=right:$y$] (y1) at (1.65,2.2) {};
  \node[vertex] (t1) at (0.65,3) {};
  \node[vertex] (t2) at (1.65,3) {};
  \draw[thick] (x1)--(y1);
  \draw[colone,very thick] (x1)--(t1)--(t2)--(y1);
  \node at (1.15,2.55) {$C_1$};
  \draw[colone,dashed,thick] (a)--(x1);
  \draw[colone,dashed,thick] (y1)--(b);
  \draw[colone,dashed,thick] (y1) to[out=-15,in=80] (c);
  \node[vertex] (x2) at (3.15,2.2) {};
  \node[vertex] (y2) at (4.15,2.2) {};
  \node[vertex] (t3) at (3.15,3) {};
  \node[vertex] (t4) at (4.15,3) {};
  \draw[thick] (x2)--(y2);
  \draw[coltwo,very thick] (x2)--(t3)--(t4)--(y2);
  \node at (3.65,2.55) {$C_2$};
  \draw[coltwo,dashed,thick] (b)--(x2);
  \draw[coltwo,dashed,thick] (y2)--(c);
  \node at (2.4,-0.85) {Other edges of $G$ and edges inside $L$ omitted};
  \node at (8.1,3.65) {(b) Artificial edges on $V(L)$};
  \node[vertex,label=below:$a$] (aa) at (6.25,1.6) {};
  \node[vertex,label=below:$b$] (bb) at (8.1,1.6) {};
  \node[vertex,label=below:$c$] (cc) at (9.95,1.6) {};
  \draw[colone,very thick] (aa)--node[above] {$1$}(bb);
  \draw[colone,very thick] (aa) to[bend left=40] node[above] {$1$} (cc);
  \draw[coltwo,very thick] (bb)--node[above] {$2$}(cc);
  \node[align=center,text width=4.4cm] at (8.1,0.05)
    {Both blue edges have colour $1$;\protect\\
     the orange edge has colour $2$.};
\end{tikzpicture}
\caption{The final configuration of Algorithm B and its artificial-edge
representation, illustrated for $s=2$. In (a), solid edges of the
4-cycles belong to $S$, and dashed connecting edges belong to
$E(G)\setminus S$. The three blue edges of $C_1$ form a spanning
shortcut path from $x$ to $y$. Together with $ax$ and either $yb$
or $yc$, they form a five-edge path represented in (b) by the
artificial edge $ab$ or $ac$, respectively, both of colour $1$.
The orange shortcut path through $C_2$ similarly gives $bc$ of
colour $2$. Colour records the originating 4-cycle, not the chosen
endpoint pair. Only the displayed choices are shown; other vertices
of $L$ remain vertices of $\Gamma$. Crossings without a marked
vertex do not indicate incidence.}
\label{fig:four-cycle-final-configuration}
\end{figure}
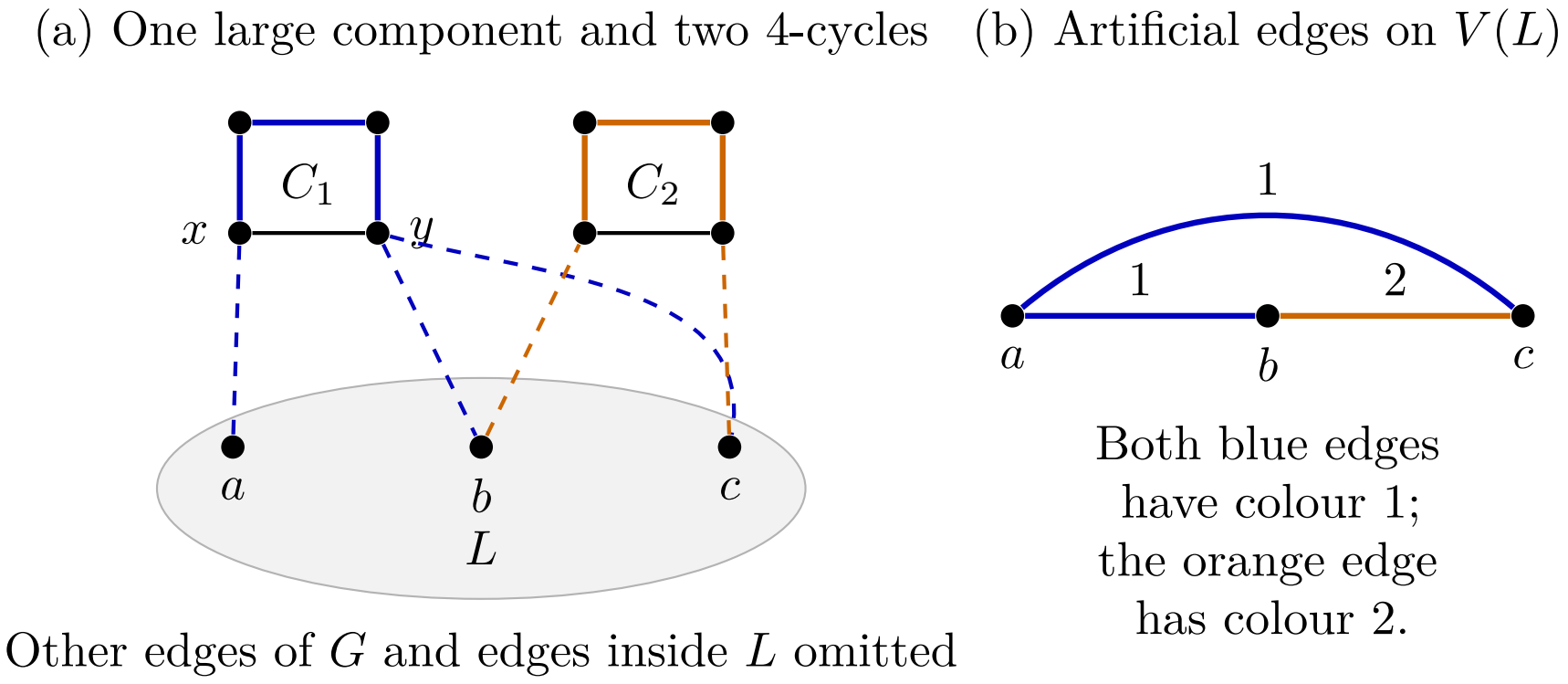

For each such choice, introduce an \emph{artificial edge} $ab$
with colour $i$, and record the corresponding set $Q_i$.
Let $\Gamma$ be the resulting multigraph on $V(L)$.
Parallel edges and loops are allowed.
The 3-matching property ensures that every colour class is
nonempty. Figure~\ref{fig:four-cycle-final-configuration} illustrates
this representation.

We choose one artificial edge of each colour so as to minimize
the number of connected components of the resulting spanning
multigraph on $V(L)$, counting isolated vertices.
Denote this minimum by $\kappa$.

\begin{lemma}
\label{lem:four-cycle-matroid-selection}
In polynomial time, one can choose sets $Q_1,\ldots,Q_s$ such
that the corresponding artificial edges induce exactly $\kappa$
connected components.
\end{lemma}

\begin{proof}
Consider the graphic matroid of $\Gamma$ and the partition
matroid whose independent sets contain at most one edge of each
colour. Using matroid intersection, compute a maximum-cardinality
common independent set $F$. Thus, $F$ is a forest whose edges
have distinct colours.

For every colour represented in $F$, select its edge in $F$.
For every remaining colour, select an arbitrary edge of that
colour. Such an edge has both endpoints in the same component
of $(V(L),F)$: otherwise, adding it to $F$ would produce a larger
common independent set. Hence, the selected artificial edges
induce exactly $h-|F|$ connected components.

Conversely, any selection of one edge of each colour contains
a spanning forest whose edges have distinct colours. Its size
is therefore at most $|F|$, so the selection has at least
$h-|F|$ connected components. Consequently,
\[
    \kappa=h-|F|.
\]
Replacing each selected artificial edge by its recorded set
$Q_i$ completes the construction.
\end{proof}

Fix such a selection, and write
\[
    Q:=\bigcup_{i=1}^{s}Q_i.
\]
Since the 4-cycles are pairwise nonadjacent, the sets $Q_i$ are
edge-disjoint. In particular,
\[
    |Q|=5s.
\]
Furthermore, $(V,Q)$ has exactly $\kappa$ connected components,
and every vertex outside $V(L)$ has degree two in $(V,Q)$.

\paragraph{A lower bound on the optimum.}
The parameter $\kappa$ also yields a lower bound on $\opt(G)$.

\begin{lemma}
\label{lem:local-four-cycle-lower-bound}
We have
\[
    \opt(G)\ge \max\{n,\,5s+\kappa-1\}.
\]
\end{lemma}

\begin{proof}
The bound $\opt(G)\ge n$ follows from the minimum-degree
condition.

For the other bound, let $\mathcal E_i$ be the colour-$i$ edge
set of $\Gamma$. For $I\subseteq\{1,\ldots,s\}$, let $c(I)$
be the number of connected components of
\[
    \left(V(L),\bigcup_{i\in I}\mathcal E_i\right).
\]
The matroid-intersection min--max theorem gives
\[
    h-\kappa
    =
    \min_{I\subseteq\{1,\ldots,s\}}
    \bigl(s-|I|+h-c(I)\bigr).
\]
Choose a set $I$ attaining this minimum, and put
\[
    q:=c(I),
    \qquad
    t:=s-|I|.
\]
Then
\[
    \kappa=q-t.
\]
Let $W_1,\ldots,W_q$ be the corresponding partition of $V(L)$.

We first show that, for each $i\in I$, all neighbours of $C_i$
in $L$ belong to a single set $W_j$.
By the 3-matching property, at least three vertices of $C_i$
have neighbours in $L$.
The subgraph of the 4-cycle induced by these vertices is
connected. Whenever two of these vertices are consecutive
on $C_i$, they form a shortcut pair. Therefore, every choice
of one neighbour in $L$ of each of these two vertices gives
an artificial edge of colour $i$. Its endpoints must belong
to the same set $W_j$. Connectivity along the cycle now
implies that all neighbours of $C_i$ belong to one set $W_j$.

Fix an optimal solution $\OPT$. For each $i$, let $p_i$ be the
number of edges of $\OPT$ with both endpoints in $V(C_i)$,
and let $d_i$ be the number with exactly one endpoint there.
Since $\OPT$ is 2-edge-connected,
\[
    d_i\ge2,
    \qquad
    2p_i+d_i\ge8.
\]
Consequently,
\[
    p_i+d_i\ge5.
\]

Identify the vertices of each $W_j$, together with the vertices
of every $C_i$, $i\in I$, whose neighbours lie in $W_j$.
Keep the four vertices of each of the remaining $t$ cycles
unidentified.
The resulting quotient of $\OPT$ is connected and has
$q+4t$ vertices. It therefore contains at least $q+4t-1$
non-loop edges.

Every edge of $\OPT$ incident to a cycle $C_i$ with $i\in I$
becomes a loop in this quotient. These edges are disjoint
from those counted above, and there are at least $5|I|$
of them. Thus,
\[
    \opt(G)
    \ge 5|I|+q+4t-1
    =5s+q-t-1
    =5s+\kappa-1.
\]
\end{proof}

\paragraph{Constructing a feasible solution.}
We construct two solutions and return the smaller one.

The first solution retains all edges of $L$:
\[
    S^{(1)}:=E(L)\cup Q.
\]
Adding each path or cycle $Q_i$ to the 2-edge-connected
component $L$ preserves 2-edge-connectivity. Hence,
\[
    |S^{(1)}|=|E(L)|+5s.
\]

For the second solution, we retain $Q$ and choose the edges
inside $L$ more carefully.

\begin{lemma}
\label{lem:local-four-cycle-second-solution}
In polynomial time, one can construct a 2-ECSS solution
$S^{(2)}$ satisfying
\[
    |S^{(2)}|\le 5s+h+\kappa-2.
\]
\end{lemma}

\begin{proof}
Since $L$ is connected, we can choose a set
$F\subseteq E(L)$ of $\kappa-1$ edges such that
$(V,Q\cup F)$ is connected.
Let $T$ be its set of odd-degree vertices.
Every vertex outside $V(L)$ has degree two, so
\[
    T\subseteq V(L).
\]

Choose a spanning tree of $L$ and let $J$ be its $T$-join:
that is, the edge set in the tree whose odd-degree vertices
are precisely $T$. Such a set exists because $|T|$ is even,
and
\[
    |J|\le h-1.
\]
Adding a copy of each edge of $J$ to $Q\cup F$ gives a
connected Eulerian multigraph. It is therefore
2-edge-connected and has at most
\[
    5s+(\kappa-1)+(h-1)
    =5s+h+\kappa-2
\]
edges, counted with multiplicity.

It remains to eliminate repeated copies of edges.
All repeated edges belong to $E(L)$.
Suppose that an edge $e$ has two copies.
If deleting one copy preserves 2-edge-connectivity, do so.
Otherwise, the underlying simple edge $e$ is a bridge.
Let $(X,V\setminus X)$ be the partition obtained by deleting
both copies. Since $L$ is 2-edge-connected and $e\in E(L)$,
there is another edge of $L$ crossing this partition.
Replace one copy of $e$ by such an edge.

This replacement preserves 2-edge-connectivity and does
not increase the number of edges. Repeating the operation
produces a 2-edge-connected spanning subgraph of $G$ with
the required bound.
\end{proof}

Returning the smaller solution therefore gives
\begin{equation}
\label{eq:many-four-final-upper-bound}
    \textsc{apx}
    \le
    5s+\min\bigl\{|E(L)|,\,h+\kappa-2\bigr\}.
\end{equation}

\paragraph{Relating the bound to the initial credit budget.}
Let $S_0$ be the initial 2-edge-cover.
Write $n_4=s$ for the number of its 4-cycle components that
survive, and let $n_4'$ be the number absorbed into $L$.
Let $m_{\ne4}$ denote the total number of edges in the components
of $S_0$ other than its 4-cycle components.
Thus, $m_{\ne4}$ is an edge count, rather than a component count.

The initial credit bound gives
\[
    \cost_B(S_0)
    \le
    \frac{24}{5}\cdot (n_4+n_4')
    +\frac{67}{50}\cdot m_{\ne4}.
\]
Since the preceding transformations do not increase cost,
and the current cover consists of $L$ and $n_4$ 4-cycles,
\[
    |E(L)|+2+\frac{24}{5}\cdot n_4
    =\cost_B(S)
    \le\cost_B(S_0).
\]
Consequently,
\begin{equation}
\label{eq:many-four-credit-bound}
    |E(L)|+5n_4
    \le
    \frac{24}{5}\cdot n_4'
    +5n_4
    +\frac{67}{50}\cdot m_{\ne4}
    -2.
\end{equation}

Combining~\eqref{eq:many-four-final-upper-bound}
and~\eqref{eq:many-four-credit-bound}, we obtain
\[
    \textsc{apx}
    \le
    \min\left\{
        \frac{24}{5}\cdot n_4'+5n_4+\frac{67}{50}\cdot m_{\ne4}-2,\,
        5n_4+h+\kappa-2
    \right\},
\]
whereas Lemma~\ref{lem:local-four-cycle-lower-bound} gives
\[
    \opt(G)
    \ge
    \max\{n,\,5n_4+\kappa-1\}.
\]

Algorithm~\ref{alg:full-B} summarizes the exchanges and the final
comparison. The potential $\phi_B$ proves termination even when
bridge covering creates a new small-cycle obstruction.
\begin{algorithm}[tb]
\SetAlgoRefName{B (full version)}
\caption{Computing a 2ECSS in the many-4-cycles case}
\label{alg:full-B}
\KwIn{A canonical 2-edge-cover $S$ for Algorithm B.}
\While{a 5-cycle component, a 4-cycle with at least two neighbors, or a bridge remains}{
 \eIf{a 5-cycle component exists or a 4-cycle has at least two neighbors}{
  Find successful exchanges by applying
  Theorem~\ref{thm:remove-small-cycle-components}\;
 }{
  Find a successful exchange by applying
  Theorem~\ref{lem:ecss-cover-A}\;
 }
}
\BlankLine
Merge the large components along component cycles as in
Section~\ref{sec:finishing-many-four-cycles}\;
\KwRet{the smaller of the two final constructions in
Section~\ref{sec:finishing-many-four-cycles}}\;
\end{algorithm}

\subsection{The final edge-connectivity approximation}
\label{sec:ecss-final}
We now combine the algorithms. Both start from the same initial
cover $S_0$. For Algorithm A we use
Theorem~\ref{thm:ecss-exact-completion-bound}; for Algorithm B we
use the augmentation and final-gluing bounds established above.
The unconditional comparison uses Algorithm A's bound in terms
of the initial 4-cycle and non-4-cycle edge counts,
\eqref{eq:ecss-few-four-bound}. The conditional proof instead
uses~\eqref{eq:ecss-exact-combined}, which incorporates the
lower bound supplied by the contracted instance.

\paragraph{Distinguishing merged and surviving 4-cycles.}
In Algorithm B, let $m_4^{\mathrm{merged}}$ count the edges of
initial 4-cycle components absorbed before the last stage, and let
$m_4^{\mathrm{surv}}=4s$ count those in the $s$ surviving components.
The primitive-cycle invariant following
Claim~\ref{clm:ecss-four-cycle-provenance} gives
\[
 m_4^{\mathrm{merged}}+m_4^{\mathrm{surv}}=m_4.
\]
Let $H$ be the final large component and put $h=|V(H)|$.
The sequential-shortcut solution $F_{B,1}$ satisfies
\begin{align}
 |F_{B,1}|&=|E(H)|+5s\notag\\
 &\le\frac65m_4^{\mathrm{merged}}
       +\frac54m_4^{\mathrm{surv}}
       +\frac{67}{50}\cdot m_{\ne4}-2.
 \label{eq:ecss-survivor-bound}
\end{align}
The matroid solution $F_{B,2}$ and its lower bound give
\[
 |F_{B,2}|\le5s+h+\kappa-2,
 \qquad \opt_E(G)\ge5s+\kappa-1.
\]
Every vertex of $H$ belongs to an initial component other than the
surviving 4-cycles. Since the initial cover has minimum degree two,
\[
 h\le m_4^{\mathrm{merged}}+m_{\ne4}.
\]
Consequently,
\begin{equation}\label{eq:ecss-matroid-combined}
 |F_{B,2}|\le\opt_E(G)+m_4^{\mathrm{merged}}+m_{\ne4}-1.
\end{equation}

\begin{proof}[Proof of Theorem~\ref{thm:ecss-combined}]
Our exact initial-cover construction gives $|S_0|\le\opt(G)$. Set
\[
 x:=m_{\ne4}/|S_0|,\qquad y:=m_4^{\mathrm{merged}}/|S_0|.
\]
Theorem~\ref{thm:ecss-exact-completion-bound}, specifically
\eqref{eq:ecss-few-four-bound}, together with
\eqref{eq:ecss-survivor-bound} and
\eqref{eq:ecss-matroid-combined} give, after dropping negative constants,
\[
 \frac{\min\{|F_A|,|F_{B,1}|,|F_{B,2}|\}}{\opt(G)}
 \le\min\left\{\frac54-\frac{x}{52},
 \frac54+\frac{9x}{100}-\frac{y}{20},1+x+y\right\}.
\]
Weight these three expressions by $728/833$, $100/833$, and $5/833$,
respectively. The coefficients of both $x$ and $y$ vanish, and the
weighted average is $1040/833$.

Choose a fixed preprocessing parameter $\eta>0$ so that
$4\eta\le\varepsilon$. The preprocessing bound
then proves the result. All cycle searches and exact computations
have polynomial running time for fixed parameters.
\end{proof}

For the conditional approximation, Algorithm A starts from the cover
provided by Lemma~\ref{lem:ecss-restricted-canonicalization}; its
remaining steps and completion analysis are unchanged.

\begin{proof}[Proof of Theorem~\ref{thm:ecss-conditional}]
Apply the assumed cover algorithm to each structured instance and
apply Lemma~\ref{lem:ecss-restricted-canonicalization} to its output.
Algorithm A requires no
initial large component, so no forcing step or associated additive
loss is needed. Apply Theorem~\ref{thm:ecss-exact-completion-bound} after obtaining
a huge component, unless the earlier procedure already returns an
optimal solution.

There are no initial 4-cycle components, so $K_A=11|S_0|/9$ and
$|S_0|\le\mu\opt_E(G)$. Equation~\eqref{eq:ecss-exact-combined} gives
\[
 |F_A|\le\left(\frac{11}{9}\cdot \mu+\frac1{144}\right)\opt_E(G).
\]
This part of Theorem~\ref{thm:ecss-exact-completion-bound} uses
the residual budget, without requiring $R\le m_{\ne4}$.
Preprocessing adds at most $4\eta$, absorbed in $\varepsilon$.
For a restricted matching PTAS, Lemma~\ref{lem:restricted-matching-cover}
supplies $\mu=1+\delta$. Since
\[
 \frac{11}{9}\cdot (1+\delta)+\frac1{144}
 =\frac{59}{48}+\frac{11}{9}\cdot \delta,
\]
choose $\delta$ and $\eta$ so that $11\delta/9+4\eta\le\varepsilon$.
\end{proof}

\section{Two-vertex-connected spanning subgraphs}
\label{sec:vcss}
Throughout this section, $\opt(G)=\opt_V(G)$, and a block of a
component of $S$ means a 2VC block. We give two versions of the
augmentation algorithm. The general version assigns $3i/10$
credits to an $i$-cycle component for $i\in\{4,5,6\}$. The second
version starts without 4-cycle components and assigns $2i/7$
credits for $i\in\{5,6\}$. Both assign two credits to a 7-cycle
and to every other 2VC component, and use one credit per complex
component, one per block, and $1/5$ per bridge. Each execution
fixes one assignment throughout.

The initial-cost bounds are $13|S|/10$ and $9|S|/7$, respectively.
Including the preprocessing loss gives
$13/10+\varepsilon$ in the general case. Under the restricted-cover
hypothesis of Theorem~\ref{thm:vc-conditional}, the second version
gives $\frac97\mu+\varepsilon$. In the conditional case, the additive error includes
the cost of enforcing the initial structural condition below.

\paragraph{A persistent component.}
We enumerate a five-edge tree on six vertices, subdivide its edges,
and compute a cover before suppressing the subdivision vertices.
For a guess contained in an optimal solution, this forces the tree
into the initial cover at the quantified cost of
Lemma~\ref{lem:vc-initial-cover}. Canonicalization preserves the existence
of a component with at least six vertices. Thereafter we maintain
a component that is neither a 4-cycle nor a 5-cycle. In particular,
after eliminating 6-cycle components, at least one large component
is available. This removes the configuration consisting entirely
of 4- and 5-cycles from the branching-cycle argument.

This initialization adapts a strategy used for
2ECSS~\cite{BGGHAL} to vertex connectivity. The adaptation must
also accommodate bridge deletions, which can split a component.
We ensure that every block of a complex component has at least six
vertices, and verify that splitting at a deletable bridge leaves
components that are still neither 4-cycles nor 5-cycles.
The invariant preserves the existence of a suitable component,
not the original guessed tree or a fixed component throughout.

\paragraph{Four configurations.}
After initialization and the choice of credits, we organize the
augmentation into four cases. If there is no 6-cycle and every
4- or 5-cycle has one neighbor, we distinguish whether all
components are 2VC or a complex component remains. The other two
cases are a 4- or 5-cycle with at least two neighbors, in the
absence of 6-cycles, and the presence of a 6-cycle. Each has its
own subsection. The common measure of progress is
$\phi_V(S)=(\cost_V(S),\comp(S),\bl(S)+\br(S))$,
ordered lexicographically.
The number of 4-cycle components never increases. An early
progress lemma explains why these local improvements suffice
for a polynomial-time augmentation algorithm.

\subsection{Preprocessing}
\label{sec:preprocessing}\label{sec:structured}

Let $G=(V,E)$, $n:=|V|$, $m:=|E|$, and let \(\opt(G)\) denote
the size of a minimum 2VC spanning subgraph of $G$. Fix
\(
 \frac65\le\alpha\le\frac43
 \quad\text{and}\quad 0<\eta<\frac1{10}.
\)
We prove by induction on the lexicographically ordered pair \((n,m)\)
that one can find a feasible solution $S$ satisfying
\begin{equation}\label{eq:prep-induction}
 |S|\le\max\{\opt(G),\alpha\opt(G)+n\eta-4\}.
\end{equation}
We allow $\alpha$ up to $4/3$ to include both the unconditional
and conditional approximation bounds. The two potentially tight
preprocessing terms satisfy
\[
 4\alpha+4\eta-8<0,\qquad 5\alpha+5\eta-8<0
\]
throughout this range; thus the reduction also includes the
endpoint $\alpha=13/10$ and a neighborhood above it.

Since every 2VC graph on $n$ vertices has at least $n$ edges,
this implies \(|S|\le(\alpha+\eta)\opt(G)\).

If $n<4/\eta+20$, we solve the instance optimally by
exhaustive search. Thus, below we may assume
\begin{equation}\label{eq:large-instance}
 n\ge\frac4\eta+20.
\end{equation}

\begin{definition}[Irrelevant edge]\label{def:IrrEdge}
An edge \(uv\in E\) is \emph{irrelevant} if \(\{u,v\}\) is a
2-vertex cut of \(G\).
\end{definition}

\begin{definition}[Forbidden 5-cycle]\label{def:forbidden-five-cycle}
A 5-cycle \(C=v_1v_2v_3v_4v_5v_1\) is \emph{forbidden} if
\(v_1\) and \(v_3\) have degree two in \(G\).
\end{definition}

We extend preprocessing techniques from 2ECSS~\cite{GGA,BGGHAL,HLL}
to vertex connectivity by excluding the following special 3-vertex
cuts and reducible subsets.

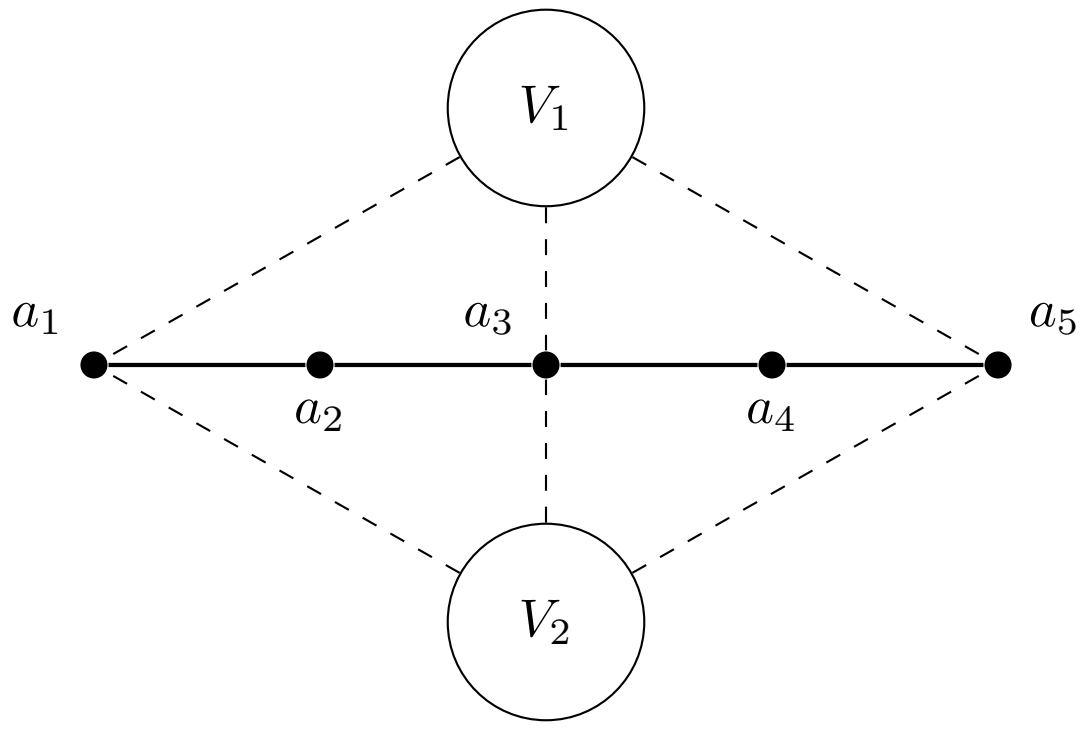
\begin{figure}[!hb]
\centering
\begin{tikzpicture}[x=1.15cm,y=1cm,
 vertex/.style={circle,fill=black,inner sep=1.8pt},
 every node/.style={font=\small}]
 \node[vertex,label=above left:$a_1$] (a1) at (0,0) {};
 \node[vertex,label=below:$a_2$] (a2) at (1.3,0) {};
 \node[vertex,label=above left:$a_3$] (a3) at (2.6,0) {};
 \node[vertex,label=below:$a_4$] (a4) at (3.9,0) {};
 \node[vertex,label=above right:$a_5$] (a5) at (5.2,0) {};
 \node[circle,draw,minimum size=13mm,inner sep=0pt]
   (V1) at (2.6,1.7) {$V_1$};
 \node[circle,draw,minimum size=13mm,inner sep=0pt]
   (V2) at (2.6,-1.7) {$V_2$};
 \draw[thick] (a1)--(a2)--(a3)--(a4)--(a5);
 \draw[dashed] (V1)--(a1) (V1)--(a3) (V1)--(a5);
 \draw[dashed] (V2)--(a1) (V2)--(a3) (V2)--(a5);
\end{tikzpicture}
\caption{A special 3-vertex cut. Deleting the vertices
$a_1,a_3,a_5$ leaves the isolated vertices $a_2,a_4$ and the
sets $V_1,V_2$, each of which may contain several connected
components. Solid edges form the specified five-vertex
path. Dashed lines indicate possible edges from $V_1,V_2$ to the
separator, not edges required by the definition. There are no
edges between the four sets left after deleting the separator.}
\label{fig:special-three-cut}
\end{figure}

\begin{definition}[Special 3-vertex cut]\label{def:special-three-cut}
Let $a_1a_2a_3a_4a_5$ be a path. We call
$T:=\{a_1,a_3,a_5\}$ a \emph{special 3-vertex cut} if there
is a partition
\[
 V(G)\setminus T
 =\{a_2\}\mathbin{\dot\cup}\{a_4\}
   \mathbin{\dot\cup}V_1\mathbin{\dot\cup}V_2,
 \qquad |V_1|,|V_2|\ge5,
\]
such that no edge joins two distinct sets of this partition.
The sets $V_1$ and $V_2$ need not be connected: each may be a
union of connected components of $G-T$.
\end{definition}
Figure~\ref{fig:special-three-cut} illustrates the four sets
in this partition after deleting the separator.

\begin{definition}[Reducible subset]\label{def:reducible-subset}
A set \(X\subsetneq V\) is \emph{reducible} if there is a set
\(T\subseteq X\) such that:
\begin{enumerate}
    \item \(6\le |X|\le 1/\eta\) and \(|T|=3\);
    \item no edge joins \(X\setminus T\) and \(V\setminus X\); and
    \item \(G[X]\) is 2VC, and every edge set that 2-connects
    \(X\setminus T\) to \(T\) has size at least
    \[
        a(X):=\opt(G[X]).
    \]
\end{enumerate}
\end{definition}

\begin{figure}[tb]
\centering
\begin{tikzpicture}[x=1.25cm,y=1.1cm,
 vertex/.style={circle,draw,fill=white,inner sep=2pt},
 forced/.style={vertex,fill=blue!65!black,draw=blue!65!black},
 every node/.style={font=\small}]
 \node[forced,label=above:$v_1$] (v1) at (0,1) {};
 \node[vertex,label=above right:$v_2$] (v2) at (1.3,0.5) {};
 \node[forced,label=below right:$v_3$] (v3) at (1.3,-0.5) {};
 \node[vertex,label=below:$v_4$] (v4) at (0,-1) {};
 \node[forced,label=below left:$v_5$] (v5) at (-1.3,-0.5) {};
 \node[vertex,label=above left:$v_6$] (v6) at (-1.3,0.5) {};
 \draw[thick] (v1)--(v2)--(v3)--(v4)--(v5)--(v6)--(v1);
 \draw[dashed] (v2)--(2.4,0.9) (v4)--(0,-1.9) (v6)--(-2.4,0.9);
 \node at (0,0) {$G[X]$};
\end{tikzpicture}
\caption{A reducible six-vertex set $X$. The filled vertices
$v_1,v_3,v_5$ have degree two in $G$, and the hollow vertices form
$T=\{v_2,v_4,v_6\}$. Dashed lines indicate possible edges to
$V(G)\setminus X$, all incident to $T$. Two disjoint paths from
each filled vertex to $T$ force its two incident cycle edges,
giving six distinct forced edges in total.}
\label{fig:reducible-six-cycle}
\end{figure}
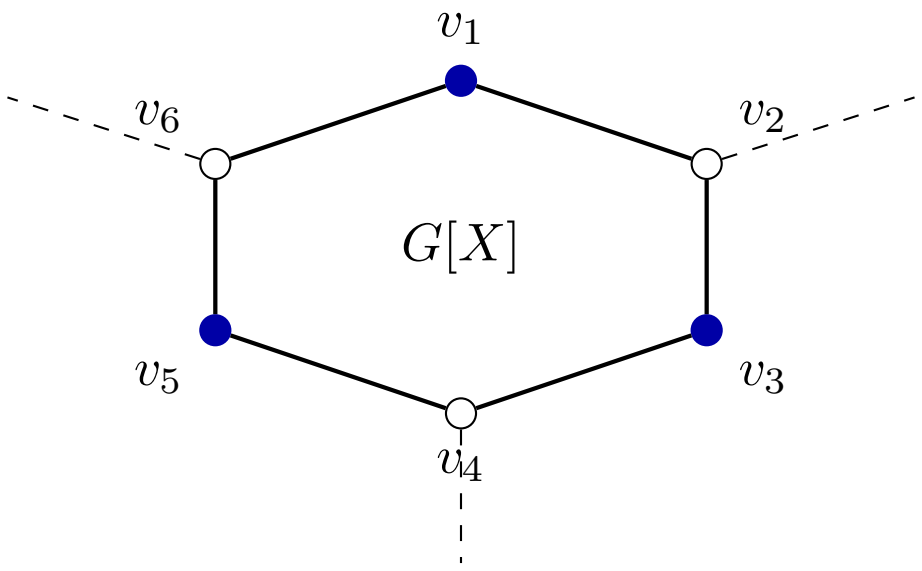

For example, consider a 6-cycle $v_1\cdots v_6v_1$ whose vertices
$v_1,v_3,v_5$ have degree two in $G$. With
$X=\{v_1,\ldots,v_6\}$ and $T=\{v_2,v_4,v_6\}$, every edge
set that 2-connects $X\setminus T$ to $T$ must contain all six
cycle edges. Since $a(X)=6$, the set $X$ is reducible whenever
it is a proper subset of $V(G)$; the size bound holds because
$\eta<1/10$. Figure~\ref{fig:reducible-six-cycle} shows this example.

The special 3-vertex-cut exclusion is used in the cut-vertex-covering
proof of Lemma~\ref{lem:cut-vertex-covering}. The absence of reducible
subsets ensures the 6-cycle shortcut property in
Lemma~\ref{lem:6-cycle}. We prove the corresponding reductions in
Lemma~\ref{lem:special-three-cut} and
Appendix~\ref{sec:vc-reducible-subsets}, respectively.
This preprocessing lets us dispense with the additional isolated-pair
and isolated-triple restrictions on the initial cover
used in~\cite{KN2026,JKN2026}; the general algorithm starts from a
triangle-free cover, while the conditional version also excludes
4-cycle components.

\begin{definition}[Structured graph]\label{def:structured}
A simple 2VC graph is \emph{structured for 2VCSS} if it has no irrelevant edge, no
non-trivial 2-vertex cut, no forbidden 5-cycle, no special
3-vertex cut, and no reducible subset, and if it satisfies the
3-matching property.
\end{definition}

The preprocessing reduction needs the following bound on the
structured instances that remain after the small-instance base case.
The additive saving of two edges is used when combining the
solutions of the reduced instances.
\begin{lemma}\label{lem:preprocessing}
Fix $6/5\le\alpha\le4/3$ and $0<\eta<1/10$.
Suppose that a polynomial-time algorithm returns, on every
structured 2VCSS instance satisfying~\eqref{eq:large-instance},
a feasible solution $F$ with
\begin{equation}\label{eq:vc-structured-bound}
 |F|\le\max\{\opt(G),\alpha\opt(G)-2\}.
\end{equation}
Then one can construct in polynomial time, for every 2VCSS
instance, a solution satisfying~\eqref{eq:prep-induction}, and
hence an $(\alpha+\eta)$-approximate solution.
\end{lemma}
The two augmentation algorithms below provide the bound
in~\eqref{eq:vc-structured-bound} for their respective choices of
$\alpha$.
The reduction proofs, the sizes of their recursive instances, and
the polynomial running-time analysis are given in
Appendix~\ref{app:vc-preprocessing}.

\subsection{The initial strongly canonical 2-edge-cover}
\label{subsec:strongly-canonical}\label{sec:vc-seed}

We construct a triangle-free initial cover with a component on at
least six vertices and the block structure needed for augmentation.
A subdivision step ensures the first property; canonicalization
ensures the second without increasing the number of edges.

A component is \emph{small} if it is a 4- or 5-cycle. We treat
6-cycles separately and call every other component \emph{large}.
A 7-cycle is therefore large. We use the 2VC block convention from
Section~\ref{sec:preliminaries}: a component is complex if it is
not 2VC, and a leaf block of a complex component contains exactly
one cut vertex of that component. As throughout the paper,
triangle-free covers exclude triangles as entire components.

We strengthen the notion of a canonical 2-edge-cover introduced
in~\cite{BGJ}.

\begin{definition}[\mbox{Canonical 2-edge-cover~\cite{BGJ}}]
A 2-edge-cover \(F\) is \emph{canonical} if it is triangle-free and:
\begin{enumerate}
\item every component of \(F\) with at most five edges is a cycle;
and
\item every leaf block of a complex component contains at least
five vertices.
\end{enumerate}
\end{definition}

\begin{samepage}
\begin{definition}[Strongly canonical 2-edge-cover]
\label{def:strongly-canonical}
A 2-edge-cover \(F\) is \emph{strongly canonical} if it is triangle-free and
\begin{enumerate}
\item every component with at most six edges, or at most five
vertices, is a cycle; and
\item every block of every complex component of \(F\) contains at
least six vertices.
\end{enumerate}
\end{definition}
\end{samepage}

The first condition additionally restricts components with six
edges and excludes non-cycle components on at most five vertices.
This ensures that every large component has at least six vertices,
even when it is itself 2VC. The second
condition applies to every block of a complex component, rather than
only to its leaf blocks. In particular, every strongly canonical
2-edge-cover is canonical.

A six-vertex non-cycle 2VC component is allowed and is classified
as large. In particular, deleting a bridge may expose such a block
as a component without violating strong canonicity.

To ensure a component with at least six vertices, enumerate trees
with five edges, subdivide their edges, compute a cover on each
auxiliary graph, and suppress the five new vertices. For a tree
contained in an optimal 2VCSS, this forces its six original vertices
into one component at the cost quantified below. We then canonicalize
on the original structured graph. The component need not retain
the guessed tree during later augmentation.

\begin{lemma}
\label{lem:vc-initial-cover}
Let $\gamma\ge1$, and suppose a polynomial-time algorithm
constructs, for every 2VC graph $H$, a triangle-free 2-edge-cover
with at most $\gamma\opt_V(H)$ edges.
On a structured 2VCSS instance $G$ satisfying~\eqref{eq:large-instance},
one can construct in polynomial time a strongly canonical
2-edge-cover $S_0$ containing a component with at least six vertices
and satisfying
\[
 |S_0|\le\gamma\opt(G)+5(\gamma-1).
\]
If the cover algorithm also excludes 4-cycle components, then
$S_0$ has no 4-cycle component.
\end{lemma}
We defer the proof, including the subdivision construction and all
canonicalization exchanges, to Appendix~\ref{app:vc-initial-cover}.
For the general algorithm, Lemma~\ref{lem:trifree-2cover} supplies
$\gamma=1$. For the conditional algorithm, a $\mu$-approximation
for the restricted cover problem supplies $\gamma=\mu$, since the
subdivided graphs remain 2-edge-connected and their restricted-cover
optimum is at most their optimum 2VCSS value.

\subsection{Two credit assignments and the initial cost}
\label{sec:credit}
Fix one of the following two versions of the algorithm:
\begin{enumerate}
\item the general version, with $\lambda=3/10$;
\item the version without 4-cycle components, with $\lambda=2/7$.
\end{enumerate}
In the second version, the absence of 4-cycle components is an
invariant of the augmentation, not merely a condition on its input.
For a strongly canonical cover $S$, assign credits as follows:
\begin{itemize}
\item an $i$-cycle component with $i\in\{4,5,6\}$ receives $i\lambda$ credits;
\item each remaining component receives one component credit;
\item each 2VC block of a remaining component receives one block credit;
\item each bridge receives $1/5$ credit.
\end{itemize}
Let $\cre_V(S)$ be the sum of these credits and put
$\cost_V(S)=|S|+\cre_V(S)$. Throughout the rest of this section,
these quantities refer to the fixed value of $\lambda$.
In particular, a large 2VC component has total credit two, and a
complex component $C$ has total credit
$1+\bl(C)+\br(C)/5$.

\begin{center}
\begin{tabular}{lcc}
\toprule
Component & $\lambda=3/10$ & $\lambda=2/7$ \\
\midrule
4-cycle & $6/5$ & excluded by the invariant \\
5-cycle & $3/2$ & $10/7$ \\
6-cycle & $9/5$ & $12/7$ \\
7-cycle or any other 2VC component & $2$ & $2$ \\
\bottomrule
\end{tabular}
\end{center}

Some shared estimates use $10/7$ or $12/7$ as lower bounds on
the credit released by a 5- or 6-cycle. Such estimates are valid
for both versions. Whenever a 4-cycle occurs, however, the version
is necessarily $\lambda=3/10$; its 5- and 6-cycles then have
credits $3/2$ and $9/5$, respectively. No exchange changes the
credit assignment.

\begin{lemma}\label{lem:initial-cost}
For a strongly canonical 2-edge-cover $S$ in the general version,
\[
 \cost_V(S)\le\frac{13}{10}|S|.
\]
\end{lemma}
\begin{lemma}
\label{lem:vc-initial-square-free}
For a strongly canonical 2-edge-cover $S$ without 4-cycle
components in the second version,
\[
 \cost_V(S)\le\frac97|S|.
\]
\end{lemma}
\begin{proof}[Proof of both lemmas]
We show that $\cre_V(S)\le\lambda|S|$. A cycle of length 4, 5, or 6 has exactly
$\lambda$ credits per edge. A large 2VC component has at least
seven edges, and $2\le7\lambda$. In a complex component every
block has at least six edges. Two leaf blocks therefore provide
at least $12\lambda\ge24/7>3$ credits, paying their block credits
and the component credit. Every other block has enough budget
for its one credit, and $1/5\le\lambda$ pays each bridge.
The blocks and bridges partition the selected edges, so summing
these bounds proves $\cost_V(S)\le(1+\lambda)|S|$.
\end{proof}

\begin{lemma}\label{lem:trans}
Let $G$ be a structured instance satisfying~\eqref{eq:large-instance},
and let $S$ be a strongly canonical 2-edge-cover having a component
that is neither a 4-cycle nor a 5-cycle.
Fix $\lambda=3/10$, or fix $\lambda=2/7$ and assume that $S$
has no 4-cycle component. The augmentation constructs in polynomial
time a 2VC spanning subgraph $F$ such that
\[
 |F|\le\cost_V(S)-2.
\]
\end{lemma}
We prove this lemma using the invariant and progress criterion of
Section~\ref{sec:vc-framework} and the four cases below. All intermediate
exchanges use the same value of $\lambda$. The final two credits
belong to the single component and its single 2VC block.

\subsection{The augmentation invariant and four cases}
\label{sec:remove}\label{sec:vc-framework}
Call a component \emph{persistent} for the purpose of the invariant
if it is neither a 4-cycle nor a 5-cycle. This is an existence
condition: we do not designate a fixed vertex set that must remain
in one component. A 6-cycle qualifies; once 6-cycles have been
excluded, a persistent component is large in the terminology above.

Throughout augmentation we maintain the following properties:
\begin{enumerate}[label=\textup{(I\arabic*)}]
\item $S$ is a strongly canonical 2-edge-cover;
\item $S$ has a persistent component;
\item the number $n_4(S)$ of 4-cycle components never increases;
\item the credit assignment, and hence $\lambda$, remains fixed.
\end{enumerate}
In particular, every block of a complex component has at least
six edges. We retain the stronger six-vertex condition from strong
canonicity, because the separator arguments in cut-vertex covering
use vertex counts. A lower bound of six edges alone would not
justify those arguments.

For the fixed credit assignment, define
\[
 \phi_V(S)=\bigl(\cost_V(S),\comp(S),\bl(S)+\br(S)\bigr),
\]
ordered lexicographically. An exchange is \emph{successful} if its output satisfies the
invariant, has no greater cost, and has strictly smaller $\phi_V$.
Equivalently, a successful exchange preserves (I1)--(I4) and satisfies
one of the following alternatives:
\begin{equation}\label{eq:progress-V}
\begin{aligned}
 &\cost_V(S')<\cost_V(S);\quad\text{or}\\
 &\cost_V(S')=\cost_V(S),\quad \comp(S')<\comp(S);\quad\text{or}\\
 &\cost_V(S')=\cost_V(S),\quad \comp(S')=\comp(S),\\
 &\hspace{20mm}\bl(S')+\br(S')<\bl(S)+\br(S).
\end{aligned}
\end{equation}
Thus the later coordinates may increase when an earlier coordinate
strictly improves. In particular, bridge deletion may increase
$\comp$ when it strictly decreases cost.
Unlike $\phi_A$ and $\phi_B$, this potential includes cost: some
2VCSS exchanges are certified by a strict cost decrease. We do not
require a separate structural decrease in those cases.
Every current solution satisfies (I1)--(I4). When a proof describes
an exchange through temporary edge sets, only its input $S$ and
output $S'$ are consecutive partial solutions; all modifications
needed to obtain $S'$ belong to that same exchange. The proof must
verify strong canonicity and the other invariant conditions for
$S'$. We do not apply an uncharged canonicalization between iterations.

\begin{lemma}\label{lem:vc-progress}
Fix either credit assignment. Suppose that, for every non-2VC
cover satisfying the invariant, a successful exchange can be found
in polynomial time. Then a 2VC spanning subgraph $F$ can be found
in polynomial time, with
\[
 |F|\le\cost_V(S_0)-2,
\]
where $S_0$ is the initial cover.
\end{lemma}
\begin{proof}
Repeat a successful exchange while the cover is not 2VC.
All credits are nonnegative, and $70\cost_V(S)$ is an integer for
either assignment. Since cost never increases and
$\cost_V(S_0)=O(m)$, its number of possible values is $O(m)$.
There are at most $n$ components and $O(m)$ blocks and bridges.
Thus only polynomially many triples can occur. Each iteration
strictly decreases the triple, so the procedure terminates.
The resulting spanning subgraph is 2VC; outside the
exhaustive-search base case its credit is two. Hence
$|F|+2=\cost_V(F)\le\cost_V(S_0)$.
\end{proof}

The four subsections below establish the required exchanges for
an exhaustive, disjoint list of configurations:
\begin{enumerate}[label=\textup{Case \arabic*.}]
\item Every component is 2VC, there is no 6-cycle component, and
      every 4- or 5-cycle component has exactly one neighbor
      (Section~\ref{sec:vc-case-one}).
\item There is a complex component, there is no 6-cycle component,
      and every 4- or 5-cycle component has exactly one neighbor
      (Section~\ref{sec:BridgeCovering}).
\item There is no 6-cycle component, but a 4- or 5-cycle component
      has at least two neighbors (Section~\ref{sec:no6_twoad}).
\item There is a 6-cycle component (Section~\ref{sec:exist6}).
\end{enumerate}
The algorithm first tests Case 4, then Case 3, and finally
distinguishes Cases 1 and 2. The exposition uses the order above
so that the simpler gluing and cut-vertex-covering tools are
available before the more involved exchanges. Every main lemma
asserts a decrease of $\phi_V$, rather than requiring the number
of components to decrease in every exchange.

\subsubsection{Shortcut and path-extension tools}
Two components are adjacent when an edge of $G$ joins them.
We use the shortcut paths from Section~\ref{sec:preliminaries};
in this section we also specify a matching of two external edges.
The first and last edges of each shortcut path belong to its
original cycle. All instances in the remainder of the section are
structured and outside the exhaustive-search base case.

\begin{lemma}
\cite[Lemma 3.4]{BGJ}
\label{lem:shortcutpath}
    Let $S$ be a canonical 2-edge-cover in a structured graph $G$, $C$ be a 4- or 5-cycle component of $S$, and  $wx$ be an edge of $G$ such that $w\in V(C)$ and $x\notin V(C)$.
    Then, there exists a shortcut pair $\{u,v\}$ such that $ux$ is an edge of the corresponding matching of $\{u,v\}$.
\end{lemma}
\begin{corollary}
\cite[Corollary 3.5]{BGJ}
\label{lem:distinct_component}
    Let $S$ be a canonical 2-edge-cover in a structured graph $G$, and $C$ be a 4- or 5-cycle component of $S$.
    If $C$ is adjacent to at least two other components of $S$, then we can find in polynomial time a shortcut pair $\{u,v\}$ of $C$ and its corresponding matching $\{ux_1,vx_2\}$ such that $x_1\in V(C_1)$ and $x_2\in V(C_2)$, where $C$, $C_1$, and $C_2$ are distinct components of $S$.
\end{corollary}
\begin{claim}
\label{clm:vc-prescribed-neighbor}
Let $D$ be a 4- or 5-cycle component adjacent to a component $L$
and to at least one other component. There is a shortcut path of
$D$ whose corresponding matching has one endpoint in $L$ and
one in a component different from $L$ and $D$. It can be found
in polynomial time.
\end{claim}
\begin{proof}
Apply Lemma~\ref{lem:shortcutpath} to an edge from $D$ to $L$.
Let $a,b$ be the resulting shortcut pair. If its two external
endpoints are in different components, the claim follows.
Otherwise both are in $L$. Choose an edge $zw$ with $z\in V(D)$
and $w$ in a component other than $L$ and $D$.
If $z\in\{a,b\}$, replace that vertex's matching edge by $zw$.
If $z$ is adjacent on $D$ to $a$ or $b$, use that consecutive pair
and its edges to $w$ and $L$.

The only remaining configuration is a 5-cycle
$D=d_1d_2d_3d_4d_5d_1$ with $a=d_1$, $b=d_2$, and $z=d_4$.
If $d_3$ or $d_5$ has an external neighbor in $L$, pair it with
$d_4$. If it has an external neighbor outside $L$, pair $d_3$
with $d_2$, or $d_5$ with $d_1$. These pairs are consecutive.
We may therefore assume that $d_3$ and $d_5$ have no external
neighbor. They cannot both have degree two in $G$, since $D$
would be a forbidden 5-cycle. Thus at least one of
$d_1d_3,d_3d_5,d_2d_5$ is present. Respectively, use the paths
\[
 d_4d_5d_1d_3d_2,\qquad
 d_4d_3d_5d_1d_2,\qquad
 d_4d_3d_2d_5d_1.
\]
Each is a spanning path of $D$ with its first and last edges on
$D$, and its endpoints have edges to $w$ and $L$.
\end{proof}

We use the following path construction in Cases 3 and 4. Let
\[
 P=u_Lu_1\cdots u_ku_R
\]
be a path satisfying:
\begin{enumerate}[label=P\arabic*.]
\item Its internal vertices are the vertex sets of distinct
cycle components of lengths 4, 5, or 6, appearing consecutively
along $P$. Its endpoints lie in distinct components $C_L,C_R$
not among those internal components.
\item The edges $u_1u_2$ and $u_{k-1}u_k$ belong to the original
cycles containing them.
\item If $C_L$ is a 4- or 5-cycle, it has a shortcut path with
external matching $\{u_Lu_1,v_Lw_L\}$, where
$w_L\in\{u_2,\ldots,u_k\}\cup V(C_R)$.
\item If $C_R$ is a 4- or 5-cycle, it has a shortcut path with
external matching $\{u_Ru_k,v_Rw_R\}$, where
$w_R\in\{u_1,\ldots,u_{k-1}\}\cup V(C_L)$.
\end{enumerate}
Only 4- and 5-cycle endpoint components are incorporated during
the extension process; an initial internal 6-cycle is retained.

\begin{claim}\label{clm:merging-path}
Given a path satisfying P1 and P2, one can in polynomial time
obtain a path satisfying P1--P4, retaining every internal component
of the original path. Each extension incorporates a new 4- or
5-cycle. If $C_L$ is neither a 4-cycle nor a 5-cycle, the left
endpoint and its component can be kept fixed throughout.
\end{claim}

The proof is deferred to Appendix~\ref{app:vc-path-extension}.

\begin{claim}\label{clm:vc-two-ends}
Suppose $P$ satisfies P1--P4 and both endpoint components are
4- or 5-cycles. Replace its internal cycles by $P$, temporarily
regarding both endpoint cycles as blocks. Unless
$w_L=u_2$ or $w_R=u_{k-1}$, shortcutting both endpoint cycles
using P3 and P4 does not increase the number of edges and releases
at least $6/5$ in bridge and block credits. Also if $|E(P)|=5$, the
released credit is at least two.
\end{claim}
\begin{proof}
The left shortcut removes one selected edge and adds $v_Lw_L$;
the right shortcut does the same. The left operation covers at
least the first three bridges of $P$, and the right operation
covers at least its last three. If the portions they cover are
edge-disjoint, at least six bridge credits are released. If they
overlap, the two resulting blocks merge, releasing an additional
block credit, and together they cover all of $P$. There are at
least five bridges on $P$, giving a release of at least
$1+5/5=2$. If a return vertex lies in the opposite endpoint
component, that operation already merges the two endpoint blocks
and covers all of $P$, with the same bound. These alternatives
also show that the length-five case releases at least two.
\end{proof}

\subsection{Case 1: 2VC components and small cycles with one neighbor}
\label{sec:vc-case-one}\label{sec:no6_onead}
We first consider the case in which $S$ has a 4- or 5-cycle.
\begin{lemma}
\label{lem:vc-local-small}
Suppose $S$ satisfies the invariant, has no 6-cycle component,
and every 4- or 5-cycle component has a unique neighbor. If such
a component $D$ has a 2VC neighbor $L$, a successful exchange
exists.
The output $S'$ preserves the augmentation invariant and satisfies
$\cost_V(S')\le\cost_V(S)$ and $\comp(S')<\comp(S)$.
Consequently $\phi_V(S')<\phi_V(S)$.
\end{lemma}
\begin{proof}
If $L$ were a 4- or 5-cycle, $D$ and $L$ would be each other's
only neighbors. Connectivity of $G$ would then imply that they
are all the components of $S$, contrary to the persistent-component
invariant. Since no 6-cycle occurs, $L$ is large and has two credits.
By Lemma~\ref{lem:shortcutpath}, $D$ has a shortcut path and an
external matching. Both external endpoints belong to its unique
neighbor $L$, and they are distinct. Replacing $D$ by this path
and adding the matching gives a 2VC component and one net extra
edge. Thus
\[
 \cost_V(S')-\cost_V(S)=1-\cre_V(D)<0.
\]
The new component has more than six vertices, old complex blocks
are unchanged, and no 4-cycle component is created. The invariant
is preserved.
\end{proof}
If all components are large, we apply the following lemma.
\begin{lemma}
\cite[Lemma 2.21]{BGJ}
\label{lem:vc-final-gluing}
Let $S$ be a canonical cover in a structured instance, all of whose
components are large and 2VC. In polynomial time one can construct
a 2VC spanning subgraph $F$ with
\[
 |F|+2\le |S|+2\comp(S).
\]
\end{lemma}
\begin{proof}
The cited gluing lemma assigns two credits to each component and
merges components without increasing this cost. Thus its initial
cost is $|S|+2\comp(S)$ and its final cost is $|F|+2$.
\end{proof}

\begin{lemma}\label{lem:no6_onead}
Suppose $S$ satisfies the invariant and is not 2VC. If every
component is 2VC, there is no 6-cycle component, and every 4- or
5-cycle component has one neighbor, a successful exchange can be
computed in polynomial time.
Specifically, the output $S'$ preserves the augmentation invariant,
including the persistent component and $n_4(S')\le n_4(S)$, and
\[
 \cost_V(S')\le\cost_V(S),\qquad
 \phi_V(S')<\phi_V(S).
\]
If the cost is unchanged, either $\comp$ decreases, or $\comp$
is unchanged and $\bl+\br$ decreases.
\end{lemma}
\begin{proof}
If a 4- or 5-cycle remains, apply Lemma~\ref{lem:vc-local-small}.
Otherwise all components are large and 2VC; apply
Lemma~\ref{lem:vc-final-gluing} and set $S'=F$. Its cost does
not increase, and its number of components strictly decreases.
The final graph is 2VC on the full vertex set, so it satisfies
the invariant and has no 4-cycle component.
\end{proof}

\subsection{Case 2: cut-vertex covering when small cycles have one neighbor}
\label{sec:BridgeCovering}
Throughout this case, every 4- or 5-cycle component has exactly
one neighboring component. Before studying a complex component,
we handle the possibility that such a small cycle has a 2VC neighbor.

\begin{lemma}\label{lem:vc-case-two}
Suppose $S$ satisfies the invariant, has no 6-cycle component,
and every 4- or 5-cycle component has exactly one neighboring
component. If a complex component
exists, a successful exchange can be found in polynomial time.
Specifically, the output $S'$ preserves the augmentation invariant,
including the persistent component and $n_4(S')\le n_4(S)$, and
\[
 \cost_V(S')\le\cost_V(S),\qquad
 \phi_V(S')<\phi_V(S).
\]
If the cost is unchanged, either $\comp$ decreases, or $\comp$
is unchanged and $\bl+\br$ decreases.
\end{lemma}
\begin{proof}
If a small cycle has a 2VC neighbor, apply
Lemma~\ref{lem:vc-local-small}. Otherwise every small cycle has
exactly one neighbor and that neighbor is complex. Apply
Lemma~\ref{lem:cut-vertex-covering}, proved below.
\end{proof}

In this subsection, we describe the cut-vertex-covering procedure for a
complex component \(C\) of \(S\). Fix either of the two credit assignments from Section~\ref{sec:credit}. Throughout this subsection, we assume
that \(S\) contains no 6-cycle component and that every small component
is adjacent to exactly one other component of \(S\), which is a
complex component.

An exchange \emph{covers a bridge} if that selected edge is deleted
or ceases to be a bridge. It \emph{merges blocks} when two or more
old blocks become contained in one block of the resulting graph.
We account for the new block credits explicitly in each exchange;
the credit of a block is not automatically released merely because
an exchange touches a vertex of that block.

We use the 2VC block tree $T_C$ from
Definition~\ref{def:block-tree}. In particular, its nodes represent
2VC blocks, bridges, or cut vertices; this is different from the
bridge tree used for 2ECSS.

For a path $P$ in $T_C$, a \emph{branch at} a node $a\in V(P)$
consists of an edge from $a$ to a component of $T_C-V(P)$,
together with that component. References to a branch in $C$
mean its expansion into the corresponding blocks, bridges,
and cut vertices. Its intersection with $P$ is only the node $a$.

Let \(B\) be a leaf block corresponding to an endpoint of a longest
path in \(T_C\), and let \(v_0\) be the unique cut vertex through which
\(B\) is attached to the remainder of \(C\).

We use paths through other components of \(S\) as virtual edges between
vertices of \(C\). They are represented by Definition~\ref{def:pseudo-edge}.

A pseudo-edge can be inserted into \(S\) by adding its \(k\) external
edges. Since every internal component is already connected, these
edges act as a connection between the two endpoints in \(C\).

We use Definition~\ref{def:chain-sequence}, with $u_0\in V(B)\setminus\{v_0\}$, to cover cut vertices along a path of the block tree.

Given a chain sequence \(\mathcal R\), let \(E(\rho_i)\) denote the
external edges of \(\rho_i\). The corresponding exchange is
\begin{equation}
\label{eq:chain-exchange}
S_{\mathcal R}:=
\left(
S\cup\bigcup_{i=1}^k E(\rho_i)
\right)
\setminus
\bigcup_{i=1}^{k-1}\{ u_iv_i\}.
\end{equation}
If the internal components of the pseudo-edges are pairwise disjoint,
then this exchange merges all components used by the chain. Moreover,
the new connections cover \(B\) and every bridge and block on the
supporting path.

For the cost analysis, we normalize chains as in the 2ECSS
bridge-covering argument of Section~\ref{sec:ecss-bridge-covering};
see Claim~\ref{clm:ecss-normalize}. Both normalizations remove
repeated internal components. For 2VCSS, we additionally require
distinct entry and exit vertices in every internal small component,
as specified below.

\begin{definition}[Normalized chain sequence]
\label{def:normalized-chain}
A chain sequence is \emph{normalized} if:

\begin{enumerate}
    \item No component of \(S\) is an internal component of two
    different pseudo-edges in the sequence; and

    \item whenever a small component \(C'\) is internal to a
    pseudo-edge, the two external edges through which the
    pseudo-edge enters and leaves \(C'\) have distinct endpoints
    in \(C'\).
\end{enumerate}

\end{definition}

In other words, every internal component occurs at most once, and the
two edges used at a small component form a matching on that component.
Recall that such a small component is adjacent to exactly one
component of \(S\); whenever it occurs in a chain for \(C\), that
unique adjacent component is \(C\).

\begin{claim}
\label{clm:IntersectionChain2VCSS}
Given a $(B,z)$-chain sequence $\mathcal R$, one can in polynomial
time either construct a successful exchange, or construct a
normalized $(B,z)$-chain sequence $\mathcal R'$.
\end{claim}

The proof is deferred to Appendix~\ref{app:vc-chain-normalization}.

\begin{claim}
\label{claim:bridgeCoveringReachPath}
Let \(\mathcal R\) be a normalized chain sequence, and suppose its
supporting path contains either a non-bridge edge or at least five
bridges. Then the exchange in~\eqref{eq:chain-exchange} produces a
2-edge-cover \(S'\) satisfying
\(        \cost_V(S')\le\cost_V(S).
   \)
The output preserves the augmentation invariant and satisfies
$\phi_V(S')<\phi_V(S)$. More precisely, if neither cost nor the
component count decreases, the covered blocks and bridges give
$\bl(S')+\br(S')<\bl(S)+\br(S)$.
\end{claim}

\begin{proof}
The portion of the supporting path covered by the chain releases
at least one unit of credit, as a non-bridge edge allows us to release
a block credit, whereas five bridges release
\(        5\cdot\frac15=1
   \)
unit of bridge credit.

Suppose that the chain uses \(t\) internal components. Since the
chain is normalized, these components are pairwise distinct. If the
chain contains \(k\) pseudo-edges, their union contains \(t+k\)
external edges, and the exchange removes \(k-1\) edges of the
supporting path. Thus, the net increase in the number of selected
edges is \(t+1\). Merging the \(t\) internal components with \(C\)
releases at least \(t\) units of component credit. Here, if an
internal component is small, we use the standing assumption that it
is adjacent only to \(C\), so it is indeed merged by the exchange.
Together with the one unit released from the supporting path,
\[
    \cost_V(S')-\cost_V(S)
    \le (t+1)-t-1=0.
\]

The old components involved in the construction are joined, not
split. If an internal component is used, the component count
decreases. Otherwise, the covering operation merges blocks or
eliminates bridges, so $\bl+\br$ strictly decreases. The new blocks
contain the covered old blocks, and any replaced small cycle is
absorbed as described above. Thus the augmentation invariant is
preserved and the displayed cost bound implies
$\phi_V(S')<\phi_V(S)$.
\end{proof}

\begin{claim}
\label{clm:2VCSSRemoval}
Let \(e\) be a bridge of a complex component \(C\). Suppose that
both components of \(C-e\) are 2-edge-covers. Then
\(        S':=S\setminus\{e\}
   \)
is a 2-edge-cover satisfying
\(        \cost_V(S')\le\cost_V(S)-\frac15.
   \)
The output preserves the augmentation invariant and has
$\phi_V(S')<\phi_V(S)$ by its first coordinate, even though
$\comp(S')=\comp(S)+1$.
\end{claim}

\begin{proof}
Removing $e$ decreases the edge count by one and splits $C$ into
two components. Their blocks are exactly the old blocks on their
respective sides, and each side contains a block because its
minimum degree is at least two. The operation adds at most one
component credit and releases the bridge credit of $e$. Hence
\[
 \cost_V(S')-\cost_V(S)\le-1+1-\frac15=-\frac15.
\]
A new component that is itself 2VC is charged by its type: a
6-cycle receives $6\lambda\le2$, a 7-cycle receives two, and
any other 2VC component also receives two. Thus the displayed
upper bound covers these cases as well.
Every old block has at least six vertices, so neither side can
be a 4- or 5-cycle. The old blocks are unchanged, a persistent
component remains, and no new 4-cycle component appears.
Consequently the exchange is successful even though the number
of components increases.
\end{proof}

We use the following two-chain exchange in the branching
configuration below. Its hypotheses specify the two length-two
paths to the branching vertex; the union of the supporting paths,
rather than the path between the leaf blocks, supplies the bridge
credits.
\begin{claim}
\label{claim:two-chain-exchange}
Let $B,B'$ be distinct leaf blocks of a complex component $C$,
with attachment vertices $v,v'$. Suppose that
$vaw$ and $v'a'w$ are paths of bridges whose only common vertex
is $w$, with their other vertices outside the two blocks except
for $v,v'$. Let $T$ be a nonempty path of bridges starting at $w$
and otherwise disjoint from these two paths and blocks.
Suppose that normalized chains $\mathcal R,\mathcal R'$ start
in $B\setminus\{v\}$ and $B'\setminus\{v'\}$ and have supporting
paths
\[
 Q=vaw+T[w,u],\qquad Q'=v'a'w+T[w,u'],
 \qquad u,u'\in V(T)\setminus\{w\}.
\]
The endpoints $u,u'$ may coincide. Define the edge set
\[
 P:=E(Q)\cup E(Q').
\]
The paths share an edge, and $|P|\ge5$.
One can find
in polynomial time a successful exchange $S'$ preserving the
augmentation invariant and satisfying
$\cost_V(S')\le\cost_V(S)$ and $\phi_V(S')<\phi_V(S)$.
\end{claim}
\begin{proof}
\emph{Choosing the prefixes.}
If either supporting path has at least five bridges, apply
Claim~\ref{claim:bridgeCoveringReachPath}. Otherwise, choose a prefix of
each chain at its first terminal vertex strictly beyond $w$ on
$T$. Such a vertex exists because the original endpoint lies
beyond $w$. Let the retained prefixes have $k,k'$ pseudo-edges
and supporting paths $\overline Q,\overline Q'$. Put
\[
 \overline P:=E(\overline Q)\cup E(\overline Q').
\]
Both prefixes still traverse the four bridges in $vaw$ and
$v'a'w$ and share the first edge of $T$. Thus
$|\overline P|\ge5$.

For the first prefix, write its successive terminal vertices as
$z_1,\ldots,z_k$, and let $p_i$ immediately precede $z_i$ on
$\overline Q$. Its added and deleted edge sets are
\[
 F^+=\bigcup_{i=1}^{k}E(\rho_i),\qquad
 F^-=\{p_i z_i:1\le i<k\}.
\]
Define $F^{\prime+},F^{\prime-}$ similarly.
Every nonterminal $z_i$ lies on $vaw$, so
$F^-\subseteq E(vaw)$; likewise,
$F^{\prime-}\subseteq E(v'a'w)$.
In particular, the deletion sets are disjoint, and neither deletes
an edge of $T$. Taking these prefixes preserves normalization.

\medskip\noindent
\emph{A common internal component.}
Suppose that the prefixes share an internal component $D$.
Follow the first prefix up to its first selected occurrence of
$D$, and return along a prefix of the second chain in reverse.
The two partial pseudo-edges meeting $D$ are joined through $D$.
Their endpoints in $C$ lie on the two length-two paths, before
$w$: each is either the initial vertex in its leaf block or the
predecessor of a nonterminal chain vertex.
The remaining pseudo-edges are those preceding this occurrence
in the first chain and those preceding it in the second chain,
in reverse order.

This gives a chain from $B$ to the initial vertex of the second
chain in $B'\setminus\{v'\}$. To check the chain condition, use
the supporting path $vaw a'v'$ followed by a path in $B'$ to that
vertex. On the reversed portion, the roles of $z'_i$ and $p'_i$
are interchanged: $z'_i$ is the predecessor of $p'_i$ in this
orientation. All supporting edges before the last chain vertex
are bridges. Repeated internal components can be removed by
joining at their first and last occurrences, as in
Claim~\ref{clm:ecss-normalize}.
Apply Claim~\ref{clm:IntersectionChain2VCSS} to enforce the
distinct-entry-and-exit condition for small internal components.
It either returns a successful exchange or a normalized chain
with the same endpoints. The supporting path of the latter
enters $B'$ and therefore contains a non-bridge edge.
Claim~\ref{claim:bridgeCoveringReachPath} gives a successful
exchange in this case.

\medskip\noindent
\emph{Disjoint internal components.}
We may now assume that the internal components of the two
prefixes are pairwise distinct. Set
\[
 S'=(S\setminus(F^-\cup F^{\prime-}))
       \cup F^+\cup F^{\prime+}.
\]
Let $t$ be their total number of internal components. The
prefixes add $t+k+k'$ external edges and delete
$(k-1)+(k'-1)$ distinct bridges. Hence
\[
 |S'|-|S|=t+2.
\]

For either prefix separately, its pseudo-edge paths and retained
supporting edges form a cycle through its starting block.
This follows by traversing the supporting edges and pseudo-edge
paths alternately across each deleted bridge; the two endpoints
in the starting block are distinct. The two resulting cycles
share the first edge of $T$, which is retained by both exchanges.
Their union is therefore 2VC. In particular, one new block
contains $B,B'$ and every retained edge of $\overline P$.
Every edge of $\overline P$ is thus either deleted or no longer
a bridge. All vertices on these paths retain degree at least two.

As in Claim~\ref{claim:bridgeCoveringReachPath}, the $t$ internal
components release at least $t$ credits after retaining credits
for blocks outside the new block. A small internal component
has $C$ as its unique neighboring component; normalization gives
distinct entry and exit vertices, so it is absorbed into the
new block. The two starting blocks release two block credits,
and the new block needs one. Therefore
\[
 \cost_V(S')-\cost_V(S)
 \le (t+2)-t+1-2-\frac{|\overline P|}{5}
 \le0.
\]
No old component is split. The new block contains both old leaf
blocks and hence has at least six vertices; other retained blocks
keep their vertex sets. No 4-cycle component is created, and the
component containing $B,B'$ satisfies the persistence condition.
Thus the augmentation invariant is preserved.
If $t>0$, the number of components decreases. If $t=0$, the
two starting blocks merge and at least five bridges disappear,
so $\bl+\br$ decreases. Consequently $\phi_V$ strictly decreases
even at equality in the cost bound. Selecting the prefixes, joining the specified pseudo-edge portions,
and normalizing the resulting chains all take polynomial time.
\end{proof}

\medskip

We use the pseudo-edge graph and Lemma~\ref{lem:3matchingVCSSBridgeCovering} from Section~\ref{sec:shared-framework}.

\begin{claim}\label{claim:blockAdjacentCutVertex}
Suppose that \(C\) has a cut vertex \(v\) that is not incident to a
bridge of \(C\). Then one can construct a 2-edge-cover \(S'\) that
merges at least two blocks incident to \(v\) and satisfies
\[
    \cost_V(S')\le\cost_V(S).
\]
The output preserves the augmentation invariant and satisfies
$\phi_V(S')<\phi_V(S)$. More precisely, if neither cost nor the
component count decreases, the covered blocks and bridges give
$\bl(S')+\br(S')<\bl(S)+\br(S)$.
\end{claim}

\begin{proof}
Since \(v\) is a cut vertex not incident to a bridge, it belongs to
at least two distinct blocks. Let \(V_1\) and \(V_2\) be the unions
of two nonempty collections of components of \(C-v\); there is no
edge of \(C-v\) between \(V_1\) and \(V_2\).

By Lemma~\ref{lem:3matchingVCSSBridgeCovering} and the 3-matching
property, \(H_C\) contains a pseudo-edge
\[
    x\mathrel{\overset{\rho}{\longleftrightarrow}}y,
    \qquad x\in V_1,\quad y\in V_2,
\]
that avoids \(v\). Adding the external edges of \(\rho\) creates a
cycle through \(v\) and therefore covers the two blocks incident
with \(v\).

Suppose first that \(\rho\) has a small internal component \(C'\).
By the standing assumption of this section, \(C'\) is adjacent to
exactly one component of \(S\), necessarily \(C\).

Replacing \(C'\) by the corresponding shortcut path gives
\[
    \cost_V(S')-\cost_V(S)
    \le 2-1-\frac65<0.
\]

Otherwise, let \(k\ge0\) be the number of large internal components
of \(\rho\). The pseudo-edge adds \(k+1\) external edges, merging the
\(k\) internal components with \(C\), and covering \(v\) releases
one block credit. Hence
\[
    \cost_V(S')-\cost_V(S)
    \le (k+1)-k-1=0.
\]
The old components involved in the construction are joined, not
split. If an internal component is used, the component count
decreases. Otherwise, the covering operation merges blocks or
eliminates bridges, so $\bl+\br$ strictly decreases. The new blocks
contain the covered old blocks, and any replaced small cycle is
absorbed as described above. Thus the augmentation invariant is
preserved and the displayed cost bound implies
$\phi_V(S')<\phi_V(S)$.
\end{proof}

\subsubsection{The cut-vertex-covering argument}
\label{subsec:cut-vertex-covering-proof}

We now establish a successful exchange in the remaining configuration
of Case 2, with the invariant and potential from
Section~\ref{sec:vc-framework}.

If $\rho$ is a pseudo-edge, we use \(E(\rho)\) for its external
edges. Accordingly, expressions such as \(S\cup E(\rho)\) always add
ordinary edges, not the pseudo-edge itself.

\begin{lemma}
\label{lem:cut-vertex-covering}
Let $C$ be a
complex component of $S$. Suppose that $S$ contains no 6-cycle
component and that every small component is adjacent to exactly one
component of $S$, which is complex. Then one can compute in
polynomial time a 2-edge-cover \(S'\) satisfying the invariant and
\[
    \phi_V(S')<\phi_V(S).
\]
In particular, $\cost_V(S')\le\cost_V(S)$ and $n_4(S')\le n_4(S)$.
If the cost is unchanged, either the component count decreases,
or it is unchanged and $\bl(S')+\br(S')<\bl(S)+\br(S)$.
%A strict cost decrease is allowed to increase the component count.
\end{lemma}

\begin{proof}
Let
\[
    \mathcal P=B,v_0,D_1,v_1,D_2,v_2,\ldots
\]
be a longest path of the block tree \(T_C\), where $B$ is a leaf
block and \(v_0\) is its unique cut vertex. Here, each \(D_i\) is
either a block node or a bridge node. Let
\[
    V_R:=\{z\in V(C)\setminus V(B):
    \text{there exists a normalized $(B,z)$-chain sequence}\}.
\]
Whenever a chain sequence is used below, we first normalize it using
Claim~\ref{clm:IntersectionChain2VCSS}. If that claim directly
produces a non-increasing exchange, the exchange merges components or
covers a block or bridge and is therefore successful. Hence, we may
assume throughout that every chain under consideration is normalized.

We first record two immediate reductions. If \(D_1\) is a block, then
\(v_0\) is a cut vertex of \(C\) not incident to a bridge. In this
case, Claim~\ref{claim:blockAdjacentCutVertex} gives a successful
exchange. Consequently, \(D_1\) is the bridge \(v_0v_1\).

If \(d_C(v_1)\ge 3\), then deleting \(v_0v_1\) leaves both endpoints
with degree at least two. Consequently, both components of
\(C-v_0v_1\) are 2-edge-covers. Thus,
Claim~\ref{clm:2VCSSRemoval} applies and strictly decreases the cost.
We may therefore assume that
\begin{equation}
\label{eq:first-two-bridges}
    d_C(v_1)=2.
\end{equation}
This means, $D_2$ is also the bridge \(v_1v_2\).

By Lemma~\ref{lem:3matchingVCSSBridgeCovering}, the pseudo-edge graph
\(H_C\) has no non-trivial 2-vertex cut. In particular,
\(B\setminus\{v_0\}\) has pseudo-edges to at least two vertices of
\(V(C)\setminus V(B)\). Hence,
\begin{equation}
\label{eq:two-reachable-vertices}
    \bigl|V_R\setminus\{v_0\}\bigr|\ge 2.
\end{equation}

\paragraph{Chains leaving the longest path.}
Suppose there is a \((B,t)\) chain $\mathcal{R}$ such that \(t\notin V(\mathcal P)\) (i.e., $t\notin V(B)\cup V(D_1) \cup V(D_2) \cup \cdots $). Let \(Q\) be the
\(v_0\)-\(t\) path in \(C\). If \(Q\) contains a non-bridge edge or
at least five bridges, then
Claim~\ref{claim:bridgeCoveringReachPath} gives a successful exchange.
We may therefore assume that every edge of \(Q\) is a bridge and that
\(
    |E(Q)|\le 4.
\)

Write
\(
    Q=v_0v_1\cdots v_i u_1\cdots u_j=t,
\)
where \(v_0,\ldots,v_i\) are precisely the vertices of
\(\mathcal P\) that belong to \(Q\). Thus, \(i+j\le 4\). The only
cases not already covered by the preceding claims are
\[
    (i,j)=(3,1)
    \qquad\text{and}\qquad
    i=2,\quad j\in\{1,2\}.
\]

\medskip
\noindent
\emph{Case \(i=3\) and \(j=1\).}
If \(d_C(u_1)\ge 3\), then deleting the bridge \(v_3u_1\) allows us
to apply Claim~\ref{clm:2VCSSRemoval}. Hence, we may assume that
\(d_C(u_1)=2\). Let \(u_1u_2\) be the other bridge incident with
\(u_1\).

Suppose first that \(u_2\) is incident with another bridge
\(u_2u_3\). The same deletion argument implies that
\(d_C(u_2)=2\). Let \(B'\) be a leaf block in the component of
\(C-u_2u_3\) containing \(u_3\). Such a leaf block exists because
\(\mathcal P\) was chosen to be a longest path of \(T_C\).

Suppose that \(B'\setminus\{u_3\}\) has a pseudo-edge \(\rho'\)
leaving
\(
    V(C)\setminus\bigl( B'\cup\{u_1,u_2,u_3\}\bigr).
\)
$S':=S(\mathcal{R})\cup E(\rho')$

merges the relevant parts of \(C\), covers a block, and releases the
credit of the leaf block \(B'\). Therefore,
\[
    \cost_V(S')-\cost_V(S)
    \le 2-1-\frac{6}{5}<0.
\]

Otherwise, Lemma~\ref{lem:3matchingVCSSBridgeCovering} supplies three
pseudo-edges from \(B'\setminus\{u_3\}\) to
\(\{u_1,u_2,u_3\}\), which we denote by
\(\rho_1,\rho_2,\rho_3\), respectively. The same lemma also provides
a pseudo-edge \(\sigma\) from \(u_3\) to a vertex outside
\[
    B'\cup\{u_1,u_2\}.
\]
Set
\[
    S':=\bigl(S(\mathcal{R})\setminus\{u_2u_3\}\bigr)
    \cup E(\sigma)\cup E(\rho_2).
\]
The resulting edge set is a 2-edge-cover. The exchange  releases one block credit together with the credit
of the 6 bridges in $v_0$-$u_3$ path in $C$. Hence,
\[
    \cost_V(S')-\cost_V(S)
    \le 3-1-1-\frac{6}{5}<0.
\]

Suppose instead that \(u_2\) is incident with no bridge other than
\(u_1u_2\). Let \(B'_1,\ldots,B'_k\) be the leaf blocks containing
\(u_2\). Combining \(\rho\) with a pseudo-edge from
\(
    \left(\bigcup_{\ell=1}^{k}V(B'_\ell)\right)\setminus\{u_2\}
\)
to \(V(C)\setminus \left(\bigcup_{\ell=1}^{k}V(B'_\ell)\cup\{u_1\}\right)
\) covers either at least five bridges or
blocks with total credit at least one. Therefore,
\[
    \cost_V(S')-\cost_V(S)
    \le 2-1-\frac{5}{5}
    =0.
\]
If equality holds, at least one block or bridge is eliminated.
Consequently,
\[
    \bl(S')+\br(S')<\bl(S)+\br(S),
\]
and the exchange is successful.

\medskip
\noindent
\emph{Case \(i=2\).}
Again, Claim~\ref{clm:2VCSSRemoval} implies that
\(d_C(u_1)=2\). Let \(u_2\) be the neighbor of \(u_1\) distinct from
\(v_2\), and let \(B'\) be a leaf block at the end of this branch.

Suppose that \(B'\setminus\{u_2\}\) has a pseudo-edge \(\rho'\)
reaching a vertex outside
\[
    B'\cup\{v_0,v_1,v_2,u_1,u_2\}.
\]
If \(\mathcal{R}\) and \(\rho'\) are internally disjoint, their simultaneous
exchange covers at least five bridges. Therefore,
\[
    \cost_V(S')-\cost_V(S)
    \le 2-1-\frac{5}{5}
    =0.
\]
At equality, the exchange eliminates at least one bridge, so the
third coordinate of \(\phi_V\) decreases.

If \(\mathcal{R}\) and \(\rho'\) are not internally disjoint, a component
common to the two pseudo-edges yields a chain sequence from \(B\) to
\(B'\). In this case,
Claim~\ref{claim:bridgeCoveringReachPath} gives a successful exchange.

If \(j=1\), choose a pseudo-edge \(\rho'\) from
\(B'\setminus\{u_2\}\) to
\[
    C\setminus\bigl(B'\cup\{u_1,u_2\}\bigr),
\]
and set
\[
    S':=
    \bigl(S(\mathcal{R})\setminus\{v_2u_1\}\bigr)
    \cup E(\rho').
\]
The exchange deletes one selected edge and covers a block and at
least two bridges. Therefore,
\[
    \cost_V(S')-\cost_V(S)
    \le 2-1-1-\frac{2}{5}<0.
\]

It remains to consider \(j=2\). If a pseudo-edge joins
\(B'\setminus\{u_2\}\) to \(v_1\), the preceding \(j=1\) exchange applies after reversing the
roles of the two branches. Hence,
Lemma~\ref{lem:3matchingVCSSBridgeCovering} implies that
\(B'\setminus\{u_2\}\) has pseudo-edges to both \(v_0\) and \(v_2\).
Symmetrically, apart from its vertex incident to an edge outside the block,
the pseudo-edges from \(B\setminus\{v_0\}\) can end only at
\(v_2\) and \(u_2\).

Suppose that \(z\in\{u_1,v_1\}\) has a pseudo-edge \(\sigma\)
to a vertex outside
\(
    V(B)\cup V(B')\cup\{v_0,v_1,v_2,u_1,u_2\}.
\)
Adding \(S':=S(\mathcal{R})\cup E(\sigma)\setminus\{zv_2\}\). Consequently,
\[
    \cost_V(S')-\cost_V(S)
    \le 2-1-\frac{4}{5}-\frac{1}{5}
    =0.
\]
Moreover, at least four bridges are covered.
\[
    \bl(S')+\br(S')<\bl(S)+\br(S).
\]
Thus, the exchange is successful.
Consequently, in the only unresolved configuration,
\[
    N_{H_C}(u_1)\cup N_{H_C}(v_1)
    \subseteq\{v_0,v_2,u_2\}.
\]
The set \(\{v_0,v_2,u_2\}\) is then a special 3-vertex cut:
deleting it isolates the two internal path vertices and separates
the sides containing \(B\) and \(B'\). This contradicts the
preprocessing of \(G\).

We may therefore assume from now on that every chain from \(B\)
stays on \(\mathcal P\). By~\eqref{eq:two-reachable-vertices}, there
is a vertex \(v_i\in V_R\) with \(i>2\). By
Claim~\ref{claim:bridgeCoveringReachPath}, we may assume that
\(
    v_0v_1\cdots v_i
\)
is a path consisting entirely of bridges.

\paragraph{Branches at \(v_2\).}
Suppose that $v_2$ has a branch outside $\mathcal P$, beginning
with a bridge $v_2u_1$. The longest-path choice of $\mathcal P$
bounds this branch by the length of the prefix from $B$ to $v_2$.
If $u_1$ belongs to a block or has degree at least three, then
both endpoints of $v_2u_1$ have degree at least three, and
Claim~\ref{clm:2VCSSRemoval} applies. Otherwise $u_1$ is a
degree-two vertex. The longest-path bound then forces its next
vertex $u_2$ to be the attachment vertex of a leaf block $B'$.
Thus the two paths to $v_2$ are precisely
$v_0v_1v_2$ and $u_2u_1v_2$.

Replacing the first of these paths by the second gives another
longest block-tree path, now starting at $B'$. Apply the preceding
off-path cases with this starting block as well. Unless they already
give a successful exchange, pseudo-edges from either starting block
end on its respective longest path. We next justify that a chain from either block reaches past $v_2$.
Consider $B$ first. If a pseudo-edge from $B\setminus\{v_0\}$
already ends past $v_2$, it supplies such a chain. Otherwise,
after excluding the preceding off-path cases, its external
endpoints lie in $\{v_1,v_2\}$. Since $\{v_0,v_1\}$ is not a
non-trivial 2-vertex cut of $H_C$, there must be a pseudo-edge
from $B\setminus\{v_0\}$ to $v_2$. Furthermore,
$\{v_0,v_2\}$ is not such a cut. Applying this to the set
$(V(B)\setminus\{v_0\})\cup\{v_1\}$ shows that $v_1$ has a
pseudo-edge to a vertex outside $V(B)\cup\{v_1,v_2\}$.
Appending it to the first pseudo-edge gives a chain: $v_1$ is
the predecessor of $v_2$ on the supporting path. Unless an
earlier exchange applies, the new endpoint lies on $\mathcal P$
past $v_2$. The same argument with $B',u_2,u_1$ in place of
$B,v_0,v_1$ gives the other chain. Thus the terminal vertices
are $v_r,v_s$ with $r,s\ge3$.
Normalize them using Claim~\ref{clm:IntersectionChain2VCSS},
unless that claim already returns a successful exchange.
By Claim~\ref{claim:bridgeCoveringReachPath}, we may assume their
supporting paths consist entirely of bridges and have fewer than
five edges. Their endpoints therefore have $r,s\in\{3,4\}$.

The two supporting paths share $v_2v_3$. Their union contains
the five distinct bridges
\[
 v_0v_1,\quad v_1v_2,\quad v_2u_1,\quad u_1u_2,\quad v_2v_3.
\]
Apply Claim~\ref{claim:two-chain-exchange} with
$v=v_0$, $a=v_1$, $w=v_2$, $v'=u_2$, and $a'=u_1$.
Figure~\ref{fig:vc-two-chain-branch} illustrates the configuration.

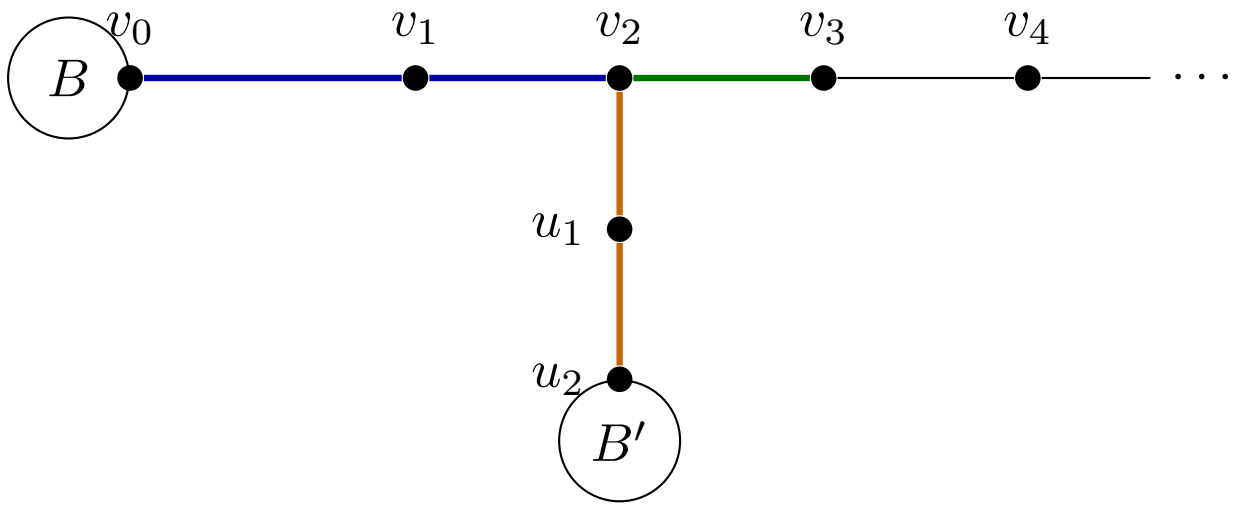
\begin{figure}[!htb]
\centering
\begin{tikzpicture}[x=1.35cm,y=1cm,
 block/.style={circle,draw,fill=white,minimum size=8mm,inner sep=0pt},
 vertex/.style={circle,fill=black,inner sep=1.7pt},
 every node/.style={font=\small}]
 \node[block] (B) at (-0.7,0) {$B$};
 \node[vertex,label=above:$v_0$] (v0) at (B.east) {};
 \node[vertex,label=above:$v_1$] (v1) at (1,0) {};
 \node[vertex,label=above:$v_2$] (v2) at (2,0) {};
 \node[vertex,label=above:$v_3$] (v3) at (3,0) {};
 \node[vertex,label=above:$v_4$] (v4) at (4,0) {};
 \node[vertex,label=left:$u_1$] (u1) at (2,-1) {};
 \node[block] (Bp) at (2,-2.4) {$B'$};
 \node[vertex,label=left:$u_2$] (u2) at (Bp.north) {};
 \draw[very thick,blue!65!black] (v0)--(v1)--(v2);
 \draw[very thick,orange!80!black] (u2)--(u1)--(v2);
 \draw[very thick,green!45!black] (v2)--(v3);
 \draw[thin] (v3)--(v4)--(4.6,0);
 \node[right] at (4.6,0) {$\cdots$};
\end{tikzpicture}
\caption{The two length-two paths from the leaf-block attachment
vertices meet at $v_2$. Both supporting paths continue through
$v_2v_3$ toward their endpoints $v_r,v_s$, with $r,s\in\{3,4\}$.
The five highlighted edges are distinct bridges in their union.
The edge $v_3v_4$ is included when an endpoint is $v_4$.
The attachment vertices $v_0$ and $u_2$ lie on the boundaries
of $B$ and $B'$, respectively. Pseudo-edges are omitted.}
\label{fig:vc-two-chain-branch}
\end{figure}

Suppose instead that the branch begins with a block \(B'\). If
\(B'\setminus\{v_2\}\) reaches \(v_1\) through a pseudo-edge
\(\rho'\), let \(\mathcal{R}\) be a chain sequence from
\(B\setminus\{v_0\}\) to a vertex outside
\(B\cup\{v_0,v_1\}\). Then
\(
    S':=
    \bigl(S(\mathcal{R})\setminus\{v_1v_2\}\bigr)
    \cup E(\rho')
\)
is a 2-edge-cover, and
\[
    \cost_V(S')-\cost_V(S)
    \le 2-1-1-\frac{2}{5}<0.
\]

If a pseudo-edge joins \(B'\) to \(v_3\), the symmetric exchange deletes
\(v_2v_3\). If either \(B\) or \(B'\) has a pseudo-edge to a vertex outside the
five-vertex local configuration, the two corresponding pseudo-edges
cover at least five bridges and give
\[
    \cost_V(S')-\cost_V(S)
    \le 2-1-\frac{5}{5}
    =0.
\]
In the equality case, the number of blocks and bridges decreases, so
the exchange is successful. Otherwise, the three vertices through
which the two sides attach form a special 3-vertex cut, again
contradicting preprocessing.

Thus, after excluding successful exchanges and special 3-vertex
cuts, we may assume that
\begin{equation}
\label{eq:four-bridge-path}
    v_0v_1v_2v_3v_4
    \quad\text{is a path consisting of four bridges.}
\end{equation}
Moreover, \(B\setminus\{v_0\}\) has a chain to \(v_4\). Indeed, the
absence of a non-trivial 2-vertex cut in \(H_C\) gives a chain from
\(B\) to a vertex outside \(\{v_0,v_1,v_2,v_3\}\). If this vertex is
not \(v_4\), or if \(v_3v_4\) is not a bridge, then
Claim~\ref{claim:bridgeCoveringReachPath} already gives a successful
exchange.

\paragraph{The final five-vertex configuration.}
Let \(V_3\) consist of \(v_3\) and all vertices in branches attached
at \(v_3\), and put
\(
    V':=
    V(C)\setminus
    \bigl(V(B)\cup V_3\cup\{v_0,v_1,v_2,v_3,v_4\}\bigr).
\)
Let \(V_R'\) be the set of vertices in $\bigl(V(B)\cup V_3\cup\{v_0,v_1,v_2,v_3,v_4\}\bigr)$ reachable from \(V'\) through
pseudo-edges. If there is a pseudo-edge \(\sigma\) from \(V'\) to
\(V_3\), $S':=(S\setminus \{v_3v_4\})\cup E(\rho_4) \cup E(\sigma)$. This gives
\[
    \cost_V(S')-\cost_V(S)
    \le 2-1-\frac{5}{5}
    =0,
\]
while satisfying
\(
    \bl(S')+\br(S')<\bl(S)+\br(S).
\)
Thus, the exchange is successful.

We may therefore assume that no such pseudo-edge exists. Since
\(H_C\) has no non-trivial 2-vertex cut,
\[
    |V_R|\ge3
    \qquad\text{and}\qquad
    |V_R'|\ge3.
\]
If $v_i\in V_R$ and $v_{i-1}\in V'_R$, then this leads to a chain of size two, whose support path satisfies Lemma~\ref{claim:bridgeCoveringReachPath}.

If either set has more than three vertices or contains a vertex
outside \(\{v_0,\ldots,v_4\}\), the resulting chain covers a
non-bridge or at least five bridges. Hence,
Claim~\ref{claim:bridgeCoveringReachPath} applies. Up to symmetry, the
only remaining possibilities are
\begin{align}
\text{\rm(I)}\quad
&V_R=V_R'=\{v_0,v_2,v_4\};
\label{eq:pattern-I}\\
\text{\rm(II)}\quad
&V_R=\{v_0,v_3,v_4\},
\qquad
V_R'=\{v_0,v_1,v_4\}.
\label{eq:pattern-II}
\end{align}

In Pattern~\eqref{eq:pattern-I}, suppose first that
\[
    V_3\setminus\{v_3\}\ne\emptyset.
\]
If a vertex \(q\in V_3\setminus\{v_3\}\) has a pseudo-edge
\(\rho_{qz}\) to a vertex \(z\in\{v_2,v_4\}\), then
\[
    S':=
    \bigl(S\setminus\{zv_3\}\bigr)
    \cup E(\rho_4)\cup E(\rho_{qz})
\]
satisfies
\[
    \cost_V(S')-\cost_V(S)
    \le 2-1-\frac{4}{5}-\frac{1}{5}
    =0.
\]
At equality, the exchange eliminates at least one bridge, so the
third coordinate of \(\phi_V\) decreases.

Otherwise, since \(\{v_0,v_3\}\) is not a non-trivial 2-vertex cut,
there is a pseudo-edge \(\sigma\) from a vertex
\(x\in V_3\setminus\{v_3\}\) to $v_1$. However, as $v_2\in V_R$, this means $x\in V_R$, a contradiction!

If \(V_3=\{v_3\}\), then \(\{v_0,v_2,v_4\}\) is a special
3-vertex cut, a contradiction.

It remains to consider Pattern~\eqref{eq:pattern-II}. Let
\(\rho_3\) and \(\rho_4\) be pseudo-edges from
\(B\setminus\{v_0\}\) to \(v_3\) and \(v_4\), respectively. The
definition of \(V_R'\), together with the absence of a non-trivial
2-vertex cut, provides a pseudo-edge \(\sigma\) from \(v_1\) to a
vertex \(z\in
    V(B)\cup V_3\cup\{v_0,v_1,v_2,v_3,v_4\}.
\)
If \(\rho_3\) and \(\rho_4\) have no common internal component and start at distinct vertices of \(V(B)\setminus\{v_0\}\),
set
\[
    S':=
    \bigl(S\setminus\{v_0v_1,v_3v_4\}\bigr)
    \cup E(\rho_3)\cup E(\rho_4)\cup E(\sigma).
\]
The net increase in the number of selected edges is at most one,
whereas the exchange decrease bridges by either five or decreases the number of blocks by one. Hence,
\[
    \cost_V(S')-\cost_V(S)
    \le 1-\frac{5}{5}
    =0.
\]
Moreover,
\[
    (\comp(S'),\bl(S')+\br(S'))<(\comp(S),\bl(S)+\br(S)),
\]
so the exchange is successful.
The following claim gives a successful exchange when an internal
component of $\rho_4$ is entered and left at distinct vertices.
\begin{claim}
\label{claim:eIsReach}
If there is an internal component $C'$ in \(\rho_4\), such that \(E(\rho_4)\) is incident to two distinct vertices of $C'$ then
\(S\cup E(\rho_4)\) yields a successful exchange.
\end{claim}
\begin{proof}
After accounting for the released component credits, the exchange
increases the number of selected edges by one. On the other hand, the
four bridges of~\eqref{eq:four-bridge-path}, together with the
additional bridges or blocks covered by the exchange, release one unit of credit.
Therefore,
\[
    \cost_V(S')-\cost_V(S)
    \le 1-\frac{4}{5}-\frac{1}{5}
    =0.
\]
If equality holds, the number of connected components decrease by at least one.
Hence \(\phi_V(S')<\phi_V(S)\).
\end{proof}

It remains to show that intersections among these pseudo-edges can
always be eliminated or one can apply Claim~\ref{claim:eIsReach}. We do this via the following claims.

Figure~\ref{fig:vc-intersection-patterns} illustrates the hypotheses
of Claims~\ref{claim:IntersectAtB} and
\ref{claim:IntersectFromFirstComponentToB}.
\begin{figure}[!htb]
\centering
\begin{tikzpicture}[x=1cm,y=1cm,
 vertex/.style={circle,fill=black,inner sep=1.5pt},
 rhoa/.style={thick,blue!65!black},
 rhob/.style={thick,red!65!black,dashed},
 every node/.style={font=\small}]
\begin{scope}[yshift=0cm]
 \node[anchor=west] at (-0.85,2.5) {(a) Common initial vertex};
 \draw[gray] (0,0) circle (0.8);
 \node at (-0.35,-0.1) {$B$};
 \node[vertex,label=below right:$v_0$] (v0a) at (0.8,0) {};
 \node[vertex,label=below:$v_1$] (v1a) at (2.8,0) {};
 \node[vertex,label=below:$v_2$] (v2a) at (4.8,0) {};
 \node[vertex,label=below:$v_3$] (v3a) at (6.8,0) {};
 \node[vertex,label=below:$v_4$] (v4a) at (8.8,0) {};
 \draw (v0a)--(v1a)--(v2a)--(v3a)--(v4a);
 \node[vertex,label=left:$r$] (ra) at (0.1,0.4) {};
 \draw[rhoa] (ra) to[out=30,in=100] node[pos=0.5,below]{$\rho_3$} (v3a);
 \draw[rhob] (ra) .. controls (1.2,2.7) and (8.8,2.7) .. node[pos=0.55,above]{$\rho_4$} (v4a);
\end{scope}
\begin{scope}[yshift=-3.7cm]
 \node[anchor=west] at (-0.85,2.5) {(b) Same entry vertex in the first internal component};
 \draw[gray] (0,0) circle (0.8);
 \node at (-0.35,-0.1) {$B$};
 \node[vertex,label=below right:$v_0$] (v0b) at (0.8,0) {};
 \node[vertex,label=below:$v_1$] (v1b) at (2.8,0) {};
 \node[vertex,label=below:$v_2$] (v2b) at (4.8,0) {};
 \node[vertex,label=below:$v_3$] (v3b) at (6.8,0) {};
 \node[vertex,label=below:$v_4$] (v4b) at (8.8,0) {};
 \draw (v0b)--(v1b)--(v2b)--(v3b)--(v4b);
 \node[vertex] (rb) at (0.05,0.5) {};
 \node[vertex] (sb) at (0.4,0.25) {};
 \draw[gray] (3.6,1.4) circle (0.65);
 \node at (3.6,1.4) {$C'$};
 \node[vertex,label=below left:$x$] (xb) at (2.98,1.4) {};
 \node[vertex] (yb) at (4,1.77) {};
 \node[vertex] (zb) at (4,1.03) {};
 \draw[rhoa] (rb) to[out=50,in=160] node[above]{$\rho_3$} (xb);
 \draw[rhob] (sb) to[out=15,in=210] node[below]{$\rho_4$} (xb);
 \draw[rhoa] (xb) to[out=-60,in=200] (zb) to[out=0,in=100] (v3b);
 \draw[rhob] (xb) to[out=60,in=160] (yb) to[out=0,in=90] (v4b);
\end{scope}

\end{tikzpicture}
\caption{The configurations in
Claims~\ref{claim:IntersectAtB} and
\ref{claim:IntersectFromFirstComponentToB}, respectively.
In both panels, the black path is $v_0v_1v_2v_3v_4$, and $v_0$
is the rightmost vertex of $B$. The initial vertices of the
pseudo-edges belong to $V(B)\setminus\{v_0\}$.
Solid blue and dashed red traces represent $\rho_3$ and $\rho_4$;
they are not individual edges of $G$. In (a), their sole
intersection is the initial vertex $r$. In (b), they enter the
same first internal component at $x$ and are internally disjoint
after leaving it. No rerouting is shown.}
\label{fig:vc-intersection-patterns}
\end{figure}
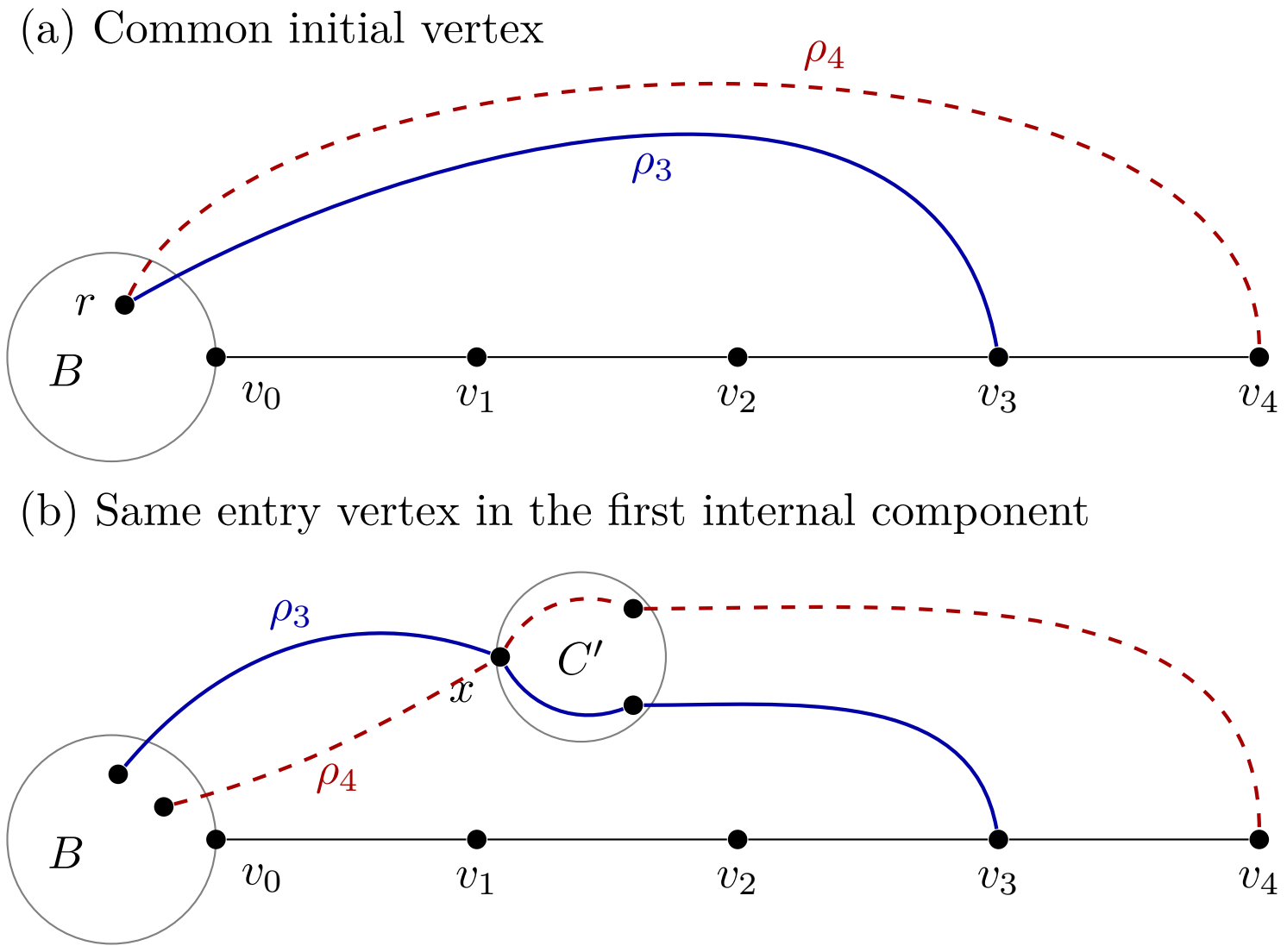

In the next two proofs, we follow a path \(P\) from \(B\) until
it first enters an internal component \(D\) of either \(\rho_3\)
or \(\rho_4\), regardless of the vertex at which it enters \(D\).
If no such component is met, we use all of \(P\).
In the portion of \(P\) used, we eliminate repeated visits to any
component of \(S\) other than \(C\) by joining the first entry
to the last exit within that component. This introduces no new
component. In particular, when we stop at \(D\), the portion
before \(D\) uses distinct components, none of which is internal
to either pseudo-edge. Only edges between successive components
are needed for the rerouting.

\begin{claim}
\label{claim:IntersectAtB}
Suppose that \(\rho_3\) and \(\rho_4\) have no common internal
component and start at the same vertex \(r\in V(B)\setminus\{v_0\}\).
Then we can reroute them, keeping their respective endpoints
\(v_3\) and \(v_4\), so that they have no common internal component
and start at distinct vertices of \(V(B)\setminus\{v_0\}\).
\end{claim}

\begin{proof}
Since \(\{r,v_0\}\) is not a non-trivial 2-vertex cut, there is
a path in \(G-\{r,v_0\}\) from \(V(B)\setminus\{r,v_0\}\) to
\(V(C)\setminus V(B)\). Choose a shortest such path \(P\).
Its internal vertices lie outside \(C\).

\smallskip\noindent
\emph{Case 1: \(P\) meets an internal component of either pseudo-edge.}
Let \(D\) be the first such component and let \(\rho_i\) be the
unique pseudo-edge among \(\rho_3,\rho_4\) that uses \(D\).
Follow \(P\) to \(D\), join its entry vertex to the exit vertex
of \(\rho_i\) inside \(D\), and follow the remainder of \(\rho_i\)
to \(v_i\). The new portion before \(D\) avoids all internal
components of both pseudo-edges, and the retained portion shares
none with the unchanged pseudo-edge. The new initial vertex is
different from \(r\).

\smallskip\noindent
\emph{Case 2: \(P\) meets no internal component of either pseudo-edge.}
Then \(P\) defines a pseudo-edge whose endpoint outside \(B\)
is \(v_i\) for some \(i\in\{3,4\}\) by
Pattern~\eqref{eq:pattern-II}. Replacing \(\rho_i\) by this
pseudo-edge gives the required pair.
\end{proof}

\begin{claim}
\label{claim:IntersectFromFirstComponentToB}
Suppose that \(\rho_3\) and \(\rho_4\) enter the same first internal
component \(C'\) at the same vertex \(x\) and have no other internal
component in common. Then either we can construct a successful
exchange or we can reroute them, keeping their respective endpoints
\(v_3\) and \(v_4\), so that they start in \(V(B)\setminus\{v_0\}\)
and have no common internal component.
\end{claim}

\begin{proof}
Unless Claim~\ref{claim:eIsReach} already gives a successful
exchange, \(\rho_4\) leaves \(C'\) at \(x\).
Since \(\{x,v_0\}\) is not a non-trivial 2-vertex cut, choose a
shortest path \(P\) in \(G-\{x,v_0\}\) from
\(V(B)\setminus\{v_0\}\) to \(V(C)\setminus V(B)\).
Its internal vertices lie outside \(C\).

\smallskip\noindent
\emph{Case 1: The first internal component met by \(P\) is \(C'\).}
Let \(y\) be the vertex at which \(P\) enters \(C'\).
Since \(P\) avoids \(x\), we have \(y\ne x\).
Follow \(P\) to \(y\), join \(y\) to \(x\) inside \(C'\), and
follow the remainder of \(\rho_4\) from \(x\) to \(v_4\).
The resulting pseudo-edge enters and leaves \(C'\) at distinct
vertices, so Claim~\ref{claim:eIsReach} gives a successful exchange.

\smallskip\noindent
\emph{Case 2: The first internal component met by \(P\) is \(D\ne C'\).}
Exactly one of the two pseudo-edges, say \(\rho_i\), uses \(D\).
As in Case~1 of Claim~\ref{claim:IntersectAtB}, follow \(P\) to
\(D\), join its entry vertex to the exit vertex of \(\rho_i\)
inside \(D\), and follow the remainder of \(\rho_i\) to \(v_i\).
This bypasses \(C'\), the only common internal component, and
introduces no new common internal component.

\smallskip\noindent
\emph{Case 3: \(P\) meets no internal component of either pseudo-edge.}
By Pattern~\eqref{eq:pattern-II}, the pseudo-edge defined by \(P\)
ends at \(v_3\) or \(v_4\). Replacing the corresponding pseudo-edge
by this one eliminates the common internal component \(C'\)
without introducing another.
\end{proof}

\begin{claim}
\label{claim:IntersectAtFirstComponent}
In polynomial time, one can either construct a successful exchange or
reroute $\rho_3$ and $\rho_4$, keeping their respective endpoints
$v_3$ and $v_4$, so that one of the following holds:
\begin{enumerate}
 \item they have no common internal component;
 \item their first internal component is the same component $C_1$,
       they enter $C_1$ at the same vertex, and they have no other
       internal component in common.
\end{enumerate}
Their initial vertices belong to $V(B)\setminus\{v_0\}$ and need
not be distinct.
\end{claim}

\begin{proof}
Let $C_1,\ldots,C_k$ be the internal components of $\rho_4$, in
order from its initial vertex $u\in V(B)\setminus\{v_0\}$.
If $k=0$, then $\rho_4$ is a single edge, and the first outcome
already holds. We may therefore assume $k\ge1$.
Unless Claim~\ref{claim:eIsReach} applies, $\rho_4$ enters and
leaves each $C_i$ at the same vertex $x_i$. In particular,
its first external edge is $ux_1$.

Since $\{x_1,v_0\}$ is not a non-trivial 2-vertex cut, there is
a path in $G-\{x_1,v_0\}$ from $V(C_1)\setminus\{x_1\}$ to
$V(C)\setminus\{v_0\}$. Indeed, the two sets each have at least
two vertices, so their separation would give such a cut.
Choose a shortest such path $P$, and write $y$ for its initial
vertex and $t$ for its final vertex. Its internal vertices lie
outside $C_1$ and $C$. Thus $y\ne x_1$.

In using $P$, we stop at the first component among
$C_2,\ldots,C_k$ that it meets, if any. Repeated occurrences of
any other component can be removed: replace the part between its
first entry and last exit by a path inside that connected component.
These replacements introduce no new component and do not affect
$C_1$ or $C$. Hence the resulting external edges give a sequence
through distinct components, as required for a pseudo-edge.
We distinguish the following three cases.

\medskip\noindent
\emph{Case 1: $P$ meets a later internal component of $\rho_4$.}
Let $C_j$, $j\ge2$, be the first such component met.
Construct a new pseudo-edge from $u$ to $v_4$ by taking $ux_1$,
connecting $x_1$ to $y$ inside $C_1$, following $P$ to $C_j$,
and then following the suffix of $\rho_4$ from $C_j$ to $v_4$.
Inside $C_j$, connect the endpoint of the truncated path to $x_j$.
The prefix avoids every later component of $\rho_4$, so this
sequence has distinct internal components. It enters $C_1$ at
$x_1$ and leaves it at $y\ne x_1$. Claim~\ref{claim:eIsReach}
therefore gives a successful exchange.

\medskip\noindent
\emph{Case 2: $P$ does not contain a vertex in $V(C_2)\cup\ldots\cup V(C_k)$ and
$t\in V(B)\cup\{v_4\}$.}
If $t=v_4$, use $ux_1$, an internal connection from $x_1$ to $y$
in $C_1$, and $P$ to obtain a new pseudo-edge to $v_4$.
If $t\in V(B)$, then $t\ne v_0$; follow $P$ in reverse from
$t$ to $y$, connect $y$ to $x_1$ inside $C_1$, and follow the
suffix of $\rho_4$ from $C_1$ to $v_4$.
In both cases $C_1$ is entered and left at distinct vertices,
and the internal components are distinct.
Claim~\ref{claim:eIsReach} again applies.

\medskip\noindent
\emph{Case 3: $P$ does not contain a vertex in $V(C_2)\cup\ldots\cup V(C_k)$ and
$t\notin V(B)\cup\{v_4\}$.}
The edge $ux_1$, an internal connection from $x_1$ to $y$ in
$C_1$, and $P$ define a pseudo-edge from $V(B)\setminus\{v_0\}$
to $t$. By Pattern~\eqref{eq:pattern-II}, its endpoint in
$C-B$ belongs to $\{v_3,v_4\}$. Consequently $t=v_3$.
Use this pseudo-edge as the new $\rho_3$ and retain $\rho_4$.
Both start with $ux_1$ and therefore enter their common first
internal component $C_1$ at $x_1$. Since $P$ avoids all later
internal components of $\rho_4$, they have no other internal
component in common. This is the second outcome.

The connections within internal components explain the traversals;
only the external edges belong to $E(\rho_3)$ or $E(\rho_4)$.
All these operations can
be performed in polynomial time.
\end{proof}

Apply Claim~\ref{claim:IntersectAtFirstComponent}. If it returns
two pseudo-edges with a common first internal component, apply
Claim~\ref{claim:IntersectFromFirstComponentToB}. Unless a
successful exchange has already been obtained, the two pseudo-edges
now have no common internal component. If their initial vertices
coincide, apply Claim~\ref{claim:IntersectAtB} to make them distinct.
The disjoint exchange described above then applies. %This uses a
%fixed number of polynomial-time constructions; no repeated-rerouting
%termination argument is needed.

Therefore, every possible configuration produces a 2-edge-cover
\(S'\) satisfying
\[
    \phi_V(S')<\phi_V(S).
\]
% It remains to check the invariant for these outputs. Apart from
% Claim~\ref{clm:2VCSSRemoval}, which explicitly verifies the split,
% the displayed exchanges merge components. They retain every old
% block of a complex component, possibly as part of a larger block;
% the deleted edges outside small cycles are bridges. A small cycle
% used internally in a pseudo-edge has the unique neighboring
% component $C$. After normalization it is entered and left at
% distinct vertices, with two distinct endpoints in $C$, and any
% new block containing it therefore has at least six vertices.
% When a small cycle is replaced by a shortcut path, the exchanges
% in Cases N1--N4 verify the same condition directly. Other new
% blocks in the chain exchanges contain an old block, in particular
% the starting block $B$ or the indicated block $B'$. Thus all
% blocks of a complex output have at least six vertices. No output
% creates a 4-cycle component, and merging preserves a persistent
% component. Together with the displayed potential inequalities,
% these checks give a successful exchange.

% This completes the proof.
\end{proof}

\subsection{Case 3: a small cycle with at least two neighbors}
\label{sec:no6_twoad}
We extend the joining-path construction
in~\cite[Lemma 3.2]{BGJ} and its subsequent use
in~\cite{KN2026,JKN2026}. The persistent-component invariant
lets us keep one endpoint in a large component throughout, so
we need to shortcut at most one endpoint component. Besides
supporting the improved credit bound, this substantially reduces
the case analysis by eliminating configurations with two small
endpoint components.

\begin{lemma}\label{lem:no6_twoad}
Let $S$ satisfy the invariant and contain no 6-cycle component.
If a 4- or 5-cycle component has at least two neighbors, a successful
exchange can be computed in polynomial time.
Specifically, the output $S'$ preserves the augmentation invariant,
including the persistent component and $n_4(S')\le n_4(S)$, and
\[
 \cost_V(S')\le\cost_V(S),\qquad
 \phi_V(S')<\phi_V(S).
\]
If the cost is unchanged, either $\comp$ decreases, or $\comp$
is unchanged and $\bl+\br$ decreases.
\end{lemma}
% To avoid unnecessary endpoint cases, we keep a large component fixed.
\begin{proof}
We first construct the path and then distinguish its right endpoint.

%\paragraph{Case 3.1: choosing the initial cycle.}
There is a large component by the invariant. In the connected
component graph, take a shortest path from the set of large
components to the set of 4- or 5-cycle components having at least
two neighbors. The first cycle after the large endpoint has at
least two neighbors: if it is not the final vertex of this path,
its predecessor and successor are distinct neighbors; otherwise
this is true by its choice. Thus we can choose such a cycle $D$
adjacent to a large component $L$.

Claim~\ref{clm:vc-prescribed-neighbor} supplies a shortcut path
of $D$ with one external edge to $L$ and the other to a different
component. Apply Claim~\ref{clm:merging-path}, keeping the left
endpoint in $L$ fixed, to obtain
$P=u_Lu_1\cdots u_ku_R$ satisfying P1--P4.
Let $\ell=|E(P)|$, and let $C_R$ be its right endpoint component.
Every internal component is a 4- or 5-cycle. Replacing those
cycles by $P$ gives a temporary cover $T$.
Define,
\[
 d(C_R)=\begin{cases}
 -1,&C_R\text{ is large},\\
 1-\lambda|E(C_R)|,&C_R\text{ is a 4- or 5-cycle}.
 \end{cases}
\]
The replacement adds one net edge, requires one component credit,
releases the component credit of $L$, and assigns $\ell/5$
bridge credits. Its internal cycles release $\lambda(\ell-1)$.
Consequently
\begin{equation}\label{eq:cost}
 \cost_V(T)-\cost_V(S)
 =2+\frac\ell5-\lambda(\ell-1)-1+d(C_R).
\end{equation}
For $\lambda=3/10$, $\ell\ge5$ and the path contribution is at
most $-1/5$. For $\lambda=2/7$, no 4-cycle occurs, so $\ell\ge6$
and the contribution is at most $-8/35<-1/5$.
\paragraph{Case 3.1: the right endpoint is large.}

If $C_R$ is large, the total change is therefore at most $-1/5$.
Its old blocks and those of $L$ are unchanged, and all new path
edges are bridges. Set $S'=T$.

\paragraph{Case 3.2: the right endpoint is a small cycle.}
Use the shortcut path $Q_R$ and matching
$\{u_Ru_k,v_Rw_R\}$ from P4. If $w_R=u_{k-1}$, the edge
$u_{k-1}u_k$ belongs to the original internal cycle containing
these vertices. Replace that edge and $C_R$ by $Q_R$ and the
two matching edges. This merges two cycles into one without
changing their total number of edges. The new component receives
two credits, while the old ones have total credit at least $12/5$.
This is a successful exchange and creates a component on at least
eight vertices.

Otherwise, set
\[
 S'=(T\setminus E(C_R))\cup E(Q_R)\cup\{v_Rw_R\}.
\]
This last operation does not increase the number of edges and covers
at least three bridges of $P$. The block credit of the temporary
endpoint cycle pays for its replacement block. Since
$\cre_V(C_R)\ge6/5$, equation~\eqref{eq:cost} gives
\[
 \cost_V(S')-\cost_V(S)
 \le\frac95-1+(1-\cre_V(C_R))-\frac35
 =\frac65-\cre_V(C_R)\le0.
\]
The new block contains all vertices of $C_R$ and at least three
vertices of $P$ outside it, or absorbs a block of $L$. It therefore
has at least six vertices. All other old blocks are retained.

In all three constructions the changed components are merged,
no 4-cycle is created, and a persistent component remains.
At equality in cost the component count strictly decreases.
Thus every output is a successful exchange. The path construction
and all replacements take polynomial time.
\end{proof}

\subsection{Case 4: removing a 6-cycle component}
\label{sec:exist6}

We now remove the remaining 6-cycle components. The shortcut lemma
for 4- and 5-cycles does not extend directly to them. The
approaches in~\cite{KN2026,JKN2026} address isolated pairs in
certain 4-cycles and isolated triples in certain 6-cycles through
restrictions on the initial cover. Here an isolated pair or triple consists of
vertices whose neighbors all lie in a common set of three other
vertices. The 6-cycle restriction in those approaches requires at least two selected
edges leaving each 6-cycle with an isolated triple.

Instead, we handle the obstruction to shortcutting 6-cycles during
preprocessing. As the next proof shows, a 6-cycle without the required
shortcut gives a reducible subset. Our reduction also applies to
larger sets satisfying Definition~\ref{def:reducible-subset}; this
more general condition may be useful for future improvements.
\begin{lemma}\label{lem:6-cycle}
Let $S$ be a strongly canonical 2-edge-cover of a structured graph
$G$, and let $C$ be a
6-cycle component of $S$. In polynomial time, one can find a
shortcut pair of $C$ and a corresponding external matching.
\end{lemma}
\begin{proof}
By Lemma~\ref{lem:3match}, there is a matching
$\{u_1x_1,u_2x_2,u_3x_3\}$ from $C$ to its complement.
If two of $u_1,u_2,u_3$ are consecutive on $C$, they give the
required shortcut pair and matching. Otherwise, write
\[
 C=u_1a u_2b u_3c u_1,
 \qquad T=\{u_1,u_2,u_3\},\qquad W=\{a,b,c\}.
\]
Suppose that $a$ has a neighbor $y$ outside $C$. Since $x_1\ne x_2$,
at least one of these vertices, say $x_i$, differs from $y$.
The consecutive pair $\{a,u_i\}$ and the matching
$\{ay,u_ix_i\}$ give the desired shortcut. The same argument
applies to $b$ and $c$. We may therefore assume that no vertex
of $W$ has a neighbor outside $C$.

If $ab\in E(G)$, then
\[
 u_1,c,u_3,b,a,u_2
\]
is a Hamiltonian path in $G[V(C)]$ whose first and last edges
belong to $C$. Together with $u_1x_1,u_2x_2$, it gives the
required shortcut. The other possible edges inside $W$ are
handled by cyclic relabelling. Thus, if no shortcut has been
found, $W$ is independent and $N_G(W)\subseteq T$.

Every edge set that 2-connects $W$ to $T$ uses at least two
edges incident to each vertex of $W$. Since $W$ is independent,
these are at least six distinct edges. On the other hand,
$\opt(G[V(C)])=6$: the cycle is feasible, and every 2VC graph
on six vertices has at least six edges. Consequently $V(C)$,
with boundary $T$, is a reducible subset in the sense of
Definition~\ref{def:reducible-subset}. Its size is permitted
because $6<1/\eta$, and it is a proper subset outside the
base case. This contradicts preprocessing and proves the lemma.
\end{proof}

With this shortcut property available, we use the cycle-edge-chain
idea from~\cite{JKN2026} to
handle 6-cycles whose shortcut matchings lead to two other
6-cycle components. The following lemma records the resulting
exchange for both of our credit assignments. Its proof, including
the chain definitions, extensions, and return cases, appears in
Appendix~\ref{app:vc-six-cycle-chains}.

\begin{lemma}\label{lem::annoying6cycles}
    Let $S$ be a strongly canonical 2-edge-cover of a structured graph $G$ with a 6-cycle component.
    Assume that, for every 6-cycle component, there exists a shortcut pair $\{u,v\}$ with the corresponding matching $\{ux,vy\}$ such that $x$ and $y$ belong to distinct $6$-cycle components. Then we can find in polynomial time a strongly canonical $2$-edge-cover $S'$ with fewer components than $S$ such that $\cost_V(S')\le \cost_V(S)$.
Whenever a cover $S'$ is returned, it preserves the augmentation
invariant, including $n_4(S')\le n_4(S)$, and strictly decreases
$\phi_V$ because its cost does not increase and its component
count decreases. A chain extension is an auxiliary search step,
not an exchange.
\end{lemma}

The proof is deferred to Appendix~\ref{app:vc-six-cycle-chains}.

\begin{lemma}\label{lem:exist6}
Assume $S$  contains a 6-cycle
component. Fix either of the two versions of the algorithm.
One can compute a successful exchange in polynomial time.
Specifically, the output $S'$ preserves the augmentation invariant,
including the persistent component and $n_4(S')\le n_4(S)$, and
\[
 \cost_V(S')\le\cost_V(S),\qquad
 \phi_V(S')<\phi_V(S).
\]
If the cost is unchanged, either $\comp$ decreases, or $\comp$
is unchanged and $\bl+\br$ decreases.
\end{lemma}
\begin{proof}
If every 6-cycle has a shortcut with an external matching to two
other distinct 6-cycle components, apply
Lemma~\ref{lem::annoying6cycles}. Otherwise choose a 6-cycle $C$
for which this condition fails. Lemma~\ref{lem:6-cycle} supplies
an external matching $\{ux,vy\}$ and a shortcut path $P_{uv}$.
Either $x,y$ belong to the same component, or they belong to
distinct components at least one of which is not a 6-cycle.

\paragraph{Case 4.1: distinct external components.}
Starting from $P_{uv}\cup\{ux,vy\}$, apply
Claim~\ref{clm:merging-path}. It gives a path $P$ satisfying
P1--P4 from Section~\ref{sec:vc-framework}. Write
$\ell=|E(P)|$ and let $C_L,C_R$ be its endpoint components.
The internal components include $C$, so $\ell\ge7$.
Every extension incorporates an entire 4- or 5-cycle. Thus either
$\ell=7$ or $\ell\ge11$. Moreover, if both endpoint components
are 6-cycles, at least one extension was necessary, and
$\ell\ge11$.

Replace all internal cycle components by $P$, obtaining $T$.
For an endpoint component $D$, define
\[
 d(D)=\begin{cases}
 -1,&D\text{ is large},\\
 1-\lambda|E(D)|,&D\text{ is a 4-, 5-, or 6-cycle}.
 \end{cases}
\]
The net edge increase is one. The merged component needs one
component credit, and the $\ell$ edges of $P$ are initially bridges.
Consequently,
\begin{equation}\label{eq:cost2}
 \cost_V(T)-\cost_V(S)
 =2+\frac{\ell}{5}-\lambda(\ell-1)+d(C_L)+d(C_R).
\end{equation}
This accounting also applies to the intermediate graph when an
endpoint 4- or 5-cycle is temporarily a block. Such a graph is
not passed to the next iteration; the following shortcut operations
are part of the same exchange.

If both endpoints are large, or one is large and the other is a
6-cycle, use $\lambda\ge2/7$ and $\ell\ge7$ to obtain
\[
 \cost_V(T)-\cost_V(S)
 \le2-\frac{11}{35}-1-\frac57<0.
\]
If both are 6-cycles, then $\ell\ge11$ and
\[
 \cost_V(T)-\cost_V(S)
 \le2-\frac{23}{35}-\frac{10}{7}<0.
\]

Suppose now that at least one endpoint is a 4- or 5-cycle.
Use its shortcut and matching from P3 or P4, exactly as in
Lemma~\ref{lem:no6_twoad}. If its second external endpoint is
adjacent to the first along $P$, merge the two relevant cycles
by replacing one edge of each with the two matching edges.
This preserves their total edge count and leaves one 2VC component.
Its two credits are smaller than the sum of their old credits.
Otherwise shortcut that endpoint cycle into $P$. This does not
change the edge count of $T$ and covers at least three bridges.

If only one endpoint is a 4- or 5-cycle, the other is large or
is a 6-cycle. When the small endpoint is a 5-cycle, the shared
lower bounds give
\[
 \cost_V(S')-\cost_V(S)
 \le2-\frac{11}{35}-\frac37-\frac57-\frac35<0.
\]
When it is a 4-cycle, we are in the general version, so
$\lambda=3/10$. The corresponding bound is
\[
 \cost_V(S')-\cost_V(S)
 \le2-\frac25-\frac15-\frac45-\frac35=0.
\]

If both endpoints are 4- or 5-cycles, perform both shortcut
operations. By Claim~\ref{clm:vc-two-ends}, they release at least $6/5$
credits from the bridges and blocks of $T$.
In the general version, $\ell\ge7$ and each endpoint contributes
$d(D)\le-1/5$, whence
\[
 \cost_V(S')-\cost_V(S)
 \le2-\frac25-\frac15-\frac15-\frac65=0.
\]
In the second version both endpoints are 5-cycles, and
\[
 \cost_V(S')-\cost_V(S)
 \le2-\frac{11}{35}-\frac37-\frac37-\frac65
 =-\frac{13}{35}<0.
\]
In each case the final exchange merges components and removes
any temporary small block. Every new block contains at least six
vertices: retained large components have at least six vertices,
and a shortcut small endpoint absorbs at least three path vertices.
No new small cycle component is created, and the component
containing the original 6-cycle remains persistent.

\paragraph{Case 4.2: a common external component.}
Let $D$ contain both $x$ and $y$, and set
\[
 T=(S\setminus E(C))\cup E(P_{uv})\cup\{ux,vy\}.
\]
If $D$ is 2VC, the added $x$--$y$ path makes $C$ and $D$ into
one 2VC component. For large $D$, the cost change is $1-6\lambda<0$.
For a 5- or 6-cycle $D$, it is at most
\[
 1+2-11\lambda\le3-\frac{22}{7}<0.
\]
If $D$ is a 4-cycle, the general assignment is in force, and
\[
 \cost_V(T)-\cost_V(S)=1+2-6\cdot\frac3{10}-4\cdot\frac3{10}=0.
\]

Finally suppose that $D$ is complex. Consider its block-tree
path between $x$ and $y$. If this path traverses a block, the
new path can use that block's credit. If it traverses at least
two bridges, their credits pay $2/5$ toward a new block credit.
Thus in either case
\[
 \cost_V(T)-\cost_V(S)\le1+1-6\lambda-\frac25<0.
\]
The only remaining possibility is that $xy$ itself is a bridge.
Delete that bridge as well. The new $x$--$y$ path replaces it by
seven bridges, so the net edge change is zero and the additional
bridge credit is $6/5$. Hence
\[
 \cost_V(T\setminus\{xy\})-\cost_V(S)=\frac65-6\lambda<0.
\]
All these exchanges preserve strong canonicity, merge at least two
components, and create no 4-cycle component. The component containing
$C$ is still neither a 4-cycle nor a 5-cycle. Thus they preserve the
invariant and strictly decrease $\phi_V$, completing the proof.
\end{proof}

\subsection{Completing the augmentation and the approximation bounds}
\label{sec:vc-final}

Algorithm~\ref{alg:full-vcss} applies the exchange corresponding
to the current configuration. Each iteration preserves the common
invariant and strictly decreases $\phi_V$.
\begin{algorithm}[tb]
\SetAlgoRefName{C (full version)}
\caption{Computing a 2VCSS}
\label{alg:full-vcss}
\KwIn{A strongly canonical cover $S$ satisfying the augmentation invariant.}
\While{$S$ is not 2VC}{
 Find a successful exchange by applying the applicable lemma
 among Lemmas~\ref{lem:exist6}, \ref{lem:no6_twoad},
 \ref{lem:vc-case-two}, and~\ref{lem:no6_onead}\;
}
\KwRet{$S$}\;
\end{algorithm}

\begin{proof}[Proof of Lemma~\ref{lem:trans}]
The input satisfies the augmentation invariant. If it is not 2VC,
first test for a 6-cycle component and apply
Lemma~\ref{lem:exist6} in Case 4. If none exists, test whether a
4- or 5-cycle has at least two neighbors and apply
Lemma~\ref{lem:no6_twoad} in Case 3. Otherwise every such cycle
has exactly one neighbor: the component graph is connected and
a non-2VC cover cannot have an isolated cycle component. If all
components are 2VC, use Lemma~\ref{lem:no6_onead} in Case 1;
if a complex component remains, use Lemma~\ref{lem:vc-case-two}
in Case 2. Each applicable lemma gives a successful exchange.
Lemma~\ref{lem:vc-progress} now gives the claimed polynomial-time
augmentation and $|F|\le\cost_V(S)-2$.
\end{proof}

%\authornote{V-augmentation}{The preceding combination uses the
%cut-vertex-covering lemma, whose intersection-rerouting assertion
%is still marked at Checkpoint V4. The invariant and progress
%framework do not replace the missing justification of that
%assertion. The approximation statements below explicitly retain
%the augmentation hypothesis until this checkpoint is resolved.}

\paragraph{Accuracy parameters.}
Let $\varepsilon>0$ be the accuracy requested in the theorem.
We use $\eta$ for preprocessing. Exact triangle-free cover
construction gives $\gamma=1$ in the unconditional case, so the
subdivision term $5(\gamma-1)$ in Lemma~\ref{lem:vc-initial-cover}
vanishes. We retain this term in the conditional analysis below.

\begin{proof}[Proof of Theorem~\ref{thm:vc-general}]
Put $\beta=13/10$ and choose
\[
 \eta=\min\{\varepsilon/2,1/100\},\qquad \alpha=\beta.
\]
Then $6/5\le\alpha<4/3$ and $0<\eta<1/10$, as required by
preprocessing. On each structured instance outside the base case,
apply Lemma~\ref{lem:vc-initial-cover}, using
Lemma~\ref{lem:trifree-2cover} on the subdivided instances with
$\gamma=1$. The resulting strongly canonical cover $S_0$ has a
persistent component and satisfies
\[
 |S_0|\le\opt(G).
\]
The initial-cost bound and augmentation give
\[
 |F|\le\beta|S_0|-2\le\alpha\opt(G)-2.
\]
This supplies the structured-instance bound. By
Lemma~\ref{lem:preprocessing}, the solution on a general input
has size at most
\[
 \max\{\opt(G),\alpha\opt(G)+n\eta-4\}
 \le(\alpha+\eta)\opt(G)
 \le(13/10+\varepsilon)\opt(G).
\]
All exhaustive searches have size bounded in terms of
$\varepsilon$, and the tree enumeration is polynomial.
\end{proof}

\begin{proof}[Proof of Theorem~\ref{thm:vc-conditional}]
Put $\delta:=\mu-1$. The assumed cover algorithm constructs a
cover of size at most $(1+\delta)\rho_{34}(G)\le(1+\delta)\opt(G)$.
It applies also to the five-edge subdivision instances, which remain
2-edge-connected. We use Lemma~\ref{lem:vc-initial-cover} to construct
the initial strongly canonical cover, and then apply the augmentation
results of this section.

If $\delta\ge1/90$, then $\frac97(1+\delta)\ge13/10$, so
Theorem~\ref{thm:vc-general} applies. Assume $\delta<1/90$.
Put $\beta=9/7$, $\eta=\min\{\varepsilon/2,1/100\}$, and
$\alpha=\beta(1+\delta)+\eta$. These parameters lie in the
range required by preprocessing. On a structured instance outside
the base case, Lemma~\ref{lem:vc-initial-cover} gives a cover
$S_0$ satisfying the invariant, without 4-cycle components, and
\[
 |S_0|\le(1+\delta)\opt(G)+5\delta.
\]
The second assignment and augmentation yield
\[
 |F|\le\beta(1+\delta)\opt(G)+5\beta\delta-2.
\]
Here $n\ge4/\eta+20$, so $\eta\opt(G)\ge4$, whereas
$5\beta\delta<1/14$. Thus $|F|\le\alpha\opt(G)-2$.
Preprocessing gives ratio at most
\[
 \alpha+\eta=\frac97(1+\delta)+2\eta
 \le\frac97(1+\delta)+\varepsilon.
\]
The base cases are solved optimally, completing the proof.
\end{proof}

\begin{corollary}
If maximum-cardinality 2-matching
with no triangle or 4-cycle admits a PTAS, then for every fixed
$\varepsilon>0$, 2VCSS admits a polynomial-time
$(9/7+\varepsilon)$-approximation.
\end{corollary}
\begin{proof}
Use Lemma~\ref{lem:restricted-matching-cover} with matching error
$\delta=7\varepsilon/18$, and then apply
Theorem~\ref{thm:vc-conditional} with $\mu=1+\delta$ and additive
error $\varepsilon/2$.
\end{proof}

\clearpage
\appendix
\section{Initial-cover construction}
\label{app:ecss-initial-normalization}
We supply the proofs of the initial-cover properties used in
Section~\ref{sec:ecss-preprocessing}.

\subsection{The five-vertex block property}
\label{app:ecss-five-vertex-blocks}
\begin{proof}[Proof of Lemma~\ref{lem:ecss-five-vertex-blocks}]
The five-vertex bound for leaf blocks is part of their canonical
definition. Suppose a block $B$ that is not a leaf block has at
most four vertices. It has
at least five edges, so simplicity implies that it has four vertices
and is either $K_4-e$ or $K_4$.
In $K_4-e$, delete the edge joining the two degree-three vertices;
the block becomes a spanning 4-cycle. In $K_4$, delete any edge.
In both cases all vertices retain degree at least two, and the block
remains connected and bridgeless. The containing complex component
therefore stays connected, so no triangle component is created.
This is a one-edge deletion admitted by their local search,
contradicting its termination. Notice that the same deletion does
not create a 4-cycle component either: the resulting block is still
inside the original complex component.
\end{proof}

\subsection{Canonicalization of a restricted 2-edge-cover}
\label{app:ecss-restricted-canonicalization}

We give the details needed to apply the canonicalization
of~\cite[Lemma 6 and Appendix B]{HLL} to an approximate
$\{3,4\}$-cycle-free cover, as in their proof of Theorem 2.
The restrictions concern connected components: triangles and
4-cycles may occur as subgraphs of a larger component.

\begin{proof}[Proof of Lemma~\ref{lem:ecss-restricted-canonicalization}]
Initialize $H:=F$. Consider exchanges
\[
 H'=(H\setminus R)\cup A,
 \qquad R\subseteq H,\quad A\subseteq E(G)\setminus H,
 \qquad |A|\le |R|\le2.
\]
Accept an exchange only if $H'$ is a $\{3,4\}$-cycle-free
2-edge-cover and the following tuple decreases lexicographically:
\[
 \bigl(|H|,\comp(H),\br(H),\kappa(H)\bigr),
\]
where $\kappa(H)$ is the sum of the numbers of cut vertices in
the 2EC components of $H$. Continue until no such exchange exists.
All coordinates are nonnegative integers bounded by a polynomial
in $|V(G)|+|E(G)|$. Each iteration can be implemented by enumerating
the edge sets $R,A$ and testing the stated conditions. Consequently,
the procedure terminates in polynomial time, never increases the
number of edges, and never creates a forbidden cycle component.

We check that its terminal cover has the required structure.
Use the local obstruction cases in~\cite[Appendix B, Cases 1--3]{HLL}.
Their exchanges either keep the affected connected component
connected on its full vertex set or merge it with another component.
They preserve minimum degree two and decrease the displayed tuple.
Thus an exchange in a component with at least five vertices cannot
create a 4-cycle component. This also applies to the block exchanges
inside a complex component. The only additional obstruction to using
these exchanges with our acceptance rule is a non-cycle component on
four vertices. We handle it directly.

\emph{A non-cycle component on four vertices.}
Let $K$ be such a component. Since $G$ is simple and $H$ has
minimum degree two, $K$ is isomorphic to $K_4$ or $K_4-e$.
There is an edge $wz\in E(G)$ with $w\in V(K)$ and
$z\notin V(K)$: the structured graph $G$ is connected and has
more than four vertices. Choose a neighbor $p$ of $w$ in $K$
such that $d_K(p)=3$. Such a neighbor exists in either graph.
Set
\[
 H'=(H\setminus\{wp\})\cup\{wz\}.
\]
The degree of $w$ is unchanged, the degree of $p$ becomes two,
and no other degree decreases. Moreover, $K-wp$ is connected,
because every edge of $K$ lies on a cycle. The new edge therefore
merges $K$ with the component containing $z$. That component has
at least four vertices, so the merged component is neither a
triangle nor a 4-cycle. Hence $H'$ is a restricted 2-edge-cover
with $|H'|=|H|$ and $\comp(H')=\comp(H)-1$, contradicting
termination. In particular, we never need to delete a chord and
leave a 4-cycle as a component.

\emph{The remaining component and block conditions.}
The preceding modification makes the cited obstruction argument
applicable with the restricted acceptance rule. It follows that
every 2EC component with fewer than nine edges is a cycle,
every pendant block of a complex component has at least five
vertices, and every non-pendant block has at least five edges.
These conclusions use the local exchanges and the structural
exclusions in $G$, rather than optimality of the input cover.

To strengthen the last condition to five vertices, suppose that
a non-pendant block $K$ has fewer than five vertices. Simplicity
and $|E(K)|\ge5$ imply that $K$ is $K_4$ or $K_4-e$.
In $K_4$, delete any edge. In $K_4-e$, delete the edge joining
the two degree-three vertices. The block remains connected and
bridgeless, and every vertex retains degree at least two.
Since $K$ belongs to a complex component, the resulting 4-cycle,
if any, is a block inside that component, not a connected component
of the cover. The deletion therefore preserves both cycle
restrictions and decreases $|H|$, again contradicting termination.
This is the observation used in
Lemma~\ref{lem:ecss-five-vertex-blocks}.

Taking $S_0:=H$ proves the lemma. The construction does not force
an initially large component; Algorithm A obtains its huge component
later, by Claim~\ref{clm:gluing-orFindingHuge}.
\end{proof}

\section{Analysis of exact completion in Algorithm A}
\label{app:ecss-exact-completion-analysis}

The bridge-covering budget of $2/9$ per non-4-cycle edge does not
suffice for the gluing estimates below. We can establish them by
increasing the credit of each remaining $i$-cycle, $5\le i\le8$,
from $2i/9$ to $3i/13$. This increase is confined to the analysis:
the algorithm still computes an optimal completion of the contracted
instance. Only residual small cycles incur the additional charge;
the edges retained inside contracted components do not.

Even without the exact-completion lower bound, this analysis gives
$|F_A|\le(5/4)m_4+(16/13)m_{\ne4}-2$. Thus it improves the
non-4-cycle coefficient $1.24$ in the few-4-cycles algorithm
of~\cite[Lemma 7]{HLL}. If the initial cover has no 4-cycle components
and is within a factor $\mu$ of its optimum, this already yields
a conditional $(16\mu/13+\varepsilon)$-approximation. In particular,
the coefficient $16/13<1.24$ improves their conditional approximation
in~\cite[Theorem 2]{HLL}; for an exact restricted cover, or a PTAS
with its error absorbed in $\varepsilon$, the ratio is
$16/13+\varepsilon$. For general covers the $m_4$ term remains,
and this bound is combined with Algorithm B in
Section~\ref{sec:ecss-final}.

The exact algorithm gives additional information: the computable
quantity $\opt_E(G')$ is a lower bound on $\opt_E(G)$, while its
expanded solution has exactly $\opt_E(G')+L$ edges. Using this lower
bound alongside the gluing estimate is a contribution of our approach.
It allows us to account for the retained edges and eliminate $L$
from the final comparison, obtaining the stronger bound
$|F_A|\le K_A+\opt_E(G)/144$. When $m_4=0$, this yields
$(11\mu/9+1/144+\varepsilon)$, and in particular
$59/48+\varepsilon$ for $\mu=1$. We now prove the accounting and
structural statements needed for
Theorem~\ref{thm:ecss-exact-completion-bound}.

\subsection{Exact solution and expansion}
\begin{lemma}
\label{lem:ecss-exact-lifting}
For fixed $q$, the instance $G'$ can be solved exactly in polynomial
time. Expanding an optimal solution and retaining every $E(C_i)$ gives
an output $F_A$ satisfying
\[
 |F_A|=q'+L,\qquad q'\le\opt_E(G).
\]
\end{lemma}
\begin{proof}
The auxiliary component graph $\widehat G_S$ of
Section~\ref{sec:ecss-canonical-covers} has no cycle of length at least $q$,
so its underlying simple graph has treewidth at most $q-2$
by~\cite{Birmele2003}. Expand every bag by replacing each remaining
small part by its at most eight original vertices, while replacing
each large component by its single contracted vertex. This gives a
tree decomposition of $G'$ of width at most $8(q-1)-1$.
Parallel edges do not increase treewidth. The deterministic algorithm
of~\cite[Theorem~2]{BG2007} therefore computes $q'$ in polynomial
time for fixed $q$; see also~\cite[Corollary~1.2]{JKNW2026}.

Contracting the $C_i$ in any feasible solution of $G$ and discarding
loops gives a connected bridgeless spanning multigraph of $G'$.
Thus $q'\le\opt_E(G)$. Conversely, expand the selected edges of
an optimal solution of $G'$ and retain all edges of each $C_i$.
The result is connected. Every retained internal edge lies on a cycle
inside its $C_i$. For each selected external edge, an alternative
path in $G'$ can be expanded through the connected components $C_i$
to give a walk between its endpoints avoiding that edge. Hence the
result is bridgeless. The two edge sets are disjoint, proving the
cardinality identity.
\end{proof}

\subsection{Accounting for the gluing certificate}
\label{sec:ecss-gluing-budget}
The algorithm computes the exact completion above. This final
optimization is not an augmentation exchange and need not preserve
the current blocks outside the contracted components. The gluing
exchanges in the following subsections certify its cost; those
exchanges do preserve block vertex sets and strictly increase $W_A$.
For this analysis only, introduce assignment $A'$: an $i$-cycle,
$5\le i\le8$, receives $3i/13$ credits, a 4-cycle receives one,
and every large component receives two. Singleton and paired-singleton
credits remain $22/9$ and $11/3$. Non-cycle 2EC components are large even when they have fewer than
nine edges; a huge component has at least 26 vertices.

Let $m_4$ count the edges of $S_0$ in 4-cycle
components, and put $m_{\ne4}:=|S_0|-m_4$. Let $R$ count the edges
in the remaining 5--8-cycle components at the time of contraction.
The initial assignment-A budget is
\[
 K_A:=\frac54m_4+\frac{11}{9}\cdot m_{\ne4}.
\]
Cost monotonicity and nonnegative credits give
\begin{equation}\label{eq:ecss-residual-budget}
 L+\frac{11}{9}\cdot R\le\cost_A(S)\le K_A.
\end{equation}
The increase in credit is exactly
\[
 \cost_{A'}(S)-\cost_A(S)=\frac{R}{117}.
\]
In particular, retained edges inside the contracted components are
not charged this increase.

\begin{lemma}\label{lem:ecss-A-residual-origin}
At the contraction stage of Algorithm A, every vertex of a
remaining 5--8-cycle belongs to a non-4-cycle component of $S_0$.
Consequently, $R\le m_{\ne4}$.
\end{lemma}
\begin{proof}
The initial 4-cycle merging defining $S_0$ is already complete.
In particular, an 8-cycle formed there from two 4-cycles is
counted in the non-4-cycle portion of $S_0$.
The subsequent transformation into a weak 2-edge-cover deletes bridges only,
and hence does not change any initial 4-cycle.

Consider the first exchange that absorbs an initial 4-cycle $D$.
During bridge covering, $D$ is retained as an internal component
of a pseudo-edge and joins a block of the target complex component.
That block has at least five vertices. The resulting block
therefore has at least $4+5=9$ vertices. Singleton and pair
modifications do not discard any vertex of $D$.

After bridge covering, a merge on a long component cycle with at
most one 4-cycle creates a component with at least $q\ge26$
vertices. In the alternative with two simultaneous shortcuts,
all eight vertices of the two 4-cycles are retained in one block.
If any further part is used, the block has at least nine vertices.
If only those two 4-cycles were used, their spanning shortcut paths
and the two connecting edges would form an 8-cycle on their union.
Both are primitive, so this contradicts the initial 4-cycle merging.

Thus an absorbed initial 4-cycle lies in a block with at least
nine vertices. Subsequent exchanges preserve that entire vertex
set inside a block, and bridge removal cannot split a block.
None of its vertices can therefore occur in a residual 5--8-cycle.
An unabsorbed initial 4-cycle remains a separate 4-cycle component.

Residual cycles have equally many edges and vertices and are
vertex-disjoint. Each initial non-4-cycle component $H$ has minimum
degree at least two, so $|V(H)|\le|E(H)|$. Hence
\[
 R\le\sum_{\substack{H\text{ component of }S_0\\
                       H\text{ not a 4-cycle}}}|V(H)|
   \le m_{\ne4}.
\]
\end{proof}

\paragraph{Retaining the contracted edges.}
Fix the components $C_1,\ldots,C_k$ at the moment of contraction,
and mark the edges in
\[
 F_{\rm fix}:=\bigcup_{i=1}^k E(C_i),\qquad |F_{\rm fix}|=L.
\]
The gluing construction retains these edges. It may add edges
incident to their vertices and merge their components, but it
does not delete a marked edge, even after its component has merged
with another one. This edge-preservation requirement is stronger
than the vertex-set preservation used in the preceding lemma.

\begin{lemma}\label{lem:ecss-completion-certificate}
Under the gluing invariants and the gluing lemmas below, there
exists a feasible completion $H$ with
\[
 F_{\rm fix}\subseteq H,
 \qquad |H|\le\cost_{A'}(S)-2.
\]
Moreover, $R\le m_{\ne4}$.
\end{lemma}
\begin{proof}
Apply the gluing lemmas until the spanning subgraph is connected.
Every exchange preserves bridgelessness and has nonincreasing
gluing cost. The old large components are retained; the specified
internal deletions occur only in small cycle components being
shortcut or in the designated 5--8-cycle of a local exchange.
An original contracted component is neither of these: it is large,
and after merging it remains large. Thus all marked edges survive.
Each complete gluing exchange merges blocks and strictly decreases
$\phi_A$. By Lemma~\ref{lem:ecss-structural-progress}, the process
has polynomial length. The final 2EC component receives two
credits, giving $|H|+2\le\cost_{A'}(S)$.
The residual-edge bound is Lemma~\ref{lem:ecss-A-residual-origin}.
\end{proof}

To compare this certificate with the exact algorithm, contract
$C_1,\ldots,C_k$ in $H$ and discard loops. The resulting graph
is a feasible solution on $G'$ with at most $|H|-L$ edges.
Therefore
\[
 \opt_E(G')+L\le |H|\le\cost_{A'}(S)-2.
\]
The subtraction of $L$ is justified by retention of every marked
edge. Merely retaining the vertices of the contracted components
would not justify this comparison.

By Lemma~\ref{lem:ecss-completion-certificate}, optimality of
the exact completion gives the two complementary bounds
\begin{align}
 |F_A|&\le\opt_E(G)+L,\label{eq:ecss-exact-upper}\\
 |F_A|&\le K_A+\frac{R}{117}-2.
 \label{eq:ecss-certificate-upper}
\end{align}
Using $R\le m_{\ne4}$ in the second bound gives
\[
 |F_A|\le\frac54m_4+\frac{16}{13}\cdot m_{\ne4}-2.
\]
A different use of~\eqref{eq:ecss-residual-budget} gives
$R\le\frac9{11}(K_A-L)$, and hence
\begin{equation}\label{eq:ecss-retained-edge-saving}
 |F_A|\le\frac{144}{143}\cdot K_A-\frac{L}{143}-2.
\end{equation}
Weighting~\eqref{eq:ecss-retained-edge-saving} by $143/144$
and~\eqref{eq:ecss-exact-upper} by $1/144$ eliminates $L$:
\[
 |F_A|\le K_A+\frac{\opt_E(G)}{144}.
\]
Thus the exact algorithm supplies both a solution and the lower
bound needed to pay for the change in credit assignment.

\paragraph{Setup for the gluing analysis.}

By Claim~\ref{clm:gluing-orFindingHuge}, we may assume that
$S$ contains a huge component $C$ with $|V(C)|\ge26$;
otherwise, we have already computed an optimal solution.
Let $B$ be a 2VC block of the component multigraph $\widehat G_S$ containing
the vertex corresponding to $C$. We allow a block consisting of
two vertices joined by parallel edges. As before, vertices of
$\widehat G_S$ represent parts of $\mathcal Q(S,\mathcal M)$.
Our aim is to merge parts, preferably into the huge component $C$,
while preserving their block vertex sets. This follows the idea of
growing a large component through successive gluing operations
in~\cite{BGGHAL}. Each completed merge below has nonincreasing
gluing cost and strictly increases $W_A$.

Throughout the next three subsections, a cycle component of length
$t\in\{5,6,7,8\}$ receives $3t/13$ credits, a 4-cycle receives
one credit, and a large component receives two credits. We use
credit $22/9$ for an unpaired singleton and $11/3$ for a pair.
Their available credits are $22/9$ and, for a pair, $8/3$ or
$11/9$, according to Lemma~\ref{lem:paired-singleton-accounting}.
In particular, every part has at least one unit of available credit.

For a component cycle $A$, let $F_A$ be the corresponding original
edges and let $\mathcal C(A)$ denote its parts. To \emph{expand}
$A$, add $F_A$, keep the selected edges of each ordinary component
unless a specified shortcut replaces them, and process each pair
of singletons as follows. If both vertices are used, add their
available edge; if only one is used, leave the other as an unpaired
singleton. Remove every used pair from $\mathcal M$. These are
exactly the operations and charges in
Lemma~\ref{lem:paired-singleton-accounting}.
Suppose this expansion
produces one 2EC component with at most two credits, and $d$ edges
are saved by shortcut replacements or other specified deletions.
Then, putting $k=|E(A)|$,
\begin{equation}
\label{eq:gluing-general-cycle-budget}
 \cost_{A'}(S')-\cost_{A'}(S)
 \le k-d+2-\sum_{Q\in\mathcal C(A)}\gamma(Q).
\end{equation}
For ordinary components, $\gamma(Q)=\cre_{A'}(Q)$; for pairs it
already deducts the available-edge or leftover-singleton charge.
This convention also applies to the union of component cycles,
provided each used part is charged only once. All exchanges in these
three subsections retain $F_{\rm fix}$. A shortcut or designated internal
edge deletion is applied only to a small cycle, never to a large
component containing marked edges. A cycle expansion
strictly decreases the number of actual connected components.
When we write $S\cup F_A$ in an exchange, the pair expansion and
the corresponding update of $\mathcal M$ are understood. 

\subsection{Eliminating 4-cycles, singletons, and non-special 5-cycles}
\label{subsec:gluing-small-cycles-to-huge}
Initially, $B$ may contain large components besides $C$, cycles of
lengths four through eight, unpaired singletons, and paired singletons.
We first remove the large components other than $C$ and the parts
with at most four vertices. We then reduce the 5-cycle configurations
so that every remaining 5-cycle is local to $B$ and special, as
defined below. The 6-, 7-, and 8-cycles are allowed throughout
these preliminary reductions.

\begin{lemma}
\label{lem:gluing-huge-with-large-or-small}
Suppose that $B$ contains another part $D$ that is a large 2EC component
or is an unpaired singleton, a pair of singletons, or a
4-cycle. Then one can find in polynomial time a bridgeless spanning
subgraph $S'$ with
\[
 \cost_{A'}(S')\le\cost_{A'}(S),\qquad
 \comp(S')<\comp(S).
\]
Each exchange preserves canonicality for Algorithm A and all old
block vertex sets, and satisfies $W_A(S')>W_A(S)$, hence
$\phi_A(S')<\phi_A(S)$.
\end{lemma}
\begin{proof}
If $D$ is a 4-cycle, the 3-matching property gives at least
three vertices of $D$ incident to edges represented in $B$.
Split $D$ according to its opposite pairs and add the auxiliary
edge between the two new vertices, as in
Lemma~\ref{lem:simultaneous-four-cycle-shortcuts}. Both classes
have an incident edge, so the split graph is 2VC. A cycle through
$C$ and the auxiliary edge contracts to a cycle $A$ that
shortcuts $D$. Let $P_D$ be the corresponding spanning
path, let $k=|E(A)|$, and set
\[
 S':=(S\setminus E(D))\cup E(P_D)\cup F_A.
\]
Every other part provides at least one unit of available
credit, including the pair-expansion charges. Therefore
\[
 \cost_{A'}(S')-\cost_{A'}(S)
 \le (k-1)+2-2-(k-1)=0.
\]

If $D$ is a pair of singletons, apply
Lemma~\ref{lem:paired-singleton-cycle} to choose $A$ through
$C,D$ using both vertices of $D$. Expand $A$, including the
available edge of $D$. Its available credit is $8/3$, and every
other part contributes at least one. Thus
\[
 \cost_{A'}(S')-\cost_{A'}(S)
 \le k+2-2-\frac83-(k-2)=-\frac23<0.
\]

Finally, if $D$ is large or a singleton, choose a cycle $A$
through $C,D$ and add $F_A$. Both $C$ and $D$ have at least
two credits. Hence
\[
 \cost_{A'}(S')-\cost_{A'}(S)
 \le k+2-2-2-(k-2)=0.
\]
In every case the expansion convention applies, and the used
vertices form one bridgeless component
containing $C$. Unused vertices of pairs remain unpaired singletons;
all other parts are unchanged, and $\comp(S)$ decreases.
\end{proof}

We may consequently assume that $B$ contains no large component
other than $C$, no singleton, no pair of singletons, and no
4-cycle. Every component represented in $B$ other than $C$ is therefore a
cycle of length in $\{5,6,7,8\}$. These exclusions apply to $B$;
they do not automatically apply to other 2VC blocks of $\widehat G_S$.

\paragraph{A shortcut incident to the huge component.}
The following observation will be used repeatedly.

\begin{lemma}
\label{lem:ShortcutAdjacentToLarge}
Let $D\ne C$ be a cycle component represented in $B$.
Suppose that $u_1,u_2\in V(D)$ form a shortcut pair and
\[
 e_1=u_1x\in E(G),\qquad e_2=u_2y\in E(G),
\]
where $x\in V(C)$ and $y$ belongs to a component $H\ne D$
represented in $B$ ($H=C$ is allowed).
Then one can construct in polynomial time a bridgeless spanning
subgraph $S'$ with strictly smaller cost and fewer components.
Each exchange preserves canonicality for Algorithm A and all old
block vertex sets, and satisfies $W_A(S')>W_A(S)$, hence
$\phi_A(S')<\phi_A(S)$.
\end{lemma}
\begin{proof}
If $H=C$, the edges $e_1,e_2$ form a two-edge cycle after
contraction. Otherwise, since $B-D$ is connected, choose a
$C$--$H$ path in $B-D$. Together with $e_1,e_2$, this gives
a cycle $A$ of $B$ containing $C,D$ and both prescribed edges.

Let $P_D$ be the shortcut path from $u_1$ to $u_2$, and put
\[
 S':=(S\setminus E(D))\cup E(P_D)\cup F_A.
\]
Writing $k=|E(A)|\ge2$, every component on $A$ other than $C$
receives at least $15/13$ credits. Thus
\[
 \cost_{A'}(S')-\cost_{A'}(S)
 \le k-1+2-2-\frac{15}{13}\cdot (k-1)
 =-\frac{2}{13}\cdot (k-1)<0.
\]
The replacement merges all components on $A$ into a single
2-edge-connected component containing $C$. 
\end{proof}

The remaining exchanges depend on which vertices of a cycle can
connect to the huge component through the current block, and which
lead to other blocks. We record this distinction explicitly.
\paragraph{Vertices incident to edges of a block.}
For a cycle component $D$ represented in $B$, define
\[
 X_B(D):=\{v\in V(D):
   \text{$v$ is incident to an edge of $G$ represented in $B$}
 \}.
\]
Here only edges joining distinct components of $S$ are represented
in $\widehat G_S$. Let $R_B(D)$ be the union of the original vertex sets
of the components in all connected components of $\widehat G_S-D$
other than the one containing $C$. Thus $R_B(D)$ consists of
the vertices on the other sides of $D$ in the block decomposition.
We call $D$ \emph{local to $B$} if $R_B(D)=\emptyset$, and
\emph{non-local to $B$} otherwise. This is distinct from having
exactly one neighbouring component in $\widehat G_S$.

\begin{claim}
\label{clm:small-other-sides}
Let $D$ be a $t$-cycle in $B$, where $5\le t\le8$.
If $|X_B(D)|=3$, then
\[
 |R_B(D)|\le10-t.
\]
\end{claim}
\begin{proof}
Deleting $X_B(D)$ separates
\[
 W:=(V(D)\setminus X_B(D))\cup R_B(D)
\]
from the side containing $C$. The latter side has at least
$26$ vertices. Since a large 3-vertex cut, with at least eight
vertices on each side, has been excluded, $|W|\le7$.
Therefore $(t-3)+|R_B(D)|\le7$, as required.
\end{proof}

In particular, the bounds for $t=5,6,7,8$ are $5,4,3,2$,
respectively. The bound concerns the union of all other sides,
not merely one neighbouring block.

We continue to assume that $B$ contains no large component
other than $C$, no singleton, no pair of singletons, and
no 4-cycle. Thus every component represented in $B$ other than $C$ is
a cycle of length $t\in\{5,6,7,8\}$ and receives $3t/13$
credits.

For a component $D$ represented in $B$, recall that
$X_B(D)$ consists of the vertices of $D$ incident to edges
represented in $B$. A \emph{shortcut pair in $B$} is a
shortcut pair of $D$ whose two vertices belong to $X_B(D)$.

The following path observation lets us remove an edge of a 5-cycle
when combining connections through two different sides.

\begin{claim}
\label{clm:five-cycle-two-paths}
Let $D$ be a 5-cycle, and let $P$ and $Q$ be two paths
with distinct endpoints in $V(D)$ and all internal vertices
outside $D$. Suppose that their internal vertex sets are
disjoint and that their unordered endpoint pairs are
different.
Then there is an edge $e\in E(D)$ such that
\[
    (D\cup P\cup Q)-e
\]
is 2-edge-connected.
\end{claim}

\begin{proof}
If the endpoints of either path are consecutive on $D$,
delete their joining cycle edge. Replacing that edge by
the external path gives a spanning cycle, and adding the
other path preserves 2-edge-connectivity.

Otherwise, both endpoint pairs are nonconsecutive.
Up to relabelling and reversing the cyclic order, there
are two possibilities:
\[
    \bigl(\{v_1,v_3\},\{v_1,v_4\}\bigr)
    \qquad\text{or}\qquad
    \bigl(\{v_1,v_3\},\{v_2,v_4\}\bigr).
\]
In the first case, delete $v_3v_4$; in the second, delete
$v_1v_2$. In either case, the two subpaths of $D-e$
joining the respective endpoint pairs together cover
every edge of $D-e$. Each such subpath, together with
its external path, forms a cycle. Their union is connected
and has no bridges.
\end{proof}

The next lemma restricts the remaining 5-cycles: either a cycle
with two shortcut pairs in $B$ can be merged, or its connections
through another 2VC block allow an edge deletion.
\begin{lemma}
\label{lem:five-cycle-two-shortcuts-or-nonlocal}
Let $D=v_1v_2v_3v_4v_5$ be a 5-cycle component represented
in $B$. Suppose that at least one of the following holds:
\begin{enumerate}
    \item $D$ has two distinct shortcut pairs in $B$;
    \item $D$ belongs to a block $B'\ne B$ of $\widehat G_S$.
\end{enumerate}

Then, in polynomial time, one can construct a bridgeless
spanning subgraph $S'$ satisfying
\[
    \cost_{A'}(S')\le\cost_{A'}(S)
    \qquad\text{and}\qquad
    \comp(S')<\comp(S).
\]
Each exchange preserves canonicality for Algorithm A and all old
block vertex sets, and satisfies $W_A(S')>W_A(S)$, hence
$\phi_A(S')<\phi_A(S)$.
\end{lemma}

\begin{proof}
For a component cycle $A$, let $F_A$ denote the
corresponding set of edges of $G$.

We first establish a rerouting observation.
Call a pair $\{a,b\}\subseteq X_B(D)$ \emph{admissible}
if there is a cycle of $B$ containing $C,D$ whose
incident edges at $D$ meet $a$ and $b$.
Suppose that $\{a,b\}$ is admissible, witnessed by a
cycle $A$, and let $w\in X_B(D)\setminus\{a,b\}$.
Choose an edge from $w$ represented in $B$.
Since $B-D$ is connected, extend this edge to a path
that first meets $A-D$ at some component vertex.
Combining this path with the portion of $A$ containing
$C$ produces a cycle witnessing at least one of
\[
    \{a,w\},\qquad \{b,w\}.
\]
Thus, at least one of these two pairs is admissible.

\medskip
\noindent
\emph{Case 1: $D$ has two distinct shortcut pairs in $B$.}

Choose a cycle $A$ through $C,D$ that meets two distinct
vertices of $D$. If they form a shortcut pair, we are done.
Otherwise, relabel them as $v_1,v_3$.
Neither $v_2v_4$ nor $v_2v_5$ belongs to $E(G)$, since
either edge would give a spanning $v_1$--$v_3$ shortcut
path in $D$.

If $v_2\in X_B(D)$, the rerouting observation gives an
admissible pair $\{v_1,v_2\}$ or $\{v_2,v_3\}$.
Both are shortcut pairs, so again we are done.

To handle all remaining possibilities, let $H$ be the
graph on $X_B(D)$ whose edges are the shortcut pairs
of $D$. We claim that $H$ is connected.
Indeed, if $|X_B(D)|=3$, its two distinct shortcut
pairs already connect all three vertices.
If $|X_B(D)|\ge4$, the edges of the original 5-cycle
with both endpoints in $X_B(D)$ form a connected
spanning subgraph of $H$, since consecutive vertices
are shortcut pairs.

Define a relation on $X_B(D)$ by declaring $a\sim b$
if $a=b$ or $\{a,b\}$ is not admissible.
This relation is reflexive and symmetric.
It is also transitive: if $a\sim b$ and $b\sim d$,
but $\{a,d\}$ were admissible, the rerouting observation
applied to $b$ would make at least one of $\{a,b\}$
and $\{b,d\}$ admissible, a contradiction.

Thus $\sim$ partitions $X_B(D)$ into equivalence classes,
and a pair is admissible precisely when its endpoints
belong to different classes.
There are at least two classes, because the initial
cycle $A$ supplies an admissible pair.
Since $H$ is connected, some edge of $H$ joins different
classes. This edge is therefore both a shortcut pair
and an admissible pair.

Choose a cycle $A$ witnessing this pair, and let $P_D$
be the corresponding spanning shortcut path in $D$.
Set
\[
    S'
    :=
    \bigl(S\setminus E(D)\bigr)
    \cup E(P_D)\cup F_A.
\]
Writing $k=|E(A)|\ge2$, the edge increase is $k-1$.
The old component $C$ and the new huge component each
receive two credits, while every other component on
$A$ releases at least $15/13$ credits. Hence
\[
    \cost_{A'}(S')-\cost_{A'}(S)
    \le
    k-1-\frac{15}{13}\cdot (k-1)
    =
    -\frac{2}{13}\cdot (k-1)
    <0.
\]

\medskip
\noindent
\emph{Case 2: $D$ belongs to another block $B'\ne B$.}

We may assume that Case 1 does not apply. The 3-matching
property gives $|X_B(D)|\ge3$, while four such vertices on
a 5-cycle would give at least two shortcut pairs. Hence
$|X_B(D)|=3$. Claim~\ref{clm:small-other-sides} gives at most
five vertices in the union of all sides outside $B$. In
particular, for the vertices $W$ on the $B'$-side outside $D$,
\[
    |W|+2\le7.
\]
Since triangle components are excluded, either this
side consists of a single $i$-cycle for $i\in \{4,5\}$, or it has at least one component that is a singleton or pair of singletons.

Choose a cycle $A$ in $B$ through $C,D$ that meets
distinct vertices of $D$. Let $T$ be its endpoint
pair on $D$.

We will choose a cycle $A'$ in $B'$ that also meets
distinct vertices of $D$, and ensure that its endpoint
pair $T'$ differs from $T$. To ensure this, note that $|X_B(D)|\ge 3$ and therefore we are able to update $A$, so that $T$ changes.
The expansions of $A-D$ and $A'-D$ then give two
external paths of $D$ with disjoint internal vertex
sets, because distinct 2VC blocks of $\widehat G_S$ have only
the component vertex $D$ in common.
Claim~\ref{clm:five-cycle-two-paths} supplies an edge
of $D$ that can be deleted after adding these cycles.

\medskip
\noindent
\emph{Case 2a: the $B'$-side consists of a single component that is a 4-cycle or a $5$-cycle $H$.}

All edges represented in $B'$ between $H$ and its other
part lead to $D$. Apply the 3-matching property to the partition
obtained by placing the other block sides with their incident part.
By the 3-matching property, there is a matching of
size three between $H$ and $D$.
Among its three endpoints on $H$,  two vertices are consecutive on $H$.
This pair gives a shortcut of $H$ and, together
with its two matching edges, a two-edge component
cycle through $D,H$.

The selected matching edges meet distinct vertices of $D$;
let $T'$ be this pair. If necessary, reroute $A$ by the earlier
observation so that $T\ne T'$. Let $P_H$ be the spanning
shortcut path of $H$, with $|V(H)|-1$ edges, and let
$e\in E(D)$ be supplied by
Claim~\ref{clm:five-cycle-two-paths}.
Set
\[
    S'
    :=
    \bigl(S\setminus(E(H)\cup\{e\})\bigr)
    \cup E(P_H)\cup F_A\cup F_{A'}.
\]
Shortcutting $H$ and deleting $e$ save two edges.
Since $|E(A')|=2$, the net edge increase is $k$,
where $k=|E(A)|$.
The component $H$ releases at least one credit, and the components
of $A$ other than $C$ release at least
$15(k-1)/13$ credits. Consequently,
\[
    \cost_{A'}(S')-\cost_{A'}(S)
    \le
    k-1-\frac{15}{13}\cdot (k-1)
    =
    -\frac{2}{13}\cdot (k-1)
    <0.
\]

\medskip
\noindent
\emph{Case 2b: There is a component $D'$ on $B'$-side that has
at most two vertices.}

Choose a cycle $A'$ through $D,D'$ meeting distinct vertices
of $D$. If $D'$ is a pair, apply
Lemma~\ref{lem:paired-singleton-cycle} to use both its vertices;
the singleton variant applies otherwise. A vertex of $D$
incident to $B'$ can be prescribed in that lemma.
Let $T'$ be its endpoint pair on $D$.

If $T'=T$, update $A$ as follows.
The standing preprocessing assumptions imply
\[
    |X_B(D)|\ge3:
\]
otherwise, at most two vertices of $D$ would separate
at least three vertices of $D$, together with its
other sides, from the huge component $C$.
Choose $w\in X_B(D)\setminus T'$ and apply the
rerouting observation to $A$.
The resulting cycle still contains $C,D$, and its
endpoint pair contains $w$, so it differs from $T'$.
Replace $A$ by this cycle.

Let $e\in E(D)$ be supplied by
Claim~\ref{clm:five-cycle-two-paths}.
Add $F_A\cup F_{A'}$, delete $e$, and expand the paired
singletons by Lemma~\ref{lem:paired-singleton-accounting}.
Write
\[
    k:=|E(A)|,\qquad h:=|E(A')|.
\]
The external-edge increase after deleting $e$ is $k+h-1$.
The distinguished part $D'$ has available credit at least
$22/9$, and each of the remaining $h-2$ parts on $A'$ has
at least one. These available credits already pay all added
available edges and leftover singleton credits.
Therefore,
\begin{align*}
    \cost_{A'}(S')-\cost_{A'}(S)
    &\le
    k+h-1-\frac{15}{13}\cdot (k-1)
           -\frac{22}{9}-(h-2)\\
    &=
    -\frac{70}{117}-\frac{2}{13}\cdot (k-2)<0.
\end{align*}

In both subcases, the two external paths and $D-e$
form a 2-edge-connected subgraph. The retained
components along the two cycles attach to this
subgraph without creating bridges.
Thus the resulting merged component is 2-edge-connected.

Every exchange merges at least two components, so
$\comp(S')<\comp(S)$.
All path searches and reroutings can be performed
in polynomial time. In Case~1, admissibility of each
of the at most ten vertex pairs can also be tested
by a standard vertex-disjoint-path computation.
\end{proof}

\paragraph{Local, special 5-cycles.}
Assume that neither case of Lemma~\ref{lem:five-cycle-two-shortcuts-or-nonlocal}
applies. Then every
5-cycle represented in $B$ is local to $B$: it belongs to no other
2VC block of $\widehat G_S$. Moreover, we may assume that every such cycle is
special in the following sense. Indeed, it has at least three
vertices incident to edges represented in $B$, by separator exclusion.
Four such vertices would yield two shortcut pairs. Exactly three
remain, and they contain a consecutive pair on a 5-cycle; any second
shortcut pair has already been excluded.

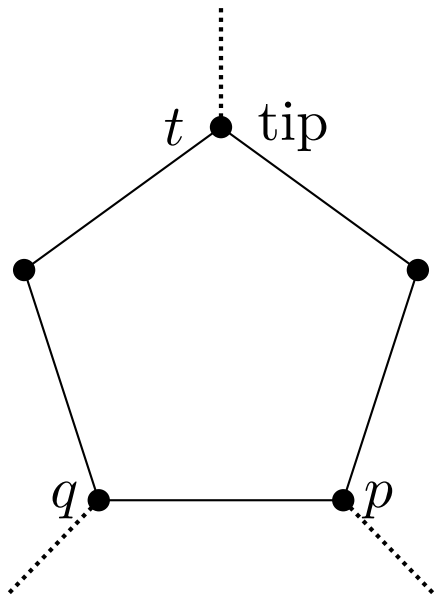
\begin{figure}[t]
\centering
\begin{tikzpicture}[scale=1.05]
\coordinate (t) at (0,1.3);
\coordinate (a) at (1.24,0.4);
\coordinate (p) at (0.77,-1.05);
\coordinate (q) at (-0.77,-1.05);
\coordinate (b) at (-1.24,0.4);
\draw (t)--(a)--(p)--(q)--(b)--(t);
\draw[densely dotted,thick] (t)--(0,2.05);
\draw[densely dotted,thick] (p)--(1.35,-1.65);
\draw[densely dotted,thick] (q)--(-1.35,-1.65);
\foreach \v in {t,a,p,q,b} \fill (\v) circle (2pt);
\node[left=3pt] at (t) {$t$};
\node[right=3pt] at (t) {tip};
\node[right] at (p) {$p$};
\node[left] at (q) {$q$};
\end{tikzpicture}
\caption{A special 5-cycle. Only $t,p,q$ have neighbors outside
the cycle, indicated by dotted edges. The pair $\{p,q\}$ is a
shortcut pair, whereas neither $\{t,p\}$ nor $\{t,q\}$ is one.}
\label{fig:special-five-cycle}
\end{figure}

\begin{definition}[Special 5-cycle]
\label{def:special-five-cycle}
A 5-cycle component $F$ is \emph{special} if exactly three vertices
of $F$ have a neighbour outside $V(F)$. These vertices can be
denoted by $t,p,q$ so that $p,q$ are consecutive on $F$, whereas
neither $\{t,p\}$ nor $\{t,q\}$ is a shortcut pair.
We call $t$ the \emph{tip} of $F$, and $p,q$ its
\emph{non-tip vertices}.
\end{definition}
Figure~\ref{fig:special-five-cycle} illustrates this configuration.
The two unmarked cycle vertices have no neighbors outside $F$;
the designation ``non-tip'' refers only to $p,q$.

In particular, $\{p,q\}$ is the unique shortcut pair among the
vertices of a special 5-cycle that have neighbours outside the
cycle. By Lemma~\ref{lem:ShortcutAdjacentToLarge}, only its tip
can have a neighbour in $C$. Indeed, an edge from $p$ to $C$,
together with any edge from $q$ to another component represented
in $B$, would give a successful exchange; the argument for $q$
is symmetric.

We record one further consequence for later use. Write
\[
 F=tapqbt.
\]
Then $a$ and $b$ have degree two in $G$. They have no neighbours
outside $F$, and any of the possible additional edges $aq$, $ab$,
or $bp$ would make $\{t,p\}$ or $\{t,q\}$ a shortcut pair.
Consequently, every feasible solution contains the four edges
\[
 ta,\quad ap,\quad qb,\quad bt.
\]

\subsection{Eliminating 8- and 7-cycle components}
\label{sec:ecss-A-eight-seven}
After the reductions in Section~\ref{subsec:gluing-small-cycles-to-huge},
the current 2VC block $B$ of $\widehat G_S$ contains the huge component
$C$ and only 5-, 6-, 7-, or 8-cycle components. Every 5-cycle in $B$
is local to $B$ and special. We first eliminate 8-cycles, and then
7-cycles. Components represented in another 2VC block $B'$ need not
satisfy these restrictions; their credits are accounted for separately.

\begin{claim}
\label{clm:seven-eight-small-other-block}
Suppose a $t$-cycle $D$, where $t\in\{7,8\}$, belongs to a
block containing a singleton or a pair of singletons $H$. Then we can find a bridgeless canonical weak 2-edge-cover $S'$
in polynomial time with $\cost_{A'}(S')\le\cost_{A'}(S)$ and fewer
connected components.

Each exchange preserves canonicality for Algorithm A and all old
block vertex sets, and satisfies $W_A(S')>W_A(S)$, hence
$\phi_A(S')<\phi_A(S)$.
\end{claim}
\begin{proof}
Choose a component cycle $A$ through $D,H$. If $H$ is a pair,
use Lemma~\ref{lem:paired-singleton-cycle} so both its vertices
are used. Expand every pair according to
Lemma~\ref{lem:paired-singleton-accounting}.
The distinguished part has available credit at least $22/9$,
the cycle $D$ has at least $21/13$, and all other parts have
available credit at least one. With $k=|E(A)|$,
\[
 \cost_{A'}(S')-\cost_{A'}(S)
 \le k+2-\frac{21}{13}-\frac{22}{9}-(k-2)
 =-\frac7{117}<0.
\]
The expansion is bridgeless and decreases $\comp(S)$.
\end{proof}

\paragraph{Global shortcut pairs of 7- and 8-cycles.}
The following standard shortcut consequence follows from the
contractibility argument in Cases 2.1 and 2.2 of the proof of
\cite[Lemma 11]{HLL}; we do not repeat that case analysis.
It applies to the set of all vertices having neighbours outside
the cycle, without prescribing the block containing those edges.
In the absence of a shortcut, that argument forces at least six
internal selected edges for a 7-cycle and at least seven for an
8-cycle. The resulting $7/6$- or $8/7$-contractibility is excluded
under our preprocessing parameters, for which $\alpha\ge11/9$.

\begin{lemma}\label{lem:global-seven-eight-shortcut}
Under the standing structured-graph assumptions, let $D$ be a
cycle component of length seven or eight. Put
\[
 X(D):=\{v\in V(D):N_G(v)\setminus V(D)\ne\emptyset\}.
\]
Then $X(D)$ contains a shortcut pair of $D$. Such a pair and a
corresponding spanning shortcut path can be found in polynomial
time. The external edges at the two endpoints need not be
represented in the same 2VC block of the component graph.
\end{lemma}

\paragraph{Seven- and eight-cycles with three neighbours in $C$.}

\begin{lemma}
\label{lem:78withLarge}
Let $D=v_1\cdots v_t$ be a cycle component in $B$, where
$t\in\{7,8\}$, and suppose that
\[
 |N_G(V(C))\cap V(D)|\ge3.
\]
Then one can find in polynomial time a bridgeless spanning
subgraph $S'$ with no greater cost and fewer components.
Each exchange preserves canonicality for Algorithm A and all old
block vertex sets, and satisfies $W_A(S')>W_A(S)$, hence
$\phi_A(S')<\phi_A(S)$.
\end{lemma}

\begin{proof}
Write $X:=X_B(D)$ and
\[
 Y:=N_G(V(C))\cap V(D),\qquad Y\subseteq X,\quad |Y|\ge3.
\]
If a shortcut pair has one endpoint in $Y$ and the other in $X$,
apply Lemma~\ref{lem:ShortcutAdjacentToLarge}. We may therefore
assume no such pair exists. In particular, no cycle edge joins
a vertex of $Y$ to another vertex of $X$.

\medskip\noindent
\emph{Case 1: $|X|=3$.}
Here $Y=X$. By Claim~\ref{clm:small-other-sides},
\[
 |R_B(D)|\le10-t\le3.
\]
If $R_B(D)\ne\emptyset$, the absence of triangle components and
the sizes of ordinary 2EC components imply that another block
containing $D$ contains a singleton or a pair of singletons.
Claim~\ref{clm:seven-eight-small-other-block} gives a successful
exchange. Otherwise $D$ is local to $B$, so $X(D)=X$.
Lemma~\ref{lem:global-seven-eight-shortcut} then gives a shortcut
pair with both endpoints in $Y$, contradicting the initial
exclusion. This settles Case 1.

\medskip\noindent
\emph{Case 2: $|X|\ge4$.}
The set $Y$ is independent in the cycle $D$. If $t=7$, then
$|Y|=3$, and every vertex outside $Y$ has a cycle neighbour in
$Y$: otherwise that vertex together with $Y$ would be an
independent set of size four in a 7-cycle. Since $X\setminus Y$
is nonempty, this contradicts the initial exclusion.

Thus $t=8$. If $|Y|=4$, it is one alternating class of $D$,
and every other vertex has a neighbour in $Y$. Hence $X=Y$.
If $|Y|=3$, choose $z\in X\setminus Y$. The initial exclusion
implies that $Y\cup\{z\}$ is independent in $D$, and hence is
an alternating class of four vertices. Every vertex outside
that class has two neighbours in the class, at least one of
which belongs to $Y$. Thus $X=Y\cup\{z\}$ in this case as well.
After relabelling, we have
\[
 t=8,\qquad X=\{v_1,v_3,v_5,v_7\}.
\]

If $B$ has at least three part vertices, choose a component
cycle $A$ through $C,D$ with $k\ge3$ parts and add $F_A$.
The exclusions already established in $B$ give
\[
 \cost_{A'}(S')-\cost_{A'}(S)
 \le k-\frac{24}{13}-\frac{15}{13}\cdot (k-2)
 =\frac{6-2k}{13}\le0.
\]
This merge increases $W_A$, preserves the marked edges, and
strictly decreases $\phi_A$. Hence assume $B$ consists only
of $C,D$. Then $Y=X$.

By Lemma~\ref{lem:global-seven-eight-shortcut}, $X(D)$ contains
a shortcut pair. Its endpoints cannot both belong to $X$, by
the initial exclusion. Consequently some vertex of
$\{v_2,v_4,v_6,v_8\}$ has a neighbour outside $D$ through a
block $B'\ne B$. Relabel so that this vertex is $v_2$.
If $B'$ contains a singleton or a pair of singletons, use
Claim~\ref{clm:seven-eight-small-other-block}. Otherwise all
its parts are ordinary 2EC components.

Choose a part $H\ne D$ of $B'$ that is not a 4-cycle, if one
exists. Split $D$ into two adjacent auxiliary vertices, assigning
the edges incident to $v_2$ to one and all other incident edges
to the other. Both classes are nonempty, since otherwise $v_2$
would be a cut vertex of $G$. The split graph is 2VC.
A cycle containing the auxiliary edge and $H$ contracts to a
component cycle $A'$ through $D,H$, meeting $D$ at $v_2$ and
some $v_j\ne v_2$.

If instead every part of $B'-D$ is a 4-cycle, choose one such
part $H$ and split it by its opposite pairs as in
Lemma~\ref{lem:simultaneous-four-cycle-shortcuts}. The 3-matching
property ensures that both classes have incident edges in $B'$.
Perform also the split of $D$ just described. A cycle containing
both auxiliary edges gives a cycle $A'$ meeting $D$ at $v_2,v_j$
and shortcutting $H$. Write $P_H$ for the resulting spanning
shortcut path. Let $d=1$ in this case and $d=0$ otherwise.

Choose $e_1=v_1x$ and $e_2=v_3y$ with $x,y\in V(C)$;
the vertices $x,y$ may coincide. Start with
\[
 S':=(S\setminus\{v_1v_2\})\cup F_{A'}\cup\{e_1,e_2\},
\]
and, if $d=1$, additionally replace $E(H)$ by $E(P_H)$.
The graph $D-v_2$, together with $C,e_1,e_2$, is bridgeless.
The external $v_2$--$v_j$ path supplied by $A'$ and the retained
edge $v_2v_3$ join $v_2$ to this graph without a bridge. This
also holds for $j=3$, when they form a cycle at $v_3$.
All other retained 2EC components on $A'$ are absorbed without
introducing a bridge. Thus $S'$ is bridgeless and has fewer
connected components.

Put $h=|E(A')|$. The net edge increase is $h+1-d$, the two
credits of $C$ pay for the new huge component, and $D$ releases
$24/13$. If $d=0$, the distinguished part $H$ releases at least
$15/13$, and each other part releases at least one. Hence
\[
 \cost_{A'}(S')-\cost_{A'}(S)
 \le h+1-\frac{24}{13}-\frac{15}{13}-(h-2)=0.
\]
If $d=1$, every part of $A'-D$ releases at least one, giving
\[
 \cost_{A'}(S')-\cost_{A'}(S)
 \le h-\frac{24}{13}-(h-1)=-\frac{11}{13}<0.
\]
All marked edges remain selected, and the new component contains
$C$ and additional vertices. Therefore $W_A$ strictly increases
and $\phi_A$ strictly decreases. All choices involve paths,
matchings, or cycles through prescribed edges and can be made
in polynomial time.
\end{proof}

\paragraph{Eliminating 8-cycles.}

\begin{lemma}
\label{lem:gluing-eight-cycle}
Assuming Lemma~\ref{lem:78withLarge}, if $B$ contains an
8-cycle component $D$, then a bridgeless spanning subgraph $S'$
of no greater cost and fewer components can be found in
polynomial time.
Each exchange preserves canonicality for Algorithm A and all old
block vertex sets, and satisfies $W_A(S')>W_A(S)$, hence
$\phi_A(S')<\phi_A(S)$.
\end{lemma}
\begin{proof}
If $B$ has at least three part vertices, choose a cycle
$A$ through $C,D$ with $k=|E(A)|\ge3$, and set $S'=S\cup F_A$.
The merged component is huge. Therefore
\[
 \cost_{A'}(S')-\cost_{A'}(S)
 \le k+2-2-\frac{24}{13}-\frac{15}{13}\cdot (k-2)
 =\frac{6-2k}{13}\le0.
\]

Otherwise, $B$ consists of $C,D$ and their parallel edges.
In the block decomposition, partition the original vertices
into the $C$-side and the $D$-side of $B$. All edges between
these sides join $C$ to $D$. Each side has at least three
vertices, so the 3-matching property gives three edges with
distinct endpoints in $D$ and distinct endpoints in $C$.
Consequently $|N_G(V(C))\cap V(D)|\ge3$, and
Lemma~\ref{lem:78withLarge} applies.
\end{proof}

\paragraph{Three external paths at a 7-cycle.}
We record the edge-deletion argument before using it in the
7-cycle case. The paths in the following claim are distinct and
edge-disjoint; they may share endpoints on the cycle.

\begin{claim}
\label{clm:seven-cycle-three-paths}
Let $D$ be a 7-cycle, and let $P_1,P_2,P_3$ be external paths
whose sets of internal vertices are pairwise disjoint. Let
$T_i$ be the two-element set of endpoints of $P_i$.
Suppose that
\[
 T_2\ne T_3,\qquad T_1\setminus(T_2\cup T_3)\ne\emptyset.
\]
Then an edge $e\in E(D)$ can be found such that
\[
 \left(D\cup P_1\cup P_2\cup P_3\right)-e
\]
is 2-edge-connected.
\end{claim}
\begin{proof}
The three endpoint pairs are pairwise distinct, and their
union contains at least four vertices. For an edge $e$ of $D$,
write $Q=D-e$. It suffices that the three subpaths of $Q$
joining the endpoints of $P_1,P_2,P_3$ together cover every
edge of $Q$. Indeed, each such subpath together with its
external path is a cycle. The union is then connected and
every edge belongs to a cycle.

If some $T_i$ consists of consecutive vertices of $D$, choose
their joining edge for $e$. Its replacement by $P_i$ gives
a spanning cycle, and adding the other external paths
preserves 2-edge-connectivity.

Assume now that no endpoint pair is consecutive. Since a
7-cycle has independence number three, two consecutive cycle
vertices are endpoints of different external paths. Label
them $v_1,v_7$, and write the corresponding endpoint pairs
as $\{v_1,v_i\}$ and $\{v_7,v_j\}$.
If $i\ge j$, the two corresponding subpaths cover
$D-v_1v_7$, so $e=v_1v_7$ works.
Otherwise,
\[
 3\le i<j\le5.
\]
Write the third pair as $\{v_a,v_b\}$ with $a<b$.
We have $b\ge a+2$, and this pair differs from the first two.

If $b\le i$, the only possibilities are
\[
 (i,j,a,b)=(4,5,2,4)
 \quad\text{or}\quad
 (4,5,1,3).
\]
In the first case choose $e=v_1v_2$, and in the second choose
$e=v_3v_4$. In each case the three subpaths of $D-e$ cover
all its edges. The case $a\ge j$ follows by reversing the
cyclic order.

It remains that $b>i$ and $a<j$. If $b<j$, necessarily
$i=3,b=4,j=5$ and $a\in\{1,2\}$; choose $e=v_3v_4$.
The case $a>i$ is symmetric. In the remaining case,
\[
 a\le i<j\le b,
\]
the third subpath covers the gap between the first two in
$D-v_1v_7$. Thus $e=v_1v_7$ works.
\end{proof}

\paragraph{Seven-cycle exchanges and their budgets.}
After applying Lemma~\ref{lem:gluing-eight-cycle}, we may assume
that $B$ contains no 8-cycle. Let $D$ be a 7-cycle represented in $B$. Every
component represented in $B$ other than $C$ is now a 5-, 6-, or
7-cycle. A $t$-cycle has $3t/13$ credits, while $C$ and every new
huge component have two credits.

For a cycle $A$ in the component multigraph, let $F_A$ denote
the corresponding edges of $G$. Its length counts component
vertices, or equivalently edges, with two-edge cycles allowed.
The exchanges below preserve bridgelessness and the marked edges,
have nonincreasing gluing cost, and merge blocks. They therefore
strictly decrease $\phi_A$ and are successful in the sense defined
in the preliminaries. They also reduce the number of components.

\begin{lemma}
\label{lem:seven-cycle-sufficient-exchanges}
A successful exchange can be constructed in each of the following
situations:
\begin{enumerate}
 \item A component cycle through $C,D$ contains another 6- or
       7-cycle.
 \item A component cycle through $C,D$ has length at least five.
 \item A component cycle through $C,D$ can be chosen so that its
       two incident edges at some cycle component form a shortcut
       pair in that component.
 \item A four-component cycle through $C,D$ can be augmented by
       replacing a further 5-cycle with a spanning shortcut path
       and joining its endpoints to the merged component by two
       edges.
 \item A component cycle through $C$ of length at least four
       omits $D$, and $D$ can subsequently be joined to its merged
       component by a spanning shortcut path and two edges.
\end{enumerate}
Each exchange preserves canonicality for Algorithm A and all old
block vertex sets, and satisfies $W_A(S')>W_A(S)$, hence
$\phi_A(S')<\phi_A(S)$.
\end{lemma}

\begin{proof}
Let $k$ be the length of the component cycle. The two credits
assigned to its merged component cancel those of $C$.
In the first case, the remaining released credits are at least
$21/13+18/13+15(k-3)/13$. Hence
\[
 \cost_{A'}(S')-\cost_{A'}(S)
 \le k-\frac{21+18+15(k-3)}{13}
 =\frac{6-2k}{13}\le0.
\]
In the second case,
\[
 \cost_{A'}(S')-\cost_{A'}(S)
 \le k-\frac{21}{13}-\frac{15(k-2)}{13}
 =\frac{9-2k}{13}<0.
\]
The third case saves an additional selected edge, giving
\[
 \cost_{A'}(S')-\cost_{A'}(S)\le\frac{9-2k}{13}-1<0.
\]

In the fourth case, the initial four-component merge increases
the cost by at most $1/13$. The additional shortcut replacement
and its two connecting edges increase the edge count by one and
release $15/13$ credits. The combined change is therefore at most
\[
 \frac1{13}+1-\frac{15}{13}=-\frac1{13}.
\]
These operations are performed as a single exchange; the
intermediate subgraph need not have nonincreasing cost.

In the fifth case, the first merge has cost change at most
$(15-2k)/13$. Attaching $D$ by a shortcut then changes the cost
by at most $1-21/13=-8/13$. Consequently,
\[
 \cost_{A'}(S')-\cost_{A'}(S)\le\frac{7-2k}{13}<0.
\]
Every construction merges the participating components into a
bridgeless component and leaves the other components unchanged.
\end{proof}

\paragraph{A shortcut pair in a 7-cycle.}
Recall that $X_B(D)$ denotes the vertices of $D$ incident to
intercomponent edges represented in $B$.

\begin{claim}
\label{clm:seven-shortcut-in-block}
Either a preceding exchange applies, or $X_B(D)$ contains a
shortcut pair.
\end{claim}

\begin{proof}
The 3-matching property gives $|X_B(D)|\ge3$. If $X_B(D)$ contains
no shortcut pair, it contains no consecutive vertices of $D$.
The independence number of a 7-cycle is three, so, after relabelling,
\[
 D=v_1\cdots v_7v_1,
 \qquad X_B(D)=\{v_1,v_3,v_5\}.
\]
Put $W:=\{v_2,v_4,v_6,v_7\}$. The only edge of $G[W]$ is
$v_6v_7$. To see this, each possible additional edge in $G[W]$
gives a spanning shortcut path with endpoints in $X_B(D)$, as
listed below:
\[
\begin{array}{c|l}
 \text{additional edge}&\text{shortcut path}\\ \hline
 v_2v_4&v_1v_7v_6v_5v_4v_2v_3\\
 v_2v_6&v_1v_7v_6v_2v_3v_4v_5\\
 v_2v_7&v_1v_2v_7v_6v_5v_4v_3\\
 v_4v_6&v_3v_2v_1v_7v_6v_4v_5\\
 v_4v_7&v_5v_6v_7v_4v_3v_2v_1
\end{array}
\]

If $D$ is local to $B$, the vertices of $W$ have no neighbours
outside $D$. Their degree requirements force at least seven
selected edges inside $G[V(D)]$: eight incidences are required,
and only $v_6v_7$ can count twice. Thus $D$ is a forbidden
contractible subgraph.

Otherwise, Claim~\ref{clm:small-other-sides} gives
$|R_B(D)|\le3$. Since triangle components have been excluded,
an external block contains $D$ and a component with at most two
vertices. Apply Claim~\ref{clm:seven-eight-small-other-block},
with its required endpoint condition for pairs of singletons.
\end{proof}

\paragraph{Reducing the component configuration.}
The next argument uses paths whose endpoints lie on a chosen
component cycle and whose internal vertices lie outside it.
It does not require a longest-cycle algorithm.

\begin{claim}
\label{clm:seven-component-reduction}
Assume that the preceding lemmas are applicable, including the
endpoint condition in
Claim~\ref{clm:seven-eight-small-other-block}.
Either a successful exchange can be found in polynomial time,
or $B$ has precisely four part vertices:
\[
 C,\quad D,\quad D_1,\quad D_2,
\]
where $D_1,D_2$ are local, special 5-cycles.
In the exchange alternative, $S'$ is a bridgeless canonical weak
2-edge-cover for Algorithm A, preserves each old block inside a
single new block, and satisfies
\[
 \cost_{A'}(S')\le\cost_{A'}(S),\qquad
 W_A(S')>W_A(S),\qquad \phi_A(S')<\phi_A(S).
\]
The other alternative changes only the structural description,
not the selected edge set.
\end{claim}

\begin{proof}
If $B$ has only $C,D$, the 3-matching property gives three vertices
of $D$ adjacent to $C$, and Lemma~\ref{lem:78withLarge} applies.
Otherwise choose a component cycle $A$ through $C,D$ of length
at least three. If it contains another 6- or 7-cycle, has length
at least five, or shortcuts a component, apply
Lemma~\ref{lem:seven-cycle-sufficient-exchanges}.

Suppose first that $A$ is a triangle. If $B$ contains another
vertex, 2-vertex-connectivity provides a path with distinct
endpoints on $A$ and at least one internal vertex outside $A$.
Together with the two-edge subpath of $A$ between its endpoints,
this gives a cycle through $C,D$ of length at least four.
Replace $A$ by this cycle and apply the preceding exchanges if
its length is at least five.

If $B$ consists of precisely the triangle, its third component
is a special 5-cycle $D_1$. At most two vertices of $D$ are
adjacent to $C$, by Lemma~\ref{lem:78withLarge}, and only the
tip of $D_1$ can be adjacent to $C$. These at most three vertices
separate the side containing $D,D_1$ from $C$. That side contains
at least $12-3=9$ vertices after their removal, whereas $C$ has
at least 26 vertices. Extending a smaller separator to three
vertices if necessary gives a forbidden large 3-vertex cut.

It remains to consider a four-component cycle $A$. Its two
vertices other than $C,D$ represent special 5-cycles. Let $H$
be a connected component of $B-V(A)$. By 2-vertex-connectivity,
$H$ has at least two distinct neighbours on $A$.

If two such neighbours are consecutive on $A$, join them by
a path with internal vertices in $H$. Together with the
three-edge subpath of $A$, this gives a cycle of length at least
five through $C,D$. We may therefore assume that the neighbours
of $H$ are exactly two opposite vertices $p,q$ of $A$.

Unless $C,D$ are opposite and $\{p,q\}=V(A)\setminus\{C,D\}$,
one of the two-edge $p$--$q$ subpaths of $A$ contains both $C,D$.
In this situation, a $p$--$q$ path with at least two internal
vertices in $H$ again gives a cycle of length at least five
through $C,D$.

If no such path exists, $H$ consists of a single vertex $Z$.
Indeed, every vertex of $H$ lies on a $p$--$q$ path with interior
in $H$, by 2-vertex-connectivity and $N_B(H)=\{p,q\}$. If all
these paths have length two, every vertex of $H$ is adjacent
to both $p,q$; an edge inside a non-singleton connected $H$
would then give a path of length three. The four-component
cycle through $C,D,Z$ either contains another 6- or 7-cycle,
or $Z$ is a special 5-cycle. In the latter case all external
neighbours of $Z$ lie in the components of $A$, since $Z$ is
local to $B$. Its two adjacent non-tip vertices therefore
allow a joining operation using a shortcut path to the merge of $A$. Apply the
fourth case of
Lemma~\ref{lem:seven-cycle-sufficient-exchanges}.

The only remaining possibility for every nonempty $H$ is that
$C,D$ are opposite on $A$ and $N_B(H)=\{p,q\}$, where $p,q$
are the other two vertices of $A$. In particular, neither
$C$ nor $D$ has a neighbour outside $A$. A $p$--$q$ path through
$H$, together with $pCq$, gives a component cycle $A'$ through
$C$ of length at least four that omits $D$.
All neighbours of $D$ represented in $B$ belong to $A'$.
By Claim~\ref{clm:seven-shortcut-in-block}, $D$ has a shortcut
pair incident to $B$, unless another exchange already applies.
Hence $D$ can be attached to the merge of $A'$ by that shortcut
and two edges. Apply the fifth case of
Lemma~\ref{lem:seven-cycle-sufficient-exchanges}.

Thus, if no successful exchange has been found, $B$ has precisely
the four part vertices of $A$. The paths used above can
be found by graph searches and vertex-disjoint path computations,
so the reduction is polynomial-time.
\end{proof}

\paragraph{The remaining four-component configuration.}
Suppose that $B$ has precisely four part vertices: the huge
component $C$, a 7-cycle $D=v_1\cdots v_7v_1$, and two local,
special 5-cycles $D_1,D_2$. We assume that none of the preceding
exchanges applies. Write
\[
 D_i=t_i a_i p_i q_i b_i t_i,\qquad i\in\{1,2\},
\]
where $t_i$ is the tip of $D_i$. Thus $t_i,p_i,q_i$ are precisely
the vertices of $D_i$ with external neighbours, $p_i,q_i$ are
consecutive, and neither forms a shortcut pair with $t_i$.
As established above, $a_i,b_i$ have degree two in $G$.

Recall that $X_B(D)$ is the set of vertices of $D$ incident to
intercomponent edges represented in $B$. We use the credits
$\cre_{A'}(D)=21/13$, $\cre_{A'}(D_i)=15/13$, one credit for a 4-cycle,
and two credits for a large component. As above, an exchange
preserves bridgelessness and the marked edges, does not increase
cost, and merges blocks. Consequently it strictly decreases
$\phi_A$ as well as the number of components.

By Lemma~\ref{lem:78withLarge}, at most two vertices of $D$
have neighbours in $C$. By
Lemma~\ref{lem:ShortcutAdjacentToLarge}, only the tip of each
$D_i$ can have a neighbour in $C$. In fact, all four of these
possible edges to other components exist: otherwise at most three vertices
separate the side containing $D,D_1,D_2$ from $C$. After their
removal, the former side has at least $17-3=14$ vertices and
the latter contains $C$, which has at least 26 vertices. This
contradicts the exclusion of large 3-vertex cuts. Here any sides
belonging to other blocks are placed with their corresponding
component; they do not introduce further edges across the cut.
A separator of size less than three can be enlarged if needed.
Consequently, exactly two vertices of $D$, and both tips
$t_1,t_2$, have neighbours in $C$.

\begin{lemma}
\label{lem:seven-distinct-matching-sets}
Every external neighbour of $p_i$ or $q_i$ belongs to $D$.
Moreover, for each $i\in\{1,2\}$, one can choose a two-edge
matching $M_i$ from $\{p_i,q_i\}$ to $V(D)$ so that the two
endpoint sets $T_1,T_2\subseteq V(D)$ satisfy $T_1\ne T_2$.
\end{lemma}

\begin{proof}
The vertices $p_i,q_i$ have no neighbours in $C$, and locality
excludes neighbours in components outside $B$. Suppose that
a non-tip vertex of $D_1$ has a neighbour in $D_2$. If $p_1,q_1$
can be joined to distinct components $D,D_2$, then the component
cycle $D_1,D_2,C,D,D_1$ shortcuts $D_1$, giving a successful
exchange. Since both $p_1,q_1$ have external neighbours, the
absence of this exchange forces all their external neighbours
to lie in $D_2$.

They cannot both have $t_2$ as their only external neighbour,
since $\{t_1,t_2\}$ would be a non-trivial 2-vertex cut.
Thus some non-tip vertex of $D_2$ has a neighbour in $D_1$.
The symmetric argument then forces all external neighbours
of $p_2,q_2$ to lie in $D_1$. Deleting $t_1,t_2$ now separates
the other eight vertices of $D_1\cup D_2$ from the rest of $G$,
again a contradiction. Hence all external neighbours of the
four non-tip vertices lie in $D$.

For each $i$, both $p_i,q_i$ have neighbours in $D$. If there
is no two-edge matching, they have the same unique external
neighbour $z$, making $\{t_i,z\}$ a non-trivial 2-vertex cut.
Thus the required matchings exist.

Suppose that their endpoint sets cannot be chosen distinct.
Then every such matching for either 5-cycle has one fixed
endpoint set $\{x,y\}$. All external neighbours of $p_i,q_i$
must consequently lie in $\{x,y\}$: any third neighbour could
be matched together with a neighbour of the other non-tip vertex.

For each $i$, combine a matching with the spanning
$p_i$--$q_i$ path in $D_i$. The resulting two $x$--$y$ paths
each have length six and are internally disjoint. Their union
is a 12-cycle on
\[
 U:=V(D_1)\cup V(D_2)\cup\{x,y\}.
\]
Every feasible solution contains the eight edges incident to
$a_1,b_1,a_2,b_2$. Each of $p_1,q_1,p_2,q_2$ still needs one
additional incident edge, and all its neighbours belong to $U$.
At least two further edges must therefore be selected inside
$G[U]$. Every feasible solution uses at least ten edges in
$G[U]$, making the displayed 12-cycle $6/5$-contractible,
contrary to preprocessing.
\end{proof}

The conclusion concerns the endpoint sets of the chosen matchings;
it does not assert that the full external neighbourhoods of
$\{p_1,q_1\}$ and $\{p_2,q_2\}$ are different.

\begin{claim}
\label{clm:seven-final-shortcut}
Either a preceding small-component exchange applies, or
$X_B(D)$ contains a shortcut pair of $D$.
\end{claim}

\begin{proof}
The 3-matching property gives $|X_B(D)|\ge3$.
Suppose first that $D$ is non-local to $B$. If $|X_B(D)|=3$,
deleting these three vertices separates the other four vertices
of $D$, together with all the other sides of $D$ in the block
decomposition, from $C$. The exclusion of large 3-vertex cuts
implies that those other sides contain at most three vertices
in total. Since triangle components have been excluded, a block
on another side contains $D$ and a component with at most two
vertices. The preceding small-component exchange applies.
Otherwise $|X_B(D)|\ge4$, so two of its vertices are consecutive
on the 7-cycle and form a shortcut pair.

Now suppose that $D$ is local to $B$ and that $X_B(D)$ contains
no shortcut pair. In particular, it contains no consecutive
vertices. Up to relabelling,
\[
 X_B(D)=\{v_1,v_3,v_5\}.
\]
Put $W:=\{v_2,v_4,v_6,v_7\}$. Its vertices have no external
neighbours. Moreover, $G[W]$ contains only $v_6v_7$: each
possible additional edge gives a shortcut pair in $X_B(D)$,
as witnessed by the following spanning paths:
\[
\begin{array}{c|l}
 v_2v_4&v_1v_7v_6v_5v_4v_2v_3\\
 v_2v_6&v_1v_7v_6v_2v_3v_4v_5\\
 v_2v_7&v_1v_2v_7v_6v_5v_4v_3\\
 v_4v_6&v_3v_2v_1v_7v_6v_4v_5\\
 v_4v_7&v_5v_6v_7v_4v_3v_2v_1
\end{array}
\]
The degree requirements of the four vertices of $W$ force at
least seven selected edges inside $G[V(D)]$: they require eight
incidences, and only $v_6v_7$ can count twice. Thus $D$ is a
forbidden contractible subgraph.
\end{proof}

\paragraph{Choosing a path through an external block.}
We use the two-4-cycle shortcut property from the preceding
gluing argument: if a component cycle contains two 4-cycles,
one can find a component cycle that shortcuts two 4-cycles.
This immediately gives a successful exchange. Indeed, if the
resulting cycle has $r$ components, each with at least one credit,
then
\[
 \cost_{A'}(S')-\cost_{A'}(S)\le r-2+2-r=0.
\]

\begin{claim}
\label{clm:seven-final-external-path}
Let $w\in V(D)$ have an external neighbour through a block
$B'\ne B$. Either a preceding exchange applies, or one can
find a component cycle $A'$ through $D$ in $B'$ whose expansion
contains an external path of $D$ with one endpoint $w$ and
the other endpoint distinct from $w$, and which satisfies
one of the following:
\begin{enumerate}
 \item Every component of $A'$ other than $D$ has at least one
       credit, and at least one has at least $15/13$ credits.
 \item $A'$ consists of $D$ and one 4-cycle, and shortcuts that
       4-cycle.
\end{enumerate}
All retained components, together with this external path, are
bridgeless after its endpoints are joined inside a
2-edge-connected subgraph.
\end{claim}

\begin{proof}
If $B'$ contains a singleton or a pair of singletons, apply
the preceding small-component exchange. We may thus assume
that all its components are 2-edge-connected and have at least
four vertices.

There is an edge represented in $B'$ incident to a vertex of
$D$ different from $w$. Otherwise deleting $w$ would separate
the side of $B'$ from $D-w$, contrary to 2-vertex-connectivity
of $G$.

First suppose that $B'$ contains a component $H\ne D$ that
is not a 4-cycle. Split the vertex $D$ of $B'$ into two vertices
$d_w,d_*$: edges incident to $w$ attach to $d_w$, and the other
edges incident to $D$ attach to $d_*$. Denote the resulting
graph by $K$. Both new vertices have neighbours, and
$K-\{d_w,d_*\}=B'-D$ is connected.

There is a $d_w$--$d_*$ path through $H$ in $K$. Indeed, the
two-path form of Menger's theorem gives such a path unless
a single vertex separates $H$ from $\{d_w,d_*\}$. Neither
$d_w$ nor $d_*$ is such a separator, since deleting either
leaves $B'-D$ and the other endpoint connected. A separator
$z\notin\{d_w,d_*\}$ would also separate $H$ from $D$ after
identifying $d_w,d_*$, contradicting 2-vertex-connectivity
of $B'$. Identifying the two endpoints of the path therefore
gives the required component cycle $A'$. Its edges at $D$
meet $w$ and a different vertex. Since $H$ is not a 4-cycle,
it has at least $15/13$ credits, and the first alternative holds.

Suppose instead that every component of $B'$ other than $D$
is a 4-cycle. If there are at least two, they lie on a common
component cycle, and the two-4-cycle shortcut exchange applies.
Thus we may assume that $B'$ consists of $D$ and a single
4-cycle $F$.

The 3-matching property gives a matching of three edges between
$D$ and $F$. To apply it, place all other block sides attached
to $F$ with $F$, and the remaining vertices with $D$; the edges
across this partition are exactly the edges between $D$ and $F$.
Choose this matching to saturate $w$. This is always possible:
if $w$ is unmatched, take an edge $wx$ with $x\in V(F)$ and
replace the matching edge incident to $x$ by $wx$; if $x$ is
unmatched, add $wx$ and discard any other matching edge.

Among the other two matched vertices of $F$, at least one is
consecutive to $x$. The corresponding two matching edges,
one incident to $w$, together with the spanning shortcut path
of $F$, give an external path of $D$ whose other endpoint is
different from $w$. This proves the second alternative.

In the first alternative all components are retained, and in
the second the only replaced component is the indicated
4-cycle. The asserted bridgelessness follows by joining the
external path's endpoints inside the stated 2-edge-connected
subgraph. The constructions use matching and disjoint-path
computations and run in polynomial time.
\end{proof}

\begin{lemma}
\label{lem:seven-final-configuration}
In the four-component configuration above, one can find in
polynomial time a bridgeless spanning subgraph $S'$ satisfying
\[
 \cost_{A'}(S')\le\cost_{A'}(S),\qquad
 \comp(S')<\comp(S).
\]
Each exchange preserves canonicality for Algorithm A and all old
block vertex sets, and satisfies $W_A(S')>W_A(S)$, hence
$\phi_A(S')<\phi_A(S)$.
\end{lemma}

\begin{proof}
Let $U$ be the two vertices of $D$ having neighbours in $C$.
If a shortcut pair in $X_B(D)$ has an endpoint in $U$, apply
Lemma~\ref{lem:ShortcutAdjacentToLarge}. We therefore assume
that no such pair exists. In particular, the vertices of $U$
are nonconsecutive. Up to symmetry, there are two cases.

\medskip
\noindent\emph{Case 1: $U=\{v_1,v_3\}$.}
None of $v_2,v_4,v_7$ belongs to $X_B(D)$, since each is
consecutive to a vertex of $U$. Thus
\[
 X_B(D)\subseteq\{v_1,v_3,v_5,v_6\}.
\]
By Claim~\ref{clm:seven-final-shortcut}, this set contains a
shortcut pair. Since such a pair cannot meet $U$, both $v_5$
and $v_6$ belong to $X_B(D)$. Consequently,
\[
 X_B(D)=\{v_1,v_3,v_5,v_6\}.
\]

Put $W:=\{v_2,v_4,v_7\}$. The set $W$ is independent in $G$:
each of its three possible edges gives a shortcut pair with
one endpoint in $U$ and the other in $X_B(D)$, using the paths
\[
\begin{array}{c|l}
 v_2v_4&v_1v_7v_6v_5v_4v_2v_3\\
 v_2v_7&v_1v_2v_7v_6v_5v_4v_3\\
 v_4v_7&v_3v_2v_1v_7v_4v_5v_6
\end{array}
\]
If no vertex of $W$ has an external neighbour, its three degree
requirements force at least six selected edges inside $G[V(D)]$.
The 7-cycle would then be $7/6$-contractible, and hence also
$6/5$-contractible, contrary to preprocessing. Therefore some
$w\in W$ has an external neighbour. Since $w\notin X_B(D)$,
the corresponding edge belongs to a block $B'\ne B$.

Apply Claim~\ref{clm:seven-final-external-path}. Unless it already
produces a successful exchange, let $A'$ be its component cycle
and $P_1$ its external path of $D$. For each $i\in\{1,2\}$,
take the matching $M_i$ from
Lemma~\ref{lem:seven-distinct-matching-sets}. Together with the
spanning $p_i$--$q_i$ shortcut path in $D_i$, it forms an
external path $P_{i+1}$ of $D$.

The three paths are internally vertex-disjoint, since $D_1,D_2$
are local to $B$ and $B'\ne B$. Their last two endpoint sets
$T_1,T_2$ are distinct and contained in $X_B(D)$, while $P_1$
has endpoint $w\notin X_B(D)$. Hence
Claim~\ref{clm:seven-cycle-three-paths} provides an edge
$e\in E(D)$ such that
\[
 (D-e)\cup P_1\cup P_2\cup P_3
\]
is 2-edge-connected.

Replace $D_1,D_2$ by their shortcut paths, add $M_1,M_2$ and
the intercomponent edges of $A'$, perform its 4-cycle shortcut
if applicable, and delete $e$. Retain the other components
on $A'$. The preceding claim ensures that the merged component
is bridgeless. It has at least $7+5+5=17$ vertices and receives
two credits.

Write $h:=|E(A')|\ge2$. The two 5-cycle shortcuts and the
deletion of $e$ save three edges, so, before a possible
4-cycle shortcut, the net edge increase is at most $h+1$.
The credits of $D,D_1,D_2$ sum to $51/13$.

In the first alternative of
Claim~\ref{clm:seven-final-external-path}, the other $h-1$
components of $A'$ have at least $h-1+2/13$ credits in total.
Thus
\[
 \cost_{A'}(S')-\cost_{A'}(S)
 \le h+1+2-\frac{51}{13}
      -\left(h-1+\frac2{13}\right)
 =-\frac1{13}<0.
\]
In the second alternative, $h=2$ and shortcutting the 4-cycle
saves one further edge. Consequently,
\[
 \cost_{A'}(S')-\cost_{A'}(S)
 \le 2+2-\frac{51}{13}-1
 =-\frac{12}{13}<0.
\]
Both exchanges reduce the number of components.

\medskip
\noindent\emph{Case 2: $U=\{v_1,v_4\}$.}
No vertex consecutive to $v_1$ or $v_4$ can belong to $X_B(D)$.
Therefore
\[
 X_B(D)\subseteq\{v_1,v_4,v_6\}.
\]
By Claim~\ref{clm:seven-final-shortcut}, $X_B(D)$ contains a
shortcut pair, unless an earlier exchange already applies.
Every pair in the displayed set contains $v_1$ or $v_4$.
Lemma~\ref{lem:ShortcutAdjacentToLarge} therefore gives a
successful exchange.

All matchings and paths can be found in polynomial time, as
can the edge supplied by the three-path claim.
\end{proof}

\subsection{Eliminating 6- and 5-cycle components}
\label{sec:ecss-A-six-five}
We now assume that the preceding reductions do not apply. The current
2VC block $B$ of $\widehat G_S$ contains the huge component $C$ and
only 5- and 6-cycle components; every 5-cycle is local to $B$ and
special. We first establish the shortcut properties needed to remove
6-cycles, then handle the remaining configurations consisting of $C$
and special 5-cycles. These restrictions concern $B$, not other
2VC blocks used by an external path.

\paragraph{Shortcut pairs of 6-cycles in $B$.}
\begin{lemma}
\label{lem:6cycleShortcutableInB}
Under the standing gluing assumptions, either a successful exchange
exists, or every 6-cycle represented in $B$ has a shortcut pair in $B$.
In the exchange alternative, $S'$ is a bridgeless canonical weak
2-edge-cover for Algorithm A, preserves each old block inside a
single new block, and satisfies
\[
 \cost_{A'}(S')\le\cost_{A'}(S),\qquad
 W_A(S')>W_A(S),\qquad \phi_A(S')<\phi_A(S).
\]
The other alternative changes only the structural description,
not the selected edge set.
\end{lemma}

\begin{proof}
Fix a 6-cycle component
\[
    D=v_1v_2v_3v_4v_5v_6v_1
\]
represented in $B$, and suppose that $D$ has no shortcut pair
in $B$. Let
\[
    X:=X_B(D)
\]
be the set of vertices of $D$ incident to intercomponent edges
represented in $B$.

\paragraph{The vertices with neighbors in $B$.}
The absence of non-trivial 2-vertex cuts implies $|X|\ge3$.
Indeed, otherwise deleting $X$ would separate the vertices of
$D-X$, together with the components on the sides of $D$ outside
$B$, from the side containing $C$.

Since consecutive vertices of $D$ form a shortcut pair, $X$
is independent in the cycle $D$. Consequently, after relabelling,
\[
    X=\{v_1,v_3,v_5\}.
\]
Put
\[
    I:=\{v_2,v_4,v_6\}.
\]
The set $I$ is independent in $G$ as well. For example, if
$v_2v_4\in E(G)$, then
\[
    v_1v_6v_5v_4v_2v_3
\]
is a spanning shortcut path of $D$ with both endpoints in $X$.
The other possible edges inside $I$ are excluded by symmetry.

\paragraph{A second block containing $D$.}
There are at least two edges from $I$ to $V(G)\setminus V(D)$.
Otherwise, every feasible 2ECSS solution would contain at least
five edges of $G[V(D)]$: the vertices of $I$ require total
degree at least six, at most one incident edge could leave
$D$, and no edge has both endpoints in $I$. This would make
the six-edge cycle $D$ a $6/5$-contractible subgraph,
contrary to preprocessing.

Choose such an external edge incident to $v_2$, relabelling
if necessary. Since $v_2\notin X$, this edge is represented
in a block $B'\ne B$ containing $D$.

Let $R$ be the union of the vertex sets of all components
on the sides of $D$ outside $B$. Deleting $X$ separates
$I\cup R$ from the side containing the huge component $C$.
The latter side has at least $26$ vertices. By the exclusion
of large 3-vertex cuts,
\[
    |I|+|R|\le7,
    \qquad\text{and hence}\qquad
    |R|\le4.
\]
Thus the components represented in $B'-D$ consist either
of a single 4-cycle or entirely of unpaired singletons and pairs of singletons.

\paragraph{Choosing the external path in $B'$.}
We choose a component cycle $A'$ in $B'$ whose incident
edges at $D$ meet a pair
\[
    T'=\{v_2,z\},
    \qquad z\ne v_2.
\]
Its expansion gives an external $v_2$--$z$ path of $D$.

If the $B'$-side consists of a 4-cycle $F$, all edges
leaving $F$ lead to $D$. The 3-matching property gives
a matching of size three between $F$ and $D$ that can
be chosen to saturate $v_2$. To see this, start with
any such matching. If $v_2$ is unmatched, use an edge
from $v_2$ to $F$, replacing the matching edge at its
endpoint if necessary and discarding another edge if
both endpoints were unmatched.

Among the other two matched vertices of $F$, at least
one is consecutive on $F$ to the vertex matched with
$v_2$. The corresponding two matching edges define
$A'$, and their endpoints in $F$ form a shortcut pair.
We replace $F$ by the associated spanning shortcut path.

If the $B'$-side consists of unpaired singletons and pairs,
choose any one of these parts $H$. By
Lemma~\ref{lem:paired-singleton-cycle} and its singleton variant,
choose $A'$ through $D,H$ that meets $D$ at $v_2$ and another
vertex, and uses both vertices of $H$ if it is a pair.
Other pairs may be used at one vertex: expand them according to
Lemma~\ref{lem:paired-singleton-accounting}.
Consequently $H$ provides at least $22/9$ available credits,
and every other part on $A'-D$ provides at least one.

\paragraph{Choosing the endpoint pair in $B$.}
Call a pair $T\subseteq X$ \emph{admissible} if a component
cycle through $C,D$ has its two incident edges at $D$
meeting precisely the two vertices of $T$.

Every vertex of $X$ belongs to an admissible pair.
Indeed, start with a component cycle $A$ through $C,D$.
For a vertex $w\in X$ not used by its incident edges at
$D$, choose an edge from $w$ represented in $B$. Since
$B-D$ is connected, extend this edge to a path that first
meets $A-D$ at a component vertex. Combining this path
with a portion of $A$ containing $C$ gives a component
cycle through $C,D$ whose endpoint pair contains $w$.
This construction also produces distinct endpoints
if the original cycle met only one vertex of $D$.
In particular, there are at least two admissible pairs.

We now distinguish three cases.

\begin{description}
\item[Case 1: $T'$ is consecutive on $D$.]
Here $z\in\{v_1,v_3\}$. Replace $D$ by its spanning
shortcut path with endpoints $v_2,z$, and add the
edges of $A'$. Together with the shortcut of $F$,
when present, this gives a bridgeless merged component.

\item[Case 2: $z=v_5$.]
Choose any admissible pair $T$. Since
$T\subseteq\{v_1,v_3,v_5\}$, it contains a vertex
$a\in\{v_1,v_3\}$. Let $A$ witness $T$.
Add the edges of $A,A'$ and delete $v_2a$.

The external paths supplied by $A-D$ and $A'-D$
are internally disjoint, since $B$ and $B'$ have
only the component vertex $D$ in common. Their union
with $D-v_2a$ is connected and bridgeless. Indeed,
each edge of the spanning path $D-v_2a$ lies on
a cycle formed with one of these external paths.

\item[Case 3: $z\in\{v_4,v_6\}$.]
By symmetry, assume $z=v_4$. Choose an admissible
pair $T$ containing $v_3$, and let $A$ witness it.
Add the edges of $A,A'$ and delete $v_2v_3$.

The pair $T$ is either $\{v_1,v_3\}$ or
$\{v_3,v_5\}$. In either case, the two external
paths together with $D-v_2v_3$ form a connected
bridgeless subgraph.
\end{description}

All retained components on the chosen component cycles
belong to the resulting bridgeless component. In Cases 2
and 3 this component contains $C$; in Case 1 it has at
least seven vertices and receives at most two credits.

\paragraph{Credit analysis.}
Write
\[
    k:=|E(A)|,
    \qquad h:=|E(A')|,
\]
where $k$ is used only in Cases 2 and 3.

Suppose first that the $B'$-side is a 4-cycle $F$.
Then $h=2$, and shortcutting $F$ saves one edge.

In Case 1, shortcutting $D$ saves another edge, so
the net edge increase is zero. Therefore,
\[
    \cost_{A'}(S')-\cost_{A'}(S)
    \le 2-\frac{18}{13}-1
    =-\frac5{13}<0.
\]
In Cases 2 and 3, deleting an edge of $D$ and
shortcutting $F$ save two edges, giving a net edge
increase of $k$. The two credits of $C$ pay for
the merged component, and each of the other $k-2$
components of $A$ releases at least one credit.
Hence,
\[
    \cost_{A'}(S')-\cost_{A'}(S)
    \le k-\frac{18}{13}-1-(k-2)
    =-\frac5{13}<0.
\]

Otherwise, $A'-D$ consists of unpaired singletons and pairs of singletons. By the
choice of $H$, their total available credit is at least
\[
    \frac{22}{9}+(h-2).
\]
In Case 1, the external-edge increase after shortcutting $D$
is $h-1$. Available credits pay the pair-expansion charges, so
\[
    \cost_{A'}(S')-\cost_{A'}(S)
    \le (h-1)+2-\frac{18}{13}
       -\frac{22}{9}-(h-2)
    =-\frac{97}{117}<0.
\]
In Cases 2 and 3, the external-edge increase after deleting
the specified edge of $D$ is $k+h-1$.
Again using the credits of $C$ for the merged component,
we obtain
\begin{align*}
    \cost_{A'}(S')-\cost_{A'}(S)
    &\le k+h-1-\frac{18}{13}
         -(k-2)-\frac{22}{9}-(h-2)\\
    &=-\frac{97}{117}<0.
\end{align*}

Every construction merges at least two components and
preserves bridgelessness. The cycles and reroutings can
be found using polynomial-time path searches. A
6-cycle without a shortcut pair in $B$ therefore yields
a successful exchange.
\end{proof}

\paragraph{Gluing 6-cycles and 5-cycles.}
\label{subsec:gluing-five-six}

\begin{lemma}
\label{lem:56withLarge}
Under the standing preprocessing and credit assumptions,
let $B$ be a 2VC block of $\widehat G_S$ containing
the huge component $C$.
Let $D$ be a cycle component represented in $B$ with
$|V(D)|\in\{5,6\}$.
If at least two distinct vertices of $D$ have neighbours
in $C$, then we can construct, in polynomial time, a
bridgeless spanning subgraph $S'$ with fewer connected
components and
\[
    \cost_{A'}(S')
    <
    \cost_{A'}(S).
\]
Each exchange preserves canonicality for Algorithm A and all old
block vertex sets, and satisfies $W_A(S')>W_A(S)$, hence
$\phi_A(S')<\phi_A(S)$.
\end{lemma}

\begin{proof}
Write $D=v_1\cdots v_t$, where $t\in\{5,6\}$, and let
\[
    U:=N_G(V(C))\cap V(D).
\]
Thus, $|U|\ge 2$.
Let $X$ be the set of vertices of $D$ incident to
intercomponent edges represented in $B$.
We have $U\subseteq X$, and the $3$-matching property
gives $|X|\ge 3$.

Suppose first that $\{u,x\}$ is a shortcut pair of $D$
with $u\in U$ and $x\in X$.
Choose edges $ua$ and $xb$, where $a\in V(C)$ and
the component containing $b$ is represented in $B$.
Since $B-D$ is connected, these edges can be completed
to a component cycle $A$ through $C,D$.
If $b\in V(C)$, this is a two-component cycle. 

Let $F_A$ be the set of intercomponent edges of $A$,
and let $P_D$ be the spanning shortcut path of $D$
with endpoints $u,x$.
Set
\[
    S'
    :=
    \bigl(S\setminus E(D)\bigr)
    \cup E(P_D)\cup F_A.
\]
This merges the components on $A$ into one bridgeless
component.
Writing $k:=|E(A)|$, the net edge increase is $k-1$.
The two credits of $C$ pay for the merged component,
and each of the other $k-2$ components has at least
one credit. Therefore,
\[
    \cost_{A'}(S')
    -
    \cost_{A'}(S)
    \le
    (k-1)-\frac{3t}{13}-(k-2)
    =
    1-\frac{3t}{13}
    <0.
\]
Henceforth, assume that no shortcut pair of $D$ has
one endpoint in $U$ and the other in $X$.

\medskip
\noindent
\emph{Case 1: $X$ contains a shortcut pair of $D$.}

Let $\{x_1,x_2\}\subseteq X$ be a shortcut pair, and
choose distinct $u_1,u_2\in U$.
If some $x_i$ equals some $u_j$, the preceding exchange
applies.
It also applies if some $x_i$ is consecutive to some
$u_j$ on $D$, since consecutive vertices form a
shortcut pair.

The vertices $u_1,u_2$ must themselves be
nonconsecutive.
On a cycle of length five or six, at most one vertex
lies outside the union of the closed
cycle-neighbourhoods of two distinct nonconsecutive
vertices.
Thus, the two distinct vertices $x_1,x_2$ cannot
both avoid these neighbourhoods.
This completes the first case.

\medskip
\noindent
\emph{Case 2: $X$ contains no shortcut pair of $D$.}

Since consecutive vertices form a shortcut pair,
$X$ is independent in the cycle $D$.
As $|X|\ge 3$, we must have $t=6$ and, after relabelling,
\[
    X=\{v_1,v_3,v_5\}.
\]
Put $I:=\{v_2,v_4,v_6\}$.

The set $I$ is also independent in $G$.
Indeed, if $v_2v_4\in E(G)$, then
\[
    v_1v_6v_5v_4v_2v_3
\]
is a spanning shortcut path whose endpoints belong
to $X$.
The other possible edges inside $I$ are excluded
symmetrically.

There must be at least two edges from $I$ to vertices
outside $D$.
Otherwise, every feasible $2$-ECSS solution uses at
least five edges inside $G[V(D)]$: the vertices of $I$
require total degree at least six, at most one
incident edge can leave $D$, and no edge has both
endpoints in $I$.
The six-edge cycle $D$ would then be
$6/5$-contractible, contrary to preprocessing.

Choose $w\in I$ with a neighbour outside $D$.
Since $w\notin X$, this edge is represented in a
block $B'\ne B$ containing $D$.

Let $R$ be the union of the vertex sets of all
components on the sides of $D$ outside $B$.
Deleting $X$ separates $I\cup R$ from the side
containing $C$.
The latter side contains at least $26$ vertices.
Since a $3$-vertex cut with at least eight vertices
on both sides has been excluded,
\[
    3+|R|\le 7,
    \qquad\text{so}\qquad
    |R|\le 4.
\]
As triangle components have already been excluded,
the components represented in $B'-D$ are either
a single $4$-cycle or components with at most
two vertices.

We choose a component cycle $A'$ in $B'$ whose
two incident edges at $D$ meet $w$ and a distinct
vertex $z\in V(D)$.
Such a cycle exists because the side represented
by $B'-D$ is connected and has an edge to $D-w$;
otherwise, $w$ would be a cut vertex of $G$.
A path through this side gives the required cycle. If this
side consists only of unpaired singletons and pairs of singletons, choose a distinguished part $H$
and use Lemma~\ref{lem:paired-singleton-cycle} (or its singleton
variant) to ensure that $A'$ uses $w$, a different vertex of $D$,
and both vertices of $H$ when $H$ is a pair. Expand all other
pairs according to Lemma~\ref{lem:paired-singleton-accounting}.

If $B'-D$ consists of a $4$-cycle $F$, we can choose
$A'$ to shortcut $F$.
Apply the $3$-matching property between $D$ and $F$.
The matching can be chosen to saturate $w$:
replace an edge at a neighbour of $w$ by the edge
from $w$; if that neighbour is unmatched, insert
this edge and discard another matching edge.
Of the other two matched vertices of $F$, at least
one is consecutive to the vertex matched with $w$.
The corresponding two matching edges and the
spanning shortcut path of $F$ give an external
$w$--$z$ path.

Let $a,b$ be the two neighbours of $w$ on $D$.
Both belong to $X$.
Since $|U|\ge 2$ and $|X|=3$, at least one of $a,b$
belongs to $U$; assume that $a\in U$.
Choose an edge from $a$ to $C$ and an edge from $b$
represented in $B$.
Since $B-D$ is connected, these edges extend to
a component cycle $A$ through $C,D$.
Its expansion supplies an external $a$--$b$ path
through $C$.

The path $D-w$, together with this external
$a$--$b$ path, forms a $2$-edge-connected subgraph.
The external $w$--$z$ path supplied by $A'$ allows
us to retain $wa$ and delete $wb$.
Indeed, this adds a path from $a$ to $z$ through $w$;
if $z=a$, it adds a cycle attached at $a$.
The resulting graph is bridgeless.
When $B'-D$ consists of a $4$-cycle, replace that
cycle by its chosen spanning shortcut path as well.

It remains to check the cost.
Write
\[
    k:=|E(A)|,
    \qquad
    h:=|E(A')|.
\]
The two component cycles have only $D$ in common,
since they belong to distinct blocks.
The two credits of $C$ pay for the merged component.

If $B'-D$ consists of a $4$-cycle $F$, then $h=2$.
Deleting $wb$ and shortcutting $F$ save two edges,
so the net edge increase is $k$.
Consequently,
\[
    \cost_{A'}(S')
    -
    \cost_{A'}(S)
    \le
    k-\frac{18}{13}-1-(k-2)
    =
    -\frac{5}{13}
    <0.
\]

Otherwise, every component of $A'-D$ has at most
two vertices.
Each has at least one unit of available credit, and the
distinguished part $H$ has at least $22/9$. The added available
edges and leftover singleton credits have already been charged.
The external-edge increase after deleting $wb$ is $k+h-1$, so
\begin{align*}
    \cost_{A'}(S')
    -
    \cost_{A'}(S)
    &\le
    k+h-1-\frac{18}{13}
    -(k-2)-(h-2)-\frac{22}{9}\\
    &=
    3-\frac{18}{13}-\frac{22}{9}\\
    &=
    -\frac{97}{117}
    <0.
\end{align*}

Every construction preserves bridgelessness,
reduces the number of components, and can be
performed in polynomial time.
\end{proof}

Let $B$ be a 2VC block of $\widehat G_S$ containing a huge component $C$,
where $|V(C)|\ge26$. We have already eliminated all other large
components, all components with at most four vertices, and all
7- and 8-cycles from $B$. Thus every component represented in
$B$ other than $C$ is a 5- or 6-cycle. Every 5-cycle in $B$ is
local and special. Recall that a special 5-cycle can be written
as $F=tapqbt$, where $t$ is its tip, $p,q$ are its two non-tip
vertices with external neighbours, and $a,b$ have degree two
in $G$. Its four edges $ta,ap,qb,bt$ belong to every feasible
solution.

We use Lemmas~\ref{lem:56withLarge} and
\ref{lem:6cycleShortcutableInB} before proceeding. Consequently,
unless a successful exchange has already been found:
\begin{enumerate}
 \item every component represented in $B$ other than $C$ has at most one
       vertex adjacent to $C$;
 \item every 6-cycle in $B$ has a shortcut pair whose vertices
       have external neighbours represented in $B$;
 \item only the tip of a special 5-cycle can have a neighbour
       in $C$.
\end{enumerate}
The last property follows from
Lemma~\ref{lem:ShortcutAdjacentToLarge}.

Throughout, the exchanges preserve bridgelessness and the marked
edges, do not increase cost, and merge blocks. Thus they strictly
decrease $\phi_A$ and the number of components. If $A$ is a component cycle, $F_A$ denotes its
corresponding intercomponent edges of $G$. All lengths of paths
and cycles in $\widehat G_S$ count edges. In particular, a cycle of
length $k$ has $k$ part vertices. In arguments involving
degrees and ears, we use the underlying simple graph of $B$,
so parallel edges do not count as distinct neighbours. Actual
edges of $G$ remain distinguished when shortcut endpoints
are prescribed.

\paragraph{The preprocessing bounds used below.}
We use the exclusion of non-trivial 2-vertex cuts, large
3-vertex cuts with at least eight vertices on each side, and
small $11/9$-contractible subgraphs. The latter also excludes
the $6/5$- and $8/7$-contractible subgraphs appearing below.
All those witnesses have at most 21 vertices.

For the 4-vertex-cut preprocessing, the precise consequence
needed here is the following: four vertices cannot separate
a side containing at least 26 vertices from a side containing
$C$, which has at least 26 vertices. 

Let $r:=|V(B)|$ and let $d_B(C)$ count distinct neighbouring
components, ignoring parallel edges. Then
\begin{equation}
\label{eq:five-six-root-degree}
 r\ge5,\qquad d_B(C)\ge4,
 \qquad r\ge7\ \Longrightarrow\ d_B(C)\ge5.
\end{equation}
Indeed, select the unique vertex adjacent to $C$ from every
neighbouring component. These vertices separate the remaining
vertices on the $B$-side from $C$; all other block sides are
placed with their corresponding components. A separator of
size at most two contradicts 2-vertex-connectivity or the
non-trivial 2-vertex-cut reduction. If $d_B(C)=3$, its side
contains at least $3\cdot5-3=12$ vertices, contradicting the
large 3-vertex-cut reduction. Finally, if $r\ge7$ and
$d_B(C)=4$, that side contains at least $6\cdot5-4=26$
vertices, contradicting the stated 4-vertex-cut consequence.

\paragraph{Basic exchanges.}
If a component cycle through $C$ contains $k_5$ 5-cycles and
$k_6$ 6-cycles, adding its edges gives
\begin{equation}
\label{eq:five-six-cycle-budget}
 \cost_{A'}(S')-\cost_{A'}(S)
 \le 1+k_5+k_6-\frac{15k_5+18k_6}{13}
 =\frac{13-2k_5-5k_6}{13}.
\end{equation}
Shortcutting one component on that cycle saves one further
edge and always makes the exchange successful. In particular,
the unmodified cycle already suffices if it has:
\begin{enumerate}
 \item at least eight part vertices;
 \item at least six part vertices and at least one 6-cycle;
 \item at least five part vertices and at least two 6-cycles.
\end{enumerate}

We will also attach components to a bridgeless subgraph that
already contains $C$. Replacing a $t$-cycle by a spanning
shortcut path and adding two edges from its endpoints to that
subgraph increases the edge count by one. The corresponding
cost change is at most $1-3t/13$, namely $-2/13$ for a 5-cycle
and $-5/13$ for a 6-cycle.

More generally, let a path have endpoints in the existing
subgraph and $q\ge1$ distinct internal part vertices,
all outside that subgraph. The two endpoints may belong to
the same component. If at least one internal component can
be shortcut along the path, adding its $q+1$ intercomponent
edges and performing that shortcut increases the edge count
by at most $q$. When all new components are 5-cycles, its cost
change is at most $-2q/13$. We apply such operations together
with the initial cycle as one exchange; the initial merge
alone is allowed to have positive cost change.

Here an external neighbor of a 5-cycle lies outside its vertex set.
An external path of a cycle has distinct endpoints on that cycle
and all internal vertices and edges outside it, as defined in
Section~\ref{sec:preliminaries}.
\begin{claim}
\label{clm:special-five-single-neighbour}
The two non-tip vertices of a special 5-cycle $F$ cannot have
all their external neighbours in a single special 5-cycle $H$.
\end{claim}
\begin{proof}
There is a two-edge matching from the two non-tip vertices of
$F$ to $H$. Otherwise their common unique external neighbour
$z$, together with the tip of $F$, would be a non-trivial
2-vertex cut. Replace $F$ by its spanning shortcut path, retain
$H$, and add the matching. This gives a 2-edge-connected
spanning subgraph of $G[V(F)\cup V(H)]$ with 11 edges.

Every feasible solution contains the eight forced edges of
$F,H$. The two non-tip vertices of $F$ each need an additional
incident edge, and all their neighbours lie in $V(F)\cup V(H)$.
At least one further internal edge is therefore necessary.
The displayed subgraph is $11/9$-contractible, a contradiction.
\end{proof}

\paragraph{Two elementary path constructions.}
We use open ears in the sense of Definition~\ref{def:open-ear},
with the indicated component graph as the ambient graph.

\begin{claim}
\label{clm:rooted-ear-three-four}
Let $H$ be a simple 2-vertex-connected graph, let $A$ be a cycle of
$H$, and let $c\in V(A)$ have a neighbour outside $A$.
\begin{enumerate}
 \item If every vertex of $H-V(A)$ has a neighbour in
       $H-V(A)$, there is an open ear of $A$ of length at least
       three with endpoint $c$.
 \item If $H-V(A)$ has minimum degree at least two, there is
       such an ear of length at least four.
\end{enumerate}
Both ears can be found in polynomial time.
\end{claim}
\begin{proof}
Choose an edge $cu$ with $u\notin V(A)$. Since $H-c$ is
connected, extend it to an open ear from $c$ to another vertex
of $A$. If this ear has length two, write it $cua$. Choose
an outside neighbour $x$ of $u$. Since $H-u$ is connected,
there is a path from $x$ to $A$ avoiding $u$; stop at its
first vertex $b$ on $A$. If $b\ne c$, prepend $cux$ to this
path. If $b=c$, traverse the path backwards and append $xua$.
Either construction gives an ear of length at least three.

For the second assertion, only an ear $cuxa$ of length three
requires attention. If $ux$ is not a bridge of $H-V(A)$,
replace it by an alternative $u$--$x$ path, obtaining an ear
of length at least four. Otherwise let $U,X$ be the two sides
of this bridge in its connected component, with $u\in U$
and $x\in X$. Minimum degree two ensures that both $U-u$
and $X-x$ are nonempty.

By connectivity of $H-x$, a component of $X-x$ adjacent to
$x$ has a path to $A$ avoiding $x$. Thus there is an
$x$--$b$ path of length at least two, with its internal
vertices in $X-x$ and $b\in V(A)$. If $b\ne c$, prepend
$cux$ to obtain the desired ear. Otherwise use, symmetrically,
a $u$--$d$ path of length at least two with internal vertices
in $U-u$ and $d\in V(A)$. If $d\ne c$, join it through $ux$
to the $x$--$c$ path. If $d=c$, traverse it backwards and
append $uxa$. The resulting ear always has length at least
four. All required paths are obtained by graph searches.
\end{proof}

\begin{claim}
\label{clm:rooted-fan-path}
Let $H$ be a graph containing the cycle $A=cx_1\cdots x_{k-1}c$.
If $k=6$ and $c$ is adjacent to all other vertices of $A$,
or if $k=7$ and $c$ is adjacent to at least five other vertices
of $A$, then every two distinct vertices of $A-c$ are joined
by a path through $c$, using only vertices of $A$, of length
at least $k-2$.
\end{claim}
\begin{proof}
Let the endpoints be $x_i,x_j$, where $i<j$, and put $d=j-i$.
If $d\le2$, the subpath of $A$ through $c$ has length $k-d\ge k-2$.
For $k=6$ and $d\ge3$, take the path along
$x_i,\ldots,x_j$ and replace an edge $x_rx_{r+1}$ by
$x_rcx_{r+1}$. Its length is $d+1\ge4$.

For $k=7$ and $d\ge4$, the same construction works: among
the at least five vertices $x_i,\ldots,x_j$, two consecutive
vertices are both adjacent to $c$. Its length is at least five.
It remains that $k=7$ and $d=3$. For $(i,j)=(1,4)$ use
\[
 x_1x_2x_3cx_6x_5x_4,
 \quad\text{or, if }cx_3\notin E(H),\quad
 x_1x_2cx_6x_5x_4.
\]
For $(i,j)=(2,5)$ use one of
\[
 x_2x_3x_4cx_6x_5,
 \qquad x_2x_1cx_3x_4x_5.
\]
At most one adjacency to $c$ is missing, so the indicated
alternative always exists. The case $(i,j)=(3,6)$ is symmetric
to $(1,4)$.
\end{proof}

\paragraph{A return path through another block.}
We record the form of the external-block construction used
in the seven-cycle argument. Its path-selection proof does
not depend on the length of the cycle component $D$.

\begin{claim}
\label{clm:five-six-external-return}
Let $D$ be a cycle component and let $w\in V(D)$ have an
external neighbour represented in a block $B'$. Either a
successful two-4-cycle exchange is available, or there is a
component cycle $A'$ in $B'$ through $D$, with its two incident
edges meeting $w$ and a different vertex of $D$, such that:
\begin{enumerate}
 \item $A'$ contains a part other than $D$ that is not a 4-cycle; or
 \item $A'$ consists of $D$ and a single 4-cycle, which is
       shortcut along $A'$.
\end{enumerate}
In the first case ordinary 2EC components are retained in full,
and pairs are expanded according to
Lemma~\ref{lem:paired-singleton-accounting}. Thus every part other
than $D$ supplies at least one unit of available credit, and the
specified non-4-cycle part supplies at least $15/13$.
\end{claim}
\begin{proof}
If $B'$ contains a part $H\ne D$ other than a 4-cycle,
split its vertex $D$ into $d_w,d_*$, attaching edges incident
to $w$ to $d_w$ and all other edges incident to $D$ to $d_*$.
Both new vertices have neighbours: otherwise $w$ would be a
cut vertex of $G$. The graph obtained by deleting both new
vertices is $B'-D$, which is connected.

There is a $d_w$--$d_*$ path through $H$. By Menger's theorem,
failure would give a single vertex separating $H$ from
$\{d_w,d_*\}$. Neither endpoint can do so, since deleting
either leaves $B'-D$ connected to the other. Any other such
separator would also be a cut vertex of $B'$ after identifying
$d_w,d_*$. Identifying the endpoints of the resulting path
gives $A'$ and the first alternative. An ordinary non-4-cycle
component has at least $15/13$ credits. An unpaired singleton
provides $22/9$, and a pair provides at least $11/9>15/13$
after its expansion charges. Thus $H$ provides the required
available credit in every case.

If all components other than $D$ in $B'$ are 4-cycles and
there are at least two, apply the preceding two-4-cycle
shortcut property. A component cycle of length $h$ with two
shortcuts has cost change at most $h-2+2-h=0$.

Otherwise $B'$ consists of $D$ and one 4-cycle $F$. The
3-matching property, applied across the two block sides, gives
three independent edges between $D,F$. This matching can be
chosen to saturate $w$: if necessary, replace the matching
edge at a neighbour of $w$ by the edge from $w$. If that
neighbour is unmatched, add its edge from $w$ and discard
another matching edge. Let $x\in V(F)$ be matched to $w$.
At least one of the other two matched vertices of $F$ is
consecutive to $x$. Those two matching edges and the spanning
shortcut path of $F$ yield the second alternative.
\end{proof}

\paragraph{One 6-cycle and three special 5-cycles.}
We first settle the exceptional configuration that has too
little credit for an arbitrary simultaneous merge.

\begin{claim}
\label{clm:six-three-distinct-pairs}
Let $D$ be a 6-cycle and let $P_1,P_2,P_3$ be internally
vertex-disjoint external paths of $D$ with pairwise distinct
endpoint sets. Either an edge of $D$ can be deleted while
their union with $D$ remains 2-edge-connected, or the endpoint
sets are the three pairs of one alternating class of $D$.
\end{claim}
\begin{proof}
For this argument, suppress the internal vertices of each
external path, keeping parallel edges distinct. A consecutive
endpoint pair permits deletion of the corresponding edge of
$D$. Also, if two pairs share an endpoint and their union
contains consecutive vertices of $D$, an edge between such
vertices can be deleted: their external connections cover
both parts of the remaining cycle path.

The remaining check is short. If an opposite pair $\{v_1,v_4\}$
occurs, any other pair incident to $v_1$ or $v_4$ gives one
of the preceding cases. Otherwise the other pairs are chosen
from $\{v_2,v_5\},\{v_3,v_6\},\{v_2,v_6\},\{v_3,v_5\}$.
Unless two share an endpoint as above, the two possibilities,
up to symmetry, are the first two rows of the following table.
If no opposite pair occurs, all pairs lie within the two
alternating classes. Unless all three belong to the same
class, the last three rows cover the possibilities up to
symmetry. In each row the displayed deletion leaves a
2-edge-connected graph; equivalently, the chords cover every
edge of the path obtained from $D$ by that deletion.
\[
\begin{array}{c|c}
 \text{endpoint pairs}&\text{edge to delete}\\ \hline
 14,25,36&v_1v_2\\
 14,26,35&v_1v_2\\
 13,15,24&v_1v_2\\
 13,15,26&v_1v_2\\
 13,15,46&v_3v_4
\end{array}
\]
Here $ij$ abbreviates $\{v_i,v_j\}$. The only remaining
configurations are the three pairs of one alternating class.
\end{proof}

\begin{claim}
\label{clm:L6three5}
If $B$ consists of $C$, one 6-cycle $D$, and three special
5-cycles $D_1,D_2,D_3$, a successful exchange can be found
in polynomial time.
Each exchange preserves canonicality for Algorithm A and all old
block vertex sets, and satisfies $W_A(S')>W_A(S)$, hence
$\phi_A(S')<\phi_A(S)$.
\end{claim}
\begin{proof}
Equation~\eqref{eq:five-six-root-degree} implies that all four
other components are adjacent to $C$. If the non-tip vertices
of some $D_i$ can be joined to distinct components $H_1,H_2$,
the cycle $C,H_1,D_i,H_2,C$ shortcuts $D_i$ and gives a
successful exchange. Otherwise all their external neighbours
belong to one component. By
Claim~\ref{clm:special-five-single-neighbour}, that component
must be $D$.

Write $D_i=t_i a_i p_i q_i b_i t_i$. For each $i$, there is a
two-edge matching from $\{p_i,q_i\}$ to $D$: otherwise their
unique common external neighbour and $t_i$ form a non-trivial
2-vertex cut. Let $\mathcal T_i$ be the nonempty family of
endpoint pairs obtainable by these matchings. Each matching,
together with the spanning $p_i$--$q_i$ path in $D_i$, gives
an external path of $D$.

No two families can both consist of the same single pair
$\{x,y\}$. Such a configuration gives a 12-cycle consisting
of the two external paths. Every feasible solution uses the
eight forced edges of those two 5-cycles and at least two
further edges to meet the remaining degree requirements of
their four non-tip vertices. All these edges lie in the
12-vertex set, so the cycle is $6/5$-contractible.

We next show that either the matchings can be chosen to permit
deleting an edge of $D$, or all external neighbours of the
six non-tip vertices lie in one alternating class of $D$.
If the families have distinct representatives, choose them
and apply Claim~\ref{clm:six-three-distinct-pairs}. In the
absence of a successful deletion, they are the three pairs
of one alternating class. Any matching pair using a vertex
of the other class would differ from all three and could
replace its representative, giving a successful deletion
by the same claim. Thus every available pair lies in that
one class.

If distinct representatives do not exist, Hall's theorem,
together with the exclusion of two identical singleton
families, implies
\[
 |\mathcal T_1\cup\mathcal T_2\cup\mathcal T_3|=2.
\]
Some family contains both pairs. These two pairs share a
vertex: two disjoint matching pairs for the same $p_i,q_i$
would also give a third pair by exchanging their endpoints.
The two pairs can be assigned to different 5-cycles. Unless
their three vertices form an alternating class, they contain
consecutive vertices of $D$ and permit an edge deletion, as
in the proof of Claim~\ref{clm:six-three-distinct-pairs}.
Finally, every external neighbour of a non-tip vertex can
occur in a two-edge matching, by exchanging an edge of any
existing matching. This proves the asserted alternative.

If an edge can be deleted, replace all three 5-cycles by
their shortcut paths, add their six matching edges, and
delete that edge of $D$. The net edge increase is two, and
the new component receives two credits. Hence
\[
 \cost_{A'}(S')-\cost_{A'}(S)
 \le2+2-\frac{18+3\cdot15}{13}
 =-\frac{11}{13}<0.
\]

Otherwise relabel $D=v_1\cdots v_6v_1$ so that all non-tip
external neighbours lie in $V_o:=\{v_1,v_3,v_5\}$. All three
vertices of $V_o$ occur: otherwise every matching family would
be the same singleton. The unique vertex of $D$ adjacent to
$C$ lies in $V_o$, since any even vertex is consecutive to a
vertex of $V_o$ and would give a shortcut incident to $C$.

Put $V_e:=\{v_2,v_4,v_6\}$. If $G[V_e]$ has an edge, relabel it
as $v_2v_4$. At least two 5-cycles have a non-tip neighbour at
$v_3$; otherwise the other two matching families would both
be the singleton $\{v_1,v_5\}$. Choose their matchings to use
$v_3$. Replace all three 5-cycles by their shortcut paths,
add the matching edges and $v_2v_4$, and delete $v_2v_3,v_3v_4$.
The vertices $v_1,v_2,v_4,v_5,v_6$ form a cycle, and $v_3$
has two external paths to this cycle. The resulting graph
is 2-edge-connected. Again the net edge increase is two and
the cost change is at most $-11/13$.

Suppose finally that $V_e$ is independent. Let
\[
 U:=V(D)\cup V(D_1)\cup V(D_2)\cup V(D_3).
\]
If no vertex of $V_e$ has a neighbour outside $U$, every feasible
solution uses at least 21 edges inside $G[U]$: twelve forced
edges of the three 5-cycles, six edges incident to the three
independent vertices of $V_e$, and at least three further edges
for the remaining degree requirements of the six non-tip
vertices. These three groups are disjoint, since the non-tip
vertices have no external neighbours in $V_e$. On the other
hand, retaining $D$ and attaching the three 5-cycles by their
shortcut paths and matchings gives a 2-edge-connected subgraph
of $G[U]$ with 24 edges. It is $8/7$-contractible, a contradiction.

Thus some $w\in V_e$ has a neighbour outside $U$. It cannot have
a neighbour in $C$: either cycle neighbor of $w$ belongs to $V_o$
and has an external neighbor represented in $B$, so an edge from
$w$ to $C$ would give a shortcut incident to $C$ and an exchange by
Lemma~\ref{lem:ShortcutAdjacentToLarge}. The only components represented
in $B$ are $C,D,D_1,D_2,D_3$. Therefore the edge leaving $U$ at $w$
is represented in another 2VC block $B'\ne B$.

Apply Claim~\ref{clm:five-six-external-return}.
Unless this already produces a successful exchange, let $A'$
be its cycle and let $P$ be the external path from $w$ to a
different vertex of $D$ in its expansion.

Choose matchings for two 5-cycles with different endpoint
pairs, and any matching for the third. Their external paths
connect all three vertices of $V_o$. Their union with $D-w$
is 2-edge-connected: the two subdivided edges of $D-w$
between consecutive vertices of $V_o$ are covered by these
connections, and every external path has both endpoints in
this connected subgraph. Retain one of the two cycle edges
incident to $w$, delete the other, and add $P$. The retained
edge and $P$ form a path with both endpoints in the preceding
subgraph, or a cycle meeting it at one vertex. Either operation
preserves 2-edge-connectivity. All retained components on $A'$
are bridgeless as well.

Writing $h:=|E(A')|$, the net edge increase before an optional
4-cycle shortcut is $h+2$. In the first alternative of
Claim~\ref{clm:five-six-external-return},
\[
 \cost_{A'}(S')-\cost_{A'}(S)
 \le h+2+2-\frac{63}{13}
       -\left(h-1+\frac2{13}\right)=0.
\]
In the second alternative, $h=2$ and the 4-cycle shortcut
saves another edge, giving
\[
 \cost_{A'}(S')-\cost_{A'}(S)\le3+2-\frac{63}{13}-1
 =-\frac{11}{13}<0.
\]
Every exchange decreases the number of components. The
matching choices involve only a fixed number of vertices;
all other constructions use polynomial-time path computations.
\end{proof}

\paragraph{Eliminating the remaining 6-cycles.}

\begin{lemma}
\label{lem:gluing-six-cycles}
If $B$ contains a 6-cycle, one can find a successful exchange
in polynomial time.
Each exchange preserves canonicality for Algorithm A and all old
block vertex sets, and satisfies $W_A(S')>W_A(S)$, hence
$\phi_A(S')<\phi_A(S)$.
\end{lemma}
\begin{proof}
Let $D$ be a 6-cycle in $B$. We first distinguish whether $B$
has a cycle of length at least five. This can be tested in
polynomial time by enumerating four-edge simple paths and
testing whether their endpoints can be joined while avoiding
their internal vertices.

Suppose no such cycle exists. Choose a cycle $A$ through $C,D$
of length four. Such a cycle exists: a triangle through $C,D$
can be extended by an open ear when $B$ has further vertices,
and the longer subpath of that triangle contains both $C,D$.
Every vertex outside $A$ has all its neighbours on $A$.
Indeed, a connected component outside $A$ has at least two
neighbours on $A$. Consecutive neighbours would give a cycle
of length at least five. Its neighbours must therefore be
two opposite vertices. By Menger's theorem, every outside
vertex lies on a path between those vertices; if all such paths have length two,
all outside vertices are adjacent to both endpoints. An
edge between two outside vertices would then give a path of
length three, again producing a cycle of length at least five.
Thus every outside connected component is a singleton.

Merge $A$ and attach every other component by a shortcut path
and two edges. This is possible because each has a shortcut
pair in $B$ and all its neighbours lie on $A$. If $k_5,k_6$
are the total numbers of 5- and 6-cycles in $B$, the combined
cost change is at most
\[
 \frac{13-2k_5-5k_6}{13}.
\]
Since $k_5+k_6\ge4$ and $k_6\ge1$, this is nonpositive except
when $(k_5,k_6)=(3,1)$, which is covered by
Claim~\ref{clm:L6three5}.

Now suppose $B$ has a cycle of length at least five. We can
find one through $C$: if a chosen cycle omits $C$, take two
internally disjoint paths from $C$ to distinct vertices of
the cycle and use its longer subpath. Denote the resulting cycle
by $A$.

If $D\notin V(A)$ and all its neighbours lie on $A$, merge
$A$ and attach $D$ by a shortcut. The worst case is that all
other components are 5-cycles, giving, for $k=|E(A)|\ge5$,
\[
 \cost_{A'}(S')-\cost_{A'}(S)
 \le\frac{15-2k}{13}-\frac5{13}
 =\frac{10-2k}{13}\le0.
\]
Otherwise, if $D\notin V(A)$, choose an edge $DH$ with both
endpoints outside $A$. Two vertex-disjoint paths from
$\{D,H\}$ to distinct vertices of $A$, together with $DH$
and an subpath of $A$ through $C$, give a cycle through $C,D$
of length at least five. The subpath can be chosen with at least
two edges. Replace $A$ by this cycle.

By \eqref{eq:five-six-cycle-budget}, only a five-component
cycle containing exactly one 6-cycle remains. Write it, after
choosing an orientation when needed, as $A$. If it spans $B$,
apply Claim~\ref{clm:L6three5}. If some component outside $A$
has no neighbour outside $A$, attach it by a shortcut. The
initial merge costs at most $2/13$, and this joining operation saves
at least $2/13$.

We may therefore assume that every outside component has an
outside neighbour. There are at least two such components,
so $|V(B)|\ge7$. By \eqref{eq:five-six-root-degree}, $C$ has
at least five neighbours, and therefore a neighbour outside
$A$. Claim~\ref{clm:rooted-ear-three-four} supplies an open
ear $Q$ of length at least three with endpoint $C$.

Combining $Q$ with the subpath of $A$ containing $D$ gives a cycle
through $C,D$. If its length is at least six, we are done.
The only remaining possibility is that $Q$ has length three
and that this subpath is the two-edge path $CDH$. The other subpath
has length three, so its union with $Q$ is a six-component
cycle $A'$ through $C$ omitting $D$. If $A'$ contains a
6-cycle, it already gives a successful exchange.

If all neighbours of $D$ lie on $A'$, attach $D$ to its merge
by a shortcut; the cost change is at most $3/13-5/13<0$.
Otherwise choose a neighbour $Z$ of $D$ outside $A'$. Since
$B-D$ is connected, find a path from $Z$ to $A'$ avoiding $D$,
and stop at its first vertex $a$ on $A'$. If $a\ne C$, prepend
$CDZ$. If $a=C$, traverse the path backwards and append
$ZDH$. In either case this gives an open ear of $A'$ of
length at least three with endpoint $C$ and internal vertex
$D$. Its union with the longer subpath of $A'$ is a cycle through
$C,D$ of length at least six, completing the exchange.

All searches use graph searches, disjoint paths, or enumeration
of paths of a fixed length. No longest-cycle computation is needed.
\end{proof}

\paragraph{Eliminating the remaining special 5-cycles.}
By Lemma~\ref{lem:gluing-six-cycles}, we may now exclude 6-cycles.
Thus the only components represented in $B$ are $C$ and local,
special 5-cycles. We finish with this configuration.

\begin{lemma}
\label{lem:gluing-five-cycles}
Suppose every component represented in $B$ other than $C$
is a special 5-cycle. Then one can find a successful exchange
in polynomial time.
Each exchange preserves canonicality for Algorithm A and all old
block vertex sets, and satisfies $W_A(S')>W_A(S)$, hence
$\phi_A(S')<\phi_A(S)$.
\end{lemma}
\begin{proof}
For every special 5-cycle $F$, its two non-tip vertices can
be joined to distinct neighbouring components. Otherwise all
their external neighbours would lie in one 5-cycle, contrary
to Claim~\ref{clm:special-five-single-neighbour}.

Suppose first that $|V(B)|\le7$. By
\eqref{eq:five-six-root-degree}, at most one component other
than $C$ is not adjacent to $C$. Choose such a component $F$
if it exists, and otherwise choose any component other than
$C$. Join its non-tip vertices to distinct components $H_1,H_2$.
Both $H_1,H_2$ are adjacent to $C$. Therefore
$C,H_1,F,H_2,C$ is a component cycle that shortcuts $F$,
and hence gives a successful exchange. In particular, if the new solution is $S'$, then
\[\cost_{A'}(S')-\cost_{A'}(S)\le 3+2-2-3\cdot\frac{15}{13}<0.\]

We may assume $|V(B)|\ge8$, so $d_B(C)\ge5$. Begin with any
component cycle $A$ through $C$ of length at least three.
If it is a triangle, use an open ear and its two-edge subpath
to obtain a cycle through $C$ of length at least four. A
cycle of length at least eight already suffices. We show
how to handle each remaining length, either by a successful
exchange or by increasing the cycle length.

First observe that if a component $F$ outside $A$ has no
neighbour outside $A$, its two non-tip vertices can be joined
to distinct vertices of $A$. Combining those edges with the
subpath of $A$ through $C$ gives a component cycle through $C$
that shortcuts $F$. We are then done.

If $|E(A)|\in\{4,5\}$, some neighbour of $C$ lies outside
$A$. Unless the preceding observation applies, every outside
vertex has an outside neighbour. By
Claim~\ref{clm:rooted-ear-three-four}, there is an open ear
of length at least three with endpoint $C$. Combining it
with the longer subpath of $A$ gives a cycle through $C$ of length
at least $|E(A)|+1$.

It remains to handle $k:=|E(A)|\in\{6,7\}$. Suppose some
outside component $F$ has exactly one outside neighbour $H$.
If its non-tip vertices have neighbours at distinct vertices
of $A$, the shortcut cycle observation again applies.
Otherwise, their ability to reach distinct components gives
one edge to a component $a$ on $A$ and one edge to $H$.
Since $B-F$ is connected, join $H$ to $A$ by a path avoiding
$F$, and stop at the first vertex of $A$. Together with the
two edges at $F$, this is a path with endpoints on $A$ and
$q\ge2$ new internal components, which shortcuts $F$.
The two endpoints may coincide, which is harmless for
2-edge-connectivity. Merging $A$ and adding this path gives
\[
 \cost_{A'}(S')-\cost_{A'}(S)
 \le\frac{15-2k}{13}-\frac{2q}{13}
 \le-\frac1{13}<0.
\]

We may thus assume that the graph induced by the components
outside $A$ has minimum degree at least two. If $C$ has an
outside neighbour, Claim~\ref{clm:rooted-ear-three-four}
provides an ear of length at least four with endpoint $C$.
Its union with the longer subpath of $A$ has length at least
seven when $k=6$, and at least eight when $k=7$.

Otherwise all neighbours of $C$ lie on $A$. For $k=6$ this
means that $C$ is adjacent to every other vertex of $A$;
for $k=7$ it is adjacent to at least five of the other six.
Choose an edge of the graph outside $A$. Two disjoint paths
from its endpoints to distinct vertices of $A$ give an open
ear of length at least three. Its endpoints are different
from $C$, since $C$ has no outside neighbour. By
Claim~\ref{clm:rooted-fan-path}, they are joined through $C$
inside $V(A)$ by a path of length at least $k-2$. The union
is therefore a cycle through $C$ of length at least $k+1$.

Every unsuccessful iteration strictly increases the length
of the cycle through $C$. After a constant number of iterations
we obtain either one of the shortcut exchanges above or a
cycle of length at least eight. For the latter,
\[
 \cost_{A'}(S')-\cost_{A'}(S)
 \le\frac{15-2|E(A)|}{13}\le-\frac1{13}<0.
\]
All operations run in polynomial time and decrease the number
of components in the resulting exchange.
\end{proof}

These three groups of reductions exhaust the possible parts in
the current 2VC block containing $C$. After an exchange, choose a
2VC block incident to the current huge component and begin again
with Section~\ref{subsec:gluing-small-cycles-to-huge}; previously
excluded configurations are not assumed to remain absent in a newly
chosen block. Whenever more than one part remains, such a block
exists because the auxiliary component graph is connected and
bridgeless. Each exchange retains the marked edges and strictly
increases $W_A$. The process therefore terminates with one 2EC
component, giving the certificate of
Lemma~\ref{lem:ecss-completion-certificate}. The implemented completion
algorithm is the exact optimization of
Section~\ref{sec:ecss-exact-completion}; the exchanges above certify
its bound.

\subsection{Proof of the exact-completion bound}
\begin{proof}[Proof of Theorem~\ref{thm:ecss-exact-completion-bound}]
Lemma~\ref{lem:ecss-exact-lifting} gives polynomial-time exact
completion and the identity $|F_A|=\opt_E(G')+L$, with
$\opt_E(G')\le\opt_E(G)$. The gluing exchanges established above
give the completion certificate of
Lemma~\ref{lem:ecss-completion-certificate}, retaining every marked
edge. Optimality on $G'$ therefore gives
\[
 |F_A|\le\cost_{A'}(S)-2
        =\cost_A(S)+\frac{R}{117}-2
        \le K_A+\frac{R}{117}-2.
\]
Lemma~\ref{lem:ecss-A-residual-origin} gives $R\le m_{\ne4}$,
which proves~\eqref{eq:ecss-few-four-bound}.
Using~\eqref{eq:ecss-residual-budget} instead yields
\[
 |F_A|\le\frac{144}{143}\cdot K_A-\frac{L}{143}-2.
\]
Combine this inequality with $|F_A|\le\opt_E(G)+L$, using weights
$143/144$ and $1/144$, respectively. The terms in $L$ cancel,
and dropping the negative constant gives
\eqref{eq:ecss-exact-combined}.
\end{proof}

\section{Preprocessing for 2VCSS}
\label{app:vc-preprocessing}
We prove the reductions used in Section~\ref{sec:preprocessing}.
The definitions and parameter range are those fixed there.
We now show that all excluded configurations can be removed while
preserving~\eqref{eq:prep-induction}. Every recursive call is made on
an explicitly stated \((n',m')\)-instance with
\((n',m')<(n,m)\) lexicographically.

\subsection{Forbidden 5-cycles}

\begin{lemma}
\cite{BGJ}
\label{lem:forbidden-five-cycle}
Let $G$ have at least $14$ vertices and no non-trivial 2-vertex
cut. If $C=v_1v_2v_3v_4v_5v_1$ is a forbidden 5-cycle, then there
is an optimal solution that does not contain $v_4v_5$. Consequently,
\[
 \opt(G)=\opt(G-\{v_4v_5\}).
\]
The reduced instance has $n$ vertices and $m-1$ edges.
\end{lemma}

Thus, after eliminating non-trivial 2-vertex cuts, a forbidden cycle
is handled by one recursive call on an \((n,m-1)\)-instance.

\subsection{Irrelevant edges}

\begin{lemma}
\cite{BGJ}
\label{lem:IrrEdge}
If $e$ is an irrelevant edge of an \((n,m)\)-instance $G$, then
\[
 \opt(G-\{e\})=\opt(G).
\]
Thus, deleting $e$ produces an equivalent \((n,m-1)\)-instance.
\end{lemma}

\subsection{Non-trivial 2-vertex cuts}

\begin{lemma}\label{lem:two-cut-reduction}
Suppose that an \((n,m)\)-instance $G$ has a non-trivial 2-vertex
cut $\{u,v\}$, and suppose irrelevant edges have been removed.
Let $V_1,V_2$ partition $V(G)\setminus\{u,v\}$ into two sets of
size at least two with no edge between them, and put
$m_i^0=|E(G[V_i\cup\{u,v\}])|$.
The two recursive instances have sizes
$\bigl(|V_i|+3,m_i^0+2\bigr)$, $i\in\{1,2\}$.
If~\eqref{eq:prep-induction} holds for smaller instances, then it
also holds for \(G\).
\end{lemma}

\begin{proof}
Let \(\{u,v\}\) be such a cut, and partition
\(V\setminus\{u,v\}=V_1\mathbin{\dot\cup}V_2\), where
\(|V_1|,|V_2|\ge2\) and no edge joins $V_1$ and $V_2$. Because
irrelevant edges have already been removed, $uv\notin E$. Put
\[
 E_i:=E(G[V_i\cup\{u,v\}]),\qquad
 n_i^0:=|V_i|,\qquad m_i^0:=|E_i|.
\]
Then \(n_1^0+n_2^0=n-2\) and \(m_1^0+m_2^0=m\).

For $i\in\{1,2\}$, add a dummy vertex $w_i$ and define
\[
 G_i:=\bigl(V_i\cup\{u,v,w_i\},E_i\cup\{uw_i,vw_i\}\bigr).
\]
The subproblem $G_i$ has size
\[
 (n_i,m_i)=(n_i^0+3,m_i^0+2).
\]
Consequently,
\[
 n_1+n_2=n+4,m_1+m_2=m+4.
\]
Since the other side contains at least two vertices,
\(n_i\le n-1<n\), so both subproblems are strictly smaller.

The standard decomposition identity is
\begin{equation}\label{eq:two-cut-opt}
 \opt(G_1)+\opt(G_2)=\opt(G)+4.
\end{equation}
Let \(q_i:=\opt(G_i)\). Induction gives $S_i$ with
\[
 |S_i|\le\max\{q_i,\alpha q_i+n_i\eta-4\}.
\]
Both dummy edges occur in $S_i$. Removing all four dummy edges and
the two dummy vertices produces a feasible solution \(S\) with
\(|S|=|S_1|+|S_2|-4\).

Set \(x_i=q_i\) and \(y_i=\alpha q_i+n_i\eta-4\). By
\eqref{eq:two-cut-opt},
\[
 x_1+x_2-4=\opt(G).
\]
Furthermore,
\begin{align*}
x_1+y_2-4
&\le\alpha\opt(G)+n\eta-4
  -(\alpha-1)q_1-(n_1-4)\eta+4(\alpha-1),\\
y_1+x_2-4
&\le\alpha\opt(G)+n\eta-4
  -(\alpha-1)q_2-(n_2-4)\eta+4(\alpha-1).
\end{align*}
Each $G_i$ has at least five vertices, so $q_i\ge n_i\ge5$, and
both error terms are non-positive. Finally,
\begin{align*}
y_1+y_2-4
&=\alpha\opt(G)+n\eta-4+4\alpha+4\eta-8\\
&\le\alpha\opt(G)+n\eta-4,
\end{align*}
because \(\alpha\le4/3\) and \(\eta<1/10\). Hence \(S\)
satisfies~\eqref{eq:prep-induction}.
\end{proof}

\subsection{Special 3-vertex cuts}

Let $a_1a_2a_3a_4a_5$ and $V_1,V_2$ be as in
Definition~\ref{def:special-three-cut}. We use the partition in
that definition; neither $G[V_1]$ nor $G[V_2]$ is required to be
connected. For $i\in\{1,2\}$, put
\[
 E_i:=\{e\in E:e\cap V_i\ne\emptyset\},\qquad
 n_i:=|V_i|,\qquad m_i:=|E_i|.
\]
Then
\[
 n=n_1+n_2+5,\qquad E_1\cap E_2=\emptyset,\qquad m_1+m_2\le m.
\]

Fix an optimal solution \(\OPT\).

Let
\(
 P:=a_1a_2a_3a_4a_5,\qquad A:=E(P)=\{a_1a_2,a_2a_3,a_3a_4,a_4a_5\}.
\)
Define \(\OPT_i:=\OPT\cap E_i\) and \(\opt_i:=|\OPT_i|\). Then
\begin{equation}\label{eq:special-cut-opt}
 \opt(G)\ge \opt_1+\opt_2+4.
\end{equation}

We use Claim~\ref{claim:separator-attachment} with
\(T=\{a_1,a_3,a_5\}\).

\paragraph{The first-side instance.}
Define
\[
 H_1:=\bigl(V_1\cup\{a_1,a_2,a_3,a_4,a_5\},E_1\cup A\bigr).
\]
Its size is
\begin{equation}\label{eq:first-side-size}
 (|V(H_1)|,|E(H_1)|)=(n_1+5,m_1+4).
\end{equation}
Since \(n_2\ge5\), \(|V(H_1)|=n-n_2\le n-5<n\).

\begin{claim}\label{claim:CLMFirstSide}
Assuming induction, one can find a feasible solution \(S_1\) for the
\((n_1+5,m_1+4)\)-instance \(H_1\) satisfying
\[
 |S_1|\le\max\{\opt_1+5,
 \alpha(\opt_1+5)+(n_1+5)\eta-4\}.
\]
\end{claim}

\begin{proof}
By Claim~\ref{claim:separator-attachment}, \(\OPT_1\) 2-connects
\(V_1\) to \(T\). Let \(J:=(V_1\cup T,\OPT_1)\).
We show that adding at most one edge of \(E_1\) to \(J\) suffices
to obtain an \(a_1\)-\(a_5\) path avoiding \(a_3\).

\smallskip
\noindent\emph{Case 1: \(J-a_3\) contains an \(a_1\)-\(a_5\) path \(Q\).}
Since the internal vertices of \(Q\) lie in \(V_1\), the union
\(P\cup Q\) is a cycle containing \(T\). After deleting any vertex,
the surviving part of this cycle is connected. Each surviving
vertex of \(V_1\) still has a path to the cycle, since at least
one of its two paths to distinct vertices of \(T\) avoids the
deleted vertex. Thus \(\OPT_1\cup A\) is feasible for \(H_1\)
and has \(\opt_1+4\) edges.

\smallskip
\noindent\emph{Case 2: \(J-a_3\) contains no \(a_1\)-\(a_5\) path.}
For \(j\in\{1,5\}\), let \(V'_j\) be the set of vertices of
\(V_1\) that can reach \(a_j\) in \(J-a_3\).
These sets are disjoint by assumption. They cover \(V_1\)
because, for every vertex of \(V_1\), at least one of its two
paths to distinct vertices of \(T\) avoids \(a_3\).

By symmetry, assume \(|V'_1|\ge |V'_5|\). Since \(|V_1|\ge5\),
we have \(|V'_1|\ge3\). By Definition~\ref{def:special-three-cut},
no edge joins \(V'_1\) to \(V_2\cup\{a_2,a_4\}\).
Hence there is an edge \(e\) from \(V'_1\) to \(V'_5\cup\{a_5\}\);
otherwise, deleting \(a_1\) and \(a_3\) would separate \(V'_1\)
from the remaining vertices, including all of \(V_2\), contrary
to the absence of a non-trivial 2-vertex cut.
By the definition of \(V'_1\) and \(V'_5\), adding \(e\) to
\(J-a_3\) yields an \(a_1\)-\(a_5\) path. The argument of Case~1
now shows that \(\OPT_1\cup A\cup\{e\}\) is feasible for \(H_1\)
and has at most \(\opt_1+5\) edges.

In either case, \(\opt(H_1)\le\opt_1+5\). Applying induction to
the subproblem of size~\eqref{eq:first-side-size} proves the claim.
\end{proof}

\paragraph{The second-side instance.}
Introduce dummy vertices \(b_1,b_2\), and let
\[
 E':=\{b_ja_k:j\in\{1,2\},\ k\in\{1,3,5\}\}.
\]
Thus $E'$ induces a \(K_{2,3}\). Define
\[
 H'_2:=\bigl(V_2\cup\{a_1,a_3,a_5,b_1,b_2\},E_2\cup E'\bigr).
\]
Its size is
\begin{equation}\label{eq:second-side-size}
 (|V(H'_2)|,|E(H'_2)|)=(n_2+5,m_2+6).
\end{equation}
Since \(n_1\ge5\), \(|V(H'_2)|=n-n_1\le n-5<n\).

\begin{claim}\label{claim:CLMSecondSide}
Assuming induction, one can find \(S_2\subseteq E_2\) that 2-connects
\(V_2\) to \(\{a_1,a_3,a_5\}\) and satisfies
\[
 |S_2|\le\max\{\opt_2,
 \alpha(\opt_2+4)+(n_2+5)\eta-8\}.
\]
\end{claim}

\begin{proof}
By Claim~\ref{claim:separator-attachment}, \(\OPT_2\) contains a
path between two distinct vertices $s,t$ of \(\{a_1,a_3,a_5\}\). Choose such a path with all internal vertices outside the separator. In
the auxiliary \(K_{2,3}\) take a four-edge path from $s$ to $t$. Adding it to \(\OPT_2\) gives a
feasible solution for \(H'_2\), so
\[
 \opt(H'_2)\le\opt_2+4.
\]
Apply induction to the \((n_2+5,m_2+6)\)-instance \(H'_2\).
Each dummy vertex has degree at least two in \(S'_2\), so \(S'_2\)
uses at least four auxiliary edges. By
Claim~\ref{claim:separator-attachment}, after deleting all auxiliary
edges, the remaining original edges 2-connect \(V_2\) to the three
separator vertices. Calling the remaining set \(S_2\), we obtain
\begin{align*}
|S_2|
&\le\max\{\opt(H'_2)-4,
 \alpha\opt(H'_2)+(n_2+5)\eta-8\}\\
&\le\max\{\opt_2,
 \alpha(\opt_2+4)+(n_2+5)\eta-8\}.
\end{align*}
\end{proof}

\begin{lemma}\label{lem:special-three-cut}
Suppose an \((n,m)\)-instance contains a special 3-vertex cut. The
reduction constructs an \((n_1+5,m_1+4)\)-instance \(H_1\) and an
\((n_2+5,m_2+6)\)-instance \(H'_2\), each with fewer than \(n\)
vertices. Assuming induction for both, one can construct a solution
satisfying~\eqref{eq:prep-induction}.
\end{lemma}

\begin{proof}
Obtain \(S_1,S_2\) from Claims~\ref{claim:CLMFirstSide} and
\ref{claim:CLMSecondSide}. Their union is feasible by
Claim~\ref{claim:separator-attachment}. Define
\begin{align*}
x_1&=\opt_1+5,&y_1&=\alpha(\opt_1+5)+(n_1+5)\eta-4,\\
x_2&=\opt_2,&y_2&=\alpha(\opt_2+4)+(n_2+5)\eta-8.
\end{align*}
Then \(|S_1\cup S_2|\le\max\{x_1,y_1\}+\max\{x_2,y_2\}\). Using
\eqref{eq:special-cut-opt}, \(n=n_1+n_2+5\), and
\(\opt_i\ge n_i+1\ge6\), we obtain
\begin{align*}
x_1+x_2
&\le\opt(G)+1
 \le\alpha\opt(G)+n\eta-4,\\
x_1+y_2
&\le\alpha\opt(G)+n\eta-4
 -(\alpha-1)\opt_1-n_1\eta+1
 \le\alpha\opt(G)+n\eta-4,\\
y_1+x_2
&\le\alpha\opt(G)+n\eta-4
 +\alpha-(\alpha-1)\opt_2-n_2\eta
 \le\alpha\opt(G)+n\eta-4,\\
y_1+y_2
&\le\alpha\opt(G)+n\eta-4
 +5\alpha+5\eta-8
 \le\alpha\opt(G)+n\eta-4.
\end{align*}
The first inequality uses~\eqref{eq:large-instance}, \(\opt(G)\ge n\),
and \(\alpha\ge6/5\); the next two use
\(\opt_i\ge n_i+1\ge6\); and the last uses
\(\alpha\le4/3\) and \(\eta<1/10\).
\end{proof}

\subsection{Reducible subsets}
\label{sec:vc-reducible-subsets}

We now prove the reduction for the sets in
Definition~\ref{def:reducible-subset}. Because \(|X|\le1/\eta\),
for fixed \(\eta\) we can
compute an optimal 2VC spanning subgraph
\(A_X\subseteq E(G[X])\) of size \(a:=a(X)\) by exhaustive search.

\begin{lemma}\label{lem:reducible-subset}
Suppose that an \((n,m)\)-instance \(G\) contains a reducible set
\(X\) with boundary \(T\). Let
\[
    R:=X\setminus T,\qquad
    q:=|E(G[X])|.
\]
The reduction produces one instance \(G'\) of size
\[
    (n',m')=(n-|R|+2,\;m-q+6).
\]
In particular, \(n'\le n-1\) and $m'\le m$, since $q\ge a(X)\ge6$. Assuming
\eqref{eq:prep-induction} for \(G'\), one can construct in polynomial
time a solution for \(G\) satisfying the same bound.
\end{lemma}

\begin{proof}
Delete \(R\) and all edges with both endpoints in \(T\), introduce two dummy vertices \(w_1,w_2\), and add all
six edges between \(T\) and \(\{w_1,w_2\}\). This gives \(G'\) with
the stated size. Since \(|R|=|X|-3\ge3\), we have
\(n'=n-|R|+2\le n-1\), so the recursive instance is strictly smaller.

Let $F_R$ and $F_O$ be the edges of $\OPT$ incident to $R$
and $V\setminus X$, respectively. Claim~\ref{claim:separator-attachment}
shows that $F_R$ 2-connects $R$ to $T$, so $|F_R|\ge a$.
The same claim shows that $F_O$ 2-connects $V\setminus X$ to $T$.
Choose an $x$--$y$ path in $F_O$ with distinct endpoints in $T$
and all internal vertices outside $T$. In the auxiliary $K_{2,3}$,
take the four-edge $x$--$y$ path through the third vertex of $T$
and both dummy vertices. These two paths form a cycle. Every
remaining vertex has two disjoint paths to $T$, so their union
with $F_O$ is 2VC by Claim~\ref{claim:separator-attachment}.
Consequently,
\begin{equation}\label{eq:reducible-opt}
    \opt(G')\le\opt(G)-a+4.
\end{equation}

Conversely, let \(S'\) be the solution returned for \(G'\). Each
dummy vertex has degree at least two in \(S'\), so \(S'\) contains at
least four auxiliary edges. Remove all auxiliary edges and add
\(A_X\). Applying Claim~\ref{claim:separator-attachment} with
\(S_1=A_X\) shows that the resulting set \(S\) is feasible for
\(G\), and
\[
    |S|\le |S'|+a-4.
\]
Writing \(q':=\opt(G')\), the inductive bound and
\eqref{eq:reducible-opt} give
\begin{align*}
|S|
&\le
\max\{q'+a-4,\,
       \alpha q'+n'\eta-4+a-4\}\\
&\le
\max\{\opt(G),\,
       \alpha\opt(G)+n\eta-4
       -(\alpha-1)(a-4)-(n-n')\eta\}\\
&\le
\max\{\opt(G),\alpha\opt(G)+n\eta-4\}.
\end{align*}
The last inequality uses \(a\ge6\) and \(n'<n\).
\end{proof}

\subsection{Completion of the preprocessing}

\begin{proof}[Proof of Lemma~\ref{lem:preprocessing}]
We use induction on \((n,m)\). Instances with
\(n<4/\eta+20\) are solved optimally. Otherwise, we delete
irrelevant edges and then reduce non-trivial 2-vertex cuts, forbidden
5-cycles, special 3-vertex cuts, and reducible subsets, in that
order. Each recursive call is on a lexicographically smaller instance
of the size stated in the corresponding lemma.

If no reduction applies, $G$ is structured and
$n\ge4/\eta+20$. The assumed algorithm therefore returns a
solution satisfying~\eqref{eq:vc-structured-bound}, namely
\[
 \max\{\opt(G),\alpha\opt(G)-2\}.
\]
Because \(n\eta\ge4\),
\[
 \alpha\opt(G)-2\le\alpha\opt(G)+n\eta-4.
\]
Thus~\eqref{eq:prep-induction} holds. Finally,
\(n\le\opt(G)\) yields the claimed
\((\alpha+\eta)\)-approximation.

For the running time, put $p(n)=\max\{1,n-6\}$.
At a two-child 2-cut reduction, the child sizes sum to $n+4$,
and each is at least five. Thus their total $p$-value is at
most $p(n)$: if one child has size five the sum is $n-6$;
otherwise it is $n-8$. At a special-3-cut reduction, both
children have at least ten vertices and their sizes sum to
$n+5$, so their total $p$-value is $n-7<p(n)$. Consequently,
the recursion has $O(n)$ leaves and branching nodes.
Between branching nodes, each one-child reduction strictly
decreases $(n,m)$. All graphs are simple and have at most the
original $n$ vertices, so a one-child chain has $O(n^3)$ steps.
Every step takes polynomial time for fixed $\eta$,
including exhaustive search on $O(1/\eta)$ vertices.
This proves a polynomial bound for the entire recursion.
\end{proof}

\section{Constructing the initial 2VCSS cover}
\label{app:vc-initial-cover}
We prove Lemma~\ref{lem:vc-initial-cover} in two steps: first
force a six-vertex component by subdivision, then impose strong
canonicity without increasing the cover size or splitting that
component. All canonicalization exchanges take place in the
original structured graph.

\subsection{Forcing a six-vertex component by subdivision}
\label{app:vc-seed}
We first ensure that the initial cover contains a component with at
least six vertices. The construction adapts the large-component
strategy used for 2ECSS~\cite{BGGHAL}. Its role here is structural:
after excluding 6-cycle components, there is always a component
other than a 4- or 5-cycle from which to start the gluing argument.
The guessed edges need not remain selected during augmentation;
what we preserve is the existence of such a component.

\begin{lemma}\label{lem:vc-seed}
Let $G$ be a 2VC graph with $n\ge6$ vertices and $m$ edges, and
let $\gamma\ge1$. Suppose a polynomial-time algorithm constructs,
for every 2VC graph $H$, a triangle-free 2-edge-cover with at most
$\gamma\opt_V(H)$ edges. Then one can construct in polynomial time
a triangle-free 2-edge-cover $F$ of $G$ containing a component with at least six
vertices and satisfying
\[
 |F|\le\gamma\opt(G)+5(\gamma-1).
\]
If the cover algorithm excludes 4-cycle components, then so does $F$.
\end{lemma}
\begin{proof}
Enumerate all sets of five edges that form a tree on six vertices.
For each such tree $T$, subdivide each of its edges once, obtaining
$G_T$, and apply the assumed cover algorithm to obtain $F_T$.
A 2-edge-cover $F_T$ of $G_T$ must contain both edges
incident to every new vertex, since that vertex has degree two.
Suppressing the five new vertices therefore gives a 2-edge-cover
$F(T)$ of $G$ with
\[
 E(T)\subseteq F(T),\qquad |F(T)|=|F_T|-5.
\]
The six original vertices of $T$ belong to one component of $F(T)$.
Only that component changes under suppression. In particular,
suppression creates neither a triangle nor a 4-cycle component.

Fix an optimal 2VCSS solution $F^*$. A spanning tree of $F^*$
contains a subtree $T^*$ on six vertices, and the enumeration
includes $T^*$. Subdividing its five edges in $F^*$ gives a 2VC
spanning subgraph of $G_{T^*}$ with $\opt(G)+5$ edges. Conversely,
suppressing the five degree-two vertices in any 2VC spanning
subgraph of $G_{T^*}$ preserves 2VC and removes five edges.
Consequently $\opt(G_{T^*})=\opt(G)+5$, and using the assumed cover algorithm,
\[
 |F(T^*)|\le\gamma(\opt(G)+5)-5.
\]
Return the smallest $F(T)$ found. All candidates contain a
six-vertex component and satisfy the required cycle restrictions.
The enumeration and suppression take polynomial time.
\end{proof}

We apply the structural transformations of the next subsection
only after suppressing the new vertices. Thus those transformations
operate on the original structured graph; the subdivided graphs
are used solely to construct covers. For the general algorithm,
Lemma~\ref{lem:trifree-2cover} supplies the cover algorithm with
$\gamma=1$. For the conditional algorithm, the assumed restricted-cover
algorithm applies to these simple auxiliary graphs with $\gamma=\mu$.
If this algorithm is supplied by a restricted matching approximation,
we use Lemma~\ref{lem:restricted-matching-cover}.

\subsection{Canonicalization}
\label{app:vc-canonicalization}
We use strong canonicity as defined in
Definition~\ref{def:strongly-canonical}.
For a 2-edge-cover \(S\), let \(\comp(S)\), \(\br(S)\), and
\(\bl(S)\) denote its numbers of connected components, bridges, and
blocks, respectively. We compare 2-edge-covers lexicographically
using the potential

\[
    \phi_{\mathrm{can}}(S):=
    \bigl(|S|,\comp(S),\br(S)+\bl(S)\bigr).
\]

Thus, decreasing the number of edges has the highest priority,
followed by decreasing the number of components and then the total
number of bridges and blocks.

We first establish the exchange operation used to eliminate blocks
with at most five vertices.

\begin{claim}
\label{clm:small-block-exchange}
Let \(S\) be a triangle-free 2-edge-cover in a structured graph \(G\), and let
\(B\) be a block of a complex component \(C\) of \(S\) with
\(|V(B)|\le5\). Then, in polynomial time, one can construct a triangle-free
2-edge-cover \(S'\) such that

\[
    \phi_{\mathrm{can}}(S')<\phi_{\mathrm{can}}(S).
\]

\end{claim}

\begin{proof}
If an edge of $B$ has both endpoints of degree at least three in
$S$, delete it. This preserves minimum degree two, and it leaves
$C$ connected because the deleted edge belongs to a block.
The component $C$ has at least five vertices, so no triangle
component is created. The first coordinate of $\phi_{\mathrm{can}}$ decreases.
We may therefore assume that every edge of $B$ has an endpoint
of degree two in $S$.

Under this assumption, a 2VC block on at most five vertices is a
cycle of length three, four, or five, or is $K_{2,3}$. To see this,
a vertex of degree at least three in $B$ can be adjacent only to
vertices of degree two. It cannot have degree four: deleting it
would leave a disconnected matching on the other four vertices,
contradicting 2-vertex-connectivity. If it has degree three, its
three neighbors have degree one in $B$ after it is deleted.
Connectivity of the remainder forces a fifth vertex adjacent
to all three. This gives
$K_{2,3}$. Otherwise all degrees in $B$ are two.

\paragraph{Leaf blocks.}
Let $v_1$ be the unique cut vertex of a leaf block $B$.
If $B=v_1v_2v_3v_1$, 2-vertex-connectivity of $G$ gives an edge
$wz$ from $\{v_2,v_3\}$ to $V(G)\setminus V(B)$.
Replace $wv_1$ by $wz$.
If $B=v_1v_2v_3v_4v_1$, the absence of a non-trivial 2-vertex
cut $\{v_1,v_3\}$ gives such an edge with $w\in\{v_2,v_4\}$;
again replace $wv_1$ by $wz$.
These operations preserve minimum degree two. If $z$ is in a
different component, they merge components. Otherwise, the
retained spanning path of $B$ and the new edge merge $B$ with
at least one bridge or block along the block-tree path from $v_1$ to $z$.
Thus the third coordinate decreases.

If $B\cong K_{2,3}$, write its two sides as
$\{u_1,u_2\}$ and $\{v_1,v_2,v_3\}$. The cut vertex must lie
in $\{u_1,u_2\}$: otherwise one of its incident edges would
have both endpoints of degree at least three in $S$.
The absence of the non-trivial cut $\{u_1,u_2\}$ gives an edge
$v_i z$ with $z\notin V(B)$. If $z$ is in a different component,
replace either $u_jv_i$ by $v_i z$. If $z\in V(C)$, replace
the edge from $v_i$ to the cut vertex. In either case both
endpoints of the deleted edge retain degree at least two after
the replacement, and the component or block count decreases
as above.

It remains to handle $B=v_1v_2v_3v_4v_5v_1$. If $v_2$ or $v_5$
has an external neighbor $z$, replace its edge to $v_1$ by
the edge to $z$. Otherwise, because the 5-cycle is not forbidden,
at least one of $v_2,v_5$ has a chord in $G[V(B)]$.
Relabelling if necessary, this chord is $v_2v_4$ or $v_2v_5$.
The absence of a non-trivial cut $\{v_1,v_4\}$ then forces
$v_3$ to have a neighbor $z$ outside $B$; the other two possible
external endpoints $v_2,v_5$ have already been excluded.
The respective spanning paths from $v_1$ to $v_3$ are
\[
 v_1v_5v_4v_2v_3
 \quad\text{and}\quad
 v_1v_2v_5v_4v_3.
\]
Replace $B$ by the appropriate path and add $v_3z$. As before,
the exchange merges components or merges blocks and bridges,
without changing the edge count.

\paragraph{Non-leaf blocks.}
Let $A_B$ be the set of vertices of $B$ incident in $S$ to
an edge outside $B$. If two of them are adjacent in $B$, their
edge is deletable, a case already handled. For a cycle of length
at most five, the remaining possibilities are a 4- or 5-cycle
with two nonadjacent cut vertices. Label these vertices $v_1,v_3$.
Every component of $C-V(B)$ has neighbors in exactly one vertex
of $B$, since otherwise it would enlarge the block. For
$j\in\{1,3\}$, let $U_j$ be the union of the vertex sets of
those components adjacent to $v_j$.

The absence of a non-trivial cut $\{v_1,v_3\}$ supplies an edge
$v_i z$ with $v_i\in V(B)\setminus\{v_1,v_3\}$ and
$z\notin V(B)$. If $z\notin V(C)$, delete an edge from $v_i$
to one of the two cut vertices and add $v_i z$. This merges
components. If $z\in U_j$ and $v_iv_j\in E(B)$, replace
$v_iv_j$ by $v_i z$. The latter operation keeps $C$ connected
and merges $B$ with blocks or bridges on the path from $v_j$
to $z$, decreasing the third coordinate of $\phi_{\mathrm{can}}$.
These cases exhaust the 4-cycle.

For a 5-cycle, the only external edges not yet handled join
$v_4$ to $U_1$ or $v_5$ to $U_3$. If either $v_2v_4$ or
$v_2v_5$ belongs to $G$, replace $B$ by the corresponding
spanning $v_1$--$v_3$ path displayed above. This saves one edge
and preserves the degree requirement and connectivity of $C$.
Otherwise $v_2$ has degree two in $G$. Since neither
$\{v_2,v_4\}$ nor $\{v_2,v_5\}$ can be the degree-two pair
of a forbidden 5-cycle, both $v_4$ and $v_5$ have additional
neighbors. The only possibilities are
\[
 N_G(v_4)\setminus\{v_3,v_5\}\subseteq U_1\cup\{v_1\},
 \qquad
 N_G(v_5)\setminus\{v_4,v_1\}\subseteq U_3\cup\{v_3\}.
\]
At least one of these additional edges is external to $B$,
by the absence of the non-trivial cut $\{v_1,v_3\}$.
If there are edges $v_4z_1,v_5z_3$ with $z_j\in U_j$, set
\[
 S'=(S\setminus\{v_3v_4,v_5v_1\})
       \cup\{v_4z_1,v_5z_3\}.
\]
The retained path $v_1v_2v_3$ and the path through $z_1,v_4,v_5,z_3$
join the two sides and merge $B$ with blocks or bridges on both
sides. Otherwise, by symmetry there are edges $v_4z_1$ and
$v_5v_3$. Replace $B$ by the spanning path
$v_1v_2v_3v_5v_4$ and the edge $v_4z_1$. This again merges
$B$ with at least one block or bridge outside it.

Finally suppose that $B$ is a non-leaf $K_{2,3}$ with sides
$\{u_1,u_2\}$ and $\{v_1,v_2,v_3\}$. The nondeletability
assumption forces its cut vertices to be exactly $u_1,u_2$.
Find $v_i z$ leaving $B$ using the absence of the non-trivial
cut $\{u_1,u_2\}$. If $z$ belongs to another component, delete
$u_1v_i$ and add $v_i z$. Otherwise $z$ lies on the side of
some $u_j$; delete $u_jv_i$ and add $v_i z$.
The remaining 4-cycle in $B$, the retained edge at $v_i$,
and the path through $z$ merge $B$ with a block or bridge
outside it. Thus $\phi_{\mathrm{can}}$ decreases.

Every exchange leaves each affected old component connected or
merges it with another component. Consequently no triangle
component is introduced. All choices are found in polynomial
time, completing the proof.
\end{proof}

We can now construct a strongly canonical 2-edge-cover.

\begin{lemma}
\label{lem:strongly-canonical}
Given a triangle-free 2-edge-cover \(F\) in a structured graph
\(G=(V,E)\) outside the exhaustive-search base case, one can compute in polynomial time a strongly canonical
2-edge-cover \(S\) such that

\[
    |S|\le |F|.
\]

\end{lemma}

\begin{proof}
Initialize \(S:=F\). As long as \(S\) is not strongly canonical, we
apply one of the following operations.

\begin{enumerate}
\item Suppose that \(S\) contains a non-cycle component \(C\)
with at most six edges or at most five vertices. First, if
$|V(C)|\le5$ and $|E(C)|>6$, delete an edge whose endpoints
both have degree at least three. Such an edge exists: the
classification in the proof of Claim~\ref{clm:small-block-exchange}
shows that otherwise a 2VC graph on at most five vertices is a
cycle or $K_{2,3}$; the only complex 2-edge-cover on at most
five vertices is the six-edge bowtie. In the present case $C$
is therefore 2VC, so deleting the edge keeps it connected.
This preserves minimum degree two and decreases $\phi_{\mathrm{can}}$.
We can consequently assume $|E(C)|\le6$. Since \(C\) has at most six edges and \(S\) contains
no triangle component, the possible pairs
\(        \bigl(|V(C)|,|E(C)|\bigr)
   \)
are
\(        (4,5),\qquad (4,6),\qquad (5,6).
   \)

If \(C\) consists of a cycle together with at least one chord
\(e\), choose an edge
\[
    f\in\delta_G(V(C)).
\]
Replacing \(e\) by \(f\) preserves the 2-edge-cover property and
decreases \(\comp(S)\).

Otherwise, \(C\) is either a bowtie or a \(K_{2,3}\).

Suppose that \(C\) is a bowtie formed by the triangles
\[
    uv_1v_2u
    \qquad\text{and}\qquad
    uv_3v_4u.
\]
Since \(u\) is not a cut vertex of \(G\), there is an edge
\(wz\in E\setminus S\) with
\[
    w\in\{v_1,v_2,v_3,v_4\},
    \qquad z\notin V(C).
\]
Replacing \(wu\) by \(wz\) preserves the 2-edge-cover property
and decreases \(\comp(S)\).

Suppose instead that \(C\cong K_{2,3}\), with bipartition
\[
    \{u_1,u_2\}
    \quad\text{and}\quad
    \{v_1,v_2,v_3\}.
\]
Since \(\{u_1,u_2\}\) is not a non-trivial 2-vertex cut, there is
an edge \(v_i z\in E\setminus S\) for some
\(i\in\{1,2,3\}\) and \(z\notin V(C)\). Replacing \(v_i u_1\)
by \(v_i z\) preserves the 2-edge-cover property and decreases
\(\comp(S)\).

\item Suppose that a block \(B\) of a complex component of \(S\)
contains at most five vertices. Apply
Claim~\ref{clm:small-block-exchange} and replace \(S\) by the
resulting 2-edge-cover \(S'\).

\end{enumerate}

Every operation preserves the 2-edge-cover property and strictly
decreases \(\phi_{\mathrm{can}}(S)\). Since the entries of \(\phi_{\mathrm{can}}(S)\) are
nonnegative integers bounded polynomially in the input size, only
polynomially many operations can be performed.

When the procedure terminates, every component with at most six
edges or at most five vertices is a cycle, and
every block of every complex component contains at least six
vertices. Therefore, the resulting 2-edge-cover \(S\) is strongly
canonical. Moreover, the first coordinate of \(\phi_{\mathrm{can}}\) never
increases, and hence
$
    |S|\le |F|.
$

\end{proof}

\begin{corollary}\label{cor:vc-canonical-no-four}
Canonicalization in Lemma~\ref{lem:strongly-canonical} never
splits the vertex set of an old component among different new
components and never creates a new 4-cycle component. In particular,
it preserves the existence of a component with at least six
vertices and preserves the absence of 4-cycle components.
\end{corollary}
\begin{proof}
In the small-component step, every non-cycle component is merged
with another component. In the small-block step, deleting a single
block edge leaves its component connected, since that edge lies
on a cycle. The replacement by a spanning path also keeps the
vertices of the block connected. The remaining exchanges either
join two components or reconnect the parts of the same component
by the displayed external edges. In particular, in the non-leaf
5-cycle case with two external edges, the retained path
$v_1v_2v_3$ and the path through $v_4v_5$ and the two external
edges reconnect both sides of the block. No operation creates a
component on a proper subset of an old component.
A complex component of a 2-edge-cover has at least five vertices,
so these operations cannot turn one into a 4-cycle component.
The extra deletion step for a component on at most five vertices
also keeps it connected and is used only when it has more than six
edges, hence on exactly five vertices. Thus no new 4-cycle component
is created, and a six-vertex component can only grow.
\end{proof}

\subsection{Proof of the initialization bound}
\begin{proof}[Proof of Lemma~\ref{lem:vc-initial-cover}]
Apply Lemma~\ref{lem:vc-seed} and choose the smallest cover
obtained from the enumerated subdivision instances. The result
is a triangle-free cover $F$ with a component on at least six
vertices and
\[
 |F|\le\gamma\opt(G)+5(\gamma-1).
\]
Apply Lemma~\ref{lem:strongly-canonical} in the original structured
graph, after suppressing the subdivision vertices. It produces a
strongly canonical cover $S_0$ with $|S_0|\le|F|$.
Corollary~\ref{cor:vc-canonical-no-four} preserves the six-vertex
component condition and, when required, the absence of 4-cycle
components. The subdivision instances have the sizes stated in
Lemma~\ref{lem:vc-seed}, and both stages take polynomial time.
\end{proof}

\section{Bridge covering for Algorithm B}
\label{app:ecss-B-bridge-covering}
We prove Theorem~\ref{lem:ecss-cover-A}. Throughout this appendix,
the partial solution satisfies the hypotheses of that theorem and costs use
assignment B. We retain the common bridge-covering notation of
Section~\ref{sec:ecss-bridge-covering}.

Apply the common bridge-covering tools of
Section~\ref{sec:ecss-bridge-covering}, with the following
assignment-B reductions and final cases.  The main additional difficulty in Algorithm B is the smaller credit
assigned to 4-cycle components. Under assignment A, every internal
part of a normalized chain contributes at least one credit toward
the added edges, after accounting for paired singletons. Under
assignment B, however, a 4-cycle component has only $4/5$ credit,
so this accounting leaves a deficit of $1/5$ when such a component
occurs internally.

Our main task is therefore to handle chains containing 4-cycles
by finding additional savings in the exchange. We first eliminate
a 4-cycle that has neighbors both in a block and outside that block
of its unique neighboring component. This excludes internal
4-cycles from pseudo-edges starting in blocks. We then handle a
4-cycle occurring in the second pseudo-edge of the remaining
chain.
After any split requiring restoration, repeat the preceding small-cycle
reductions as specified in the proof of
Theorem~\ref{thm:ecss-bridge-covering}.

\paragraph{A 4-cycle meeting a block and the rest of its neighboring component.}
\begin{claim}
\label{clm:ecss-local-four-cycle}
Under assignment $B$, suppose a 4-cycle $L$ has a neighbor
in a block $B$ of $C$ and a neighbor in $V(C)\setminus V(B)$.
Then there is a cost-nonincreasing exchange eliminating $L$
as a component and creating no new bridge.
The output is canonical for Algorithm B and preserves the blocks
in $\mathcal L$ and the surviving primitive 4-cycles. It satisfies
$W_B(S')>W_B(S)$ and $s_B(S')<s_B(S)$, and hence
$\phi_B(S')<\phi_B(S)$.
\end{claim}
\begin{proof}
The unique neighboring component of $L$ is $C$.
Let $X_B,X_O\subseteq V(L)$ be the vertices having neighbors
in $B$ and in $C-B$, respectively.
A 3-matching from $L$ to $C$ gives $|X_B\cup X_O|\ge3$.
Some $x\in X_B$ and $y\in X_O$ are consecutive on $L$:
otherwise their two cycle neighbors would belong to neither
set, contradicting this inequality.
Choose edges $xp,yz$ with $p\in B$, $z\in C-B$, and put
\[
 S'=(S\setminus\{xy\})\cup\{xp,yz\}.
\]
The new path through $L$ forms a cycle with a $p$--$z$ path
in $C$. It joins $L$ to the block containing $B$.
If $z$ is lonely, the cost change is at most
$1-4/5-1/5=0$; if it belongs to another block, the bound
is $1-4/5-1<0$. The new block contains $V(B)$ and all four
vertices of $L$, so it belongs to $\mathcal L$ and strictly
increases $W_B$. Thus the exchange strictly decreases $\phi_B$.
\end{proof}

After exhausting this reduction, a pseudo-edge from a block
to the rest of $C$ cannot contain a 4-cycle internally.
Indeed, the unique-neighbor assumption forces any pseudo-edge
using a 4-cycle to consist of two edges through that cycle.
Thus Claim~\ref{clm:ecss-internal-accounting} applies to all
pseudo-edges starting in blocks under assignment $B$.

\subsection{Completion of the exchange}
\begin{proof}[Proof of Theorem~\ref{lem:ecss-cover-A}]
Apply Lemma~\ref{lem:ecss-longest-path} and
Claim~\ref{clm:ecss-escape-four}.
If the resulting chain uses no 4-cycle, its effective edge
cost is one. It either joins two blocks or covers at least
five lonely vertices, so~\eqref{eq:ecss-B-budget} applies.

A 4-cycle can occur only in the second pseudo-edge of the
two-edge chain. Write the first pseudo-edge as
$\rho:B\leftrightarrow v_j$, put $p=v_{j-1}$, and let
$L$ be the internal 4-cycle of the second pseudo-edge.
Its other endpoint lies outside $B\cup\{v_1,\ldots,v_a\}$,
with $a$ as in Claim~\ref{clm:ecss-escape-four}.
Recall that $L$ has no neighboring component other than $C$.

Choose a 3-matching from $L$ to $C$ saturating $p$.
This is possible without fixing its endpoint in $L$:
if a matching misses $p$, replace the matching edge at a
neighbor of $p$ by the edge to $p$, or replace any edge if
that neighbor is unmatched.
Write its edge at $p$ as $pu$. Another matching edge $xw$
has $x$ consecutive to $u$ on $L$ and $w\ne p$.
Use $L-ux$ as the shortcut path.

If $pw$ is a bridge of $C$, replace it by the path through $L$:
\[
 S'=(S\setminus\{pw,ux\})\cup\{pu,xw\}.
\]
The edge count is unchanged. Four new lonely vertices receive
$4/5$ credit, exactly the credit released by $L$. The old blocks
other than $L$ remain unchanged. Thus $W_B$ is unchanged and
$s_B$ decreases by one, so $\phi_B$ strictly decreases despite
the increase in the number of bridges.

If the path from $B$ to $w$ contains $v_j$, put
\[
 S'=(S\setminus\{pv_j,ux\})
       \cup E(\rho)\cup\{pu,xw\}.
\]
After paying for the internal components of $\rho$, the edge
increase is one. The cycle uses the existing block $B$ and
covers at least one lonely vertex, giving
$1-4/5-1/5\le0$.
An endpoint $w$ in $B$ is already handled by
Claim~\ref{clm:ecss-local-four-cycle}.

Since $v_1,v_2,v_3$ have degree two, the only remaining
possibility is $j=4$, $p=v_3$, and $w=v_1$.
Consider an edge $tz$ of $L$ to outside
$B\cup\{v_1,\ldots,v_4\}$, whose existence follows from
the original second pseudo-edge.
If $t$ is a shortcut partner of $u$, the preceding forward
case applies. For opposite shortcut endpoints, replace all
of $E(L)$ by the chosen Hamiltonian path, rather than deleting
a single cycle edge; the net edge count is the same.
Otherwise $t=u$ or $t$ is opposite $u$;
in either case $t$ is consecutive to $x$.
We can therefore use the path $L-xt$ between $v_1$ and $z$.

If a pseudo-edge joins $B$ to $v_2$, combine it with this
path and delete $v_1v_2$. The preceding forward calculation
applies. Otherwise
$N_{H_C}(B)\setminus B=\{v_1,v_3,v_4\}$.
Choose pseudo-edges $\rho_3,\rho_4$ from $B$ to $v_3,v_4$.
If their internal components are disjoint, put
\[
 S'=(S\setminus\{v_0v_1,v_3v_4,xt\})
       \cup E(\rho_3)\cup E(\rho_4)\cup\{xv_1,tz\}.
\]
Its effective edge increase is one; the new cycle contains
$B$ and at least four lonely vertices. Thus its cost change
is at most $1-4/5-4/5<0$.

If $\rho_3,\rho_4$ share an internal component, this means that $\rho_4$ has an internal component. In this case it is enough to set $S':=S\cup E(\rho_4)$. Note that each vertex  of these internal components that is in a path between to endpoint of $E(\rho_4)$ in that component also becomes part of the new block. Hence, we also release at least $1/5$ credit from these components.
\[\cost(S')-\cost(S)\le 1-\frac{4}{5}-\frac{1}{5}.\]

All exchanges preserve degree at least two and the blocks in
$\mathcal L$. Except for the bridge-path replacement already
accounted for, they enlarge an existing block or create a block
containing the starting block and additional vertices. Such an
exchange strictly increases $W_B$. The bridge-path replacement
decreases $s_B$. Thus every completed exchange strictly decreases
$\phi_B$ and does not increase cost.
\end{proof}

\section{Auxiliary augmentation proofs for 2VCSS}
\label{app:vc-augmentation-tools}
We give the path-extension, chain-normalization, and 6-cycle
arguments deferred from Section~\ref{sec:vcss}. All standing
structural assumptions and the chosen credit assignment of that
section remain in force.

\subsection{Extending a joining path}
\label{app:vc-path-extension}
The endpoint conditions P1--P4 are defined before
Claim~\ref{clm:merging-path}. We include the proof to record
explicitly that an endpoint in a component other than a 4- or
5-cycle can remain fixed throughout the extension.

\begin{proof}[Proof of Claim~\ref{clm:merging-path}]
Suppose P4 fails. Apply Lemma~\ref{lem:shortcutpath} to the edge
$u_ku_R$. It gives a shortcut path $Q$ in $C_R$ with external
matching $\{au_k,bw\}$. Replace $u_ku_R$ by $u_ka$.
If $w$ belongs to an internal component or to $C_L$, the adjusted
path satisfies P4. Otherwise append $Q$ and $bw$; its new
endpoint component is outside the current path. This incorporates
$C_R$ and preserves P1 and P2. Treat P3 symmetrically when needed.
An adjustment that does not extend the path settles that endpoint;
subsequent extension at the other end retains its return vertex.
There are at most $\comp(S)$ extensions. If $C_L$ is neither a
4-cycle nor a 5-cycle, P3 imposes no condition and only the right
end is changed.
\end{proof}

\subsection{Normalizing a chain sequence}
\label{app:vc-chain-normalization}
The first step is analogous to removing repeated internal parts
in Claim~\ref{clm:ecss-normalize}. The remaining cases enforce
the distinct-entry-and-exit condition needed for 2VCSS and check
the corresponding credit and invariant bounds.

\begin{proof}[Proof of Claim~\ref{clm:IntersectionChain2VCSS}]
Write $Q=q_0q_1\cdots q_t=z$ for the supporting path. If a
component is internal to both $\rho_i$ and $\rho_j$, with $i<j$,
concatenate the prefix of $\rho_i$ up to that component and the
suffix of $\rho_j$ after it. Remove repeated internal components
from this new pseudo-edge, and omit the intervening part of the
chain. Its endpoints are $u_{i-1}$ and $v_j$, so the chain
conditions remain satisfied. Each such operation shortens the
chain. We may therefore assume that its internal components are
pairwise distinct.

Suppose a small component $D$ is entered and left at the same
vertex $x$, and choose its first occurrence $\rho_i$. Since $D$
has exactly one neighboring component, and $\rho_i$ joins vertices
of $C$, this neighbor is $C$. In particular, $D$ is the only
internal component of $\rho_i$, and all its external edges end
in $C$.

If $i=1$, apply Lemma~\ref{lem:shortcutpath} to the edge from
$D$ to $u_0\in V(B)\setminus\{v_0\}$. It gives a shortcut
path of $D$ with an external matching into $C$, one endpoint of
which is $u_0$. Replacing $D$ by that path and adding the matching
adds one net edge. The resulting block contains $B$ and can use
its block credit, so the cost change is at most
$1-\cre_V(D)<0$.

Assume $i>1$, and write
\[
 E(\rho_i)=\{q_jx,xq_r\},\qquad
 v_{i-1}=q_{j+1},\qquad v_i=q_r,
 \qquad r\ge j+2.
\]
If a vertex of $D-x$ has an edge to $q_j$ or $q_r$, replace the
corresponding external edge of $\rho_i$; this normalizes its two
endpoints in $D$. Otherwise apply Lemma~\ref{lem:shortcutpath}
to $xq_j$. Its matching edge to $q_j$ must still use $x$.
The other edge is $x'w$ with $x'\ne x$ and
$w\notin\{q_j,q_r\}$. Let $R$ be the resulting spanning
$x$--$x'$ shortcut path of $D$.

\begin{description}
\item[Case N1: the path from $q_j$ to $w$ has an edge of a block.]
Here and below, use the unique path in the block tree, replacing
its passage through each block by a path inside that block. Set
\[
 S'=(S\setminus E(D))\cup E(R)\cup\{q_jx,x'w\}.
\]
The new block absorbs an old block, so its credit is already
available. The cost change is at most $1-\cre_V(D)<0$.

\item[Case N2: $q_jw$ is a bridge.]
Exclude Case N1 and use the same replacement, deleting $q_jw$
as well. The edge count is unchanged. The old bridge is replaced
by a path with $|V(D)|+1$ edges, all of which are bridges.
The cost change is
\[
 |V(D)|/5-\cre_V(D)<0.
\]

\item[Case N3: the bridge path from $q_j$ to $w$ contains $q_{j+1}$.]
Exclude Cases N1 and N2. Shorten the chain by removing the part of chain after $\rho_{i-1}$,
and append the pseudo-edge with external edges $q_jx,x'w$ and
endpoint $w$. Apply its chain exchange, and replace $D$ by $R$
in the same operation. If the new chain uses $a$ internal
components, its edge increase is $a$. Its new block contains all vertices of $B$,
and every other internal component releases at least one credit.
Thus the cost change is at most
\[
 a-(a-1)-\cre_V(D)=1-\cre_V(D)<0.
\]

\item[Case N4: none of Cases N1--N3 applies.]
Set
\[
 S'=(S\setminus E(D))\cup E(R)\cup\{q_rx,x'w\}.
\]
The bridge path from $w$ to $q_j$ has at least two edges and
approaches $q_j$ from the side opposite $q_{j+1}$. The route
from $q_j$ to $q_r$ has at least two further edges. If the
combined route traverses a block, its credit pays for the new
block. Otherwise at least four bridges cease to be bridges.
In the latter, weaker accounting,
\[
 \cost_V(S')-\cost_V(S)
 \le1+1-\frac45-\cre_V(D)\le0.
\]
At equality the two components are merged.
\end{description}
All newly formed blocks in these exchanges either contain an old
block or contain the small cycle's vertices and at least two
vertices of $C$. They therefore have at least six vertices.
The bridge replacement in N2 changes no old block. No new cycle
component on four or five vertices is created. The successful
outputs satisfy the invariant; otherwise a repeated component or
a coincident entry and exit has been removed. The number of such
obstructions decreases, proving the polynomial-time claim.
\end{proof}

\subsection{Cycle-edge chains of 6-cycle components}
\label{app:vc-six-cycle-chains}
We use the cycle-edge-chain approach of~\cite{JKN2026}. The proof below records the exchanges
under both credit assignments of this paper, including the
preservation of the augmentation invariant.

\begin{proof}[Proof of Lemma~\ref{lem::annoying6cycles}]
All components used in this lemma are 6-cycles. Their credit is
$6\lambda\ge12/7$, so the estimates below apply to both versions.
The operations only merge these components and create no 4-cycle.

    We say that a sequence $\langle C_1,e_1,C_2,e_2,\ldots,e_{k-1},C_k \rangle$ is a \emph{cycle-edge chain} if
    \begin{itemize}
        \item $C_i$'s are distinct 6-cycle components of $S$,
        \item $e_i=u_iv_{i+1}$ is an edge in $E(G)\setminus S$, where $u_i\in C_i$ and $v_{i+1}\in C_{i+1}$,
        \item $\{e_1,\ldots,e_{k-1}\}$ is a matching (in particular, $u_j\neq v_j$ for every $1<j<k$).
    \end{itemize}
    Moreover, we say that such a cycle-edge chain is \emph{nice} if $\{u_{k-1},v_{k-1}\}$ is a shortcut pair of $C_{k-1}$.

    In order to prove the lemma, we start by constructing a cycle-edge chain with $k=3$.
    Let $C_2$ be an arbitrary $6$-cycle component and let $\{x_1,x_2\}$ be its shortcut pair with the matching $\{x_1y_1, x_2y_2\}$, where $y_1$ and $y_2$ belong to distinct $6$-cycle components $C_1$ and $C_3$, respectively. In this case, $\langle C_1,x_1y_1,C_2,x_2y_2,C_3 \rangle$ is a nice cycle-edge chain.

    We now use the following claims either to extend the cycle-edge chain or to obtain the desired $S'$.

    \begin{claim}\label{claim:VeryNice}
        Given a nice cycle-edge chain $\langle C_1,e_1,C_2,\ldots,e_{k-1},C_k \rangle$, in polynomial time we can compute either a longer (not necessarily nice) cycle-edge chain or a strongly canonical $2$-edge-cover $S'$ with fewer connected components than $S$ such that $\cost_V(S')\le \cost_V(S)$.
    Whenever a cover $S'$ is returned, it preserves the augmentation
invariant, including $n_4(S')\le n_4(S)$, and strictly decreases
$\phi_V$ because its cost does not increase and its component
count decreases. 
\end{claim}
    \begin{proof}
        Let $\{x_1y_1, x_2y_2\}$ be the matching corresponding to the shortcut pair $\{x_1,x_2\}$ in $C_k$ such that $y_1$ and $y_2$ belong to distinct $6$-cycles. Let $P_{x_1 x_2}$ denote the corresponding shortcut path.

        We may assume that $v_k\notin \{x_1,x_2\}$ or $e_{k-1}\in \{x_1y_1,x_2y_2\}$. Indeed, otherwise, without loss of generality, $v_k=x_1$ and $y_1\neq u_{k-1}$. If $y_2\notin V(C_{k-1})$, we simply redefine $y_1:=u_{k-1}$. If $y_2=u_{k-1}$, we redefine $v_k:=x_2$. Finally, if $y_2\in V(C_{k-1})\setminus \{u_{k-1}\}$, then $S':=(S\setminus E(C_k))\cup \{e_{k-1},x_2y_2\}\cup P_{x_1x_2}$ satisfies that
        \begin{align*}
        \cost_V(S') &\le\cost_V(S) + |S'|-|S| + 2 - \cre_V(C_{k-1}) - \cre_V(C_{k}) \\
        &\le \cost_V(S) + 3 - 2 \cdot 6 \cdot \frac{2}{7} \\
        &< \cost_V(S),
        \end{align*}
        and hence it is a desired strongly canonical $2$-edge-cover.

        Since $y_1$ and $y_2$ are assumed to belong to different 6-cycles, at least one of them, say $y_2$, is not contained in $V(C_{k-1})$.
        It follows that $x_2\neq v_k$, for otherwise, the above argument would imply that $e_{k-1}=x_2y_2$, contradicting $y_2\notin V(C_{k-1})$.

        We consider the following cases separately.

        \begin{enumerate}
        \item
        Suppose that $y_2 \not\in \bigcup_{i=1}^{k-1} V(C_{i})$, that is, $y_2 \in V(C_{k+1})$, where $C_{k+1}$ is a 6-cycle component of $S$ distinct from $C_1,\ldots,C_k$.
        In this case, we obtain a longer cycle-edge chain $\langle C_1,e_1,\ldots,C_k,e_k,C_{k+1} \rangle$,
        where $e_k := x_2y_2$.
        \item
            Suppose that $y_2 \in V(C_j)$ for some $j \in \{1, 2, \dots , k-2\}$.
            Let $P$ be the shortcut path in $C_{k-1}$, and
            set
            $S':=(S\setminus E(C_{k-1}))\cup P \cup \{e_j, \dots , e_{k-1}\} \cup \{x_2 y_2\}$.
            One can see that $S'$ is a strongly canonical $2$-edge-cover with fewer connected components than $S$. In $S'$, there is a large connected component $C'$ that contains all the vertices in $C_j,\ldots,C_k$.
            Note that $C'$ is a large bridgeless connected component that has at most two blocks:
            it has two blocks if $y_2 = u_j$, and one block otherwise, and hence its contribution to the credit is at most $3$. Therefore,
            \begin{align*}
              \cost_V(S') &\le \cost_V(S)+|S'|-|S|+3-\sum_{i=j}^k\cre_V(C_i)  \\
                        &\le \cost_V(S)+(k-j)+3-6\cdot\frac{2}{7}\cdot (k-j+1) \\
                        &\le \cost_V(S)+2+3-\frac{12}{7}\cdot 3 \\
                        &<\cost_V(S),
            \end{align*}
        which shows that $S'$ is a desired strongly canonical $2$-edge-cover.
        \end{enumerate}
        Since $y_2\notin V(C_{k-1})$, only the above two cases need to be considered, completing the proof of the claim.
    \end{proof}

    \begin{claim}\label{claim:Nice}
Given a cycle-edge chain $\langle C_1,e_1,\ldots,e_{k-1},C_k\rangle$
with $k\ge3$, one can compute in polynomial time either a longer
cycle-edge chain or a strongly canonical cover $S'$ with fewer
components and $\cost_V(S')\le\cost_V(S)$.
Whenever a cover $S'$ is returned, it preserves the augmentation
invariant, including $n_4(S')\le n_4(S)$, and strictly decreases
$\phi_V$ because its cost does not increase and its component
count decreases.
\end{claim}
\begin{proof}
Choose a shortcut pair $\{x_1,x_2\}$ of $C_k$, a shortcut path
$Q$, and an external matching $\{x_1y_1,x_2y_2\}$ whose external
endpoints lie in distinct 6-cycle components. The adjustment in
Claim~\ref{claim:VeryNice} either gives a successful exchange or
ensures that $v_k\notin\{x_1,x_2\}$ or that $e_{k-1}$ is one of
these matching edges. This adjustment keeps $u_{k-1}$ fixed;
only the endpoint $v_k$ of the last connecting edge may change.
Relabel the matching so that $y_2\notin V(C_{k-1})$. Then
$x_2\ne v_k$.

If $y_2$ lies outside the components of the cycle-edge chain, append its component using
$x_2y_2$. If $y_2\in V(C_j)$ for some $j\le k-2$, consider
adding $e_j,\ldots,e_{k-1},x_2y_2$. This merges
$r=k-j+1$ cycle components. When $y_2\ne u_j$, their union is
2VC, and the cost change is at most
\[
 r+2-r\cdot\frac{12}{7}\le3+2-3\cdot\frac{12}{7}<0.
\]
When $y_2=u_j$, the union has two blocks and total credit three.
For $j\le k-4$, we have $r\ge5$, so the cost change is at most
\[
 r+3-r\cdot\frac{12}{7}\le5+3-5\cdot\frac{12}{7}<0.
\]
Thus only $y_2=u_j$ with $j\in\{k-2,k-3\}$ and $j\ge1$
remains.

If $x_1=v_k$, then $y_1=u_{k-1}$. Replace $C_k$ by $Q$ and
add $e_j,\ldots,e_{k-1},x_2y_2$. This saves one edge compared
with the preceding construction, so for $a=k-j\in\{2,3\}$
its cost change is at most
\[
 a+3-(a+1)\cdot\frac{12}{7}\le-\frac17.
\]
We may assume from now on that $x_1\ne v_k$. Either matching
edge can now be used as the outgoing edge of the terminal
component. Apply the preceding extension and return tests also
to $x_1y_1$. If none succeeds, the two external endpoints lie
in distinct components and have one of the following forms.

\begin{enumerate}
\item One endpoint, say $y_2$, is $u_{k-2}$, and
$y_1\in V(C_{k-1})$. Reorder the final two components to obtain
\[
 \langle C_1,e_1,\ldots,C_{k-2},
          y_2x_2,C_k,x_1y_1,C_{k-1}\rangle.
\]
The unchanged entry vertex of $C_{k-2}$ differs from its exit
$u_{k-2}$, and the two vertices used in $C_k$ form the shortcut
pair $\{x_2,x_1\}$. This is a nice cycle-edge chain with the same
components. Apply Claim~\ref{claim:VeryNice}.

\item The endpoints are $y_1=u_{k-2}$ and $y_2=u_{k-3}$,
up to interchanging their indices. This case requires $k\ge4$.
Set
\[
 S'=(S\setminus E(C_k))\cup E(Q)
       \cup\{e_{k-3},x_1y_1,x_2y_2\}.
\]
The components $C_{k-3},C_{k-2},C_k$ are merged. The new
component has two blocks: the retained $C_{k-3}$ and the block
formed by $C_{k-2}$ and the added path through $C_k$.
The net edge increase is two, and therefore
\[
 \cost_V(S')-\cost_V(S)\le2+3-3\cdot\frac{12}{7}<0.
\]

\item The endpoints satisfy $y_2=u_{k-3}$ and
$y_1\in V(C_{k-1})\setminus\{v_{k-1}\}$. Set
\[
 S'=(S\setminus E(C_k))\cup E(Q)
       \cup\{e_{k-3},e_{k-2},x_1y_1,x_2y_2\}.
\]
This merges the last four components. The distinct entry and
exit vertices in $C_{k-2}$ and $C_{k-1}$ place both cycles
in the new block; $C_{k-3}$ is the only other block.
The net edge increase is three, giving
\[
 \cost_V(S')-\cost_V(S)\le3+3-4\cdot\frac{12}{7}<0.
\]

\item The endpoints are $y_1=v_{k-1}$ and $y_2=u_{k-3}$.
Reorder the last three components using the cycle-edge chain
\[
 \langle C_1,\ldots,C_{k-3},
 u_{k-3}x_2,C_k,v_ku_{k-1},C_{k-1},
 v_{k-1}u_{k-2},C_{k-2}\rangle.
\]
The edges $v_ku_{k-1}$ and $v_{k-1}u_{k-2}$ are the old
connecting edges traversed in reverse. At $C_k$, the entry $x_2$
differs from $v_k$; at $C_{k-1}$, the entry $u_{k-1}$ differs
from $v_{k-1}$. Thus this is a valid cycle-edge chain.

Apply the matching adjustment and the preceding extension and
return tests to its terminal component $C_{k-2}$. If they do
not already give a longer cycle-edge chain, a successful exchange, or a
nice cycle-edge chain, the only remaining form is this fourth case again.
In the new order, the penultimate entry vertex is $u_{k-1}$
and the exit of the component three positions from the end is
$u_{k-3}$. Hence there is a shortcut path $Q'$ in $C_{k-2}$
with matching edges
\[
 x'_1u_{k-1},\qquad x'_2u_{k-3}.
\]
Replace $C_k$ and $C_{k-2}$ by $Q$ and $Q'$, and add these
two edges together with $x_1v_{k-1},x_2u_{k-3}$. These paths
join $u_{k-3}$ to the distinct vertices $v_{k-1},u_{k-1}$
of $C_{k-1}$. Consequently their union with $C_{k-1}$ is 2VC;
the retained cycle $C_{k-3}$ is attached at $u_{k-3}$.
The merged component has two blocks, and its net edge increase
is two. In particular,
\[
 \cost_V(S')-\cost_V(S)\le2+3-4\cdot\frac{12}{7}<0.
\]
\end{enumerate}
All new blocks contain at least six vertices. No component other
than the listed 6-cycles is altered. There is at most one additional
matching analysis after reordering, and each operation takes
polynomial time. This proves the claim.
\end{proof}

    Since the length of a cycle-edge chain is $O(n)$, by applying Claim~\ref{claim:Nice} repeatedly,
    we obtain a desired strongly canonical $2$-edge-cover in polynomial time.
\end{proof}
\paragraph{AI methodology.} All results, algorithms, proofs, and technical arguments in this paper are the author’s own; the author had complete proofs and a first draft before using any AI tool. The author used OpenAI’s ChatGPT to improve the organization, exposition, and presentation of this draft throughout the paper, and to produce figures following the author’s detailed specifications. The tool also helped with the numerical calculations for the author’s bounds in Sections 3.3, 4.3, 8.4, and 9.9. It did not contribute research ideas. The author verified the correctness and originality of all content, including references.

\clearpage
\begingroup
\makeatletter
\@fileswfalse
\let\hyper@natanchorstart\@gobble
\let\hyper@natanchorend\relax
\makeatother
\InputIfFileExists{\jobname.bbl}{}{}
\endgroup
\end{document}